\documentclass[
reprint,
superscriptaddress,
nobibnotes,
 aps,
 prx,
]{revtex4-2}

\usepackage{graphicx}
\usepackage{mathtools}
\usepackage{amsthm,amssymb}
\usepackage{braket}
\usepackage{dsfont}
\usepackage[colorlinks=true, allcolors=blue]{hyperref}
\usepackage{cleveref}
\usepackage{acro}
\usepackage{algorithm,algpseudocode}
\usepackage{array}
\usepackage{tabularx}
\usepackage{tikz}
\usepackage{circuitikz}
\usetikzlibrary{patterns}
\usepackage{pgfplots}
\pgfplotsset{compat=newest}
\usetikzlibrary{arrows.meta,decorations.pathmorphing,calc}

\newtheorem{theorem}{Theorem}
\newtheorem{definition}[theorem]{Definition}
\newtheorem{corollary}[theorem]{Corollary}
\newtheorem{lemma}[theorem]{Lemma}
\newtheorem{assumption}[theorem]{Assumption}
\newtheorem{problem}[theorem]{Problem}

\DeclareAcronym{AA}{short=AA, long=amplitude amplification,}
\DeclareAcronym{AE}{short=AE, long=amplitude estimation,}
\DeclareAcronym{QC}{short=QC, long=quantum computer,}
\DeclareAcronym{HS}{short=HS, long=Hamiltonian simulation,}
\DeclareAcronym{BE}{short=BE, long=block encoding,}
\DeclareAcronym{FT}{short=FT, long=Fourier transform,}
\DeclareAcronym{FFT}{short=FFT, long=fast Fourier transform,}
\DeclareAcronym{QSP}{short=QSP, long=quantum signal processing,}
\DeclareAcronym{QSVT}{short=QSVT, long=quantum singular value transformation,}
\DeclareAcronym{LCU}{short=LCU, long=linear-combination-of-unitaries,}
\DeclareAcronym{SOSSA}{short=SOSSA, long=sum-of-squares spectral amplification,}
\DeclareAcronym{QSV}{short=QSV, long=Quantum Spectral Verification,}
\DeclareAcronym{CMS}{short=CMS, long=Chebyshev-Markov-Stieltjes,}

\newcommand{\ketbra}[2]{|#1\rangle\!\langle#2|}
\newcommand{\diag}{\operatorname{diag}}
\newcommand{\rank}{\mathrm{rank}}

\makeatletter
\def\switch@array{}
\makeatother

\begin{document}

\title{Experimentally Certifiable Quantum Advantage for Oscillator Model Verification}

\author{Malte Schade}
\email{mschade@ethz.ch}
\affiliation{Institute of Geophysics, ETH Zürich, 8092 Zürich, Switzerland}

\author{Rolando D. Somma}
\email{rsomma@google.com}
\author{Guang Hao Low}
\author{Ryan~Babbush}
\affiliation{Google Quantum AI, Venice, CA 90291, USA}

\author{Scott Keating}
\affiliation{Institute of Geophysics, ETH Zürich, 8092 Zürich, Switzerland}

\author{Cyrill Bösch}
\affiliation{Department of Computer Science, Princeton University, Princeton, NJ 08544, USA}

\author{Andreas Fichtner}
\affiliation{Institute of Geophysics, ETH Zürich, 8092 Zürich, Switzerland}


\begin{abstract}
    We develop a framework using measurements from a physical experiment to certify in advance a quantum runtime upper bound for deciding whether a candidate oscillator model can reproduce the experiment's response within tolerance. We contribute three advances for coupled classical oscillator networks with $N$ spatial degrees of freedom. First, we derive a spectral-projection verification algorithm, Quantum Spectral Verification (QSV), adapting classical variable projection via singular value thresholding. We prove an $\mathcal{O}(1)$ versus $\Omega(\sqrt{N})$ quantum oracle separation at constant failure probability between QSV and methods accessing the candidate only through its unnormalized time-evolved state, such as standard $L^2$ comparisons. Second, we block-encode a candidate model via Hamiltonian simulation, introducing data-based temporal weighting and split spectral amplification to polynomially reduce the encoding normalization. Third, we show how classically processed experimental responses certify the spectral truncation threshold, yielding an a priori quantum runtime upper bound. Combining these, we prove end-to-end QSV costs covering experimental acquisition, classical certification, and quantum verification. We study a two-dimensional benchmark in heterogeneous media, where favorable certified parameters yield a conditional end-to-end classical and quantum cost of $\tilde{\mathcal{O}}(N^{1/2})$, versus $\Omega(N^{3/2})$ for classical explicit full-field time stepping. Numerical simulations indicate that these parameters can coexist, suggesting super-quadratic speedups for locally coupled dynamics provided classical hardness holds under the same experimental access and constant factors are optimized. We further show BQP-completeness of QSV for succinctly specified oscillator networks, establishing worst-case quantum advantage assuming $\mathrm{BPP} \neq \mathrm{BQP}$.
\end{abstract}
\maketitle

\onecolumngrid
\noindent\begin{minipage}{\textwidth}
\centering
\par
\resizebox{\textwidth}{!}{
\begingroup%
\definecolor{wfInk}{HTML}{19334A}%
\definecolor{wfMuted}{HTML}{607583}%
\definecolor{wfMetal}{HTML}{CBD5DA}%
\definecolor{wfTeal}{HTML}{007F83}%
\definecolor{wfBlue}{HTML}{325E9B}%
\definecolor{wfGold}{HTML}{B37017}%
\definecolor{wfRed}{HTML}{B84B46}%
\tikzset{
    wf/.style={x=1cm,y=1cm,line cap=round,line join=round,every node/.style={font=\sffamily\fontsize{10}{12}\selectfont,text=wfInk,align=center,inner sep=1pt}},
    wf label/.style={font=\sffamily\bfseries\fontsize{10}{12}\selectfont},
    wf small/.style={font=\sffamily\fontsize{8}{10}\selectfont},
    wf arrow/.style={-{Stealth[length=2.6mm,width=1.9mm]},line width=1.1pt,rounded corners=3pt},
    wf data/.style={wf arrow,draw=wfTeal},
    wf model/.style={wf arrow,draw=wfBlue},
    wf cert/.style={wf arrow,draw=wfGold,line width=1.35pt},
    wf spring/.style={draw=wfMuted,line width=.75pt,decorate,decoration={coil,aspect=.48,segment length=3.2pt,amplitude=2.5pt,pre length=2pt,post length=2pt}},
    pics/rig/.style={code={
        \fill[wfInk!7] (.05,-.57) ellipse (2.13 and .09);
        \draw[wfMuted,fill=wfMuted!40,line width=.65pt] (-1.75,-.30) rectangle (-1.51,-.57);
        \draw[wfMuted,fill=wfMuted!40,line width=.65pt] (1.47,-.30) rectangle (1.71,-.57);
        \draw[wfMuted,fill=wfMetal!40,line width=.75pt] (-2.08,-.15) -- (1.99,-.15) -- (2.23,.09) -- (-1.84,.09) -- cycle;
        \draw[wfMuted,fill=wfMetal,line width=.75pt] (-2.08,-.15) -- (1.99,-.15) -- (1.99,-.35) -- (-2.08,-.35) -- cycle;
        \draw[wfMuted,fill=wfMuted!55,line width=.75pt] (1.99,-.15) -- (2.23,.09) -- (2.23,-.11) -- (1.99,-.35) -- cycle;
        \draw[white,line width=.9pt] (-1.98,-.18) -- (1.88,-.18);
        \foreach \x in {-1.87,1.78}{
            \draw[wfMuted,fill=white,line width=.55pt] (\x,-.25) circle (.037);
            \draw[wfMuted,line width=.45pt] (\x-.025,-.25) -- (\x+.025,-.25);
        }
        \draw[wfMuted,line width=2.0pt] (-1.55,.08) -- (1.74,.08);
        \draw[white,line width=.65pt] (-1.55,.105) -- (1.74,.105);
        \draw[wfMuted,fill=wfMetal!65,rounded corners=1.5pt,line width=.8pt] (-1.94,.10) rectangle (-1.37,.72);
        \draw[wfMuted,fill=wfMetal!25,line width=.65pt] (-1.94,.72) -- (-1.82,.84) -- (-1.25,.84) -- (-1.37,.72) -- cycle;
        \draw[wfMuted,fill=wfMuted!45,line width=.65pt] (-1.37,.10) -- (-1.25,.22) -- (-1.25,.84) -- (-1.37,.72) -- cycle;
        \foreach \y in {.25,.35,.45,.55}
            \draw[wfMuted,line width=.6pt] (-1.83,\y) -- (-1.51,\y);
        \draw[wfMuted,line width=2.1pt] (-1.25,.40) -- (-1.01,.40);
        \foreach \x/\tone in {-.72/17,.28/24,1.28/32}{
            \draw[wfTeal!85,fill=wfTeal!\tone,line width=.85pt] (\x-.24,.10) rectangle (\x+.24,.66);
            \draw[wfTeal!75,fill=wfTeal!8,line width=.75pt] (\x-.24,.66) -- (\x-.11,.79) -- (\x+.37,.79) -- (\x+.24,.66) -- cycle;
            \draw[wfTeal!85,fill=wfTeal!42,line width=.75pt] (\x+.24,.10) -- (\x+.37,.23) -- (\x+.37,.79) -- (\x+.24,.66) -- cycle;
            \draw[white,line width=.8pt] (\x-.18,.60) -- (\x+.17,.60);
            \draw[wfMuted,fill=white,line width=.6pt] (\x,.19) circle (.035);
        }
        \draw[wf spring] (-.48,.40) -- (.04,.40);
        \draw[wf spring] (.52,.40) -- (1.04,.40);
        \draw[wfMuted,line width=1.05pt] (1.88,.10) -- (1.88,.68);
        \draw[wf spring] (1.65,.40) -- (1.88,.40);
        \draw[wfTeal,fill=wfTeal!10,rounded corners=1pt,line width=.85pt] (1.21,.79) rectangle (1.46,1.02);
        \fill[wfTeal] (1.335,.905) circle (.035);
        \draw[wfTeal,line width=.9pt,rounded corners=2pt] (1.46,.92) -- (1.92,.92) -- (2.15,.72) -- (2.15,.25);
        \coordinate (-data) at (2.15,.25);
        \coordinate (-certificate) at (1.335,1.02);
        \coordinate (-probe) at (-1.64,.92);
        \coordinate (-north) at (0,1.15);
        \coordinate (-south) at (0,-.60);
    }},
    pics/scope/.style={code={
        \draw[wfMuted,fill=wfMetal!25,rounded corners=2pt,line width=.8pt] (-.83,-.50) rectangle (.83,.50);
        \draw[wfMuted!70,fill=white,rounded corners=1pt,line width=.6pt] (-.69,-.33) rectangle (.43,.34);
        \foreach \x in {-.48,-.27,-.06,.15}
            \draw[wfTeal!10,line width=.3pt] (\x,-.29) -- (\x,.30);
        \foreach \y in {-.17,0,.17}
            \draw[wfTeal!10,line width=.3pt] (-.65,\y) -- (.39,\y);
        \draw[wfTeal,line width=1.0pt] plot[domain=0:1.02,samples=70,smooth] ({-.65+\x},{.23*exp(-1.3*\x)*sin(900*\x)});
        \foreach \y in {-.21,.17}
            \draw[wfMuted,fill=white,line width=.65pt] (.63,\y) circle (.075);
        \fill[wfTeal] (.63,.36) circle (.028);
        \draw[wfMuted,line width=1.1pt] (-.56,-.50) -- (-.56,-.59) (.56,-.50) -- (.56,-.59);
        \coordinate (-in) at (-.83,0);
        \coordinate (-out) at (.83,0);
        \coordinate (-bottom) at (0,-.59);
        \coordinate (-top) at (0,.50);
    }},
    pics/chip/.style={code={
        \foreach \s in {-.48,0,.48}{
            \draw[wfBlue,line width=.9pt] (-1.04,\s) -- (-.83,\s) (.83,\s) -- (1.04,\s);
            \draw[wfBlue,line width=.9pt] (\s,-.94) -- (\s,-.73) (\s,.73) -- (\s,.94);
        }
        \draw[wfBlue,fill=wfBlue!4,rounded corners=3pt,line width=1.0pt] (-.83,-.73) rectangle (.83,.73);
        \draw[wfBlue!45,fill=white,rounded corners=1.5pt,line width=.6pt] (-.67,-.57) rectangle (.67,.57);
        \foreach \y in {-.32,0,.32}
            \draw[wfBlue!85,line width=.7pt] (-.57,\y) -- (.57,\y);
        \draw[wfBlue,fill=wfBlue!12,line width=.7pt] (-.41,.17) rectangle (-.13,.47);
        \draw[wfBlue,line width=.8pt] (.17,.32) -- (.17,-.32);
        \fill[wfBlue] (.17,.32) circle (.045);
        \draw[wfBlue,fill=white,line width=.75pt] (.17,-.32) circle (.095);
        \draw[wfBlue,line width=.7pt] (.17,-.415) -- (.17,-.225) (.075,-.32) -- (.265,-.32);
        \draw[wfBlue,fill=wfBlue!12,line width=.7pt] (.33,-.14) rectangle (.55,.14);
        \coordinate (-in) at (-1.04,0);
        \coordinate (-data) at (-1.04,.48);
        \coordinate (-out) at (1.04,0);
        \coordinate (-top) at (0,.94);
        \coordinate (-bottom) at (0,-.94);
    }},
    pics/meter/.style={code={
        \draw[wfBlue,fill=white,line width=1.0pt] (0,0) circle (.36);
        \draw[wfBlue,line width=.8pt] (-.23,-.04) arc[start angle=180,end angle=0,radius=.23];
        \draw[wfBlue,line width=1pt] (-.015,-.19) -- (.15,.19);
        \fill[wfBlue] (-.015,-.19) circle (.025);
        \coordinate (-in) at (-.36,0);
        \coordinate (-out) at (.36,0);
        \coordinate (-top) at (0,.36);
    }},
    pics/decision/.style={code={
        \draw[wfTeal,line width=1.9pt] (-.13,.52) -- (.02,.36) -- (.35,.72);
        \draw[wfRed,line width=1.8pt] (-.08,-.70) -- (.26,-.36) (-.08,-.36) -- (.26,-.70);
        \coordinate (-yes) at (-.38,.53);
        \coordinate (-no) at (-.38,-.53);
        \coordinate (-in) at (-.95,0);
    }},
    pics/certificate/.style={code={
        \draw[wfGold!65,fill=white,line width=.85pt,rounded corners=2pt] (-.76,-.94) -- (.76,-.94) -- (.76,.64) -- (.43,.97) -- (-.76,.97) -- cycle;
        \draw[wfGold!65,fill=wfGold!12,line width=.75pt] (.43,.97) -- (.43,.64) -- (.76,.64);
        \fill[wfGold!9] (0,.15) circle (.49);
        \begin{scope}[shift={(0,.15)}]
            \fill[wfGold!18] (0,0) -- (90:.49) arc[start angle=90,end angle=25,radius=.49] -- cycle;
        \end{scope}
        \draw[wfGold,line width=1.15pt] (0,.15) circle (.49);
        \draw[wfGold,line width=1.1pt] (0,.64) -- (0,.76);
        \draw[wfGold,line width=1.6pt] (-.14,.78) -- (.14,.78);
        \draw[wfGold,line width=.95pt] (.35,.51) -- (.43,.59);
        \draw[wfGold,line width=1.0pt] (0,.46) -- (0,.15) -- (.22,.04);
        \foreach \a in {0,90,180,270}
            \draw[wfGold!55,line width=.5pt] ({.41*cos(\a)},{.15+.41*sin(\a)}) -- ({.46*cos(\a)},{.15+.46*sin(\a)});
        \draw[wfGold!30,line width=3.2pt] (-.48,-.58) -- (.36,-.58);
        \draw[wfGold,line width=3.2pt] (-.48,-.58) -- (.12,-.58);
        \draw[wfInk,line width=1.1pt] (.36,-.73) -- (.36,-.43);
        \draw[wfTeal,fill=white,line width=.9pt] (.64,-.79) circle (.25);
        \draw[wfTeal,line width=1.45pt] (.51,-.79) -- (.60,-.89) -- (.78,-.68);
        \coordinate (-in) at (-.84,0);
        \coordinate (-out) at (.84,0);
        \coordinate (-bottom) at (0,-1.02);
        \coordinate (-top) at (0,1.04);
    }},
    pics/classicalcertificate/.style={code={
        \draw[wfMuted,fill=wfMetal!75,line width=.7pt] (-.15,-.60) -- (.15,-.60) -- (.22,-1.10) -- (-.22,-1.10) -- cycle;
        \draw[wfMuted,fill=wfMetal!50,rounded corners=1pt,line width=.7pt] (-.58,-1.22) rectangle (.58,-1.10);
        \draw[wfMuted,fill=wfInk!10,rounded corners=3pt,line width=1.0pt] (-1.32,-.75) rectangle (1.32,1.08);
        \draw[wfMuted!60,fill=white,rounded corners=1pt,line width=.6pt] (-1.18,-.59) rectangle (1.18,.95);
        \fill[wfMuted] (0,1.015) circle (.022);
        \fill[wfTeal] (1.15,-.67) circle (.022);
        \pic[scale=.68] at (0,.17) {certificate};
        \coordinate (-in) at (-1.32,0);
        \coordinate (-out) at (1.32,0);
        \coordinate (-bottom) at (0,-1.25);
        \coordinate (-top) at (0,1.08);
    }},
    pics/probes/.style={code={
        \fill[white] (-.59,-.16) rectangle (.59,.16);
        \foreach \x in {-.41,0,.41}
            \draw[wfGold,line width=.95pt] (\x-.13,0) -- (\x-.055,0) -- (\x,.15) -- (\x+.055,-.13) -- (\x+.10,0) -- (\x+.14,0);
    }}
}%
\tikzset{pics/blueprint/.style={code={
    \begin{scope}[shift={(.12,.10)},rotate=7]
        \draw[wfBlue!28,fill=white,line width=.65pt] (-1.20,-.78) -- (1.15,-.78) -- (1.15,.55) -- (.85,.85) -- (-1.20,.85) -- cycle;
    \end{scope}
    \begin{scope}[shift={(.10,.12)},rotate=-4]
        \draw[wfBlue!42,fill=white,line width=.7pt] (-1.20,-.78) -- (1.15,-.78) -- (1.15,.55) -- (.85,.85) -- (-1.20,.85) -- cycle;
    \end{scope}
    \fill[wfInk!8] (-1.15,-.83) -- (1.20,-.83) -- (1.20,.50) -- (.90,.80) -- (-1.15,.80) -- cycle;
    \draw[wfBlue!65,fill=white,line width=.8pt] (-1.20,-.78) -- (1.15,-.78) -- (1.15,.55) -- (.85,.85) -- (-1.20,.85) -- cycle;
    \begin{scope}
        \clip (-1.10,-.67) -- (1.04,-.67) -- (1.04,.51) -- (.79,.75) -- (-1.10,.75) -- cycle;
        \draw[wfBlue!10,step=.20,line width=.25pt] (-1.10,-.67) grid (1.04,.75);
    \end{scope}
    \draw[wfBlue!65,fill=wfBlue!8,line width=.75pt] (.85,.85) -- (.85,.55) -- (1.15,.55);
    \foreach \x in {-.82,-.06,.70}{
        \foreach \y in {-.26,.37}
            \draw[wfBlue,fill=wfBlue!8,line width=.75pt] (\x,\y) circle (.075);
        \draw[wf spring,draw=wfBlue,decoration={coil,aspect=.5,segment length=2.5pt,amplitude=1.5pt,pre length=1pt,post length=1pt}] (\x,-.185) -- (\x,.295);
    }
    \foreach \y in {-.26,.37}{
        \draw[wf spring,draw=wfBlue,decoration={coil,aspect=.5,segment length=2.5pt,amplitude=1.5pt,pre length=1pt,post length=1pt}] (-.745,\y) -- (-.135,\y);
        \draw[wf spring,draw=wfBlue,decoration={coil,aspect=.5,segment length=2.5pt,amplitude=1.5pt,pre length=1pt,post length=1pt}] (.015,\y) -- (.625,\y);
    }
    \draw[wfBlue!55,line width=.45pt] (-.82,-.35) -- (-.82,-.55) (.70,-.35) -- (.70,-.55);
    \draw[{Stealth[length=1.0mm,width=.7mm]}-{Stealth[length=1.0mm,width=.7mm]},wfBlue!65,line width=.45pt] (-.82,-.48) -- (.70,-.48);
    \draw[wfBlue!45,line width=.4pt] (.04,-.70) rectangle (1.03,-.58);
    \draw[wfBlue!45,line width=.4pt] (.66,-.70) -- (.66,-.58) (.04,-.64) -- (.66,-.64);
    \coordinate (-in) at (-1.20,0);
    \coordinate (-out) at (1.29,0);
    \coordinate (-top) at (0,1.10);
}}}%
\begin{tikzpicture}[wf]
\path[use as bounding box] (0,0) rectangle (17.8,7.10);

\fill[wfGold!5,rounded corners=8pt] (5.95,.15) rectangle (17.20,3.55);
\draw[wfGold,line width=1.6pt] (5.95,3.20) -- (5.95,3.55) -- (17.20,3.55) -- (17.20,3.20);

\pic (e) at (2.85,4.60) {rig};
\pic (s) at (6.30,4.85) {scope};
\pic (c) at (10.05,5.90) {classicalcertificate};
\pic (m) at (2.85,1.77) {blueprint};
\pic (q) at (9.72,1.77) {chip};
\pic (r) at (13.20,1.77) {meter};
\pic (d) at (16.10,1.77) {decision};

\draw[wf data] (e-data) -- (s-in);
\draw[wf data] (s-out) -- (7.65,4.85) -- (7.65,3.02) -- (9.72,3.02) -- (q-top);
\draw[wf cert] (s-top) -- (6.30,5.90) -- (c-in);
\pic at (7.75,5.90) {probes};
\draw[wf cert] (c-bottom) -- (10.05,3.55);

\draw[wf model] (m-out) -- (q-in);
\draw[wf model] (q-out) -- (r-in);
\draw[wf model,-] (r-out) -- (14.93,1.77);
\draw[wf data] (14.93,1.77) |- (d-yes);
\draw[wf arrow,wfRed] (14.93,1.77) |- (d-no);

\node[wf label] at (2.85,3.62) {Experiment};
\node[wf small,text=wfGold] at (7.75,6.33) {Probes};
\node[wf label,text=wfGold,anchor=west] at (11.60,5.90) {Runtime Bounds};
\node[wf label] at (2.85,.52) {Candidate};
\node[wf label,text=wfGold,anchor=south east] at (17.20,3.77) {Quantum Spectral Verification};
\node[wf label] at (9.72,.52) {Model Encoding};
\end{tikzpicture}%
\endgroup%

}

\makeatletter\def\@captype{figure}\makeatother
\caption{Using the experiment itself to bound the runtime of quantum verification.
We encode a candidate description of the physical system and test whether it can reproduce the measured response.
The final measurement accepts or rejects the candidate.
The orange branch shows our main idea: inexpensive experimental probes, processed cheaply on a classical computer, can certify an upper bound on the runtime of this quantum rejection test.
The experiment therefore provides both the data to be explained and a way to assess the cost of verification before running the quantum algorithm.}
\label{fig:executive_pipeline}
\end{minipage}
\par\clearpage
\twocolumngrid

\section{Executive Summary} \label{s:summary}

Consider a manufacturer who builds a component and wants to know whether its measured response agrees with the intended design or with one of several possible variations.
They might, for example, inject an ultrasonic pulse and record the returning signals \cite{thompson1983model,zhang2008defect,thomsen1986surface,grahn1988vibrations}.
Suppose a quantum algorithm could test whether these observations are consistent with what a candidate model would produce.
Before using this algorithm, the manufacturer wants an \emph{a priori} runtime bound to assess economic feasibility, but that bound depends on properties of the physical system and its response that are not known in advance.
Analytical guarantees are often unavailable.
Establishing whether the runtime is favorable can therefore become a costly problem in its own right.

Our central idea is to use access to the physical experiment itself to resolve this difficulty.
The manufacturer still has the component and can perform further measurements.
Cheap classical processing of these acquisitions can then suffice to upper bound the quantum cost of solving the decision problem.
The experiment thus becomes a resource for certifying the cost of a computation before that computation is run (\Cref{fig:executive_pipeline}).
We develop this idea for verification of a candidate model of a coupled oscillator system.

\textbf{The verification problem.}
Consider a network of coupled classical oscillators with $N$ spatial degrees of freedom (nodal velocities and internal spring forces) evolving over $T$ discrete time steps.
The linear dynamics of this system are described by the causal, invertible space-time Green's operator $\mathbf{G}_0 \in \mathbb{R}^{NT \times NT}$ for the unknown component and $\mathbf{G} \in \mathbb{R}^{NT \times NT}$ for a tested candidate (\Cref{s:wave_eq}).
Their columns store the discrete space-time impulse responses (Green's functions) of the system, mapping any spatiotemporal excitation to the corresponding response in space and time.

In an experiment, we can typically only inject excitations and measure responses on restricted spatiotemporal subspaces defined by the acquisition geometry. For example, we might only have a limited number of localized sources and receivers operating over subsets of the experiment duration.
Hence we introduce the diagonal projectors $\mathbf{P}_{\mathbf{b}} \in \{0,1\}^{NT \times NT}$ and $\mathbf{P}_{\mathbf{x}} \in \{0,1\}^{NT \times NT}$, which project onto the restricted input and output subspaces, respectively.
This defines the restricted transfer operators $\bar{\mathbf{G}}_0 = \mathbf{P}_{\mathbf{x}}\mathbf{G}_0\mathbf{P}_{\mathbf{b}}$ and $\bar{\mathbf{G}} = \mathbf{P}_{\mathbf{x}}\mathbf{G}\mathbf{P}_{\mathbf{b}}$, with experimentally measured response $\mathbf{x}_0 = \bar{\mathbf{G}}_0\mathbf{b}_0 \neq \mathbf{0}$ for some target excitation $\mathbf{b}_0 \in \operatorname{ran}(\mathbf{P}_{\mathbf{b}})$.
In the component example, $\mathbf{b}_0$ represents the injected ultrasonic pulse at the spatiotemporal source locations $\mathbf{P}_{\mathbf{b}}$ and $\mathbf{x}_0$ the corresponding recorded sensor signals at the spatiotemporal receiver locations $\mathbf{P}_{\mathbf{x}}$.
Rather than requiring full access to $\mathbf{b}_0$, we ask whether a candidate $\bar{\mathbf{G}}$ can reproduce $\mathbf{x}_0$ under some admissible excitation $\mathbf{b} \in \operatorname{ran}(\mathbf{P}_{\mathbf{b}})$.
This will be motivated further below.
In general, $\bar{\mathbf{G}}_0$ and $\bar{\mathbf{G}}$ can be rank-deficient.
Consequently, $\mathbf{x}_0 = \bar{\mathbf{G}}\mathbf{b}$ may have no solution $\mathbf{b}$ at all.

In the formulation above, $\mathbf{P}_{\mathbf{x}}$ and $\mathbf{P}_{\mathbf{b}}$ define binary weights in the output and input inner products, $\braket{\mathbf{x} | \mathbf{y}}_{\mathbf{P}_{\mathbf{x}}} = \braket{\mathbf{x} | \mathbf{P}_{\mathbf{x}} | \mathbf{y}}$ and $\braket{\mathbf{a} | \mathbf{b}}_{\mathbf{P}_{\mathbf{b}}} = \braket{\mathbf{a} | \mathbf{P}_{\mathbf{b}} | \mathbf{b}}$.
In practice, however, we may wish to weight space-time components unequally, for example to reflect varying measurement uncertainties or emphasize specific signal windows.
We hence generalize these masks to diagonal positive-semidefinite weight matrices $\mathbf{W}_{\mathbf{x}}, \mathbf{W}_{\mathbf{b}} \succeq \mathbf{0}$ satisfying $\operatorname{ran}(\mathbf{W}_{\mathbf{x}}) \subseteq \operatorname{ran}(\mathbf{P}_{\mathbf{x}})$ and $\operatorname{ran}(\mathbf{W}_{\mathbf{b}}) \subseteq \operatorname{ran}(\mathbf{P}_{\mathbf{b}})$, which define the weighted norms
\begin{equation}
    \|\mathbf{x}\|_{\mathbf{W}_{\mathbf{x}}}^2 = \braket{\mathbf{x} | \mathbf{W}_{\mathbf{x}} | \mathbf{x}}, \qquad
    \|\mathbf{b}\|_{\mathbf{W}_{\mathbf{b}}}^2 = \braket{\mathbf{b} | \mathbf{W}_{\mathbf{b}} | \mathbf{b}},
\end{equation}
with $\mathbf{b}_0 \in \operatorname{ran}(\mathbf{W}_{\mathbf{b}})$ and $\|\mathbf{x}_0\|_{\mathbf{W}_{\mathbf{x}}} > 0$.

Without a bound on the excitation size, an inaccurate candidate $\bar{\mathbf{G}}$ could still match $\mathbf{x}_0$ by driving weakly coupled input directions with arbitrarily large amplitude.
We therefore restrict admissible inputs to $\|\mathbf{b}\|_{\mathbf{W}_{\mathbf{b}}} \le B$, with a budget large enough to include the true excitation, $\|\mathbf{b}_0\|_{\mathbf{W}_{\mathbf{b}}} \le B$.
To establish a minimal, method-agnostic baseline before generalizing to a tolerant formulation that also covers approximate candidates, we first state an idealized verification problem:

\begin{problem}[Oscillator Model Verification] \label{pr:physical_verification}
    Given a threshold $\varepsilon \in (0,1]$ and a candidate model $\bar{\mathbf{G}}$ promised to satisfy one of the two cases
    \begin{equation}
        \begin{cases}
            \bar{\mathbf{G}} = \bar{\mathbf{G}}_0, & \text{(ACCEPT)}, \\[6pt]
            \displaystyle\min_{\substack{\mathbf{b}\in\operatorname{ran}\mathbf{W}_{\mathbf{b}} \\ \|\mathbf{b}\|_{\mathbf{W}_{\mathbf{b}}} \le B}}
            \frac{\|\bar{\mathbf{G}}\mathbf{b} - \mathbf{x}_0\|_{\mathbf{W}_{\mathbf{x}}}^2}{\|\mathbf{x}_0\|_{\mathbf{W}_{\mathbf{x}}}^2}
            \ge \varepsilon, & \text{(REJECT)},
        \end{cases}
    \end{equation}
    decide which case holds.
\end{problem}

This formulation admits multiple verification strategies.
For example, when $\mathbf{b}_0$ is known, feasibility of $\mathbf{b}_0$ reduces \Cref{pr:physical_verification} directly to evaluating a standard (weighted) $L^2$ loss at $\mathbf{b} = \mathbf{b}_0$ (\Cref{s:problem_reductions}).
However, knowledge of $\mathbf{b}_0$ may be incomplete or limited to aggregate properties such as its norm or temporal envelope, $\mathbf{b}_0$ may be too costly to represent because it occupies a large fraction of the system, or most of its norm may lie in the kernel or weakly coupled modes of $\bar{\mathbf{G}}_0$, in which case evaluating a fixed-source $L^2$ loss can incur prohibitive estimation overhead on quantum computers \cite{bosch_quantum_2025,sato2025explicit}.
We therefore introduce a spectral loss function that does not explicitly use $\mathbf{b}_0$ and to which \Cref{pr:physical_verification} conditionally reduces (\Cref{s:problem_reductions}).
We additionally relax exact equality $\bar{\mathbf{G}} = \bar{\mathbf{G}}_0$ to a tolerant acceptance criterion that also covers approximate candidates.

\textbf{Quantum spectral verification (QSV).}
We define the diagonal weighting factors
\begin{equation}
    \mathbf{R}_{\mathbf{x}} = \mathbf{W}_{\mathbf{x}}^{1/2}, \qquad
    \mathbf{R}_{\mathbf{b}} = (\mathbf{W}_{\mathbf{b}}^+)^{1/2},
\end{equation}
where $\mathbf{W}_{\mathbf{b}}^+$ is the Moore-Penrose pseudoinverse, and form the transformed operators and vectors
\begin{equation}
\begin{aligned}
    \tilde{\mathbf{G}}_0 &= \mathbf{R}_{\mathbf{x}}\bar{\mathbf{G}}_0\mathbf{R}_{\mathbf{b}}, \qquad &
    \tilde{\mathbf{G}} &= \mathbf{R}_{\mathbf{x}}\bar{\mathbf{G}}\mathbf{R}_{\mathbf{b}}, \\
    \tilde{\mathbf{x}}_0 &= \mathbf{R}_{\mathbf{x}}\mathbf{x}_0, \qquad &
    \tilde{\mathbf{b}}_0 &= \mathbf{W}_{\mathbf{b}}^{1/2}\mathbf{b}_0,
\end{aligned}
\end{equation}
such that $\tilde{\mathbf{x}}_0 = \tilde{\mathbf{G}}_0\tilde{\mathbf{b}}_0$.
For the unweighted masks $\mathbf{W}_{\mathbf{x}}=\mathbf{P}_{\mathbf{x}}$ and $\mathbf{W}_{\mathbf{b}}=\mathbf{P}_{\mathbf{b}}$, this leaves the operators and vectors unchanged: $\tilde{\mathbf{G}}_0=\bar{\mathbf{G}}_0$, $\tilde{\mathbf{G}}=\bar{\mathbf{G}}$, $\tilde{\mathbf{x}}_0=\mathbf{x}_0$, and $\tilde{\mathbf{b}}_0=\mathbf{b}_0$.
For general weights, $(\mathbf{R}_{\mathbf{x}},\mathbf{R}_{\mathbf{b}})$ map the weighted norms of \Cref{pr:physical_verification} into standard Euclidean norms. 
Changing the weights therefore changes the verification metric.

The singular values of $\tilde{\mathbf{G}}$ measure how strongly the weighted model transfers input norm along each right singular direction into output norm along the corresponding left singular direction.
Given a spectral threshold $\lambda>0$, we split the output space of $\tilde{\mathbf{G}}$ into strongly coupled directions with singular values greater than $\lambda$ and weakly coupled directions with singular values at most $\lambda$.
We define the spectral loss $E_{\lambda}^{\perp}(\tilde{\mathbf{G}}, \tilde{\mathbf{x}}_0)\in[0,1]$ as the fraction of the squared Euclidean norm $\|\tilde{\mathbf{x}}_0\|_2^2$ that lies outside this strongly coupled candidate output subspace.
This yields the following spectral decision problem.

\begin{problem}[\ac{QSV} Problem] \label{pr:qsv_problem}
    Fix a tolerance $0 < c_E < 1$, a gap $0 < \Delta \le 1 - c_E$, and a certified threshold $\lambda > 0$ such that $E_{\lambda}^{\perp}(\tilde{\mathbf{G}}_0, \tilde{\mathbf{x}}_0) \le c_E$ for $\tilde{\mathbf{x}}_0 \neq \mathbf{0}$.
    Given a candidate $\tilde{\mathbf{G}}$ promised to satisfy one of the two cases
    \begin{equation}
        \begin{cases}
            E_\lambda^\perp(\tilde{\mathbf{G}}, \tilde{\mathbf{x}}_0) \le c_E, & \text{(ACCEPT)}, \\[6pt]
            E_{\lambda/2}^\perp(\tilde{\mathbf{G}}, \tilde{\mathbf{x}}_0) \ge c_E + \Delta, & \text{(REJECT)},
        \end{cases}
    \end{equation}
    decide which case holds.
\end{problem}
By construction, $E_{\lambda}^{\perp}$ is nondecreasing in $\lambda$.
The condition $E_\lambda^\perp(\tilde{\mathbf{G}}_0, \tilde{\mathbf{x}}_0) \le c_E$ ensures that $\bar{\mathbf{G}} = \bar{\mathbf{G}}_0$ lies in the acceptance case, while testing rejection at $\lambda/2$ creates a finite transition interval for discrimination.
As shown in \Cref{s:problem_reductions}, for fixed weights $(\mathbf{W}_{\mathbf{x}}, \mathbf{W}_{\mathbf{b}})$, setting $c_E + \Delta = \varepsilon$ reduces \Cref{pr:physical_verification} directly to \Cref{pr:qsv_problem} whenever $B \ge 2\|\mathbf{x}_0\|_{\mathbf{W}_{\mathbf{x}}}/\lambda$.
Independently of the budget $B$, for any valid weights and certified threshold, every candidate in the rejection case of \Cref{pr:qsv_problem} necessarily satisfies $\bar{\mathbf{G}} \neq \bar{\mathbf{G}}_0$ (\Cref{s:problem_reductions}).
Rejection under \ac{QSV} is therefore sound, whereas ruling out rejection ($E_{\lambda/2}^\perp(\tilde{\mathbf{G}}, \tilde{\mathbf{x}}_0) < c_E + \Delta$) certifies that $\bar{\mathbf{G}}$ reproduces $\mathbf{x}_0$ within relative squared error $c_E + \Delta$ using an admissible input of weighted norm at most $2\|\mathbf{x}_0\|_{\mathbf{W}_{\mathbf{x}}}/\lambda$.

\textbf{The verification algorithm and its cost.}
We solve \Cref{pr:qsv_problem} with a quantum adaptation of the classical \emph{variable projection method} \cite{golub1973differentiation,aravkin2012estimating}, which eliminates the input $\tilde{\mathbf{b}}$ and tests whether $\tilde{\mathbf{x}}_0$ lies in the retained spectral output space of $\tilde{\mathbf{G}}$, related to quantum least-squares fit estimation \cite{wiebe2012quantum,wang2017quantum} (\Cref{s:spectral_verification}).
Using \ac{QSVT} \cite{gilyen_quantum_2019} to implement a smooth spectral filter across $[\lambda/2, \lambda]$ and \ac{AE} \cite{brassard_quantum_2002} to estimate the squared residual norm, we obtain the following query bound.

\begin{theorem}[Efficient algorithm for \ac{QSV}, Informal, \Cref{th:certified_spectral_verification}]
    Assume access to a \ac{BE} (see \Cref{apx:prerequisites}) of $\tilde{\mathbf{G}}$ with negligible error, normalization $\alpha_{\tilde{\mathbf{G}}}\geq\lambda$, and preparation access to a normalized version of $\tilde{\mathbf{x}}_0$.
    Then for fixed $c_E>0$, $\Delta>0$, $\delta\in(0,1/3]$, \Cref{pr:qsv_problem} can be solved with
    \begin{equation}
        Q_{\mathrm{model}} = \mathcal{O}\!\left(\frac{\alpha_{\tilde{\mathbf{G}}}}{\lambda} \right), \qquad
        Q_{\mathrm{data}} = \mathcal{O}\!\left(1\right),
    \end{equation}
    queries to the \ac{BE} of $\tilde{\mathbf{G}}$ and the preparation of $\tilde{\mathbf{x}}_0$, respectively.
\end{theorem}

Because the implemented spectral filter varies smoothly across its transition interval, candidates sufficiently close to $\tilde{\mathbf{G}}_0$ in spectral norm are likewise accepted (\Cref{lem:robust_completeness}).
Crucially, the query cost has no explicit dependence on the transfer ratio $\|\tilde{\mathbf{x}}_0\|_2/\|\tilde{\mathbf{b}}_0\|_2$, because the measured response $\tilde{\mathbf{x}}_0$ enters directly as a normalized quantum state: \emph{reality has already paid the propagation cost}.
In contrast, most standard verification methods compare observations against the simulated candidate response $\tilde{\mathbf{G}}\tilde{\mathbf{b}}_0$, whose relative amplitude $\|\tilde{\mathbf{G}}\tilde{\mathbf{b}}_0\|_2/\|\tilde{\mathbf{b}}_0\|_2$ can be strongly suppressed when $\tilde{\mathbf{b}}_0$ couples weakly to $\tilde{\mathbf{G}}$.
We prove an $\mathcal{O}(1)$ versus $\Omega(\sqrt{N})$ quantum oracle separation at constant failure probability between \ac{QSV} and verification methods that only access $\tilde{\mathbf{G}}\tilde{\mathbf{b}}_0$ through a flagged state preparation (\Cref{th:source_data_separation}).

For fixed tolerances $c_E, \Delta$, and $\delta$, turning the query bound into an end-to-end runtime bound requires controlling three ingredients: the block-encoding normalization $\alpha_{\tilde{\mathbf{G}}}$ and per-query cost, the certified truncation threshold $\lambda$, and the data and model preparation costs.
We address each of these three ingredients in turn below.

\textbf{First, encode the candidate model.}
Following \cite{babbush2023exponential,costa2019quantum,schade2024quantum,bosch_quantum_2025}, the oscillator dynamics map to unitary evolution $\mathbf{U} = e^{-\mathrm{i}\mathbf{H}\Delta t}$ under a Hermitian Hamiltonian $\mathbf{H} \in \mathrm{i}\mathbb{R}^{N \times N}$ at time step $\Delta t$, so the causal Green's operator takes the block-triangular form
\begin{equation}
    \mathbf{G} = \begin{bmatrix}
        \mathbf{I}_N & \mathbf{0} & \cdots & \mathbf{0} \\
        \mathbf{U} & \mathbf{I}_N & \cdots & \mathbf{0} \\
        \vdots & \vdots & \ddots & \vdots \\
        \mathbf{U}^{T-1} & \mathbf{U}^{T-2} & \cdots & \mathbf{I}_N
    \end{bmatrix} \in \mathbb{R}^{NT \times NT}.
\end{equation}
This operator can be block-encoded via \ac{HS} \cite{low2017optimal,low2019hamiltonian} coupled to a clock register (\Cref{s:wave_eq}).
A naive encoding of $\bar{\mathbf{G}}$ has normalization $\alpha_{\bar{\mathbf{G}}} = T$ (\Cref{lem:effective_encoding}).
Given a \ac{BE} of $\mathbf{H}$ with normalization $\alpha_{\mathbf{H}} \ge \|\mathbf{H}\|$ satisfying $\alpha_{\mathbf{H}}\Delta t = \mathcal{O}(1)$, each call to this encoding requires $\tilde{\mathcal{O}}(T)$ queries to the Hamiltonian \ac{BE}, where $\tilde{\mathcal{O}}(\cdot)$ hides polylogarithmic factors.
When the spectral norm satisfies $\|\bar{\mathbf{G}}\| \ll T$, as typically occurs under restricted acquisition geometries defined by $\mathbf{P}_{\mathbf{b}}$ and $\mathbf{P}_{\mathbf{x}}$, this normalization introduces substantial overhead.

We introduce two complementary mechanisms to reduce this normalization.
First, because any valid choice of weights $(\mathbf{W}_{\mathbf{x}}, \mathbf{W}_{\mathbf{b}})$ preserves sound rejection, we form $(\mathbf{R}_{\mathbf{x}}, \mathbf{R}_{\mathbf{b}})$ from the spatially $\ell_2$-aggregated and peak-normalized temporal analytic envelopes $\mathbf{x}_T/\|\mathbf{x}_T\|_\infty \in \mathbb{R}^T$ and $\mathbf{b}_T/\|\mathbf{b}_T\|_\infty \in \mathbb{R}^T$, i.e., the instantaneous amplitudes obtained via the Hilbert transform of $\mathbf{x}_0$ and $\mathbf{b}_0$ (\Cref{s:wave_eq_candidate}).
This concentrates the operator sensitivity onto the active temporal windows where $\mathbf{x}_0$ and $\mathbf{b}_0$ have significant amplitude.
For systems where all input times precede or coincide with all output times (\Cref{def:temporally_disjoint}), this data-adapted weighting reduces the block-encoding normalization of $\tilde{\mathbf{G}} = \mathbf{R}_{\mathbf{x}}\bar{\mathbf{G}}\mathbf{R}_{\mathbf{b}}$ to
\begin{equation}
    \alpha_{\tilde{\mathbf{G}}} = \frac{\|\mathbf{x}_T\|_2\|\mathbf{b}_T\|_2}{\|\mathbf{x}_T\|_\infty\|\mathbf{b}_T\|_\infty} \le T,
\end{equation}
replacing the total record length by the effective temporal spread of the signals (\Cref{th:precond_system}).

In addition, in the same setting, $\tilde{\mathbf{G}}$ factorizes into an input factor, a central unitary propagator, and an output factor (\Cref{th:disjoint_system,th:precond_system}).
Applying uniform spectral amplification \cite{low2017uniform,gilyen_quantum_2019,low2025fast,king2026quantum} separately to the input and output factors further reduces $\alpha_{\tilde{\mathbf{G}}}$ while leaving the central unitary unamplified, yielding up to quadratic reductions in amplification overhead compared with amplifying the full operator.

\textbf{Second, certify the truncation threshold.}
To control $\alpha_{\tilde{\mathbf{G}}}/\lambda$, we seek a large threshold $\lambda > 0$ certified to satisfy $E_{\lambda}^{\perp}(\tilde{\mathbf{G}}_0, \tilde{\mathbf{x}}_0) \le c_E$.
We use continued experimental access to the physical component to apply $\tilde{\mathbf{G}}_0$ (or its adjoint $\tilde{\mathbf{G}}_0^\dagger$) and process the resulting responses cheaply on a classical computer (\Cref{fig:executive_pipeline}).
We develop three certification procedures under increasingly strong experimental access:
\begin{enumerate}
    \item \emph{A single acquisition} uses only the weighted norms of the target excitation $\|\tilde{\mathbf{b}}_0\|_2$ and measured output $\|\tilde{\mathbf{x}}_0\|_2$ to establish a baseline upper bound on $E_{\lambda}^{\perp}(\tilde{\mathbf{G}}_0, \tilde{\mathbf{x}}_0)$ with no additional probes.
    \item \emph{Additional forward probes} construct a dictionary of probe input and output pairs that monotonically tightens this upper bound and can certify larger thresholds.
    \item \emph{Roundtrip access}, motivated by time reversal and reciprocity, uses a Lanczos quadrature procedure \cite{golub2010matrices,simon2008christoffel} with access to $\tilde{\mathbf{G}}_0\tilde{\mathbf{G}}_0^\dagger$ to yield tightening lower and upper bounds on $E_{\lambda}^{\perp}(\tilde{\mathbf{G}}_0, \tilde{\mathbf{x}}_0)$, simultaneously certifying safe thresholds and ruling out unsafe ones.
\end{enumerate}
All certificates assume noiseless acquisition and exact real arithmetic.
For fixed target data and weights, the resulting certificate is independent of the candidate model $\tilde{\mathbf{G}}$ and can be reused across arbitrarily many candidates.
We count the acquisition cost of each digitized forward or adjoint probe by the number of space-time input and output samples, whereas analog roundtrip access uses physical time reversal to return the response without recording or replaying the intermediate input state, so its cost scales only with the receiver record size.
Under this idealized experimental access, acquiring and classically processing these probes can be far cheaper than numerically simulating $\tilde{\mathbf{G}}$ (\Cref{s:focusing_sys}).

\textbf{Third, account for state and model preparation.}
Running \ac{QSV} requires preparing normalized quantum states encoding $\tilde{\mathbf{x}}_0$ and the temporal envelopes $\mathbf{x}_T, \mathbf{b}_T$, together with implementing the \ac{BE} of $\mathbf{H}$.
For low-dimensional observation subspaces, sparse state preparation \cite{malvetti2021sparse, gleinig2021efficient} keeps these loading costs subdominant.
Furthermore, because $Q_{\mathrm{data}}$ is independent of $\alpha_{\tilde{\mathbf{G}}}/\lambda$, larger observational datasets $\tilde{\mathbf{x}}_0$ can be accommodated without dominating the model-query cost.
For compactly specified materials, the Hamiltonian \ac{BE} can be implemented with polylogarithmic gate cost, pointing to regimes with feasible end-to-end data loading without Quantum random access memory (QRAM) \cite{giovannetti2008quantum} (\Cref{s:runtime_advantages}).

\textbf{When the certified cost is favorable.}
To test whether all factors in the end-to-end cost can scale favorably at once, we analyze an idealized two-dimensional benchmark.
Exterior sources spanning $\Theta(N)$ spatial degrees of freedom excite a heterogeneous interior scattering region at a single time, and a constant number of localized receivers record the response over the domain-crossing time $T = \Theta(N^{1/2})$.
Under our physical, analog roundtrip access, and succinct encoding assumptions, the per-probe acquisition, state-preparation, per-query model-encoding, and classical setup costs all scale as $\tilde{\mathcal{O}}(N^{1/2})$.
What remains to be determined experimentally are just two quantities from roundtrip certification: the acquisition depth $k$ (the target experiment plus $k-1$ roundtrip probes) and the certified threshold $\widehat{\lambda}_k$.
Without spectral amplification, the single-time excitation simplifies the encoding normalization to $\alpha_{\tilde{\mathbf{G}}} = \|\mathbf{x}_T\|_2/\|\mathbf{x}_T\|_\infty$, so the model-query factor depends only on $\widehat{\lambda}_k$ relative to the measured output envelope $\mathbf{x}_T$.

\begin{corollary}[Conditional end-to-end advantage, Informal, \Cref{cor:focusing_instance_complexity}]
    Consider the two-dimensional benchmark of \Cref{s:runtime_advantages} with $N$ spatial degrees of freedom, $T = \Theta(N^{1/2})$ time steps, and fixed $c_E, \Delta, \delta$.
    If certification returns a valid threshold $\widehat{\lambda}_k > 0$ satisfying
    \begin{equation}
        k = \mathcal{O}(\operatorname{polylog} N),
        \qquad
        \frac{\|\mathbf{x}_T\|_2}{\|\mathbf{x}_T\|_\infty \widehat{\lambda}_k} = \mathcal{O}(\operatorname{polylog} N),
    \end{equation}
    then \Cref{pr:qsv_problem} is solved with probability at least $1-\delta$ at total classical and quantum cost $\tilde{\mathcal{O}}(N^{1/2})$, compared with $\Omega(NT)=\Omega(N^{3/2})$ operations for full-field explicit time stepping.
\end{corollary}

This bound accounts for experimental acquisition, classical certification, and quantum verification together.
Two main questions remain: whether these favorable certification scalings occur in practice alongside manageable constant factors, and whether verification remains classically hard beyond explicit full-field time stepping \cite{virieux2009overview,treeby2010kwave} under the same experimental access.
Our numerical experiments support the certification scalings, showing moderate values and weak system-size dependence for both $k$ and $\|\mathbf{x}_T\|_2/(\|\mathbf{x}_T\|_\infty\widehat{\lambda}_k)$ while cleanly separating mismatched models (\Cref{ss:numerical_experiments}), whereas full circuit-level resource estimates remain open.

\textbf{Provable quantum advantage.}
To address classical hardness beyond explicit time stepping baselines, we establish worst-case complexity-theoretic evidence for \ac{QSV} (\Cref{ss:BQP}).
Building on the circuit-to-oscillator mapping of \cite{babbush2023exponential}, any $n$-qubit quantum circuit of size $\operatorname{poly}(n)$ can be encoded into a succinctly specified sparse candidate network of $N = 2^{\Theta(n)}$ oscillators whose receiver response aligns with a fixed reference response according to the circuit's acceptance probability.
Accepting and rejecting circuits produce a constant separation in the spectral verification loss at an analytically known threshold $\lambda$ that is inverse-polynomial in $n$.
Together with our quantum algorithm, this establishes that \Cref{pr:qsv_problem} is BQP-complete for succinctly specified oscillator networks.
Assuming $\mathrm{BPP} \neq \mathrm{BQP}$, this rules out efficient general classical algorithms for \ac{QSV}.
Worst-case super-polynomial advantages rely on general sparse interaction graphs rather than locally coupled $D$-dimensional grids, where only polynomial speedups are expected \cite{babbush2023exponential,somma2025shadow,schade2026quantumsimulationdissipativenonmarkovian}.
Together, these results show how experimental access can certify concrete end-to-end quantum runtime bounds for a BQP-complete verification problem before the quantum computation is run.

\section{Coupled Classical Oscillator Networks} \label{s:wave_eq}

The simulation of classical coupled oscillator networks on \acp{QC} has been studied extensively in recent years.
Here we provide a short summary of the most important algorithmic steps.
A detailed derivation can be found in \cite{babbush2023exponential, schade2026quantumsimulationdissipativenonmarkovian}.

\subsection{Hamiltonian Form} \label{s:ham_form}

The motivation of the approach is that the classical evolution of an oscillator network over time $t$ can be mapped to the Schrödinger equation \begin{equation}
    \mathrm{i}\partial_t\ket{\boldsymbol{\psi}(t)} = \mathbf{H}\ket{\boldsymbol{\psi}(t)},
\end{equation}
with solution $\ket{\boldsymbol{\psi}(t)} = \mathbf{U}(t)\ket{\boldsymbol{\psi}(0)}$ and $\mathbf{U}(t) = e^{-\mathrm{i}\mathbf{H}t}$, where $\mathbf{H}$ is the Hermitian Hamiltonian and $\ket{\boldsymbol{\psi}(t)}$ is the normalized state vector.
This equation can be integrated on \acp{QC} using \ac{HS} algorithms with up to super-polynomial runtime advantages \cite{babbush2023exponential}.

To derive the mapping, we consider the constitutive relations of the network in first-order form \cite{schade2026quantumsimulationdissipativenonmarkovian}.
Our state is defined by the internal spring forces $\mathbf{f}(t) \in \mathbb{R}^K$ and the nodal velocities $\mathbf{v}(t) \in \mathbb{R}^M$.
Writing Hooke's law and Newton's laws using the network topology matrix $\mathbf{T}\in \{-1,0,1\}^{K \times M}$ which specifies the routing, we obtain
\begin{equation}
    \frac{d \mathbf{f}(t)}{d t} = \mathbf{K} \mathbf{T} \mathbf{v}(t), \quad
    \frac{d \mathbf{v}(t)}{d t} = -\mathbf{M}^{-1} \mathbf{T}^\dagger \mathbf{f}(t),
\end{equation}
with diagonal stiffness matrix $\mathbf{K}\succ0 \in \mathbb{R}^{K \times K}$ where $k_{\max}=\max_i \mathbf{K}_{ii}$ and diagonal mass matrix $\mathbf{M} \succ0\in \mathbb{R}^{M \times M}$ where $m_{\min}=\min_i \mathbf{M}_{ii}$.
Note that we assume a simple graph, i.e., that no two springs connect the same pair of masses and no spring connects a mass to itself.
This is general as parallel springs can always be united to an equivalent single spring, while a self-loop exerts no net force.
By defining the system state $\boldsymbol{\phi}(t)=[\mathbf{v}(t); \mathbf{f}(t)] \in \mathbb{R}^N$ with $N=M+K$ we can combine both equations into a first-order system
\begin{equation} \label{eq:wave_first_order}
    \frac{d \boldsymbol{\phi}(t)}{d t} = \mathbf{B} \mathbf{A} \boldsymbol{\phi}(t),
\end{equation}
where 
$\mathbf{A}=-\mathbf{A}^\dagger = \begin{bmatrix} \mathbf{0} & -\mathbf{T}^\dagger \\ \mathbf{T} & \mathbf{0} \end{bmatrix}$ and $\mathbf{B} = \begin{bmatrix} \mathbf{M}^{-1} & \mathbf{0} \\ \mathbf{0} & \mathbf{K} \end{bmatrix} \succ \mathbf{0}$.

As typically $[\mathbf{A}, \mathbf{B}] \neq 0$, we cannot define a Hermitian operator directly from their product.
To obtain the Hermitian form of the system we instead perform a basis change using the similarity transform $\mathbf{B}^{-1/2}$ and normalize the resulting state:
\begin{equation}
    \mathbf{B}^{-1/2}\frac{d \boldsymbol{\phi}(t)}{d t} = \mathbf{B}^{1/2}\mathbf{A} \mathbf{B}^{1/2} \mathbf{B}^{-1/2}\boldsymbol{\phi}(t) = -\mathrm{i} \mathbf{H} \boldsymbol{\psi}(t),
\end{equation}
where $\mathbf{H} = \mathrm{i} \mathbf{B}^{1/2}\mathbf{A} \mathbf{B}^{1/2} \in \mathrm{i}\mathbb{R}^{N \times N}$ is the Hermitian Hamiltonian and $\boldsymbol{\psi}(t)=\mathbf{B}^{-1/2}\boldsymbol{\phi}(t)$ is the transformed state vector.
For $\boldsymbol{\psi}(0) \neq \mathbf{0}$, the normalized state is $\ket{\boldsymbol{\psi}(t)} = \boldsymbol{\psi}(t)/\|\boldsymbol{\psi}(0)\|_2$, since $\mathbf{U}(t) \in \mathbb{R}^{N \times N}$ is unitary.
Importantly, this basis change maps the squared Euclidean norm of the state vector exactly to twice the physical energy of the system
\begin{equation}
    E(t) = \frac{1}{2} \boldsymbol{\phi}(t)^\dagger \mathbf{B}^{-1} \boldsymbol{\phi}(t) = \frac{1}{2} \boldsymbol{\psi}(t)^\dagger \boldsymbol{\psi}(t),
\end{equation}
incorporating both the kinetic energy $\tfrac{1}{2}\mathbf{v}(t)^\dagger\mathbf{M}\mathbf{v}(t)$ and potential energy $\tfrac{1}{2}\mathbf{f}(t)^\dagger\mathbf{K}^{-1}\mathbf{f}(t)$.

\subsection{Evolution Encoding}

It has been shown that one can efficiently encode the evolution of such a system given access to standard oracles \cite{babbush2023exponential, somma2025shadow, bosch_quantum_2025, schade2026quantumsimulationdissipativenonmarkovian}.
To formalize this, we decompose the directed incidence matrix as $\mathbf{T} = \mathbf{S}^+ - \mathbf{S}^-$, where $\mathbf{S}^+, \mathbf{S}^- \in \{0,1\}^{K \times M}$ are the spring heads and tails selection matrices, each containing exactly one $1$ per row.
Let $d_{\operatorname{in}}$ and $d_{\operatorname{out}}$ denote the maximum column sparsities of $\mathbf{S}^+$ and $\mathbf{S}^-$, respectively, representing the maximum number of incoming and outgoing spring connections to any single mass.

\begin{definition}[Index Oracles, \cite{schade2026quantumsimulationdissipativenonmarkovian}] \label{def:topology_oracles}
Let $\mathcal{M} \in \{\mathbf{S}^+, \mathbf{S}^-\}$ denote the topological selection matrices.
Let $O_r^{(\mathcal{M})}$ and $O_c^{(\mathcal{M})}$ be index oracles acting as in-place permutation unitaries on two registers of suitable sizes, such that
\begin{equation}
\begin{aligned}
    O_r^{(\mathcal{M})} &: \ket{i} \ket{0} \rightarrow \ket{i} \ket{r^{(\mathcal{M})}_{i0}}, \\
    O_c^{(\mathcal{M})} &: \ket{l} \ket{j} \rightarrow \ket{c^{(\mathcal{M})}_{lj}} \ket{j},
\end{aligned}
\end{equation}
where $r^{(\mathcal{M})}_{i0}$ is the column index of the single non-zero entry of row $i$, and $c^{(\mathcal{M})}_{lj}$ is the row index of the $l$-th non-zero entry of column $j$ in matrix $\mathcal{M}$.
We assume controlled and inverse access at $\mathcal{O}(1)$ additional cost.
\end{definition}

\begin{definition}[Phase Oracles, \cite{schade2026quantumsimulationdissipativenonmarkovian}] \label{def:material_oracles}
Let $\mathbf{R} \in \{\mathbf{M}^{-1/2}, \mathbf{K}^{1/2}\}$ be a diagonal material matrix of dimension $N_{\mathbf{R}} \times N_{\mathbf{R}}$.
We define the phase vector $\boldsymbol{\theta}_{\mathbf{R}} \in \mathbb{R}^{N_{\mathbf{R}}}$, where $(\theta_{\mathbf{R}})_k = \arccos(\mathbf{R}_{kk} / \alpha_{\mathbf{R}})$, and $\alpha_{\mathbf{R}} = \|\mathbf{R}\|$.
An $\varepsilon'$-approximate \emph{phase oracle} for $\mathbf{R}$ is a unitary $O_{\mathbf{R}}$ acting on $n_{\mathbf{R}} = \lceil \log_2 N_{\mathbf{R}} \rceil$ qubits such that
\begin{equation}
    \bigg\| O_{\mathbf{R}} - \sum_{k=0}^{N_{\mathbf{R}}-1} e^{-\mathrm{i} (\theta_{\mathbf{R}})_k} \ketbra{k}{k} \bigg\| \le \varepsilon'.
\end{equation}
We assume controlled and inverse access at $\mathcal{O}(1)$ additional cost.
\end{definition}

Given these oracles, the Hamiltonian can be block-encoded via unitary dilation of the
weighted topology matrix $\mathbf{K}^{1/2}\mathbf{T}\mathbf{M}^{-1/2}$:
\begin{lemma}[Hamiltonian Encoding \cite{babbush2023exponential, schade2026quantumsimulationdissipativenonmarkovian}]
\label{lem:undamped_hamiltonian}
    For any target error $\varepsilon_{\mathbf{H}} > 0$, the Hamiltonian $\mathbf{H} = \mathrm{i} \mathbf{B}^{1/2}\mathbf{A} \mathbf{B}^{1/2}$ admits an $(\alpha_{\mathbf{H}}, a_{\mathbf{H}}, \varepsilon_{\mathbf{H}})$-\ac{BE} $\mathcal{U}_{\mathbf{H}}$ with normalization factor
    \begin{equation}
        \alpha_{\mathbf{H}} = (\sqrt{d_{\operatorname{in}}} + \sqrt{d_{\operatorname{out}}}) \sqrt{\frac{k_{\max}}{m_{\min}}}.
    \end{equation}
    The encoding requires $a_{\mathbf{H}} = \mathcal{O}(\log N)$ ancilla qubits, $\mathcal{O}(\log N)$ additional quantum gates, and $\mathcal{O}(1)$ queries to $O_r^{(\mathcal{M})}, O_c^{(\mathcal{M})}$ and to the $\mathcal{O}(\varepsilon_{\mathbf{H}}/\alpha_{\mathbf{H}})$-approximate $O_{\mathbf{M}^{-1/2}}, O_{\mathbf{K}^{1/2}}$.
\end{lemma}

The encoding of the propagator $\mathbf{U}(t)=e^{-\mathrm{i}\mathbf{H}t}$ is achieved using the \ac{QSP} framework:
\begin{lemma}[Propagator Encoding \cite{low2017optimal, schade2026quantumsimulationdissipativenonmarkovian}] \label{lem:undamped_evolution}
    For any target error $\varepsilon_{\mathbf{U}} \in (0,1)$ the time evolution operator $\mathbf{U}(t) = e^{-\mathrm{i} \mathbf{H}t}$ admits a $(1, a_{\mathbf{U}}, \varepsilon_{\mathbf{U}})$-\ac{BE} $\mathcal{U}_{\mathbf{U}}$ that can be constructed using
    \begin{equation}
        Q_{\mathbf{U}} = \mathcal{O}\left( \alpha_{\mathbf{H}} |t| + \frac{\log(1/\varepsilon_{\mathbf{U}})}{\log\log(1/\varepsilon_{\mathbf{U}})} \right)
    \end{equation}
    queries to $O_r^{(\mathcal{M})}, O_c^{(\mathcal{M})}$ and to the $\mathcal{O}(\varepsilon_{\mathbf{U}}/Q_{\mathbf{U}})$-approximate $O_{\mathbf{M}^{-1/2}}, O_{\mathbf{K}^{1/2}}$, where
    \begin{equation}
        \alpha_{\mathbf{H}} = (\sqrt{d_{\operatorname{in}}} + \sqrt{d_{\operatorname{out}}}) \sqrt{\frac{k_{\max}}{m_{\min}}}.
    \end{equation}
    The circuit requires $a_{\mathbf{U}} = \mathcal{O}(\log N)$ ancillary qubits and uses $\mathcal{O}\big( Q_{\mathbf{U}} \log N\big)$ additional quantum gates.
\end{lemma}

\subsection{System Propagator} \label{s:sys_prop}

While the previous derivation shows that one can implement the evolution of a coupled oscillator system from $0 \rightarrow t$ on a \ac{QC} using the propagator $\mathbf{U}(t)$, in practice we often want to track interactions over different time steps $\{0,\dots, T-1\}$ with step length $\Delta t$.
To achieve this, we define the discrete causal Green's operator $\mathbf{G}$ associated with the recurrence $\boldsymbol{\psi}_i=\mathbf{U}\boldsymbol{\psi}_{i-1}+\mathbf{b}^{(i)}$ for $i\in\{0,\dots,T-1\}$ with $\boldsymbol{\psi}_{-1}=\mathbf{0}$, where $\boldsymbol{\psi}_i\in\mathbb{R}^N$ is the transformed network state and $\mathbf{b}^{(i)}\in\mathbb{R}^N$ is the external input injected at time step $i$, with any initial state absorbed into the $i=0$ input $\mathbf{b}^{(0)}$.
This takes the block-Toeplitz form
\begin{equation} \label{eq:full_greens}
    \mathbf{G} = \begin{bmatrix}
    \mathbf{U}^0 & \mathbf{0} & \mathbf{0} & \cdots & \mathbf{0} \\
    \mathbf{U}^1 & \mathbf{U}^0 & \mathbf{0} & \cdots & \mathbf{0} \\
    \mathbf{U}^2 & \mathbf{U}^1 & \mathbf{U}^0 & \cdots & \mathbf{0} \\
    \vdots & \vdots & \vdots & \ddots & \mathbf{0} \\
    \mathbf{U}^{T-1} & \mathbf{U}^{T-2} & \mathbf{U}^{T-3} & \cdots & \mathbf{U}^0
    \end{bmatrix} \in \mathbb{R}^{NT \times NT},
\end{equation}
where $\mathbf{U} \equiv \mathbf{U}(\Delta t)$.
It maps the full spatiotemporal input history to the spatiotemporal network state and can be decomposed as
\begin{align}
    \mathbf{G} &= \left(\bigoplus_{i=0}^{T-1} \mathbf{U}^i\right) (\mathbf{L}_T \otimes \mathbf{I}_N) \left(\bigoplus_{i=0}^{T-1} \mathbf{U}^{-i}\right) \\
    &= \mathbf{U}_T (\mathbf{L}_T \otimes \mathbf{I}_N) \mathbf{U}_T^\dagger,
\end{align}
where $\mathbf L_T$ is the $T\times T$ discrete integration operator
\begin{equation} \label{eq:LT_unprec}
    \mathbf{L}_T = \sum_{i=0}^{T-1}\sum_{j=0}^{i} \ket{i}\!\bra{j}.
\end{equation}
The spectral norm of $\mathbf L_T$ is analytically known:
\begin{lemma} [Temporal Spectral Norm,  \Cref{s:spec_bounds}] \label{lem:spec_norm_original}
    The spectral norm $\|\mathbf{L}_T\|$ is given by
    \begin{equation}
        \|\mathbf{L}_T\| = \bigg(2\sin \Big(\frac{\pi}{4T+2}\Big)\bigg)^{-1} \ge \frac{2}{\pi}T\approx0.64T.
    \end{equation}
\end{lemma}

We can block-encode $\mathbf L_T$ with near-optimal block-encoding constant $\alpha_{\mathbf L}=T$, where we assume without loss of generality that $N, T$ are powers of $2$ or padded accordingly:
\begin{lemma} [Integrator Block Encoding,  \Cref{s:block_enc}] \label{lem:integrator_encoding}
    The discrete integration operator $\mathbf{L}_T$ admits an $(\alpha_{\mathbf{L}}, a_{\mathbf{L}}, 0)$-\ac{BE} $\mathcal{U}_{\mathbf{L}}$ with normalization factor
    \begin{equation}
        \alpha_{\mathbf{L}} = T.
    \end{equation}
    The encoding requires $a_{\mathbf{L}} = \log_2 T + 1$ ancilla qubits and $\mathcal{O}(\log T)$ quantum gates.
\end{lemma}

By extracting a single column $\mathbf{g}_{l} \in \mathbb{R}^{NT}$ with $l \in \{0, \dots, NT-1\}$ from $\mathbf{G}$, we obtain a discrete space-time impulse response (Green's function) of the system.
This vector encapsulates the temporal evolution of the joint state across the entire network for all $T$ times, resulting from a unit input at a specific spatiotemporal index $l$.
For example, as $\mathbf{G}$ is causal, all entries at times prior to the impulse vanish.

\subsection{Effective System} \label{s:eff_sys}

As $\mathbf{G}$ contains all possible space-time impulse responses $\mathbf{g}_l$ of our system, it fully solves the network dynamics.
However, to match real experimental conditions it is useful to define a more restricted system that reflects the reality of incomplete observational information.
In the simplest case, we can only inject and extract signal at a subset of points in space and time.
This can be represented by two diagonal projectors: $\mathbf{P}_\mathbf{b} \in \{0,1\}^{NT \times NT}$ which selects the possible input locations and $\mathbf{P}_\mathbf{x} \in \{0,1\}^{NT \times NT}$ which selects the possible output locations in space-time.
We can then write
\begin{equation}
    \bar{\mathbf{G}} = \mathbf{P}_\mathbf{x}\mathbf{G}\mathbf{P}_\mathbf{b}.
\end{equation}
This operator solves the space-time linear system
\begin{equation} \label{eq:linear_system}
    \mathbf{x} = \bar{\mathbf{G}} \mathbf{b},
\end{equation}
where $\mathbf{x}$ is the output vector and $\mathbf{b}$ is the input vector.

To characterize this restricted operator, we analyze its singular value decomposition
\begin{equation}
    \bar{\mathbf{G}} = \sum_{j=1}^{NT} \alpha_j\ket{\mathbf{u}_j}\!\bra{\mathbf{v}_j}, \qquad \alpha_j \ge 0.
\end{equation}
The right and left singular vectors $\ket{\mathbf{v}_j}$ and $\ket{\mathbf{u}_j}$ define orthogonal, decoupled transfer channels from the accessible input subspace to the observed output subspace.
The singular value $\alpha_j$ measures the norm-transfer gain of the $j^{\text{th}}$ channel.
Consequently, the spectral norm $\|\bar{\mathbf{G}}\|$ gives the maximum norm transfer of the effective system.

We can construct a direct \ac{BE} of this operator using the results on multiplications of \acp{BE} and optimal \ac{QSP} \cite{low2017optimal, gilyen_quantum_2019}.
For this we first define the quantum access model for $ \mathbf{P}_\mathbf{x}$ and $ \mathbf{P}_\mathbf{b}$, which reduces to simple marking oracles:

\begin{definition}[Marking Oracles, \cite{schade2026quantumsimulationdissipativenonmarkovian}] \label{def:marking_oracles}
Let $\mathbf{P} \in \{\mathbf{P}_\mathbf{x}, \mathbf{P}_\mathbf{b}\}$ be a diagonal projection matrix of dimension $N_{\mathbf{P}} \times N_{\mathbf{P}}$ that selects a subspace $\mathcal{S}_{\mathbf{P}}$.
We define the binary indicator $p_k = \mathbf{P}_{kk} \in \{0, 1\}$, such that $p_k = 1$ if the index $k \in \mathcal{S}_{\mathbf{P}}$ and $p_k = 0$ otherwise.
A \emph{marking oracle} for $\mathbf{P}$ is a unitary $O_{\mathbf{P}}$ acting on an $n_{\mathbf{P}} = \lceil \log_2 N_{\mathbf{P}} \rceil$ qubit index register such that
\begin{equation}
    O_{\mathbf{P}} \ket{k} = (-1)^{p_k} \ket{k},
\end{equation}
or equivalently $O_{\mathbf{P}} = \mathbf{I} - 2\mathbf{P}$.
We assume controlled and inverse access at $\mathcal{O}(1)$ additional cost.
\end{definition}

Using this new access oracle, \Cref{lem:undamped_evolution} and \Cref{lem:integrator_encoding} we provide the composite encoding:
\begin{lemma} [Effective System Encoding,  \Cref{s:block_enc}] \label{lem:effective_encoding}
    For any target error $\varepsilon_{\bar{\mathbf{G}}} \in (0,1)$, the effective system operator $\bar{\mathbf{G}} = \mathbf{P}_\mathbf{x} \mathbf{G} \mathbf{P}_\mathbf{b}$ admits an $(\alpha_{\bar{\mathbf{G}}}, a_{\bar{\mathbf{G}}}, \varepsilon_{\bar{\mathbf{G}}})$-\ac{BE} $\mathcal{U}_{\bar{\mathbf{G}}}$ with normalization constant
    \begin{equation}
        \alpha_{\bar{\mathbf{G}}} = T.
    \end{equation}
    The encoding requires $1$ query each to $O_{\mathbf{P}_\mathbf{x}}$, $O_{\mathbf{P}_\mathbf{b}}$, $\mathcal{U}_{\mathbf{L}}$, and $\mathcal{O}(Q_{\mathbf{U}_T})$ queries to $O_r^{(\mathcal{M})}, O_c^{(\mathcal{M})}$ and to the $\mathcal{O}\big(\varepsilon_{\bar{\mathbf{G}}}/(T Q_{\mathbf{U}_T})\big)$-approximate $O_{\mathbf{M}^{-1/2}}, O_{\mathbf{K}^{1/2}}$, where
    \begin{equation}
    \begin{aligned}
        Q_{\mathbf{U}_T} = \mathcal{O}\bigg(\alpha_{\mathbf{H}}t_{\max} + \log T \frac{\log(T/\varepsilon_{\bar{\mathbf{G}}})}{\log\log(T/\varepsilon_{\bar{\mathbf{G}}})} \bigg),
    \end{aligned}
    \end{equation}
    with $t_{\max}=T\Delta t$ and
    \begin{equation}
        \alpha_{\mathbf{H}} = (\sqrt{d_{\operatorname{in}}} + \sqrt{d_{\operatorname{out}}}) \sqrt{\frac{k_{\max}}{m_{\min}}}.
    \end{equation}
    It uses $a_{\bar{\mathbf{G}}} = \mathcal{O}(\log(NT))$ ancilla qubits and $\mathcal{O}(Q_{\mathbf{U}_T} \log N)$ additional quantum gates.
\end{lemma}

Notably, this \ac{BE} can suffer from an arbitrarily loose normalization factor.
While the true spectral norm is bounded by $\|\mathbf{P}_\mathbf{x}\mathbf{G}\mathbf{P}_\mathbf{b}\| \leq \|\mathbf{P}_\mathbf{x}\|\|\mathbf{G}\|\|\mathbf{P}_\mathbf{b}\| = \|\mathbf{L}_T\| \approx \frac{2}{\pi}T$, it can be arbitrarily close to $0$ if the chosen input and output subspaces are weakly coupled.
Meanwhile, the \ac{BE} normalization remains fixed at $\alpha_{\bar{\mathbf{G}}} = T$.
Hence, extracting expectation values from a target state $\bar{\mathbf{G}}\ket{\boldsymbol{\psi}}$ using \ac{AE} incurs a multiplicative query overhead of $\Theta\Big(\frac{T}{\|\bar{\mathbf{G}}\ket{\boldsymbol{\psi}}\|_2}\Big)$ \cite{brassard_quantum_2002, knill2007optimal}.
In the following sections we show how this encoding and normalization can be optimized.

\subsection{Disjoint System} \label{s:disjoint_sys}

For a significant class of practically relevant systems, all input times precede or coincide with all output times.
In such cases we can prove an asymptotic runtime reduction through a meet-in-the-middle approach of input and output simulation.
Interestingly, this method shares similarities with the recently introduced \ac{SOSSA} algorithm \cite{low2025fast, king2026quantum} applied to a differential equation context.
We formally define:
\begin{definition}[Temporally Disjoint System] \label{def:temporally_disjoint}
    Let $\mathbf{P}_\mathbf{b} = \bigoplus_{i=0}^{T-1}\mathbf{P}_\mathbf{b}^{(i)}$ and $\mathbf{P}_\mathbf{x} = \bigoplus_{i=0}^{T-1}\mathbf{P}_\mathbf{x}^{(i)}$, where $\mathbf{P}_\mathbf{b}^{(i)}$ and $\mathbf{P}_\mathbf{x}^{(i)}$ are the spatial input and output projectors at discrete time steps $i \in \{0, \dots, T-1\}$.
    Define the active temporal supports as $\mathcal{T}_\mathbf{b} = \{ i \mid \mathbf{P}_\mathbf{b}^{(i)} \neq \mathbf{0} \}$ and $\mathcal{T}_\mathbf{x} = \{ i \mid \mathbf{P}_\mathbf{x}^{(i)} \neq \mathbf{0} \}$, and assume that both supports are nonempty.
    A system is \emph{temporally disjoint} if
    \begin{equation}
        \max(\mathcal{T}_\mathbf{b}) \le \min(\mathcal{T}_\mathbf{x}).
    \end{equation}
    For such systems, we define the active temporal window durations $T_{\mathbf{b}} = \max(\mathcal{T}_{\mathbf{b}}) - \min(\mathcal{T}_{\mathbf{b}}) + 1$ and $T_{\mathbf{x}} = \max(\mathcal{T}_{\mathbf{x}}) - \min(\mathcal{T}_{\mathbf{x}}) + 1$, alongside their respective central reference frames
    \begin{equation}
        \tau_{\mathbf{b}} = \frac{\max(\mathcal{T}_{\mathbf{b}}) + \min(\mathcal{T}_{\mathbf{b}})}{2}, \quad \tau_{\mathbf{x}} = \frac{\max(\mathcal{T}_{\mathbf{x}}) + \min(\mathcal{T}_{\mathbf{x}})}{2}.
    \end{equation}
\end{definition}
 
Because the active input times strictly precede or coincide with the active output times, the causal condition $i \ge j$ in the discrete integration operator \eqref{eq:LT_unprec} is satisfied for all input-output combinations.
On this active subspace, the integration operator acts identically to the all-ones matrix.
By extracting the temporal dimension $T$ as a scalar, we can factorize the projected temporal operator into a rank-1 outer product of the normalized uniform superposition state $\ket{+} = \frac{1}{\sqrt{T}} \sum_{\tau=0}^{T-1} \ket{\tau}$:
\begin{equation}
    \mathbf{P}_{\mathbf{x}} \big( \mathbf{L}_T \otimes \mathbf{I}_N \big) \mathbf{P}_{\mathbf{b}} = T \cdot \mathbf{P}_{\mathbf{x}} \big( \ket{+}\!\bra{+} \otimes \mathbf{I}_N \big) \mathbf{P}_{\mathbf{b}}.
\end{equation}
This lowers the spectral norm upper bound, i.e., the maximum possible norm transfer, of the temporally disjoint, projected integration operator:
\begin{lemma} [Disjoint Temporal Spectral Norm,  \Cref{s:spec_bounds}] \label{lem:spec_norm_disjoint}
    Let $\mathbf{P}_{\mathbf{x}} = \sum_{i=0}^{T-1} \ket{i}\!\bra{i} \otimes \mathbf{P}_{\mathbf{x}}^{(i)}$ and $\mathbf{P}_{\mathbf{b}} = \sum_{j=0}^{T-1} \ket{j}\!\bra{j} \otimes \mathbf{P}_{\mathbf{b}}^{(j)}$ be projectors that map onto subspaces which satisfy the temporal disjointness condition (\Cref{def:temporally_disjoint}).
    Then 
    \begin{equation}
    \begin{aligned}
        \|\mathbf{P}_{\mathbf{x}} \big( \mathbf{L}_T \otimes \mathbf{I}_N \big) \mathbf{P}_{\mathbf{b}}\| &\le \sqrt{|\mathcal{T}_{\mathbf{x}}| \, |\mathcal{T}_{\mathbf{b}}|} \\&\le \sqrt{T_{\mathbf{x}} T_{\mathbf{b}}} \le \frac{T+1}{2} \approx 0.5T.
    \end{aligned}
    \end{equation}
\end{lemma}
 
Using this simplified form, we rewrite the system to
\begin{equation} \label{eq:factorization}
\begin{aligned}
    \bar{\mathbf{G}} &= \mathbf{P}_{\mathbf{x}} \mathbf{U}_T \Big(\mathbf{L}_T \otimes \mathbf{I}_N \Big) \mathbf{U}_T^\dagger \mathbf{P}_{\mathbf{b}} \\
    &= \mathbf{P}_{\mathbf{x}} \mathbf{U}_T \Big(T\ket{+}\!\bra{+} \otimes \mathbf{I}_N \Big) \mathbf{U}_T^\dagger \mathbf{P}_{\mathbf{b}} \\
    &= \left( \sum_{i=0}^{T-1} \ket{i} \otimes \mathbf{P}_{\mathbf{x}}^{(i)} \mathbf{U}^i \right) \left( \sum_{j=0}^{T-1} \bra{j} \otimes \mathbf{U}^{-j} \mathbf{P}_{\mathbf{b}}^{(j)} \right) \\
    &= \sqrt{|\mathcal{T}_{\mathbf{x}}|\, |\mathcal{T}_{\mathbf{b}}|} \, \bar{\mathbf{O}}_{\mathbf{x}}(0) \bar{\mathbf{O}}_{\mathbf{b}}^\dagger(0),
\end{aligned}
\end{equation}
where we have the normalized factorization
\begin{equation}
\begin{aligned}
    \bar{\mathbf{O}}_{\mathbf{x}}(0) &= \frac{1}{\sqrt{|\mathcal{T}_{\mathbf{x}}|}}\sum_{i=0}^{T-1} \ket{i} \otimes \mathbf{P}_{\mathbf{x}}^{(i)} \mathbf{U}^i, \\
    \bar{\mathbf{O}}_{\mathbf{b}}(0) &= \frac{1}{\sqrt{|\mathcal{T}_{\mathbf{b}}|}}\sum_{j=0}^{T-1} \ket{j} \otimes \mathbf{P}_{\mathbf{b}}^{(j)}\mathbf{U}^{j}.
\end{aligned}
\end{equation}
Evidently, both factors operate in a shared reference frame at $\tau=0$, which we indicate by the argument $(0)$.
 
However, because the propagator satisfies the unitary group property $\mathbf{U}^a \mathbf{U}^b = \mathbf{U}^{a+b}$, we can arbitrarily shift these reference frames without altering the underlying operator.
By inserting the identity matrix $\mathbf{I}_N = \mathbf{U}^{-\tau_{\mathbf{x}}} \mathbf{U}^{\tau_{\mathbf{x}} - \tau_{\mathbf{b}}} \mathbf{U}^{\tau_{\mathbf{b}}}$ between the previously defined $\bar{\mathbf{O}}_{\mathbf{x}}(0)$ and $\bar{\mathbf{O}}_{\mathbf{b}}^\dagger(0)$, we transition to independent local reference frames $\tau_{\mathbf{b}}$ and $\tau_{\mathbf{x}}$ for the input and output spaces that are in the center of their respective active temporal windows.
The central spatial propagator $\mathbf{U}^{\tau_{\mathbf{x}} - \tau_{\mathbf{b}}}$ bridges the temporal gap between these input and output reference frames.
The resulting space-time factorization becomes
\begin{equation} \label{eq:fact_time}
    \bar{\mathbf{G}} = \sqrt{|\mathcal{T}_{\mathbf{x}}| |\mathcal{T}_{\mathbf{b}}|} \bar{\mathbf{O}}_{\mathbf{x}}(\tau_{\mathbf{x}}) \mathbf{U}^{\tau_{\mathbf{x}} - \tau_{\mathbf{b}}} \bar{\mathbf{O}}_{\mathbf{b}}^\dagger(\tau_{\mathbf{b}}),
\end{equation}
where 
\begin{equation} \label{eq:factors_form}
\begin{aligned}
    \bar{\mathbf{O}}_{\mathbf{x}}(\tau_{\mathbf{x}}) &= \frac{1}{\sqrt{|\mathcal{T}_{\mathbf{x}}|}}\sum_{i=0}^{T-1} \ket{i} \otimes \mathbf{P}_{\mathbf{x}}^{(i)} \mathbf{U}^{i - \tau_{\mathbf{x}}}, \\
    \bar{\mathbf{O}}_{\mathbf{b}}(\tau_{\mathbf{b}}) &= \frac{1}{\sqrt{|\mathcal{T}_{\mathbf{b}}|}}\sum_{j=0}^{T-1} \ket{j} \otimes \mathbf{P}_{\mathbf{b}}^{(j)} \mathbf{U}^{j - \tau_{\mathbf{b}}}.
\end{aligned}
\end{equation}
 
The derivation above reveals two complementary types of encoding improvements.
First, we can independently and uniformly amplify the singular values of $\bar{\mathbf{O}}_{\mathbf{x}}(\tau_{\mathbf{x}})$ and of $\bar{\mathbf{O}}_{\mathbf{b}}(\tau_{\mathbf{b}})$ before multiplication to reduce any amplification complexity of $\bar{\mathbf{G}}$ by up to a quadratic factor.
Let $\gamma_{\mathbf{x}}^* = \|\bar{\mathbf{O}}_{\mathbf{x}}(\tau_{\mathbf{x}})\|^{-1}$ and $\gamma_{\mathbf{b}}^* = \|\bar{\mathbf{O}}_{\mathbf{b}}(\tau_{\mathbf{b}})\|^{-1}$ be the amplification factors required to amplify $\bar{\mathbf{O}}_{\mathbf{x}}(\tau_{\mathbf{x}})$ and $\bar{\mathbf{O}}_{\mathbf{b}}(\tau_{\mathbf{b}})$ to unit spectral norm.
Because the Gramian of each factor is a normalized sum of exactly $|\mathcal{T}_{\mathbf{x}}|$ or $|\mathcal{T}_{\mathbf{b}}|$ nonzero conjugated projectors, respectively, we have $\gamma_{\mathbf{x}}^* \in [1, \sqrt{|\mathcal{T}_{\mathbf{x}}|}]$ and $\gamma_{\mathbf{b}}^* \in [1, \sqrt{|\mathcal{T}_{\mathbf{b}}|}]$ for any instance.
Implementing this amplification requires known upper bounds on $\|\bar{\mathbf{O}}_{\mathbf{x}}(\tau_{\mathbf{x}})\|$ and $\|\bar{\mathbf{O}}_{\mathbf{b}}(\tau_{\mathbf{b}})\|$, as formalized in \Cref{th:disjoint_system} and bounded explicitly in \Cref{lem:acquisition_mask_bound}.

Because uniform spectral amplification costs scale linearly with these amplification factors \cite{gilyen_quantum_2019}, direct amplification of the combined system requires $\mathcal{O}(\gamma_{\mathbf{x}}^* \gamma_{\mathbf{b}}^*)$ queries to the composite encoding, each of which in turn contains one query to $\bar{\mathbf{O}}_{\mathbf{x}}(\tau_{\mathbf{x}})$, one to $\bar{\mathbf{O}}_{\mathbf{b}}(\tau_{\mathbf{b}})$, and one to the central propagator.
By instead amplifying the operators individually before multiplication, we require only $\mathcal{O}(\gamma_{\mathbf{x}}^*)$ queries to $\bar{\mathbf{O}}_{\mathbf{x}}(\tau_{\mathbf{x}})$, $\mathcal{O}(\gamma_{\mathbf{b}}^*)$ queries to $\bar{\mathbf{O}}_{\mathbf{b}}(\tau_{\mathbf{b}})$, and a single query to the central propagator.
The quadratic advantage limit is obtained for balanced supports $|\mathcal{T}_{\mathbf{x}}| = |\mathcal{T}_{\mathbf{b}}|$ with $\gamma_{\mathbf{x}}^* = \sqrt{|\mathcal{T}_{\mathbf{x}}|}$ and $\gamma_{\mathbf{b}}^* = \sqrt{|\mathcal{T}_{\mathbf{b}}|}$.
The reachable normalization of this split spectral amplification is limited by the alignment of the two factors across the central propagator
\begin{equation} \label{eq:residual_gap}
    \eta = \frac{\|\bar{\mathbf{O}}_{\mathbf{x}}(\tau_{\mathbf{x}}) \mathbf{U}^{\tau_{\mathbf{x}} - \tau_{\mathbf{b}}} \bar{\mathbf{O}}_{\mathbf{b}}^\dagger(\tau_{\mathbf{b}})\|}{\|\bar{\mathbf{O}}_{\mathbf{x}}(\tau_{\mathbf{x}})\| \, \|\bar{\mathbf{O}}_{\mathbf{b}}(\tau_{\mathbf{b}})\|} \in (0,1],
\end{equation}
where the alignment factor $\eta > 0$ for any non-vanishing effective system $\bar{\mathbf{G}}$.
Amplifying both factors to unit spectral norm yields a normalization of $\sqrt{|\mathcal{T}_{\mathbf{x}}| \, |\mathcal{T}_{\mathbf{b}}|}/(\gamma_{\mathbf{x}}^* \gamma_{\mathbf{b}}^*) = \|\bar{\mathbf{G}}\| / \eta$.
The alignment factor therefore isolates the spectral norm loss that is attributable exclusively to the alignment of the input and output subspaces as seen through the rotation $\mathbf{U}^{\tau_{\mathbf{x}} - \tau_{\mathbf{b}}}$.
This distinction is essential because local incoherence within each window can be amplified without repeating the central propagator, whereas any residual alignment loss $\eta \ll 1$ reflects weak norm transfer across the bulk evolution and cannot be recovered independently of $\mathbf{U}^{\tau_{\mathbf{x}} - \tau_{\mathbf{b}}}$.
Note that it is entirely possible that $\gamma_{\mathbf{x}}^* = \gamma_{\mathbf{b}}^* = 1$ while $\eta \ll 1$, in which case the entire spectral norm loss stems from this alignment and we obtain no amplification advantage.
This arises, for example, if $|\mathcal{T}_{\mathbf{x}}| = |\mathcal{T}_{\mathbf{b}}| = 1$, which is the standard single unitary evolution (\Cref{lem:undamped_evolution}) projected onto a spatial input and output space.
 
Second, by extracting the central propagator $\mathbf{U}^{\tau_{\mathbf{x}} - \tau_{\mathbf{b}}}$, we obtain a unitary central component, which factorizes out of the amplification steps entirely.
Hence, each individual query in the spectral amplification of $\bar{\mathbf{O}}_{\mathbf{x}}(\tau_{\mathbf{x}})$ and $\bar{\mathbf{O}}_{\mathbf{b}}(\tau_{\mathbf{b}})$ is cheaper than querying the unshifted operators $\bar{\mathbf{O}}_{\mathbf{x}}(0)$ and $\bar{\mathbf{O}}_{\mathbf{b}}(0)$.
Because the reference frames are centered and \Cref{lem:undamped_evolution} realizes forward and backward evolution at equal cost, the maximum evolution time inside these split operators is half of their respective temporal window durations, $(T_{\mathbf{x}}-1)\Delta t/2$ and $(T_{\mathbf{b}}-1)\Delta t/2$.
Consequently, the individual amplification overhead only multiplies with these local propagation times, in contrast to a joint amplification which scales multiplicatively with the full end-to-end evolution time $t_{\max}$.
 
Taking both types together, the comparison between the split and the joint amplification becomes term by term.
To reach the same normalization scale $\|\bar{\mathbf{G}}\| / \eta$, the joint amplification requires $\mathcal{O}(\gamma_{\mathbf{x}}^* \gamma_{\mathbf{b}}^*)$ queries to each of $\bar{\mathbf{O}}_{\mathbf{x}}(\tau_{\mathbf{x}})$, $\bar{\mathbf{O}}_{\mathbf{b}}(\tau_{\mathbf{b}})$ and $\mathbf{U}^{\tau_{\mathbf{x}} - \tau_{\mathbf{b}}}$, whereas the split amplification requires $\mathcal{O}(\gamma_{\mathbf{x}}^*)$, $\mathcal{O}(\gamma_{\mathbf{b}}^*)$ and exactly one query, respectively.
Even when the active temporal windows are contiguous with $\max(\mathcal{T}_{\mathbf{b}}) = \min(\mathcal{T}_{\mathbf{x}})$, this factorization can yield an amplification advantage due to the centered reference frames and the resulting unitary central propagator.

To encode this system, we define a general state preparation oracle. 
For $\mathcal{T} \in \{\mathcal{T}_{\mathbf{x}}, \mathcal{T}_{\mathbf{b}}\}$, we write $O_{\mathcal{T}}$ for the oracle preparing the uniform indicator state $\ket{\mathds{1}_{\mathcal{T}}} = |\mathcal{T}|^{-1/2}\sum_{\tau \in \mathcal{T}}\ket{\tau}$:
\begin{definition}[State Preparation Oracle] \label{def:state_preparation_oracle}
Let $\mathbf{v}\in\mathbb{C}^{N_{\mathbf{v}}}$ be a nonzero vector with norm
$\alpha_{\mathbf{v}}=\|\mathbf{v}\|_2$, and let
$n_{\mathbf{v}}=\lceil\log_2 N_{\mathbf{v}}\rceil$.
An $\varepsilon'$-approximate \emph{state preparation oracle} for $\mathbf{v}$ is a unitary $O_{\mathbf{v}}$ acting on an $n_{\mathbf{v}}$-qubit register such that
\begin{equation}
    \bigl\|O_{\mathbf{v}}\ket{0}_{n_{\mathbf{v}}}-\ket{\mathbf{v}}\bigr\|_2
    \leq \varepsilon',
\end{equation}
where
\begin{equation}
    \ket{\mathbf{v}}
    =
    \frac{\mathbf{v}}{\alpha_{\mathbf{v}}}
    =
    \frac{1}{\|\mathbf{v}\|_2}
    \sum_{j=0}^{N_{\mathbf{v}}-1} v_j\ket{j}.
\end{equation}
We assume controlled and inverse access at $\mathcal{O}(1)$ additional cost.
\end{definition}

We can now encode the effective system operator.
For this we assume that the active temporal windows are binary-aligned.
Specifically, assuming the input and output window durations $T_{\mathbf{b}}, T_{\mathbf{x}}$ are powers of two, we require that their start indices $\min(\mathcal{T}_{\mathbf{b}}), \min(\mathcal{T}_{\mathbf{x}})$ are exact integer multiples of their respective window duration.
This alignment assumption is without loss of generality.
For an arbitrary active window $\mathcal{T}\in\{\mathcal{T}_{\mathbf{b}},\mathcal{T}_{\mathbf{x}}\}$ of duration $T_{\mathcal{T}}$, conjugating the local select-evolution by an in-place modular shift $\ket{i}\mapsto\ket{i-\min(\mathcal{T})\pmod{T}}$ on the temporal register, padding the duration to $\tilde{T}_{\mathcal{T}}=2^{\lceil\log_2 T_{\mathcal{T}}\rceil}<2T_{\mathcal{T}}$, and applying the residual constant evolution $\mathbf{U}^{(\tilde{T}_{\mathcal{T}}-T_{\mathcal{T}})/2}$ recovers the exact centered factor without changing the stated asymptotic query, gate, or ancilla complexities.
\begin{theorem} [Disjoint System Encoding, \Cref{s:block_enc}] \label{th:disjoint_system}
    Assume $\bar{\mathbf{G}}$ is temporally disjoint (\Cref{def:temporally_disjoint}) and that $\mathcal{T}_{\mathbf{x}}, \mathcal{T}_{\mathbf{b}}$ are binary aligned (\Cref{lem:factor_encoding}).
    
    Let $c_{\mathbf{x}}, c_{\mathbf{b}}$ be known bounds $\|\bar{\mathbf{O}}_{\mathbf{x}}(\tau_{\mathbf{x}})\| \le c_{\mathbf{x}} \le 1$ and $\|\bar{\mathbf{O}}_{\mathbf{b}}(\tau_{\mathbf{b}})\| \le c_{\mathbf{b}} \le 1$, let the chosen gap parameter be $\delta_{\mathrm{amp}} \in (0,1/2)$, and let
    \begin{equation}
    \begin{aligned}
        \gamma_{\mathbf{x}} &= \max\left\{1,\frac{1-2\delta_{\mathrm{amp}}}{c_{\mathbf{x}}}\right\}, \quad 1 \le \gamma_{\mathbf{x}} \le \gamma_{\mathbf{x}}^* \le \sqrt{|\mathcal{T}_{\mathbf{x}}|}, \\
        \gamma_{\mathbf{b}} &= \max\left\{1,\frac{1-2\delta_{\mathrm{amp}}}{c_{\mathbf{b}}}\right\}, \quad 1 \le \gamma_{\mathbf{b}} \le \gamma_{\mathbf{b}}^* \le \sqrt{|\mathcal{T}_{\mathbf{b}}|}
    \end{aligned}
    \end{equation}
    be the resulting amplification factors.
    For any target error $\varepsilon_{\bar{\mathbf{G}}} \in (0, 2\delta_{\mathrm{amp}})$, the operator $\bar{\mathbf{G}} = \mathbf{P}_{\mathbf{x}} \mathbf{G} \mathbf{P}_{\mathbf{b}}$ admits an $(\alpha_{\bar{\mathbf{G}}}, a_{\bar{\mathbf{G}}}, \varepsilon_{\bar{\mathbf{G}}})$-\ac{BE} $\mathcal{U}_{\bar{\mathbf{G}}}$ with normalization constant
    \begin{equation}
        \alpha_{\bar{\mathbf{G}}} = \frac{\sqrt{|\mathcal{T}_{\mathbf{x}}| \, |\mathcal{T}_{\mathbf{b}}|}}{\gamma_{\mathbf{x}} \gamma_{\mathbf{b}}} \le \frac{T+1}{2 \gamma_{\mathbf{x}} \gamma_{\mathbf{b}}}.
    \end{equation}
    The encoding requires $\mathcal{O}\big(\frac{\gamma_{\mathbf{x}}}{\delta_{\mathrm{amp}}} \log(T/\varepsilon_{\bar{\mathbf{G}}})\big)$ queries to $O_{\mathbf{P}_{\mathbf{x}}}$ and $O_{\mathcal{T}_{\mathbf{x}}}$, $\mathcal{O}\big(\frac{\gamma_{\mathbf{b}}}{\delta_{\mathrm{amp}}} \log(T/\varepsilon_{\bar{\mathbf{G}}})\big)$ queries to $O_{\mathbf{P}_{\mathbf{b}}}$ and $O_{\mathcal{T}_{\mathbf{b}}}$, and $\mathcal{O}(Q_{\bar{\mathbf{G}}})$ queries to $O_r^{(\mathcal{M})}, O_c^{(\mathcal{M})}, O_{\mathbf{M}^{-1/2}}, O_{\mathbf{K}^{1/2}}$, where $O_{\mathcal{T}_{\mathbf{x}}}, O_{\mathcal{T}_{\mathbf{b}}},O_{\mathbf{M}^{-1/2}}, O_{\mathbf{K}^{1/2}}$ are $\mathcal{O}\big(\varepsilon_{\bar{\mathbf{G}}}/(T Q_{\bar{\mathbf{G}}})\big)$-approximate and
    \begin{equation}
    \begin{aligned}
        &Q_{\bar{\mathbf{G}}} \!=\! \mathcal{O}\bigg(
        \alpha_{\mathbf{H}} \Delta t \bigg[ (\tau_{\mathbf{x}} - \tau_{\mathbf{b}}) + \frac{\log(T/\varepsilon_{\bar{\mathbf{G}}})}{\delta_{\mathrm{amp}}} \big( \gamma_{\mathbf{x}} T_{\mathbf{x}} + \gamma_{\mathbf{b}} T_{\mathbf{b}} \big) \bigg] \\
        &\!+\!\frac{\log(T/\varepsilon_{\bar{\mathbf{G}}})}{\log\log(T/\varepsilon_{\bar{\mathbf{G}}})} \bigg[ 1\! +\! \frac{\log(T/\varepsilon_{\bar{\mathbf{G}}})}{\delta_{\mathrm{amp}}} \big( \gamma_{\mathbf{x}} \log T_{\mathbf{x}} \!+\! \gamma_{\mathbf{b}} \log T_{\mathbf{b}} \big) \bigg] \!\bigg),
    \end{aligned}
    \end{equation}
    with $\alpha_{\mathbf{H}} = (\sqrt{d_{\operatorname{in}}} + \sqrt{d_{\operatorname{out}}}) \sqrt{\frac{k_{\max}}{m_{\min}}}$.
    It uses $a_{\bar{\mathbf{G}}} = \mathcal{O}(\log (NT))$ ancilla qubits and $\mathcal{O}(Q_{\bar{\mathbf{G}}} \log (NT))$ additional quantum gates.
\end{theorem}

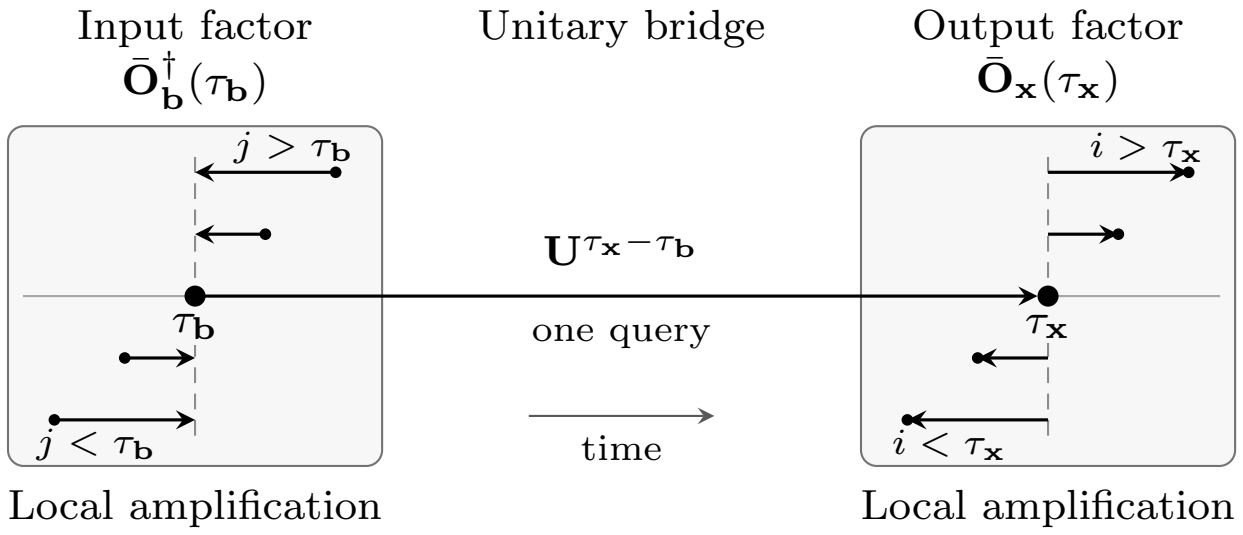
\begin{figure}[t] 
\centering
\resizebox{0.98\columnwidth}{!}{%
\begin{tikzpicture}[
    x=1cm,y=0.88cm,
    every node/.style={align=center,font=\footnotesize},
    branch/.style={->,>=stealth,semithick},
    guide/.style={black!45,densely dashed,thin},
    window/.style={draw=black!55,fill=black!3,rounded corners=3pt},
    endpoint/.style={circle,fill=black,inner sep=0pt,minimum size=2.2pt}
]
    \path[use as bounding box] (-4.28,-1.79) rectangle (4.28,2.22);

    \draw[window] (-4.10,-1.29) rectangle (-1.60,1.29);
    \draw[window] (1.60,-1.29) rectangle (4.10,1.29);

    \node at (-2.85,2.03) {Input factor};
    \node at (-2.85,1.64)
        {$\bar{\mathbf O}_{\mathbf b}^{\dagger}(\tau_{\mathbf b})$};
    \node at (0,2.03) {Unitary bridge};
    \node at (2.85,2.03) {Output factor};
    \node at (2.85,1.64)
        {$\bar{\mathbf O}_{\mathbf x}(\tau_{\mathbf x})$};

    \draw[guide] (-2.85,-1.06) -- (-2.85,1.06);
    \draw[guide] (2.85,-1.06) -- (2.85,1.06);
    \draw[black!35,thin] (-4.00,0) -- (-2.85,0);
    \draw[black!35,thin] (2.85,0) -- (4.00,0);

    \draw[branch] (-2.38,0.47) -- (-2.85,0.47);
    \draw[branch] (-1.91,0.94) -- (-2.85,0.94);
    \node[endpoint] at (-2.38,0.47) {};
    \node[endpoint] at (-1.91,0.94) {};
    \draw[branch] (-3.32,-0.47) -- (-2.85,-0.47);
    \draw[branch] (-3.79,-0.94) -- (-2.85,-0.94);
    \node[endpoint] at (-3.32,-0.47) {};
    \node[endpoint] at (-3.79,-0.94) {};
    \node[font=\scriptsize] at (-2.19,1.13)
        {$j>\tau_{\mathbf b}$};
    \node[font=\scriptsize] at (-3.51,-1.13)
        {$j<\tau_{\mathbf b}$};

    \draw[branch] (2.85,0.47) -- (3.32,0.47);
    \draw[branch] (2.85,0.94) -- (3.79,0.94);
    \node[endpoint] at (3.32,0.47) {};
    \node[endpoint] at (3.79,0.94) {};
    \draw[branch] (2.85,-0.47) -- (2.38,-0.47);
    \draw[branch] (2.85,-0.94) -- (1.91,-0.94);
    \node[endpoint] at (2.38,-0.47) {};
    \node[endpoint] at (1.91,-0.94) {};
    \node[font=\scriptsize] at (3.51,1.13)
        {$i>\tau_{\mathbf x}$};
    \node[font=\scriptsize] at (2.19,-1.13)
        {$i<\tau_{\mathbf x}$};

    \draw[branch,shorten >=2pt] (-2.85,0) -- (2.85,0);
    \fill (-2.85,0) circle (2pt);
    \fill (2.85,0) circle (2pt);
    \node[fill=black!3,inner sep=1pt] at (-2.85,-0.23)
        {$\tau_{\mathbf b}$};
    \node[fill=black!3,inner sep=1pt] at (2.85,-0.23)
        {$\tau_{\mathbf x}$};
    \node at (0,0.37)
        {$\mathbf U^{\tau_{\mathbf x}-\tau_{\mathbf b}}$};
    \node[font=\scriptsize] at (0,-0.31) {one query};

    \draw[->,>=stealth,thin,black!65] (-0.62,-0.91) -- (0.62,-0.91);
    \node[font=\scriptsize] at (0,-1.15) {time};
    \node at (-2.85,-1.61) {Local amplification};
    \node at (2.85,-1.61) {Local amplification};
\end{tikzpicture}%
}
\caption{Three-factor decomposition of a temporally disjoint system.
The input factor gathers projected input branches at $\tau_{\mathbf b}$ through $\mathbf U^{\tau_{\mathbf b}-j}$.
The output factor branches from $\tau_{\mathbf x}$ through $\mathbf U^{i-\tau_{\mathbf x}}$, followed by output projection.
The central unitary $\mathbf{U}^{\tau_{\mathbf{x}} - \tau_{\mathbf{b}}}$ connects the reference frames and is queried once per composite block-encoding query.
Only the two local factors are independently spectrally amplified.}
\label{fig:disjoint_decomposition}
\end{figure}

To interpret this result, it is instructive to contrast it with the naive composite encoding of \Cref{lem:effective_encoding}, which is fixed at the normalization $\alpha_{\bar{\mathbf{G}}} = T$ regardless of how strongly the chosen input and output subspaces actually couple.
The disjoint encoding improves on this in two distinct ways, which are depicted in \Cref{fig:disjoint_decomposition}.

First, the normalization is reduced from $T$ to $\sqrt{|\mathcal{T}_{\mathbf{x}}||\mathcal{T}_{\mathbf{b}}|}/(\gamma_{\mathbf{x}} \gamma_{\mathbf{b}})$, which in the tight case $c_\mathbf{x} = \|\bar{\mathbf{O}}_\mathbf{x}(\tau_{\mathbf{x}})\|$ and $c_\mathbf{b} = \|\bar{\mathbf{O}}_\mathbf{b}(\tau_{\mathbf{b}})\|$ with $\gamma_{\mathbf{x}},\gamma_{\mathbf{b}}>1$ evaluates to $\|\bar{\mathbf{G}}\|/\big(\eta(1-2\delta_{\mathrm{amp}})^2\big)$.
Up to the alignment factor $\eta$ and the reserved amplification gap $\delta_{\mathrm{amp}}$, the encoding is therefore normalized to the true spectral norm of the effective system, and the amplitude estimation overhead $\Theta\big(\alpha_{\bar{\mathbf{G}}}/\|\bar{\mathbf{G}}\ket{\boldsymbol{\psi}}\|_2\big)$ incurred when extracting observables is reduced accordingly.
Because the amplification of the two factors proceeds independently, this reduction can be up to quadratically cheaper than amplifying the composite encoding directly, which is in agreement with related results \cite{low2017uniform, king2026quantum}.
Referring all input and output times to a common reference frame, the factor norms measure how coherently the individual contributions add under the dynamics, and the amplification recovers the integration gain left unused by this imperfect alignment.

Second, the dominant \ac{HS} cost no longer multiplies the amplification overhead with the full end-to-end evolution time $t_{\max}$.
The central propagator $\mathbf{U}^{\tau_{\mathbf{x}} - \tau_{\mathbf{b}}}$, which bridges the bulk of the evolution, is unitary and is queried exactly once, while the amplification factors $\gamma_{\mathbf{x}}, \gamma_{\mathbf{b}}$ only multiply the local window durations $T_{\mathbf{x}} \Delta t$ and $T_{\mathbf{b}} \Delta t$.
The advantage is consequently largest for systems in which short active input and output windows are separated by a long intermediate evolution, $T_{\mathbf{x}}, T_{\mathbf{b}} \ll \tau_{\mathbf{x}} - \tau_{\mathbf{b}}$, which is precisely the structure of typical experimental configurations where a brief excitation is followed by a delayed observation \cite{thompson1983model,thomsen1986surface,fink1992time}.

Conversely, the result degrades gracefully towards the naive encoding in the unfavorable limits.
If $\gamma_{\mathbf{x}}^* = \gamma_{\mathbf{b}}^* = 1$, no amplification gain is available and any remaining spectral norm loss is attributable entirely to the alignment quantified by $\eta$, which no amount of split spectral amplification can recover.
We note that the bounds $c_{\mathbf{x}}, c_{\mathbf{b}}$ must be known in advance, with loose bounds directly translating into a proportionally looser normalization.
For the uniform factors in \eqref{eq:factors_form}, \Cref{lem:acquisition_mask_bound} gives a choice of these bounds in terms of $\alpha_{\mathbf{H}}$, the respective window durations, and the maximum number of active times at which any one spatial index is accessible.
To reduce the encoding normalization further, we can reweight the operator using information from the injected or measured signals themselves, motivating the data-adapted temporal weighting developed in the following section.

\section{Data-Adapted Temporal Weighting} \label{s:wave_eq_candidate}

The disjoint encoding of \Cref{th:disjoint_system} depends only on the acquisition projectors $\mathbf{P}_{\mathbf{x}}$ and $\mathbf{P}_{\mathbf{b}}$, leaving its normalization tied to the full active window sizes $|\mathcal{T}_{\mathbf{x}}|$ and $|\mathcal{T}_{\mathbf{b}}|$.
Because any valid diagonal weights $(\mathbf{W}_{\mathbf{x}}, \mathbf{W}_{\mathbf{b}})$ preserve sound rejection under \Cref{pr:qsv_problem} (\Cref{s:problem_reductions}), we can instead weight the candidate operator $\bar{\mathbf{G}}$ using temporal information from the measured response $\mathbf{x}_0 = \bar{\mathbf{G}}_0\mathbf{b}_0$ and excitation $\mathbf{b}_0$ to improve the \ac{BE} normalization.
In this section, we construct these data-adapted temporal weights from analytic envelopes and derive the resulting \ac{BE} of $\tilde{\mathbf{G}} = \mathbf{R}_{\mathbf{x}}\bar{\mathbf{G}}\mathbf{R}_{\mathbf{b}}$.

\subsection{Analytic Envelopes} \label{s:anenv}

The projectors $\mathbf{P}_{\mathbf{x}}$ and $\mathbf{P}_{\mathbf{b}}$ of \Cref{s:eff_sys} select accessible space-time locations but weight all active times uniformly regardless of signal magnitude.
To incorporate the measured signals, we classically construct non-negative temporal weights from $\mathbf{b}_0$ and $\mathbf{x}_0$ using the complex \emph{analytic signal} \cite{marple1999analytic}.
We define the analytic signal vectors along the temporal dimension for the measured output and excitation as
\begin{equation}
    \mathbf{x}_a(t) = \mathbf{x}_0(t) + \mathrm{i}\mathcal{H}(\mathbf{x}_0)(t), \quad
    \mathbf{b}_a(t) = \mathbf{b}_0(t) + \mathrm{i}\mathcal{H}(\mathbf{b}_0)(t),
\end{equation}
where $\mathcal{H}$ denotes the discrete Hilbert transform applied over the $T$ time samples for each spatial component.
We then define the elements of the temporal envelope vectors $\mathbf{x}_T, \mathbf{b}_T \in \mathbb{R}^T$ at time step $\tau \in \{0,\dots,T-1\}$ as
\begin{equation}
    x_{T,\tau} = \|\mathbf{x}_a(\tau\Delta t)\|_2, \quad
    b_{T,\tau} = \|\mathbf{b}_a(\tau\Delta t)\|_2.
\end{equation}
These non-negative quantities are the temporal \emph{analytic envelopes}.
For real signals,
\begin{equation*}
\begin{aligned}
    \|\mathbf{x}_a(t)\|_2^2
    &= \|\mathbf{x}_0(t)\|_2^2
       + \|\mathcal{H}(\mathbf{x}_0)(t)\|_2^2 \\
    &\geq \|\mathbf{x}_0(t)\|_2^2.
\end{aligned}
\end{equation*}
The same identity holds for $\mathbf{b}_0$, so both envelopes dominate the instantaneous signal norms.

Because the Hilbert transform kernel decays only algebraically, the envelope of a temporally windowed signal can carry decaying tails outside the active temporal supports of the projectors.
We remove these inaccessible tails by restricting the envelopes to the active temporal supports,
\begin{equation} \label{eq:env_restriction}
    x_{T,\tau} \gets x_{T,\tau} \, \mathds{1}\big[\mathbf{P}_{\mathbf{x}}^{(\tau)} \neq \mathbf{0}\big], \quad
    b_{T,\tau} \gets b_{T,\tau} \, \mathds{1}\big[\mathbf{P}_{\mathbf{b}}^{(\tau)} \neq \mathbf{0}\big].
\end{equation}
Because $\mathbf{x}_0 \in \operatorname{ran}(\mathbf{P}_{\mathbf{x}})$ and $\mathbf{b}_0 \in \operatorname{ran}(\mathbf{P}_{\mathbf{b}})$, the restricted envelopes still dominate $\|\mathbf{x}_0(\tau\Delta t)\|_2$ and $\|\mathbf{b}_0(\tau\Delta t)\|_2$ at every time step and therefore remain nonzero.
Finally we peak-normalize $\bar{\mathbf{x}}_T = \mathbf{x}_T/\|\mathbf{x}_T\|_\infty$ and $\bar{\mathbf{b}}_T = \mathbf{b}_T/\|\mathbf{b}_T\|_\infty$.

These envelopes now define the diagonal positive-semidefinite weight matrices
\begin{equation}
\begin{aligned}
    \mathbf{W}_{\mathbf{x}} &= \big(\diag(\bar{\mathbf{x}}_T)^2 \otimes \mathbf{I}_{N}\big)\mathbf{P}_{\mathbf{x}}, \\
    \mathbf{W}_{\mathbf{b}} &= \big((\diag(\bar{\mathbf{b}}_T)^+)^2 \otimes \mathbf{I}_{N}\big)\mathbf{P}_{\mathbf{b}}.
\end{aligned}
\end{equation}
The corresponding weighting factors $\mathbf{R}_{\mathbf{x}} = \mathbf{W}_{\mathbf{x}}^{1/2}$ and $\mathbf{R}_{\mathbf{b}} = (\mathbf{W}_{\mathbf{b}}^+)^{1/2}$ take the form
\begin{equation}
    \mathbf{R}_{\mathbf{x}} = \big(\diag(\bar{\mathbf{x}}_T) \otimes \mathbf{I}_{N}\big)\mathbf{P}_{\mathbf{x}}, \quad
    \mathbf{R}_{\mathbf{b}} = \big(\diag(\bar{\mathbf{b}}_T) \otimes \mathbf{I}_{N}\big)\mathbf{P}_{\mathbf{b}}.
\end{equation}
In the following subsection we show how these operators yield a signal-weighted extension of \Cref{th:disjoint_system}.

\subsection{Signal Weighting} \label{s:precond}

For any admissible input $\mathbf{b} \in \operatorname{ran}(\mathbf{W}_{\mathbf{b}})$ and output $\mathbf{x}=\bar{\mathbf{G}}\mathbf{b}$, the weighted coordinates satisfy
\begin{equation}
    \tilde{\mathbf{b}} = \mathbf{W}_{\mathbf{b}}^{1/2}\mathbf{b} = \mathbf{R}_{\mathbf{b}}^+\mathbf{b}, \qquad
    \tilde{\mathbf{x}} = \mathbf{R}_{\mathbf{x}}\mathbf{x} = \tilde{\mathbf{G}}\tilde{\mathbf{b}},
\end{equation}
where $\tilde{\mathbf{G}} = \mathbf{R}_{\mathbf{x}}\bar{\mathbf{G}}\mathbf{R}_{\mathbf{b}}$.
In particular, $\tilde{\mathbf{x}}_0 = \tilde{\mathbf{G}}_0\tilde{\mathbf{b}}_0$ holds for the generating experiment, while output discrepancies at times with zero envelope weight are removed and quiescent intervals with small weights are attenuated in the weighted residual.
Because the same envelope weights apply to both $\bar{\mathbf{G}}_0$ and $\bar{\mathbf{G}}$, this weighting preserves sound rejection under \Cref{pr:qsv_problem} (\Cref{s:problem_reductions}).

Using that $\diag(\bar{\mathbf{x}}_T) \otimes \mathbf{I}_N$ and $\diag(\bar{\mathbf{b}}_T) \otimes \mathbf{I}_N$ are diagonal and act as the identity in space, they commute with the projectors $\mathbf{P}_{\mathbf{x}}, \mathbf{P}_{\mathbf{b}}$ and with the block-diagonal unitary evolution operators $\mathbf{U}_T, \mathbf{U}_T^\dagger$.
We can therefore write
\begin{equation}
\begin{aligned}
    \tilde{\mathbf{G}} &= \mathbf{R}_{\mathbf{x}} \mathbf{P}_{\mathbf{x}} \Big(\mathbf{U}_T (\mathbf{L}_T \otimes \mathbf{I}_N) \mathbf{U}_T^\dagger\Big) \mathbf{P}_{\mathbf{b}} \mathbf{R}_{\mathbf{b}} \\
    &= \mathbf{P}_{\mathbf{x}} \mathbf{U}_T \Big(\diag(\bar{\mathbf{x}}_T) \mathbf{L}_T \diag(\bar{\mathbf{b}}_T) \otimes \mathbf{I}_N \Big) \mathbf{U}_T^\dagger \mathbf{P}_{\mathbf{b}} \\
    &= \mathbf{P}_{\mathbf{x}} \mathbf{U}_T \Big(\tilde{\mathbf{L}}_T \otimes \mathbf{I}_N \Big) \mathbf{U}_T^\dagger \mathbf{P}_{\mathbf{b}},
\end{aligned}
\end{equation}
where $\tilde{\mathbf{L}}_T$ is the weighted discrete integration operator.
It can be written explicitly as
\begin{equation} \label{eq:precond_integration_op}
    \tilde{\mathbf{L}}_T
    = \diag(\bar{\mathbf{x}}_T) \mathbf{L}_T \diag(\bar{\mathbf{b}}_T)
    = \sum_{i=0}^{T-1}\sum_{j=0}^{i} \bar{x}_{T,i}\bar{b}_{T,j}\ket{i}\!\bra{j}.
\end{equation}
Its spectral norm is tightly bounded by the following discrete Hardy-type inequality:
\begin{lemma}[Weighted Spectral Norm, \Cref{s:spec_bounds}] \label{lem:spec_norm_precond}
    Define
    \begin{equation}
        B_\tau = \sum_{j=0}^{\tau} \bar{b}_{T,j}^2, \qquad X_\tau = \sum_{i=\tau}^{T-1} \bar{x}_{T,i}^2,
    \end{equation}
    and set $C = \max_{0 \le \tau < T} \sqrt{B_\tau X_\tau}$.
    Then
    \begin{equation} \label{eq:hardy_bound_candidate}
        C \le \|\tilde{\mathbf{L}}_T\| \le 2C.
    \end{equation}
\end{lemma}

This bound recovers three limiting regimes.
For a single active input time $\tau_0$ and a single active output time $\tau_1 \ge \tau_0$, we obtain $C = 1$ and hence $1 \le \|\tilde{\mathbf{L}}_T\| \le 2$.
For a fully active input ($\bar{b}_{T,j} = 1$) with a single output at $\tau_1 = T-1$, or symmetrically a single input at $\tau_0 = 0$ with a fully active output ($\bar{x}_{T,i} = 1$), we obtain $C = \sqrt{T}$ and $\sqrt{T} \le \|\tilde{\mathbf{L}}_T\| \le 2\sqrt{T}$.
Finally, for fully active inputs and outputs ($\bar{b}_{T,j} = \bar{x}_{T,i} = 1$), maximizing $\sqrt{(\tau+1)(T-\tau)}$ over $\tau \in \{0,\dots,T-1\}$ gives $C \in [\tfrac{T}{2}, \tfrac{T+1}{2}]$ and $T/2 \le \|\tilde{\mathbf{L}}_T\| \le T+1$, capturing the exact asymptotic scaling $\tfrac{2}{\pi}T \approx 0.64T$ of \Cref{lem:spec_norm_original}.

We now construct a \ac{BE} of $\tilde{\mathbf{G}}$ as a direct extension of the disjoint system encoding (\Cref{th:disjoint_system}).
Assuming the system is temporally disjoint (\Cref{def:temporally_disjoint}), \eqref{eq:env_restriction} ensures that $\bar{\mathbf{x}}_T$ and $\bar{\mathbf{b}}_T$ vanish outside $\mathcal{T}_{\mathbf{x}}$ and $\mathcal{T}_{\mathbf{b}}$, so $\tilde{\mathbf{L}}_T$ factorizes to a rank-1 outer product
\begin{equation}
    \tilde{\mathbf{L}}_T = \bar{\mathbf{x}}^{}_T \bar{\mathbf{b}}_T^\dagger.
\end{equation}
Compared to the disjoint factorization \eqref{eq:factorization}, the uniform superposition $T\ket{+}\!\bra{+}$ is simply replaced by this envelope-weighted outer product.
Repeating the derivation of \eqref{eq:factorization} step by step yields
\begin{equation} \label{eq:precond_factorization}
\begin{aligned}
    \tilde{\mathbf{G}} &= \mathbf{P}_{\mathbf{x}} \mathbf{U}_T \Big(\bar{\mathbf{x}}_T \bar{\mathbf{b}}_T^\dagger \otimes \mathbf{I}_N \Big) \mathbf{U}_T^\dagger \mathbf{P}_{\mathbf{b}} \\
    &= \left( \sum_{i=0}^{T-1} \bar{x}_{T,i} \ket{i} \otimes \mathbf{P}_{\mathbf{x}}^{(i)} \mathbf{U}^i \right) \left( \sum_{j=0}^{T-1} \bar{b}_{T,j} \bra{j} \otimes \mathbf{U}^{-j} \mathbf{P}_{\mathbf{b}}^{(j)} \right) \\
    &= \|\bar{\mathbf{x}}_T\|_2 \, \|\bar{\mathbf{b}}_T\|_2 \, \tilde{\mathbf{O}}_{\mathbf{x}}(0) \tilde{\mathbf{O}}_{\mathbf{b}}^\dagger(0),
\end{aligned}
\end{equation}
where we have the normalized factorization
\begin{equation}
\begin{aligned}
    \tilde{\mathbf{O}}_{\mathbf{x}}(0) &= \frac{1}{\|\bar{\mathbf{x}}_T\|_2}\sum_{i=0}^{T-1} \bar{x}_{T,i} \ket{i} \otimes \mathbf{P}_{\mathbf{x}}^{(i)} \mathbf{U}^{i}, \\
    \tilde{\mathbf{O}}_{\mathbf{b}}(0) &= \frac{1}{\|\bar{\mathbf{b}}_T\|_2}\sum_{j=0}^{T-1} \bar{b}_{T,j} \ket{j} \otimes \mathbf{P}_{\mathbf{b}}^{(j)} \mathbf{U}^{j}.
\end{aligned}
\end{equation}
By the unitary group property we can again shift to the centered reference frames, giving
\begin{equation} \label{eq:precond_fact_time}
    \tilde{\mathbf{G}} = \|\bar{\mathbf{x}}_T\|_2 \, \|\bar{\mathbf{b}}_T\|_2 \, \tilde{\mathbf{O}}_{\mathbf{x}}(\tau_{\mathbf{x}}) \mathbf{U}^{\tau_{\mathbf{x}} - \tau_{\mathbf{b}}} \tilde{\mathbf{O}}_{\mathbf{b}}^\dagger(\tau_{\mathbf{b}}),
\end{equation}
with the time-referenced input and output operators
\begin{equation} \label{eq:precond_factors_form}
\begin{aligned}
    \tilde{\mathbf{O}}_{\mathbf{x}}(\tau_{\mathbf{x}}) &= \frac{1}{\|\bar{\mathbf{x}}_T\|_2}\sum_{i=0}^{T-1} \bar{x}_{T,i}\ket{i} \otimes \mathbf{P}_{\mathbf{x}}^{(i)} \mathbf{U}^{i - \tau_{\mathbf{x}}}, \\
    \tilde{\mathbf{O}}_{\mathbf{b}}(\tau_{\mathbf{b}}) &= \frac{1}{\|\bar{\mathbf{b}}_T\|_2}\sum_{j=0}^{T-1} \bar{b}_{T,j} \ket{j} \otimes \mathbf{P}_{\mathbf{b}}^{(j)} \mathbf{U}^{j - \tau_{\mathbf{b}}}.
\end{aligned}
\end{equation}
This final form unites all encoding improvements introduced so far.
It identically uses the split spectral amplification and centered reference frames of \Cref{th:disjoint_system}, while additionally weighting the temporal branches of $\tilde{\mathbf{O}}_{\mathbf{x}}(\tau_{\mathbf{x}})$ and $\tilde{\mathbf{O}}_{\mathbf{b}}(\tau_{\mathbf{b}})$ by the envelopes $\bar{\mathbf{x}}_T$ and $\bar{\mathbf{b}}_T$.

The encoding of $\tilde{\mathbf{G}}$ follows the construction of \Cref{th:disjoint_system} with a single substitution: the uniform preparation oracles $O_{\mathcal{T}_{\mathbf{x}}}, O_{\mathcal{T}_{\mathbf{b}}}$ are replaced by the envelope preparation oracles $O_{\bar{\mathbf{x}}_T}, O_{\bar{\mathbf{b}}_T}$.
\begin{theorem} [Weighted System Encoding, \Cref{s:block_enc}] \label{th:precond_system}
    Assume $\bar{\mathbf{G}}$ is temporally disjoint (\Cref{def:temporally_disjoint}) and that $\mathcal{T}_{\mathbf{x}}, \mathcal{T}_{\mathbf{b}}$ are binary aligned (\Cref{lem:factor_encoding}).

    Let $\tilde{c}_{\mathbf{x}}, \tilde{c}_{\mathbf{b}}$ be known bounds $\|\tilde{\mathbf{O}}_{\mathbf{x}}(\tau_{\mathbf{x}})\| \le \tilde{c}_{\mathbf{x}} \le 1$ and $\|\tilde{\mathbf{O}}_{\mathbf{b}}(\tau_{\mathbf{b}})\| \le \tilde{c}_{\mathbf{b}} \le 1$, let the chosen gap parameter be $\delta_{\mathrm{amp}} \in (0,1/2)$, and let
    \begin{equation}
    \begin{aligned}
        \tilde{\gamma}_{\mathbf{x}} &= \max\left\{1,\frac{1-2\delta_{\mathrm{amp}}}{\tilde{c}_{\mathbf{x}}}\right\}, \quad 1 \le \tilde{\gamma}_{\mathbf{x}} \le \|\bar{\mathbf{x}}_T\|_2, \\
        \tilde{\gamma}_{\mathbf{b}} &= \max\left\{1,\frac{1-2\delta_{\mathrm{amp}}}{\tilde{c}_{\mathbf{b}}}\right\}, \quad 1 \le \tilde{\gamma}_{\mathbf{b}} \le \|\bar{\mathbf{b}}_T\|_2
    \end{aligned}
    \end{equation}
    be the resulting amplification factors.
    For any target error $\varepsilon_{\tilde{\mathbf{G}}} \in (0, 2\delta_{\mathrm{amp}})$, the weighted system operator $\tilde{\mathbf{G}} = \mathbf{R}_{\mathbf{x}} \bar{\mathbf{G}} \mathbf{R}_{\mathbf{b}}$ admits an $(\alpha_{\tilde{\mathbf{G}}}, a_{\tilde{\mathbf{G}}}, \varepsilon_{\tilde{\mathbf{G}}})$-\ac{BE} $\mathcal{U}_{\tilde{\mathbf{G}}}$ with normalization constant
    \begin{equation}
        \alpha_{\tilde{\mathbf{G}}} = \frac{\|\bar{\mathbf{x}}_T\|_2 \, \|\bar{\mathbf{b}}_T\|_2}{\tilde{\gamma}_{\mathbf{x}} \tilde{\gamma}_{\mathbf{b}}}.
    \end{equation}
    The encoding requires $\mathcal{O}\big(\frac{\tilde{\gamma}_{\mathbf{x}}}{\delta_{\mathrm{amp}}} \log(T/\varepsilon_{\tilde{\mathbf{G}}})\big)$ queries to $O_{\mathbf{P}_{\mathbf{x}}}$ and the state preparation oracle $O_{\bar{\mathbf{x}}_T}$, $\mathcal{O}\big(\frac{\tilde{\gamma}_{\mathbf{b}}}{\delta_{\mathrm{amp}}} \log(T/\varepsilon_{\tilde{\mathbf{G}}})\big)$ queries to $O_{\mathbf{P}_{\mathbf{b}}}$ and the state preparation oracle $O_{\bar{\mathbf{b}}_T}$, and $\mathcal{O}(Q_{\tilde{\mathbf{G}}})$ queries to $O_r^{(\mathcal{M})}, O_c^{(\mathcal{M})}, O_{\mathbf{M}^{-1/2}}, O_{\mathbf{K}^{1/2}}$, where $O_{\bar{\mathbf{x}}_T}, O_{\bar{\mathbf{b}}_T}, O_{\mathbf{M}^{-1/2}}, O_{\mathbf{K}^{1/2}}$ are $\mathcal{O}\big(\varepsilon_{\tilde{\mathbf{G}}}/(T Q_{\tilde{\mathbf{G}}})\big)$-approximate and
    \begin{equation}
    \begin{aligned}
        &Q_{\tilde{\mathbf{G}}} = \mathcal{O}\bigg(
        \alpha_{\mathbf{H}} \Delta t \bigg[ (\tau_{\mathbf{x}} - \tau_{\mathbf{b}}) + \frac{\log(T/\varepsilon_{\tilde{\mathbf{G}}})}{\delta_{\mathrm{amp}}} \big( \tilde{\gamma}_{\mathbf{x}} T_{\mathbf{x}} + \tilde{\gamma}_{\mathbf{b}} T_{\mathbf{b}} \big) \bigg] \\
        &+\!\frac{\log(T/\varepsilon_{\tilde{\mathbf{G}}})}{\log\log(T/\varepsilon_{\tilde{\mathbf{G}}})} \bigg[ 1\! +\! \frac{\log(T/\varepsilon_{\tilde{\mathbf{G}}})}{\delta_{\mathrm{amp}}} \big( \tilde{\gamma}_{\mathbf{x}} \log T_{\mathbf{x}} \!+\! \tilde{\gamma}_{\mathbf{b}} \log T_{\mathbf{b}} \big) \!\bigg] \!\bigg),
    \end{aligned}
    \end{equation}
    with $\alpha_{\mathbf{H}} = (\sqrt{d_{\operatorname{in}}} + \sqrt{d_{\operatorname{out}}}) \sqrt{\frac{k_{\max}}{m_{\min}}}$.
    It uses $a_{\tilde{\mathbf{G}}} = \mathcal{O}(\log(NT))$ ancilla qubits and $\mathcal{O}(Q_{\tilde{\mathbf{G}}} \log(NT))$ additional quantum gates.

    The same $(\alpha_{\tilde{\mathbf{G}}}, a_{\tilde{\mathbf{G}}}, \varepsilon_{\tilde{\mathbf{G}}})$-\ac{BE} of $\tilde{\mathbf{G}}$ holds if all entries $\bar{x}_{T,\tau}, \bar{b}_{T,\tau} < \varepsilon_{\tilde{\mathbf{G}}} / (4\|\mathbf{L}_T\|)$ are set to zero, retaining $\mathcal{T}_{\mathbf{x}}, \mathcal{T}_{\mathbf{b}}$ and evaluating all envelope-dependent quantities on the truncated envelopes.
\end{theorem}

The truncation clause of \Cref{th:precond_system} accounts for residual transform tails and low-amplitude codas inside the accessible windows.
By \Cref{lem:spec_norm_original}, the truncation threshold is $\Theta(\varepsilon_{\tilde{\mathbf{G}}}/T)$.
Writing $\tilde{\mathbf{G}}'$ for the operator formed from the truncated envelopes, \Cref{s:block_enc} establishes
\begin{equation}
    \|\tilde{\mathbf{G}}-\tilde{\mathbf{G}}'\|
    \leq \varepsilon_{\tilde{\mathbf{G}}}/2.
\end{equation}
Encoding $\tilde{\mathbf{G}}'$ to accuracy $\varepsilon_{\tilde{\mathbf{G}}}/2$ therefore yields an encoding of the original $\tilde{\mathbf{G}}$ with total error at most $\varepsilon_{\tilde{\mathbf{G}}}$.

It remains to obtain nontrivial upper bounds $\tilde{c}_{\mathbf{x}}\geq \|\tilde{\mathbf{O}}_{\mathbf{x}}(\tau_{\mathbf{x}})\|$ and $\tilde{c}_{\mathbf{b}}\geq \|\tilde{\mathbf{O}}_{\mathbf{b}}(\tau_{\mathbf{b}})\|$.
The following lemma provides one such bound, which for $\mathbf{w}=\mathds{1}_{\mathcal{T}}$ also applies to \eqref{eq:factors_form}:
\begin{lemma}[Input and Output Factor Norms, \Cref{s:spec_bounds}] \label{lem:acquisition_mask_bound}
    Let $\tilde{\mathbf{O}}(\tau)$ be either factor in \eqref{eq:precond_factors_form}, with corresponding envelope $\mathbf{w}\in\{\bar{\mathbf{x}}_T,\bar{\mathbf{b}}_T\}$, spatial projectors $\mathbf{P}^{(i)}$, active temporal support $\mathcal{T}$, and window duration $T_{\mathcal{T}}$.
    For $\alpha_{\mathbf{H}}\geq\|\mathbf{H}\|$, we have $\|\tilde{\mathbf{O}}(\tau)\|\leq\tilde{c}\leq1$ with
    \begin{equation} \label{eq:acquisition_mask_bound}
        \tilde{c}^2 =
        \min\left\{1,\,
        \frac{1+\alpha_{\mathbf{H}}(T_{\mathcal{T}}-1)\Delta t}
             {\|\mathbf{w}\|_2^2}
        \max_s\sum_{i\in\mathcal{T}}w_i^2(\mathbf{P}^{(i)})_{ss}
        \right\}.
    \end{equation}
\end{lemma}
The factor-norm bound \eqref{eq:acquisition_mask_bound} yields a nontrivial amplification factor $\tilde{\gamma} > 1$ only when the accessible spatial supports vary across time and the sampling interval is small relative to $\alpha_{\mathbf{H}}^{-1}$.
Because every peak-normalized envelope satisfies $\|\mathbf{w}\|_\infty = 1$ at an active time where at least one spatial index is accessible, the maximum in \eqref{eq:acquisition_mask_bound} is at least $1$, bounding the achievable gain by
\begin{equation} \label{eq:acquisition_mask_gain}
    \tilde{\gamma} \le \max\left\{1,\, \frac{(1-2\delta_{\mathrm{amp}})\|\mathbf{w}\|_2}{\sqrt{1+\alpha_{\mathbf{H}}(T_{\mathcal{T}}-1)\Delta t}}\right\}.
\end{equation}
Equality holds when the spatial supports at distinct active times are pairwise disjoint.
If additionally $\alpha_{\mathbf{H}}(T_{\mathcal{T}}-1)\Delta t = \mathcal{O}(1)$ and $\delta_{\mathrm{amp}}$ is fixed, this achieves the optimal order $\tilde{\gamma} = \Theta(\|\mathbf{w}\|_2)$.
Conversely, because $\|\mathbf{w}\|_2^2 \le |\mathcal{T}| \le T_{\mathcal{T}}$, \eqref{eq:acquisition_mask_bound} saturates at the trivial bound $\tilde{c} = 1$ whenever $\alpha_{\mathbf{H}}\Delta t \ge 1$, as well as at any sampling interval if even one spatial index remains accessible at every active time.

Finally, for temporally disjoint windows with full spatial access, both factors are isometries and the unamplified encoding gives the exact normalization
\begin{equation}
    \alpha_{\tilde{\mathbf{G}}} = \|\bar{\mathbf{x}}_T\|_2\|\bar{\mathbf{b}}_T\|_2 = C = \|\tilde{\mathbf{G}}\|,
\end{equation}
attaining the lower Hardy-type bound of \Cref{lem:spec_norm_precond} exactly.
In the next section, we use the resulting block encoding of $\tilde{\mathbf{G}}$ to solve \Cref{pr:qsv_problem}, testing whether $\tilde{\mathbf{x}}_0$ lies in the output singular subspace of $\tilde{\mathbf{G}}$ with singular values above a chosen threshold $\lambda$.

\section{Quantum Spectral Verification} \label{s:spectral_verification}

The block encoding of $\tilde{\mathbf{G}}$ admits the estimation of various physically motivated observables, including subsystem energies \cite{babbush2023exponential, schade2026quantumsimulationdissipativenonmarkovian} and fixed-source loss functions \cite{bosch_quantum_2025}.
In this section, we develop the \ac{QSV} algorithm for \Cref{pr:qsv_problem}, formulated as a spectrally truncated quantum adaptation of the classical variable projection method \cite{golub1973differentiation,aravkin2012estimating}.
This approach offers two key advantages for verification.
First, truncating the output singular spectrum at a threshold $\lambda$ allows the spectral cost factor to be certified directly from experimental acquisitions (\Cref{s:focusing_sys}), enabling \emph{a priori} end-to-end runtime bounds (\Cref{s:runtime_advantages}).
Second, optimizing out the unknown input separates candidate subspace misalignment from source coupling, allowing \ac{QSV} to verify instances where fixed-source $L^2$ comparisons incur prohibitive small-amplitude overhead.

\subsection{Truncated Variable Projection} \label{s:varpro}

For any fixed candidate model, the weighted system operator $\tilde{\mathbf{G}} = \mathbf{R}_{\mathbf{x}}\bar{\mathbf{G}}\mathbf{R}_{\mathbf{b}}$ acts linearly on the unknown input $\tilde{\mathbf{b}}$, while depending nonlinearly on the physical model parameters.
In the weighted coordinates of \Cref{s:precond}, the unconstrained least-squares relaxation of \Cref{pr:physical_verification} eliminates $\tilde{\mathbf{b}}$ via variable projection,
\begin{equation}
\label{eq:varpro}
    \min_{\tilde{\mathbf{b}}} \frac{\left\|\tilde{\mathbf{G}}\tilde{\mathbf{b}} - \tilde{\mathbf{x}}_0\right\|_2^2}{\|\tilde{\mathbf{x}}_0\|_2^2} = \left\|\left(\mathbf{I}_{NT}-\mathbf{Q}\right)\ket{\tilde{\mathbf{x}}_0}\right\|_2^2,
\end{equation}
where $\tilde{\mathbf{x}}_0\neq\mathbf{0}$,
\begin{equation}
    \ket{\tilde{\mathbf{x}}_0} = \frac{\tilde{\mathbf{x}}_0}{\|\tilde{\mathbf{x}}_0\|_2},
\end{equation}
and
\begin{equation}
\label{eq:varpro_projector}
    \mathbf{Q} = \tilde{\mathbf{G}}\tilde{\mathbf{G}}^{+}
\end{equation}
is the orthogonal projector onto $\operatorname{ran}(\tilde{\mathbf{G}})$, with $\tilde{\mathbf{G}}^{+}$ denoting the Moore-Penrose pseudoinverse.
Since $\mathbf{Q} \succeq\mathbf{0}$ is an orthogonal projector,
\begin{equation}
    \left\|\left(\mathbf{I}_{NT}-\mathbf{Q}\right)\ket{\tilde{\mathbf{x}}_0}\right\|_2^2 = 1 - \bra{\tilde{\mathbf{x}}_0}\mathbf{Q}\ket{\tilde{\mathbf{x}}_0} = \bra{\tilde{\mathbf{x}}_0}\mathbf{Q}^\perp\ket{\tilde{\mathbf{x}}_0},
\end{equation}
where $\mathbf{Q}^\perp=\mathbf{I}_{NT}-\mathbf{Q}$ is the orthogonal projector onto $\operatorname{ran}(\tilde{\mathbf{G}})^\perp = \operatorname{ker}(\tilde{\mathbf{G}}^\dagger)$.

To express this projector spectrally, we use the singular value decomposition
\begin{equation} \label{eq:verification_svd}
    \tilde{\mathbf{G}} = \sum_{j=1}^{NT}\alpha_j\ket{\mathbf{u}_j}\!\bra{\mathbf{v}_j}, \qquad \alpha_j\geq0,
\end{equation}
with the singular values ordered nonincreasingly.
The orthogonal projector onto $\operatorname{ran}(\tilde{\mathbf{G}})$ then reads
\begin{equation} \label{eq:geometric_projector}
    \mathbf{Q} = \sum_{\alpha_j>0}\ket{\mathbf{u}_j}\!\bra{\mathbf{u}_j}.
\end{equation}

Equation \eqref{eq:geometric_projector} retains arbitrarily small nonzero singular values.
To regularize this projector while keeping it orthogonal, we introduce a spectral threshold $\lambda \geq 0$ and define the truncated output-space projector
\begin{equation} \label{eq:truncated_projector}
    \mathbf{Q}_{\lambda} = \sum_{\alpha_j>\lambda}\ket{\mathbf{u}_j}\!\bra{\mathbf{u}_j},
\end{equation}
the unnormalized residual vector
\begin{equation} \label{eq:spectral_residual}
    \boldsymbol{\chi}_{\lambda}^\perp = \big(\mathbf{I}_{NT}-\mathbf{Q}_{\lambda}\big)\ket{\tilde{\mathbf{x}}_0} = \mathbf{Q}^\perp_{\lambda} \ket{\tilde{\mathbf{x}}_0},
\end{equation}
and the spectral loss
\begin{equation} \label{eq:spectral_misfit}
    E_{\lambda}^\perp(\tilde{\mathbf{G}}, \tilde{\mathbf{x}}_0) = \braket{\boldsymbol{\chi}_{\lambda}^\perp|\boldsymbol{\chi}_{\lambda}^\perp} \in[0,1].
\end{equation}
The quantity $E_{\lambda}^\perp(\tilde{\mathbf{G}}, \tilde{\mathbf{x}}_0)$ measures the fraction of $\|\tilde{\mathbf{x}}_0\|_2^2$ that cannot be represented by transfer channels of $\tilde{\mathbf{G}}$ with singular values larger than $\lambda$.
Setting a positive threshold $\lambda > 0$ is physically natural, since reproducing data through channels with arbitrarily small $\alpha_j$ requires disproportionately large squared input norms scaling as $\alpha_j^{-2}$ and is limited by experimental noise floors.
In particular, \Cref{s:problem_reductions} shows how this spectral cutoff links directly to the input-norm budget $B$ of \Cref{pr:physical_verification} and ensures sound rejection under \Cref{pr:qsv_problem}.
Other regularizations of $\mathbf{Q}$, such as Tikhonov damping or smooth spectral filters, are also possible \cite{gilyen_quantum_2019} and are not discussed further.

To verify consistency, let the measured data be generated by the true weighted system,
\begin{equation}
    \tilde{\mathbf{x}}_0 = \tilde{\mathbf{G}}_0\tilde{\mathbf{b}}_0,
\end{equation}
and consider the exact candidate $\tilde{\mathbf{G}}=\tilde{\mathbf{G}}_0$.
Writing
\begin{equation}
    \tilde{\mathbf{b}}_0 = \sum_{j=1}^{NT}\beta_j\ket{\mathbf{v}_j}
\end{equation}
gives
\begin{equation}
    \tilde{\mathbf{x}}_0 = \sum_{j=1}^{NT}\alpha_j\beta_j\ket{\mathbf{u}_j}.
\end{equation}
The spectral loss then evaluates to the squared-norm fraction in the discarded singular-value tail,
\begin{equation} \label{eq:consistent_spectral_misfit}
    E_{\lambda}^\perp(\tilde{\mathbf{G}}_0, \tilde{\mathbf{x}}_0) = \frac{\displaystyle\sum_{\alpha_j\leq\lambda}\alpha_j^2|\beta_j|^2}{\displaystyle\sum_{j=1}^{NT}\alpha_j^2|\beta_j|^2}.
\end{equation}
In particular, $E_0^\perp(\tilde{\mathbf{G}}_0, \tilde{\mathbf{x}}_0) = 0$, since channels with $\alpha_j = 0$ do not contribute to $\tilde{\mathbf{x}}_0$.
For a general candidate $\tilde{\mathbf{G}}$ and $\lambda > 0$, the spectral loss solves the truncated least-squares problem
\begin{equation}
    E_\lambda^\perp(\tilde{\mathbf{G}}, \tilde{\mathbf{x}}_0) = \min_{\tilde{\mathbf{b}}\in \operatorname{span}\left\{\ket{\mathbf{v}_j}:\alpha_j>\lambda\right\}} \frac{\|\tilde{\mathbf{G}}\tilde{\mathbf{b}}-\tilde{\mathbf{x}}_0\|_2^2}{\|\tilde{\mathbf{x}}_0\|_2^2}.
\end{equation}

Optimizing over $\tilde{\mathbf{b}}$ makes $E_\lambda^\perp(\tilde{\mathbf{G}}, \tilde{\mathbf{x}}_0)$ a test of consistency with the candidate's retained output space, so a small loss does not identify the candidate operator uniquely.
For fixed data, weights, and threshold, right multiplication of $\tilde{\mathbf{G}}$ by a unitary $\mathbf{V}$ acting within the admissible input space leaves $\tilde{\mathbf{G}}\tilde{\mathbf{G}}^\dagger$, and hence $E_\lambda^\perp(\tilde{\mathbf{G}}, \tilde{\mathbf{x}}_0)$, unchanged.
Similarly, the loss does not compare singular-value magnitudes within a fixed retained output space, and multiplying $\tilde{\mathbf{G}}$ by a scalar greater than one cannot increase the loss at fixed $\lambda$.
Lowering $\lambda$ enlarges the retained output space and can therefore reduce discrimination between candidates.
Once all nonzero singular values are retained, the loss equals $E_0^\perp(\tilde{\mathbf{G}}, \tilde{\mathbf{x}}_0)$, which vanishes if and only if $\tilde{\mathbf{x}}_0 \in \operatorname{ran}\tilde{\mathbf{G}}$.

\subsection{Spectral Verification Algorithm} \label{s:spec_ver}

We now derive a quantum algorithm that implements \ac{QSV}, given access to a \ac{BE} of $\tilde{\mathbf{G}}$.
For this we prove three results.
First, we establish a one-sided spectral encoding of the residual at threshold $\lambda$ using \ac{QSVT}.
The transformation retains singular components below $\lambda/2$, rejects components above $\lambda$, and remains bounded throughout the transition interval $[\lambda/2,\lambda]$.
Second, provided that the residual branch has nonzero probability, we show how its normalized state can be prepared using \ac{AA}.
Finally, we estimate the residual probability using \ac{AE}.

\begin{lemma}[Spectral Residual Encoding \cite{gilyen_quantum_2019}, \Cref{s:meas}]
\label{lem:spectral_instrument}
    Let $\lambda \in (0,\alpha_{\tilde{\mathbf{G}}}]$ and $\varepsilon_{\mathbf{Q}} \in (0,1/2)$, and let
    \begin{equation} \label{eq:spectral_degree}
        d = \mathcal{O}\left(\frac{\alpha_{\tilde{\mathbf{G}}}}{\lambda}\log\frac{1}{\varepsilon_{\mathbf{Q}}}\right).
    \end{equation}
    Let $\mathcal{U}_{\tilde{\mathbf{G}}}$ be an $\left(\alpha_{\tilde{\mathbf{G}}}, a_{\tilde{\mathbf{G}}}, \mathcal{O}\!\left(\frac{\alpha_{\tilde{\mathbf{G}}}\varepsilon_{\mathbf{Q}}}{d}\right)\right)$-\ac{BE} of $\tilde{\mathbf{G}}$.
    Then there exists a unitary $\mathcal{U}_{\mathbf{Q}}$ acting on $a_{\mathbf{Q}}=a_{\tilde{\mathbf{G}}}+1$ ancilla qubits and the system register such that
    \begin{equation} \label{eq:instrument_action}
        E_{\lambda/2}^{\perp}(\tilde{\mathbf{G}}, \tilde{\mathbf{x}}_0) - \varepsilon_{\mathbf{Q}} \leq \check{E}_{\lambda}^{\perp} \leq E_{\lambda}^{\perp}(\tilde{\mathbf{G}}, \tilde{\mathbf{x}}_0) + \varepsilon_{\mathbf{Q}},
    \end{equation}
    where $\check{E}_{\lambda}^{\perp} = \braket{\check{\boldsymbol{\chi}}_{\lambda}^{\perp}| \check{\boldsymbol{\chi}}_{\lambda}^{\perp}}$, with $\check{\boldsymbol{\chi}}_{\lambda}^{\perp} = \big(\bra{0}_{f}\bra{0}_{a_{\tilde{\mathbf{G}}}} \otimes \mathbf{I}_{NT}\big)\mathcal{U}_{\mathbf{Q}}\ket{0}_{f}\ket{0}_{a_{\tilde{\mathbf{G}}}}\ket{\tilde{\mathbf{x}}_0}$.
    The construction uses $d$ uncontrolled queries to $\mathcal{U}_{\tilde{\mathbf{G}}}$ or $\mathcal{U}_{\tilde{\mathbf{G}}}^{\dagger}$ and $\mathcal{O}(da_{\tilde{\mathbf{G}}})$ additional quantum gates.
\end{lemma}
The result for the complementary retained branch follows verbatim by applying the same construction to the complementary high-pass polynomial.

We can now coherently prepare the normalized residual state $\check{\boldsymbol{\chi}}_{\lambda}^\perp/\|\check{\boldsymbol{\chi}}_{\lambda}^\perp\|_2$, which in the vanishing error limit satisfies $\|\boldsymbol{\chi}_{\lambda/2}^\perp\|_2 \leq \|\check{\boldsymbol{\chi}}_{\lambda}^\perp\|_2 \leq \|\boldsymbol{\chi}_{\lambda}^\perp\|_2$:
\begin{theorem}[Spectral Residual Preparation \cite{gilyen_quantum_2019}, \Cref{s:meas}]
\label{th:spectral_residual_preparation}
    Assume a nonzero constant-factor lower bound on $\|\check{\boldsymbol{\chi}}_{\lambda}^{\perp}\|_2$ is known, and assume access to a state-preparation unitary $O_{\tilde{\mathbf{x}}_0}$ and the \ac{BE} $\mathcal{U}_{\mathbf{Q}}$ and their inverses.
    For any target error $\varepsilon_{\boldsymbol{\chi}}\in(0,1/2)$, the normalized residual state $\check{\boldsymbol{\chi}}_{\lambda}^{\perp} / \|\check{\boldsymbol{\chi}}_{\lambda}^{\perp}\|_2$ can be prepared to error $\varepsilon_{\boldsymbol{\chi}}$ using
    \begin{equation}
        \mathcal{O}\left(\frac{1}{\|\check{\boldsymbol{\chi}}_{\lambda}^{\perp}\|_2}\log\frac{1}{\varepsilon_{\boldsymbol{\chi}}}\right)
    \end{equation}
    queries to $\mathcal{U}_{\mathbf{Q}}$ or $\mathcal{U}_{\mathbf{Q}}^{\dagger}$ and to $O_{\tilde{\mathbf{x}}_0}$ or $O_{\tilde{\mathbf{x}}_0}^{\dagger}$.
\end{theorem}

Similarly we can estimate the residual $\check{E}_{\lambda}^{\perp} = \braket{\check{\boldsymbol{\chi}}_{\lambda}^{\perp}| \check{\boldsymbol{\chi}}_{\lambda}^{\perp}}$:
\begin{theorem}[Spectral Residual Estimation \cite{brassard_quantum_2002}, \Cref{s:meas}]
\label{th:spectral_residual_estimation}
    Assume access to $\mathcal{U}_{\mathbf{Q}}$ and $O_{\tilde{\mathbf{x}}_0}$ and their inverses.
    For any target error scale $\varepsilon_{E}\in(0,1/2)$ and failure probability $\delta\in(0,1/2)$, the residual probability $\check{E}_{\lambda}^{\perp}$ can be estimated by $\widehat{E}_{\lambda}^{\perp}$ such that, with probability at least $1-\delta$,
    \begin{equation}
        \big|\widehat{E}_{\lambda}^{\perp} - \check{E}_{\lambda}^{\perp}\big| = \mathcal{O}\left(\sqrt{\check{E}_{\lambda}^{\perp}\varepsilon_E} + \varepsilon_E\right),
    \end{equation}
    using
    \begin{equation}
        \mathcal{O}\left(\frac{1}{\sqrt{\varepsilon_E}}\log\frac{1}{\delta}\right)
    \end{equation}
    queries to $\mathcal{U}_{\mathbf{Q}}$ or $\mathcal{U}_{\mathbf{Q}}^{\dagger}$ and to $O_{\tilde{\mathbf{x}}_0}$ or $O_{\tilde{\mathbf{x}}_0}^{\dagger}$.
\end{theorem}

Together, these results provide two complementary outputs of \ac{QSV}.
The residual probability $\check{E}_{\lambda}^{\perp}$ gives a scalar measure of model disagreement, while the normalized residual state $\check{\boldsymbol{\chi}}_{\lambda}^{\perp}/\|\check{\boldsymbol{\chi}}_{\lambda}^{\perp}\|_2$ can be passed coherently to downstream routines, for example to estimate residual observables, localize disagreement, or compare candidate models.
One such application is importance-sampling the residual field:
\begin{corollary}[Residual Importance Sampling]
\label{cor:residual_importance_sampling}
    Under the hypotheses of \Cref{th:spectral_residual_preparation}, measuring the prepared residual state in the computational basis returns an index $i$ with probability
    \begin{equation}
        p_i = \frac{|\braket{i|\check{\boldsymbol{\chi}}_{\lambda}^{\perp}}|^2}{\|\check{\boldsymbol{\chi}}_{\lambda}^{\perp}\|_2^2},
    \end{equation}
    up to total variation error $\varepsilon_{\boldsymbol{\chi}}$.
\end{corollary}

\begin{proof}
    The result follows directly from \Cref{th:spectral_residual_preparation} and measurement in the computational basis.
\end{proof}
Applying the same construction to the complementary retained branch instead prepares the component of the measured data supported by the strongly transmitting channels of the candidate, acting as a model-conditioned spectral purification.
Applications might range from model-conditioned noise suppression to separation of distinct physical effects.

Importantly, the model and data access costs remain separated.
The \ac{QSVT} degree multiplies the number of queries to the \ac{BE} of $\tilde{\mathbf{G}}$, but not the number of preparations of $\ket{\tilde{\mathbf{x}}_0}$.
The latter is queried only by the outer \ac{AA} or \ac{AE} procedure.
This separation is advantageous when data loading is expensive, as spectral resolution, model simulation, and state-preparation costs can be balanced independently.

The two tasks also behave differently for a good model.
Preparing a normalized residual state becomes expensive as $\|\check{\boldsymbol{\chi}}_{\lambda}^{\perp}\|_2\rightarrow0$, whereas estimating its probability remains efficient in the small-residual regime.
Conversely, the complementary retained state becomes easier to prepare as the fit improves.

Finally, within the stated access model, the verification complexity has no explicit dependence on $\|\tilde{\mathbf{G}} \tilde{\mathbf{b}}_0\|_2$.
The data enters the spectral algorithm at unit norm under the assumed state-preparation access: \emph{reality has already paid the propagation cost}.
A strategy that accesses the candidate only through  $\tilde{\mathbf{G}} \tilde{\mathbf{b}}_0$ instead sees the simulated field as a flagged branch whose probability can be suppressed by the forward transfer strength.
We formalize this restricted access model and prove an $\mathcal{O}(1)$ versus $\Omega(\sqrt N)$ quantum-to-quantum oracle separation at constant failure probability:

\begin{definition}[Fixed-Source Verification] \label{def:fixed_source}
For a given source $\tilde{\mathbf{b}}_0$ with $\|\tilde{\mathbf{b}}_0\|_2=1$ and corresponding measured data $\tilde{\mathbf{x}}_0=\tilde{\mathbf{G}}_0\tilde{\mathbf{b}}_0$, a \emph{forward encoding} of a candidate $\tilde{\mathbf{G}}$ satisfying $\|\tilde{\mathbf{G}}\tilde{\mathbf{b}}_0\|_2\leq1$ is any unitary $\mathcal{U}_{\mathbf{x}}$ acting on a flag qubit, $a$ ancillas, and the system register, such that
\begin{equation} \label{eq:forward_oracle}
    \big(\bra{0}_f \bra{0}_a \otimes \mathbf{I}_{NT}\big)\mathcal{U}_{\mathbf{x}}\ket{0}_f\ket{0}_a\ket{0} = \tilde{\mathbf{G}}\tilde{\mathbf{b}}_0.
\end{equation}
A \emph{fixed-source strategy} accesses the presented candidate only through controlled applications of $\mathcal{U}_{\mathbf{x}}$ and $\mathcal{U}_{\mathbf{x}}^\dagger$, interleaved with unitaries independent of the presented candidate.
For a promised pair of candidates, it must identify which candidate is presented and must succeed for every valid forward encoding of either promised candidate.
\end{definition}
This access model captures normalization bottlenecks of existing forward-loss constructions.
The subspace-$L^2$ estimator of \cite{bosch_quantum_2025} assumes preparation of the normalized concatenation of simulated and reference fields and notes that vanishing measurement probabilities increase the sampling cost.
Similarly, \cite{sato2025explicit} applies uniform singular value amplification to the extended forward simulation.
Its query overhead depends inversely on a known upper bound on the solution norm that is uniform over the design parameters, up to logarithmic and amplification-gap factors.
Both existing approaches can therefore inherit small-transfer penalties.

We illustrate this separation on an example with a rapidly decaying singular spectrum excited by a broadly spread source, where weak norm transfer suppresses $\|\tilde{\mathbf{G}}_0\tilde{\mathbf{b}}_0\|_2$ while the measured response stays concentrated in the dominant output modes.
Motivated by the bound $\rank(\tilde{\mathbf{G}}) \leq N$ for disjoint systems \eqref{eq:precond_fact_time}, we take $\rank(\tilde{\mathbf{G}}_0) = N/2$, retaining $\Theta(N)$ rank with $N/2$ nontrivial singular values:

\begin{theorem}[Verification Cost Separation, \Cref{s:meas}]
\label{th:source_data_separation}
Let $N \ge 10$ be even, let $\{\ket{\mathbf{u}_j}\}_{j=1}^{N/2}$ and $\{\ket{\mathbf{v}_j}\}_{j=1}^{N/2}$ be orthonormal families in $\mathbb{R}^{NT}$, and define
\begin{equation} \label{eq:sep_instance}
    \tilde{\mathbf{G}}_0 = \sum_{j=1}^{N/2} 2^{-(j-1)} \ket{\mathbf{u}_j}\!\bra{\mathbf{v}_j}, \qquad
    \tilde{\mathbf{b}}_0 = \sqrt{\frac{2}{N}} \sum_{j=1}^{N/2} \ket{\mathbf{v}_j},
\end{equation}
with $\tilde{\mathbf{x}}_0 = \tilde{\mathbf{G}}_0 \tilde{\mathbf{b}}_0$ and $\lambda = \frac{1}{4}$.
Let $\tilde{\mathbf{G}}$ be obtained from $\tilde{\mathbf{G}}_0$ by exchanging $\ket{\mathbf{u}_1} \leftrightarrow \ket{\mathbf{u}_{N/2}}$, so that $\tilde{\mathbf{G}}^\dagger \tilde{\mathbf{G}} = \tilde{\mathbf{G}}_0^\dagger \tilde{\mathbf{G}}_0$ and $\operatorname{ran}(\tilde{\mathbf{G}}) = \operatorname{ran}(\tilde{\mathbf{G}}_0)$.
Assume exact preparation oracles (and inverses) for $\ket{\tilde{\mathbf{b}}_0}$ and $\ket{\tilde{\mathbf{x}}_0}$, and known $\|\tilde{\mathbf{x}}_0\|_2$.
Then
\begin{equation} \label{eq:sep_geometry}
\begin{aligned}
    \big\|\tilde{\mathbf{G}} - \tilde{\mathbf{G}}_0\big\| &\ge \sqrt{2}, \\
    \big\|\tilde{\mathbf{G}}\tilde{\mathbf{b}}_0\big\|_2^2 = \big\|\tilde{\mathbf{x}}_0\big\|_2^2 &= \Theta\!\left(\frac{1}{N}\right), \\
    \big\|\tilde{\mathbf{G}}\tilde{\mathbf{b}}_0 - \tilde{\mathbf{x}}_0\big\|_2^2 &= \Theta\!\left(\frac{1}{N}\right), \\
    \min_{\|\tilde{\mathbf{b}}\|_2 \le B} \frac{\big\|\tilde{\mathbf{G}}\tilde{\mathbf{b}} - \tilde{\mathbf{x}}_0\big\|_2^2}{\big\|\tilde{\mathbf{x}}_0\big\|_2^2} &> \frac{1}{2}
    \qquad \text{for all } 1 \le B \le \frac{2^{N/2 - 1}}{5\sqrt{N}}.
\end{aligned}
\end{equation}
In particular, $(\tilde{\mathbf{G}}_0, \tilde{\mathbf{G}})$ satisfies \Cref{pr:physical_verification} with $\mathbf{W}_{\mathbf{x}} = \mathbf{W}_{\mathbf{b}} = \mathbf{I}_{NT}$, $\varepsilon = \frac{1}{2}$, and any budget $1 \le B \le \frac{2^{N/2 - 1}}{5\sqrt{N}}$.
For any $\delta \in (0, 1/3]$:
\begin{enumerate}
    \item[i)] Given an exact $(1, a, 0)$-\ac{BE} (and inverse) of the presented operator, \ac{QSV} at threshold $\lambda$ distinguishes $\tilde{\mathbf{G}}_0$ and $\tilde{\mathbf{G}}$ with probability at least $1 - \delta$ using $\mathcal{O}\bigl(\log\frac{1}{\delta}\bigr)$ queries to the \ac{BE} and $O_{\tilde{\mathbf{x}}_0}$ (and their inverses).
    \item[ii)] Every fixed-source strategy (\Cref{def:fixed_source}) distinguishing $\tilde{\mathbf{G}}_0$ and $\tilde{\mathbf{G}}$ requires $\Omega(\sqrt{N})$ queries to $\mathcal{U}_{\mathbf{x}}$ or $\mathcal{U}_{\mathbf{x}}^\dagger$ in the worst case over valid forward encodings; conversely, $\mathcal{O}\bigl(\sqrt{N}\log\frac{1}{\delta}\bigr)$ queries to $\mathcal{U}_{\mathbf{x}}$, $O_{\tilde{\mathbf{x}}_0}$, and their inverses suffice via \ac{AE} \cite{brassard_quantum_2002}.
\end{enumerate}
\end{theorem}

As stated in \Cref{th:source_data_separation}, the two promised operators have identical input Gramians.
Consequently, they have the same singular values and right singular basis, and $\tilde{\mathbf{b}}_0$ has the same decomposition in this basis. 
Thus, even perfect knowledge of the input-side singular structure is insufficient to distinguish the two instances. 
The distinguishing information lies in the left singular vectors.

It is instructive to ask which properties of the construction in \Cref{th:source_data_separation} allow the spectral verifier to remain efficient even though the fixed-source action is suppressed as $\|\tilde{\mathbf{G}}_0\tilde{\mathbf{b}}_0\|_2=\Theta(N^{-1/2})$.
At the constant threshold $\lambda=1/4$, the generating instance has
\begin{equation} \label{eq:sep_gen}
    E_{\lambda}^{\perp}(\tilde{\mathbf{G}}_0, \tilde{\mathbf{x}}_0)
    =
    \frac{\sum_{\alpha_j\leq\lambda}\alpha_j^2|\beta_j|^2}
         {\sum_j\alpha_j^2|\beta_j|^2}
    <\frac{1}{16},
\end{equation}
whereas the alternative candidate satisfies
\begin{equation}
    E_{\lambda/2}^{\perp}(\tilde{\mathbf{G}}, \tilde{\mathbf{x}}_0)>\frac{3}{4}.
\end{equation}
The accepted and rejected instances are therefore separated by a constant loss gap despite the finite \ac{QSVT} transition region.
Moreover, the presented operator has an exact $(1,a,0)$-\ac{BE}, so $\alpha_{\tilde{\mathbf{G}}}/\lambda=4$ and the required \ac{QSVT} degree is $\mathcal{O}(1)$.
These observations motivate the certificate formulation below.

\section{Spectral Certificates} \label{s:focusing_sys}

\begin{figure}[t]
\centering
\resizebox{0.97\columnwidth}{!}{%
\begin{tikzpicture}[
    every node/.style={align=center,font=\footnotesize}
]
    \path[use as bounding box]
        (0.50,0.15) rectangle (7.32,4.90);

    \fill[black!3] (2.85,2.55) circle (2.25);

    \fill[black!6] (5.12,2.35) circle (2.10);

    \fill[black!12] (2.35,1.62) circle (1.06);

    \begin{scope}
        \clip (2.85,2.55) circle (2.25);
        \clip (5.12,2.35) circle (2.10);
        \fill[
            pattern=north east lines,
            pattern color=black!45,
            even odd rule
        ]
            (0,0) rectangle (7.5,5.0)
            (2.35,1.62) circle (1.06);
    \end{scope}

    \draw[semithick]
        (2.85,2.55) circle (2.25);
    \draw[semithick]
        (2.35,1.62) circle (1.06);
    \draw[semithick,dashed]
        (5.12,2.35) circle (2.10);

    \node at (2.12,3.68)
        {$\mathcal F$\\Spectrally\\favorable};

    \node[font=\scriptsize] at (2.18,1.62)
        {$\mathcal A$\\A priori\\certifiably\\favorable};

    \node at (6.12,2.25)
        {$\mathcal H$\\Classically\\costly};

    \node[
        font=\scriptsize,
        fill=white,
        rounded corners=1.5pt,
        inner sep=2pt
    ] at (4.10,2.78)
        {Hypothesized\\target region};

\end{tikzpicture}%
}
\caption{%
Conceptual relationship between spectrally favorable
instances ($\mathcal F$), instances whose spectral
favorability can be established inexpensively a priori
($\mathcal A\subseteq\mathcal F$), and classically costly
verification instances ($\mathcal H$).
The hatched region
$\mathcal F\cap\mathcal H\setminus\mathcal A$
represents the hypothesized regime in which favorable
spectral properties are difficult to predict a priori
but can potentially be certified experimentally.
The overlaps are schematic and equivalences are unknown.%
}
\label{fig:spectral_favorability_classes}
\end{figure}
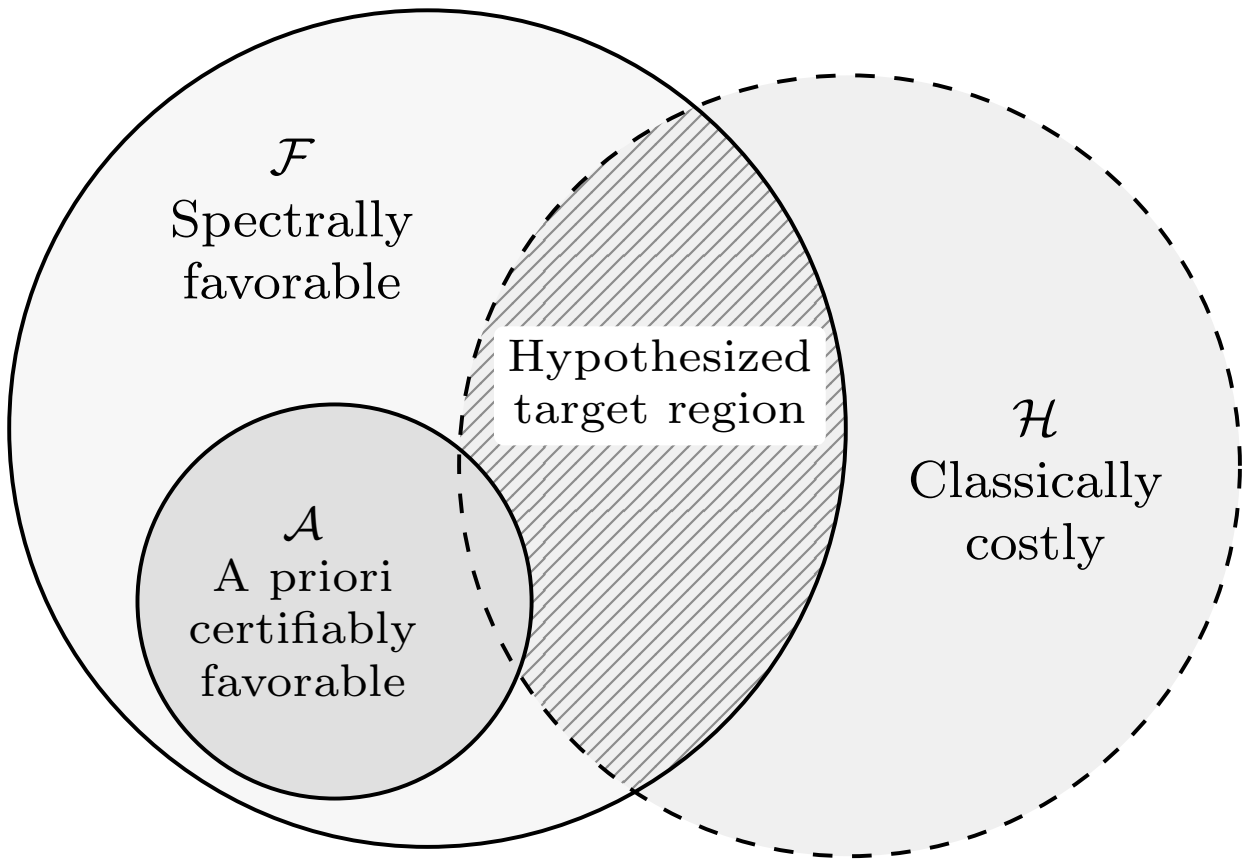

In this section, we develop experimental procedures that certify a safe spectral threshold $\lambda > 0$ for \ac{QSV}, turning the query complexity of \Cref{s:spectral_verification} into an instance-dependent runtime bound.
Analytical guarantees of a large safe threshold are rarely available, and structural assumptions strong enough to yield them may also enable classical shortcuts.
We instead certify $\lambda$ directly from physical measurements of the generating system, potentially reaching spectrally favorable instances that resist \emph{a priori} analysis while remaining classically costly to simulate (\Cref{fig:spectral_favorability_classes}).

\ac{QSV} is governed by a single candidate-independent spectral truncation threshold $\lambda$.
This threshold is selected using the generating experiment $\tilde{\mathbf{G}}_0$ and is then held fixed when a candidate $\tilde{\mathbf{G}}$ is tested against the measured data.
Importantly, because the threshold is candidate-independent, it can be certified once and reused for arbitrarily many candidates.
By \eqref{eq:consistent_spectral_misfit}, the spectral loss \eqref{eq:spectral_misfit} evaluated for the generating system $\tilde{\mathbf{G}}_0$ takes the form
\begin{equation} \label{eq:certificate_accepted_loss}
    E_{\lambda}^{\perp}(\tilde{\mathbf{G}}_0, \tilde{\mathbf{x}}_0) = \frac{\displaystyle\sum_{\alpha_{0,j}\leq\lambda}\alpha_{0,j}^{2}|\beta_{0,j}|^{2}}{\displaystyle\sum_{j=1}^{NT}\alpha_{0,j}^{2}|\beta_{0,j}|^{2}},
\end{equation}
where $\alpha_{0,j}\geq 0$ are the singular values of $\tilde{\mathbf{G}}_0$ and
\begin{equation}
    \beta_{0,j} = \braket{\mathbf{v}_{0,j}|\tilde{\mathbf{b}}_0}
\end{equation}
are the corresponding source overlap coefficients.
Thus $E_{\lambda}^{\perp}(\tilde{\mathbf{G}}_0, \tilde{\mathbf{x}}_0)$ is the fraction of $\|\tilde{\mathbf{x}}_0\|_2^2$ falsely discarded at threshold $\lambda$ for the true model.
We require
\begin{equation} \label{eq:certificate_accepted_endpoint}
    E_{\lambda}^{\perp}(\tilde{\mathbf{G}}_0, \tilde{\mathbf{x}}_0)\leq c_E,
\end{equation}
where $c_E\in(0,1)$ is the prescribed acceptance tolerance.
Moreover, $E_{\lambda}^{\perp}(\tilde{\mathbf{G}}, \tilde{\mathbf{x}}_0)$ is monotone in $\lambda$:
\begin{lemma}[Verification Monotonicity, \Cref{s:certificate_mono}] \label{lem:verif_mono}
    For any operator $\tilde{\mathbf{G}}$, nonzero datum $\tilde{\mathbf{x}}_0$, and thresholds $0\leq\lambda_1\leq\lambda_2$,
    \begin{equation}
        E_{\lambda_1}^{\perp}(\tilde{\mathbf{G}}, \tilde{\mathbf{x}}_0) \leq E_{\lambda_2}^{\perp}(\tilde{\mathbf{G}}, \tilde{\mathbf{x}}_0).
    \end{equation}
\end{lemma}
Because every smaller threshold remains safe and $E_{\lambda/2}^{\perp}(\tilde{\mathbf{G}}, \tilde{\mathbf{x}}_0) \leq E_{\lambda}^{\perp}(\tilde{\mathbf{G}}, \tilde{\mathbf{x}}_0)$ keeps the accept and reject cases of \Cref{pr:qsv_problem} disjoint, any threshold $\lambda$ certified from $\tilde{\mathbf{G}}_0$ can be used for candidate verification.

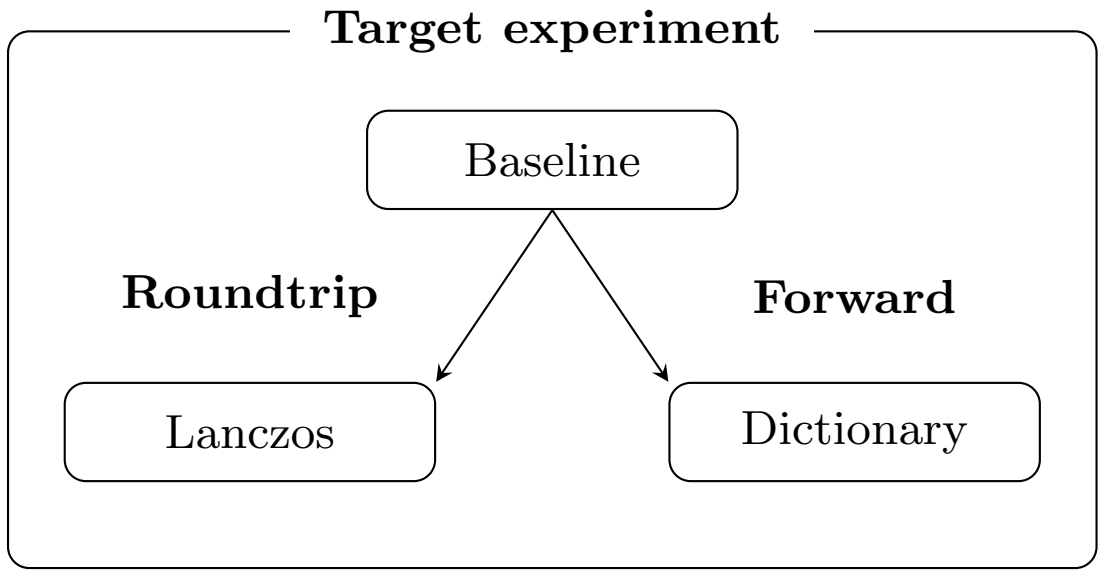
\begin{figure}[t]
\centering
\begin{tikzpicture}[
    every node/.style={align=center,font=\small},
    cert/.style={
        draw,rounded corners,
        minimum width=2.45cm,
        minimum height=0.65cm,
        inner xsep=6pt,
        inner ysep=3pt
    },
    arrow/.style={->,>=stealth}
]
    \draw[rounded corners] (-3.6,0) rectangle (3.6,-3.55);
    \node[fill=white,inner xsep=6pt] at (0,0)
        {\textbf{Target experiment}};

    \node[cert] (baseline) at (0,-0.85)
        {Baseline};

    \node at (-2.0,-1.75) {\textbf{Roundtrip}};
    \node at (2.0,-1.75) {\textbf{Forward}};

    \node[cert] (lanczos) at (-2.0,-2.65)
        {Lanczos};
    \node[cert] (dictionary) at (2.0,-2.65)
        {Dictionary};

    \draw[arrow] (baseline.south) -- (lanczos.north east);
    \draw[arrow] (baseline.south) -- (dictionary.north west);
\end{tikzpicture}
\caption{
    Experimental certificate hierarchy.
    Forward access yields a deterministic upper certificate that strengthens monotonically as additional forward probes are added.
    Roundtrip access yields lower and upper bounds from the same completed Lanczos transcript and becomes exact at Lanczos breakdown.
}
\label{fig:certification_hierarchy}
\end{figure}

We provide three certification procedures that translate into runtime bounds for \ac{QSV} (\Cref{fig:certification_hierarchy}) under successively stronger experimental access models.
First, we derive a baseline certificate that uses only the single initial acquisition.
We generalize this to a dictionary certificate using multiple acquisitions with differing inputs.
Finally, we introduce a Lanczos certificate using roundtrip experimental access.
All three certificates provide safe upper bounds $c_E^+(\lambda)$, such that $c_E^+(\lambda) \leq c_E$ guarantees \eqref{eq:certificate_accepted_endpoint}.
However, only the Lanczos certificate additionally provides a lower bound $c_E^-(\lambda)$, which can be used to assess certificate tightness.

\subsection{Experimental Access \& Algorithm Composition} \label{s:data_cert}

Before presenting the certification procedures, we define the experimental access models and the composition step that turns a certified threshold into a runtime bound for \ac{QSV}.
We distinguish three experimental primitives: forward, adjoint, and roundtrip acquisition.

\begin{definition}[Exact Forward Acquisition Oracle] \label{def:forward_acquisition_oracle}
    An exact forward acquisition oracle is the experimental primitive
    \begin{equation}
        \mathcal{O}_{\bar{\mathbf{G}}_0}: \mathbf{b}\in\operatorname{ran}(\mathbf{P}_{\mathbf{b}}) \longmapsto \mathbf{x}=\bar{\mathbf{G}}_0\mathbf{b} \in\operatorname{ran}(\mathbf{P}_{\mathbf{x}}).
    \end{equation}
\end{definition}

\begin{definition}[Exact Adjoint Acquisition Oracle] \label{def:adjoint_acquisition_oracle}
    An exact adjoint acquisition oracle is the experimental primitive
    \begin{equation}
        \mathcal{O}_{\bar{\mathbf{G}}_0^\dagger}: \mathbf{x}\in\operatorname{ran}(\mathbf{P}_{\mathbf{x}}) \longmapsto \mathbf{b}=\bar{\mathbf{G}}_0^\dagger\mathbf{x} \in\operatorname{ran}(\mathbf{P}_{\mathbf{b}}).
    \end{equation}
\end{definition}

\begin{definition}[Exact Roundtrip Acquisition Oracle] \label{def:roundtrip_acquisition_oracle}
    An exact roundtrip acquisition oracle is the experimental primitive
    \begin{equation}
        \mathcal{O}_{\bar{\mathbf{G}}_0\bar{\mathbf{G}}_0^\dagger}: \mathbf{x}\in\operatorname{ran}(\mathbf{P}_{\mathbf{x}}) \longmapsto \bar{\mathbf{G}}_0\bar{\mathbf{G}}_0^\dagger\mathbf{x} \in\operatorname{ran}(\mathbf{P}_{\mathbf{x}}).
    \end{equation}
\end{definition}

Time-reversal experiments and reciprocity relations motivate experimental implementations and limitations of these actions \cite{chakroun1995time,auld1979reciprocity,fink1992time, kohler2024reciprocity}.
Note that one adjoint query followed by one forward query suffices to implement the roundtrip oracle digitally and accommodates arbitrary input weighting $\mathbf{R}_{\mathbf{b}}$ between the two calls.
However, we define $\mathcal{O}_{\bar{\mathbf{G}}_0\bar{\mathbf{G}}_0^\dagger}$ as a separate primitive because in experimental settings digital access on $\operatorname{ran}(\mathbf{P}_{\mathbf{b}})$ may be unavailable or far costlier than physical roundtrip access, for example via analog time reversal.
Whenever $\mathbf{R}_{\mathbf{b}} = \mathbf{P}_{\mathbf{b}}$, for instance for a single-time input or uniform input weights, the unweighted roundtrip oracle directly implements the weighted roundtrip action $\tilde{\mathbf{G}}_0\tilde{\mathbf{G}}_0^\dagger = \mathbf{R}_{\mathbf{x}}\bar{\mathbf{G}}_0\bar{\mathbf{G}}_0^\dagger\mathbf{R}_{\mathbf{x}}$.

We treat the acquisition oracles and subsequent classical post-processing as exact, with noiseless acquisition and exact real arithmetic.
Robust certification under acquisition and numerical errors is application-dependent and requires further research.
Classical post-processing costs count real arithmetic operations.

\begin{assumption}[Experimental Acquisition Cost] \label{ass:experimental_acquisition_cost}
    For digitized inputs and outputs, one query to either $\mathcal{O}_{\bar{\mathbf{G}}_0}$ or $\mathcal{O}_{\bar{\mathbf{G}}_0^\dagger}$ has classical arithmetic complexity
    \begin{equation}
        \mathcal{O}\bigl(\rank(\mathbf{P}_{\mathbf{x}}) + \rank(\mathbf{P}_{\mathbf{b}})\bigr).
    \end{equation}
    If analog roundtrip access is available, one query to $\mathcal{O}_{\bar{\mathbf{G}}_0\bar{\mathbf{G}}_0^\dagger}$ has classical arithmetic complexity
    \begin{equation}
        \mathcal{O}\bigl(\rank(\mathbf{P}_{\mathbf{x}})\bigr).
    \end{equation}
    If $\mathbf{b}$ is applied in analog, one query to $\mathcal{O}_{\bar{\mathbf{G}}_0}$ with input $\mathbf{b}$ has classical arithmetic complexity
    \begin{equation}
        \mathcal{O}\bigl(\rank(\mathbf{P}_{\mathbf{x}})\bigr).
    \end{equation}
\end{assumption}

Importantly, neither \ac{QSV} nor analog roundtrip certification requires a discretized representation of $\mathbf{b}$, although aggregate continuum properties of the excitation, such as its temporal envelope $\mathbf{b}_T$ or its norm $\|\tilde{\mathbf{b}}\|_2$, may still be used when available.

The weighting factors $\mathbf{R}_{\mathbf{x}}$ and $\mathbf{R}_{\mathbf{b}}$ used below are fixed from the initial acquisition.
For any chosen threshold $\lambda$, the certification procedures below provide an upper bound
\begin{equation} \label{eq:acc_condition}
    E_{\lambda}^{\perp}(\tilde{\mathbf{G}}_0, \tilde{\mathbf{x}}_0) \leq c_E^+(\lambda).
\end{equation}
Hence $c_E^+(\lambda) \leq c_E$ certifies that $\tilde{\mathbf{G}}_0$ lies in the accept case $E_\lambda^\perp(\tilde{\mathbf{G}}, \tilde{\mathbf{x}}_0) \le c_E$ of \Cref{pr:qsv_problem}.
In the reject case of \Cref{pr:qsv_problem}, candidates satisfy
\begin{equation} \label{eq:certificate_rejected_endpoint}
    E_{\lambda/2}^{\perp}(\tilde{\mathbf{G}}, \tilde{\mathbf{x}}_0) \geq c_E+\Delta,
\end{equation}
where the use of $\lambda/2$ accounts for the transition interval of \Cref{lem:spectral_instrument} and $\Delta$ is the promised spectral-loss gap relative to $c_E$.

\begin{lemma}[Certified Loss Gap, \Cref{s:certificate_comp}] \label{lem:det_certificate_composition}
    Let $0 < c_E < 1$, $0 < \Delta \le 1 - c_E$, and $0 < \varepsilon_{\mathbf{Q}} < \Delta/2$.
    Assume that the hypotheses of \Cref{lem:spectral_instrument} hold at a certified threshold $\lambda$ satisfying $c_E^+(\lambda) \le c_E$.
    If a candidate $\tilde{\mathbf{G}}$ lies in the accept or reject case of \Cref{pr:qsv_problem}, then
    \begin{equation}
        \begin{aligned}
            \check{E}_\lambda^\perp(\tilde{\mathbf{G}}, \tilde{\mathbf{x}}_0) &\le c_E + \varepsilon_{\mathbf{Q}}, \\
            \check{E}_\lambda^\perp(\tilde{\mathbf{G}}, \tilde{\mathbf{x}}_0) &\ge c_E + \Delta - \varepsilon_{\mathbf{Q}},
        \end{aligned}
    \end{equation}
    respectively.
    The implemented loss gap is therefore at least $\Delta - 2\varepsilon_{\mathbf{Q}}$, and the required \ac{QSVT} degree is
    \begin{equation}
        d = \mathcal{O}\left(\frac{\alpha_{\tilde{\mathbf{G}}}}{\lambda}\log\frac{1}{\varepsilon_{\mathbf{Q}}}\right).
    \end{equation}
\end{lemma}

Composing this loss gap with \Cref{th:spectral_residual_estimation} gives the following decision guarantee.
\begin{theorem}[Certified \ac{QSV}, \Cref{s:certificate_comp}] \label{th:certified_spectral_verification}
    Assume the hypotheses and certification conditions of \Cref{lem:det_certificate_composition} with $\varepsilon_{\mathbf{Q}}=\Delta/8$.
    Assume additionally access to a fixed $\varepsilon'$-approximate state preparation oracle $O_{\tilde{\mathbf{x}}_0}$ in the sense of \Cref{def:state_preparation_oracle}, with $\varepsilon'\leq\Delta/32$, and to its inverse.
    For any failure probability $\delta\in(0,1/3]$, a candidate promised to satisfy either the accept or reject case of \Cref{pr:qsv_problem} can be classified correctly with probability at least $1-\delta$ using
    \begin{equation} \label{eq:certified_verification_model_queries}
        Q_{\mathrm{model}} = \mathcal{O}\left(
            \frac{\alpha_{\tilde{\mathbf{G}}}}{\lambda}
            \frac{\sqrt{c_E+\Delta}}{\Delta}
            \Big(1 + \log\frac{1}{\Delta}\Big)
            \log\frac{1}{\delta}
        \right)
    \end{equation}
    queries to $\mathcal{U}_{\tilde{\mathbf{G}}}$ or $\mathcal{U}_{\tilde{\mathbf{G}}}^\dagger$, and
    \begin{equation} \label{eq:certified_verification_data_queries}
        Q_{\mathrm{data}} = \mathcal{O}\left( \frac{\sqrt{c_E+\Delta}}{\Delta} \log\frac{1}{\delta} \right)
    \end{equation}
    queries to $O_{\tilde{\mathbf{x}}_0}$ or $O_{\tilde{\mathbf{x}}_0}^{\dagger}$.
\end{theorem}

Assuming a constant truncation tolerance $c_E=\Theta(1)$ and decision gap $\Delta=\Theta(1)$, the complexity reduces to
\begin{equation}
    Q_{\mathrm{model}} = \mathcal{O}\left( \frac{\alpha_{\tilde{\mathbf{G}}}}{\lambda} \log\frac{1}{\delta} \right), \qquad Q_{\mathrm{data}} = \mathcal{O}\left( \log\frac{1}{\delta} \right).
\end{equation}
A constant truncation tolerance $c_E=\Theta(1)$ represents an application-level relative tolerance, for example prescribing that at most $1\%$ of the weighted squared norm $\|\tilde{\mathbf{x}}_0\|_2^2$ lies in discarded spectral channels.
Similarly, a constant decision gap $\Delta=\Theta(1)$ specifies the resolution of the verification task, requiring reliable rejection only for candidates whose spectral loss exceeds $c_E$ by at least $\Delta$ as a fraction of $\|\tilde{\mathbf{x}}_0\|_2^2$.

In practice, a candidate $\tilde{\mathbf{G}}$ approximates $\tilde{\mathbf{G}}_0$ up to discretization or modeling errors rather than equaling $\tilde{\mathbf{G}}_0$ exactly, and a small perturbation of singular values across the sharp cutoff $\lambda$ can push $E_\lambda^\perp(\tilde{\mathbf{G}}, \tilde{\mathbf{x}}_0)$ above $c_E$.
Because \ac{QSV} replaces the sharp projector with the bounded-degree polynomial filter of \Cref{lem:spectral_instrument}, acceptance in \Cref{th:certified_spectral_verification} remains robust in spectral norm around $\tilde{\mathbf{G}}_0$.

\begin{lemma}[Robust Completeness, \Cref{s:certificate_comp}] \label{lem:robust_completeness}
    Assume the hypotheses of \Cref{th:certified_spectral_verification} at a certified threshold $\lambda \in (0, \alpha_{\tilde{\mathbf{G}}}]$ satisfying $c_E^+(\lambda) \le c_E$, without assuming the candidate promise.
    For a sufficiently small implied constant, every candidate $\tilde{\mathbf{G}}$ satisfying
    \begin{equation} \label{eq:robust_completeness}
        \|\tilde{\mathbf{G}} - \tilde{\mathbf{G}}_0\| = \mathcal{O}\left(\frac{\lambda \Delta}{\sqrt{c_E + \Delta}\Big(1 + \log\frac{1}{\Delta}\Big)}\right)
    \end{equation}
    obeys $\check{E}_\lambda^\perp(\tilde{\mathbf{G}}, \tilde{\mathbf{x}}_0) \le c_E + \Delta/4$ and $E_{\lambda/2}^\perp(\tilde{\mathbf{G}}, \tilde{\mathbf{x}}_0) < c_E + \Delta$, and is accepted in \Cref{th:certified_spectral_verification} with probability at least $1 - \delta$ at the same query cost \eqref{eq:certified_verification_model_queries} and \eqref{eq:certified_verification_data_queries}.
\end{lemma}
In summary, this gives the following certification procedure:
\begin{enumerate}
    \item Choose the certification method and prescribe $\Delta$, $\delta$, and $c_E$.
    \item Acquire the experimental data required by the chosen method up to some prescribed level $k$.
    \item For fixed $k$, determine a certified threshold $\lambda_k>0$ satisfying $c_{E,k}^+(\lambda_k)\leq c_E$, either by analytic inversion, where possible, or by bisection in $\lambda$ using the acquired data.
    \item If a desired threshold $\lambda$ is not certified at level $k$, acquire additional data to increase $k$, and test again whether $c_{E,k}^+(\lambda)\leq c_E$.
    If an available lower bound satisfies $c_{E,k}^-(\lambda)>c_E$, reject the threshold.
    If refinement terminates without either test succeeding, leave the threshold uncertified.
\end{enumerate}

\subsection{Baseline Certificate} \label{s:certificate_composition}

The target experiment itself provides a baseline certificate without any additional physical acquisition.
In weighted coordinates, its single forward query gives
\begin{equation}
    \tilde{\mathbf{x}}_0 = \mathbf{R}_{\mathbf{x}} \mathcal{O}_{\bar{\mathbf{G}}_0} \left( \mathbf{R}_{\mathbf{b}}\tilde{\mathbf{b}}_0 \right) = \tilde{\mathbf{G}}_0\tilde{\mathbf{b}}_0.
\end{equation}

\begin{lemma}[Baseline Certificate, \Cref{s:certificate_comp}] \label{lem:single_experiment_certificate}
    For every fixed $\lambda>0$,
    \begin{equation} \label{eq:single_experiment_tail_certificate}
        E_{\lambda}^{\perp}(\tilde{\mathbf{G}}_0, \tilde{\mathbf{x}}_0) \leq c_E^+(\lambda) := \min\left\{ 1, \lambda^2 \frac{\|\tilde{\mathbf{b}}_0\|_2^2} {\|\tilde{\mathbf{x}}_0\|_2^2} \right\}.
    \end{equation}
    The certificate requires one query to $\mathcal{O}_{\bar{\mathbf{G}}_0}$.
    The arithmetic certification cost is
    \begin{equation}
        \mathcal{O}\left( \rank(\mathbf{P}_{\mathbf{x}})+\rank(\mathbf{P}_{\mathbf{b}}) \right)
    \end{equation}
    for a general digitized input and
    \begin{equation}
        \mathcal{O}\left( \rank(\mathbf{P}_{\mathbf{x}}) \right)
    \end{equation}
    if $\mathbf{b}_0$ is applied in analog and $\|\tilde{\mathbf{b}}_0\|_2^2$ is known.
\end{lemma}

For subsequent comparison with the multi-acquisition certificates, we write
\begin{equation} \label{eq:baseline_certificate_bounds}
    0=:c_{E,1}^-(\lambda) \leq E_{\lambda}^{\perp}(\tilde{\mathbf{G}}_0, \tilde{\mathbf{x}}_0) \leq c_{E,1}^+(\lambda) := c_E^+(\lambda).
\end{equation}
Consequently, any threshold satisfying $c_E^+(\lambda)\leq c_E$ is certified for use in \Cref{lem:det_certificate_composition}.
The bound can be conservative when the measured transfer ratio $\|\tilde{\mathbf{x}}_0\|_2/\|\tilde{\mathbf{b}}_0\|_2$ is small.
For the separation family of \Cref{th:source_data_separation}, for example, $\|\tilde{\mathbf{x}}_0\|_2=\Theta(N^{-1/2})$ for a normalized source, so constant $c_E$ certifies only $\lambda=\mathcal{O}(N^{-1/2})$, even though the spectral verifier itself admits a constant threshold.
The additional acquisitions introduced below strengthen this baseline certificate.

\subsection{Dictionary Certificate} \label{s:dictionary_cert}

The baseline certificate uses only the measured transfer of the target experiment.
Additional forward acquisitions can strengthen this bound.
Let the first acquisition be the target experiment,
\begin{equation}
    \tilde{\mathbf{x}}_0^{(1)} = \tilde{\mathbf{G}}_0\tilde{\mathbf{b}}_0^{(1)},
\end{equation}
and choose $k-1$ additional inputs $\tilde{\mathbf{b}}_0^{(2)},\ldots,\tilde{\mathbf{b}}_0^{(k)} \in\operatorname{ran}(\mathbf{P}_{\mathbf{b}})$.
Since $\mathbf{R}_{\mathbf{b}}$ commutes with $\mathbf{P}_{\mathbf{b}}$, the corresponding physical inputs $\mathbf{R}_{\mathbf{b}}\tilde{\mathbf{b}}_0^{(j)}$ are admissible inputs to the forward acquisition oracle.
Each additional forward query gives
\begin{equation}
    \tilde{\mathbf{x}}_0^{(j)} = \mathbf{R}_{\mathbf{x}} \mathcal{O}_{\bar{\mathbf{G}}_0} \left( \mathbf{R}_{\mathbf{b}}\tilde{\mathbf{b}}_0^{(j)} \right) = \tilde{\mathbf{G}}_0\tilde{\mathbf{b}}_0^{(j)}.
\end{equation}
We collect the acquired inputs and outputs as
\begin{equation} \label{eq:dictionary_outputs}
    \tilde{\mathbf{B}}_k = \begin{bmatrix}
        \tilde{\mathbf{b}}_0^{(1)} & \cdots & \tilde{\mathbf{b}}_0^{(k)}
    \end{bmatrix}, \qquad
    \tilde{\mathbf{X}}_k = \begin{bmatrix}
        \tilde{\mathbf{x}}_0^{(1)} & \cdots & \tilde{\mathbf{x}}_0^{(k)}
    \end{bmatrix},
\end{equation}
such that
\begin{equation}
    \tilde{\mathbf{X}}_k = \tilde{\mathbf{G}}_0\tilde{\mathbf{B}}_k.
\end{equation}
We then have the following certificate:
\begin{theorem}[Dictionary Certificate, \Cref{s:certificate_comp}] \label{lem:dictionary_certificate}
    For every fixed $\lambda>0$, the generating loss satisfies
    \begin{equation} \label{eq:dictionary_certificate_objective}
        \begin{aligned}
            &E_{\lambda}^{\perp}(\tilde{\mathbf{G}}_0, \tilde{\mathbf{x}}_0) \leq c_{E,k}^+(\lambda) := \min\bigg\{1,\,
            \frac{1}{\|\tilde{\mathbf{x}}_0^{(1)}\|_2^2}
            \bigg[
            \min_{\mathbf{c}\in\mathbb{C}^k}
            \Big(\\
            &\qquad\left\|\tilde{\mathbf{x}}_0^{(1)}-\tilde{\mathbf{X}}_k\mathbf{c}\right\|_2
            +\lambda\left\|\tilde{\mathbf{B}}_k\mathbf{c}\right\|_2\Big)
            \bigg]^2
            \bigg\}.
        \end{aligned}
    \end{equation}
    For any $\varepsilon_{\mathrm{opt}}\in(0,1)$, coefficients $\widehat{\mathbf{c}}\in\mathbb{C}^k$ can be computed such that
    \begin{equation}
        \begin{aligned}
            c_{E,k}^+(\lambda)
            &\leq \min\bigg\{1,\,
            \frac{
                \big(
                \|\tilde{\mathbf{x}}_0^{(1)}-\tilde{\mathbf{X}}_k\widehat{\mathbf{c}}\|_2
                +\lambda\|\tilde{\mathbf{B}}_k\widehat{\mathbf{c}}\|_2
                \big)^2
            }{
                \|\tilde{\mathbf{x}}_0^{(1)}\|_2^2
            }\bigg\} \\
            &\leq c_{E,k}^+(\lambda)+\varepsilon_{\mathrm{opt}}.
        \end{aligned}
    \end{equation}
    Using the target experiment and $k-1$ additional acquisitions, the certificate requires $k$ queries to $\mathcal{O}_{\bar{\mathbf{G}}_0}$. The arithmetic certification cost is
    \begin{equation}
        \mathcal{O}\left(k^2\big(\rank(\mathbf{P}_{\mathbf{x}})+\rank(\mathbf{P}_{\mathbf{b}})\big)
        +k^3\log\frac{2k}{\varepsilon_{\mathrm{opt}}}\right)
    \end{equation}
    for general digitized inputs and
    \begin{equation}
        \mathcal{O}\left(k^2\,\rank(\mathbf{P}_{\mathbf{x}})
        +k^3\log\frac{2k}{\varepsilon_{\mathrm{opt}}}\right)
    \end{equation}
    if the physical inputs $\mathbf{R}_{\mathbf{b}}\tilde{\mathbf{b}}_0^{(1)},\ldots,\mathbf{R}_{\mathbf{b}}\tilde{\mathbf{b}}_0^{(k)}$ are applied in analog and $\tilde{\mathbf{B}}_k^\dagger\tilde{\mathbf{B}}_k$ is known.
\end{theorem}
By construction, $c_{E,k}^+(\lambda)$ is nondecreasing in $\lambda$ and cannot increase when additional probes are appended to the dictionary.
For $k=1$ the certificate reduces to \Cref{lem:single_experiment_certificate}.
The benefit of an additional probe depends on its overlap with the right singular vectors of $\tilde{\mathbf{G}}_0$ and on the responses already acquired.
In analog settings, the input Gram matrix $\tilde{\mathbf{B}}_k^\dagger\tilde{\mathbf{B}}_k$ can be known without digitizing the inputs, for instance with spatially disjoint transducers, fixed transducers driven by orthogonal waveforms, or continuum sources with analytic overlaps such as plane waves.

Although additional forward probes cannot weaken the upper certificate, convergence to the true spectral loss is not guaranteed.
Moreover, because $\tilde{\mathbf{X}}_k = \tilde{\mathbf{G}}_0 \tilde{\mathbf{B}}_k$ implies $\|\tilde{\mathbf{x}}_0^{(1)} - \tilde{\mathbf{X}}_k \mathbf{c}\|_2 + \lambda \|\tilde{\mathbf{B}}_k \mathbf{c}\|_2 \ge \min\{1, \lambda/\|\tilde{\mathbf{G}}_0\|\}\,\|\tilde{\mathbf{x}}_0^{(1)}\|_2$ by the triangle inequality, the dictionary bound obeys the probe-independent floor $c_{E,k}^+(\lambda) \ge \min\{1, \lambda^2/\|\tilde{\mathbf{G}}_0\|^2\}$ and therefore cannot certify any threshold above $\sqrt{c_E}\,\|\tilde{\mathbf{G}}_0\|$ regardless of $k$.
This motivates a third certificate under a stronger experimental access model that establishes two-sided bounds and overcomes this ceiling.

\subsection{Lanczos Certificate} \label{s:lanczos_cert}

Roundtrip experimental access allows us to strengthen the baseline certificate from both sides.
Starting from the target output, the Lanczos iteration uses repeated roundtrips to bound what squared-norm fraction of $\tilde{\mathbf{x}}_0$ lies in channels of the roundtrip operator $\tilde{\mathbf{G}}_0\tilde{\mathbf{G}}_0^\dagger$ at or below a chosen threshold $\lambda^2$.
The experimental realization of this process shares similarities with time-reversal mirroring \cite{fink1992time, oberai2009lanczos}.

To acquire the required information, we start from the initial experimental acquisition
\begin{equation}
    \ket{\tilde{\mathbf{x}}_0^{(1)}}=
    \frac{\tilde{\mathbf{x}}_0^{(1)}}{\|\tilde{\mathbf{x}}_0^{(1)}\|_2},
    \qquad \ket{\tilde{\mathbf{x}}_0^{(0)}}=\mathbf{0},
    \qquad b_0=0,
\end{equation}
and apply one adjoint and one forward acquisition at step $j$:
\begin{align}
    \tilde{\mathbf{b}}_0^{(j+1)}
    &=\mathbf{R}_{\mathbf{b}}\mathcal{O}_{\bar{\mathbf{G}}_0^\dagger}
      \!\left(\mathbf{R}_{\mathbf{x}}\ket{\tilde{\mathbf{x}}_0^{(j)}}\right)
     =\tilde{\mathbf{G}}_0^\dagger\ket{\tilde{\mathbf{x}}_0^{(j)}},
    \label{eq:physical_adjoint_action}\\
    \tilde{\mathbf{G}}_0\tilde{\mathbf{b}}_0^{(j+1)}
    &=\mathbf{R}_{\mathbf{x}}\mathcal{O}_{\bar{\mathbf{G}}_0}
      \!\left(\mathbf{R}_{\mathbf{b}}\tilde{\mathbf{b}}_0^{(j+1)}\right)
     =\tilde{\mathbf{G}}_0\tilde{\mathbf{G}}_0^\dagger
      \ket{\tilde{\mathbf{x}}_0^{(j)}}.
    \label{eq:physical_round_trip_action}
\end{align}
The adjoint acquisition returns the current output vector to the input space, and the forward acquisition completes the roundtrip.
Lanczos removes the components along the current and preceding directions and normalizes the remainder:
\begin{equation} \label{eq:certificate_lanczos}
    \begin{aligned}
        a_j &=
            \bra{\tilde{\mathbf{x}}_0^{(j)}}
            \tilde{\mathbf{G}}_0\tilde{\mathbf{G}}_0^\dagger
            \ket{\tilde{\mathbf{x}}_0^{(j)}},\\
        b_j &= \left\|
            \tilde{\mathbf{G}}_0\tilde{\mathbf{G}}_0^\dagger
            \ket{\tilde{\mathbf{x}}_0^{(j)}}
            -a_j\ket{\tilde{\mathbf{x}}_0^{(j)}}
            -b_{j-1}\ket{\tilde{\mathbf{x}}_0^{(j-1)}}
        \right\|_2,\\
        \ket{\tilde{\mathbf{x}}_0^{(j+1)}} &= \frac{
            \tilde{\mathbf{G}}_0\tilde{\mathbf{G}}_0^\dagger
            \ket{\tilde{\mathbf{x}}_0^{(j)}}
            -a_j\ket{\tilde{\mathbf{x}}_0^{(j)}}
            -b_{j-1}\ket{\tilde{\mathbf{x}}_0^{(j-1)}}
        }{b_j}.
    \end{aligned}
\end{equation}
Here $a_j=\|\tilde{\mathbf{b}}_0^{(j+1)}\|_2^2=\|\tilde{\mathbf{G}}_0^\dagger\ket{\tilde{\mathbf{x}}_0^{(j)}}\|_2^2$ is the squared norm of the adjoint response, and $b_j$ measures the coupling into a new output direction orthogonal to the previously generated Lanczos directions.
If $b_j=0$, no new direction remains.
This is Lanczos breakdown, and the iteration stops before the division.
To prevent loss of orthogonality in finite precision, each residual is reorthogonalized against all preceding Lanczos directions in $\operatorname{ran}(\mathbf{P}_{\mathbf{x}})$ \cite{golub2010matrices}, which leaves the exact recurrence \eqref{eq:certificate_lanczos} unchanged and requires $\mathcal{O}(j\,\rank(\mathbf{P}_{\mathbf{x}}))$ arithmetic operations at step $j$.

Before breakdown, the acquired coefficients also define scalar polynomials through the same recurrence
\begin{equation} \label{eq:certificate_orthogonal_polynomials}
    \begin{aligned}
        p_{-1}(z)&=0,\qquad p_0(z)=1, \\
        p_j(z)&= \frac{(z-a_j)p_{j-1}(z)-b_{j-1}p_{j-2}(z)}{b_j},
    \end{aligned}
\end{equation}
for $1\leq j\leq k-1$.
These polynomials express the measured Lanczos directions in the squared-singular-value coordinate $z$:
\begin{equation} \label{eq:certificate_polynomial_vectors}
    p_j\!\left(\tilde{\mathbf{G}}_0\tilde{\mathbf{G}}_0^\dagger\right)
    \ket{\tilde{\mathbf{x}}_0^{(1)}}
    =\ket{\tilde{\mathbf{x}}_0^{(j+1)}}.
\end{equation}
Consequently, they are orthonormal with respect to the target's spectral weights
\begin{equation}
    \frac{\alpha_{0,j}^{2}|\beta_{0,j}|^{2}}{\displaystyle\sum_{i=1}^{NT}\alpha_{0,i}^{2}|\beta_{0,i}|^{2}}
\end{equation}
at the squared singular values $\alpha_{0,j}^{2}$.

We now replace the unknown spectral distribution by quadrature nodes and positive weights that match the low-degree spectral moments supplied by the acquisitions.
To construct the rule, define the Christoffel-Darboux kernel \cite{simon2008christoffel}
\begin{equation} \label{eq:certificate_cd_kernel}
    K_j(z,z')=\sum_{i=0}^{j}p_i(z)p_i(z'), \qquad z,z'\in\mathbb{R}.
\end{equation}
The cutoff $\lambda^2$ is inserted explicitly as a node, while the kernel determines the remaining nodes and all weights:
\begin{equation} \label{eq:certificate_kernel_nodes}
    \begin{aligned}
        \Xi_k(\lambda) &=\{\lambda^2\}\cup \{\xi\in\mathbb{R}:K_{k-1}(\lambda^2,\xi)=0\}, \\
        \omega_k(\xi) &=\frac{1}{K_{k-1}(\xi,\xi)}, \qquad \xi\in\Xi_k(\lambda).
    \end{aligned}
\end{equation}
There are at most $k$ distinct real nodes, and their weights are positive and sum to one.
If the polynomial $K_{k-1}(\lambda^2,z)$ has degree below $k-1$ at a particular cutoff, its actual roots are used with no change to the construction.
The \ac{CMS} inequalities give the certificate by summing these weights \cite{simon2008christoffel}:
\begin{equation} \label{eq:cms_lower_definition}
\begin{aligned}
    c_{E,k}^-(\lambda) &:=\sum_{\substack{\xi\in\Xi_k(\lambda)\\\xi<\lambda^2}} \omega_k(\xi), \\
    c_{E,k}^+(\lambda) &:=\min\left\{ c_{E,k}^-(\lambda)+\omega_k(\lambda^2),\, c_{E,1}^+(\lambda) \right\}.
\end{aligned}
\end{equation}
The kernel construction \eqref{eq:certificate_kernel_nodes} and the endpoint definitions \eqref{eq:cms_lower_definition} apply before breakdown.
The lower sum excludes $\lambda^2$, while the upper sum includes its weight to account for possible spectral weight exactly at the threshold.
If the first breakdown occurs at step $k-1$, the Krylov subspace closes and the acquired Lanczos coefficients determine the spectral distribution of $\tilde{\mathbf{x}}_0$ exactly, yielding coinciding endpoints $c_{E,k}^-(\lambda)=c_{E,k}^+(\lambda)$ (see \Cref{s:certificate_comp}).
We formulate the following certificate:
\begin{theorem}[Lanczos Certificate, \Cref{s:certificate_comp}] \label{th:lanczos_cms_certificate}
    For every fixed $\lambda>0$, the generating loss satisfies
    \begin{equation} \label{eq:cms_loss_interval}
        c_{E,k}^-(\lambda)
        \leq E_{\lambda}^{\perp}(\tilde{\mathbf{G}}_0, \tilde{\mathbf{x}}_0)
        \leq c_{E,k}^+(\lambda),
    \end{equation}
    with equality reached at Lanczos breakdown.
    For any $\varepsilon_{\mathrm{opt}}\in(0,1)$, evaluated endpoints
    $\widehat{c}_{E,k}^{\pm}(\lambda)\in[0,1]$ can be computed such that
    \begin{equation} \label{eq:cms_evaluated_endpoints}
        \begin{aligned}
            c_{E,k}^-(\lambda)-\varepsilon_{\mathrm{opt}}
            &\leq \widehat{c}_{E,k}^-(\lambda)
            \leq c_{E,k}^-(\lambda),\\
            c_{E,k}^+(\lambda)
            &\leq \widehat{c}_{E,k}^+(\lambda)
            \leq c_{E,k}^+(\lambda)+\varepsilon_{\mathrm{opt}}.
        \end{aligned}
    \end{equation}
    The certificate requires $k$ forward and $k-1$ adjoint acquisitions, or one initial target acquisition and $k-1$ roundtrip acquisitions. The arithmetic certification cost is
    \begin{equation} \label{eq:cms_certification_cost}
        \mathcal{O}\left(k^2\,\rank(\mathbf{P}_{\mathbf{x}})
        +k\,\rank(\mathbf{P}_{\mathbf{b}})
        +k^3\log\frac{2k}{\varepsilon_{\mathrm{opt}}}\right)
    \end{equation}
    for general digitized roundtrip access and
    \begin{equation} \label{eq:cms_certification_cost_rt}
        \mathcal{O}\left(k^2\,\rank(\mathbf{P}_{\mathbf{x}})
        +k^3\log\frac{2k}{\varepsilon_{\mathrm{opt}}}\right)
    \end{equation}
    if analog roundtrip access is available with $\mathbf{R}_{\mathbf{b}}=\mathbf{P}_{\mathbf{b}}$, $\mathbf{b}_0$ is applied in analog, and $\|\tilde{\mathbf{b}}_0\|_2^2$ is known.
\end{theorem}
Whenever consecutive levels are available, the exact lower bounds are nondecreasing in $k$, the exact upper bounds are nonincreasing in $k$, and both are nondecreasing in $\lambda$.
Before breakdown, the weight assigned to the cutoff bounds the remaining uncertainty of the quadrature certificate:
\begin{equation} \label{eq:cms_kernel_width}
    0\leq c_{E,k}^+(\lambda)-c_{E,k}^-(\lambda) \leq\frac{1}{K_{k-1}(\lambda^2,\lambda^2)}.
\end{equation}
For $k=1$, the rule has only the cutoff node with unit weight and reduces to the baseline certificate.

\section{Runtime Advantages} \label{s:runtime_advantages}

In this section, we combine the preceding results into a complete end-to-end complexity bound for \ac{QSV} of coupled oscillator networks.
We then identify physical regimes with favorable runtime under realistic access assumptions and measurable instance parameters, finding that wave-based scattering problems are a natural candidate for super-quadratic end-to-end speedups.
We support this regime with numerical experiments and conclude with a BQP-completeness reduction for \ac{QSV}.
Throughout the section, we assume the idealized analog experimental access model of \Cref{ass:experimental_acquisition_cost} (see \Cref{app:analog_experimental_access}), although digital access does not by itself preclude advantageous regimes and leads to a different cost composition.

\subsection{Certified End-to-End Cost} \label{s:certified_advantage}

For a quantum oracle $O$, let $C(O)$ denote an upper bound on the gate cost of one call.
We write $C_{\mathrm{setup}}$ for the classical setup cost, including constructing the data weights and oracle decompositions, obtaining the required factor-norm bounds, and computing the quantum-signal-processing phases.
Experimental acquisition costs and certificate evaluation are accounted for separately.

When the accessible space-time indices are listed by spatial index, the two maxima in \eqref{eq:acquisition_mask_bound} can be computed in one pass using $\mathcal{O}\big(\rank(\mathbf{P}_{\mathbf{x}})+\rank(\mathbf{P}_{\mathbf{b}})\big)$ arithmetic operations.
For fixed projectors and envelope weights, these maxima can be reused across candidates.
Once $\alpha_{\mathbf{H}}$ is available for a candidate, evaluating $\tilde{c}_{\mathbf{x}}$ and $\tilde{c}_{\mathbf{b}}$ then requires $\mathcal{O}(1)$ further operations.
If amplification is omitted these costs are not incurred.

Next, we specify the certification cost.
For one prescribed threshold $\lambda$, the selected certification procedure has cost $C_{\mathrm{cert},\lambda}$, where \Cref{lem:single_experiment_certificate} and \Cref{lem:dictionary_certificate,th:lanczos_cms_certificate} under their analog and analog-roundtrip conditions give
\begin{equation}
    C_{\mathrm{cert},\lambda} =
    \begin{cases}
        \mathcal{O}\big(\rank(\mathbf{P}_{\mathbf{x}})\big), \\
        \mathcal{O}\left(k^2\,\rank(\mathbf{P}_{\mathbf{x}}) + k^3\log\frac{2k}{\varepsilon_{\mathrm{opt}}}\right),
    \end{cases}
\end{equation}
for the baseline certificate, and for the dictionary and Lanczos certificates, respectively.
These costs include the experimental acquisitions: one forward acquisition, $k$ forward acquisitions, or one initial target acquisition and $k-1$ roundtrip acquisitions, respectively.

Importantly, evaluating a single fixed threshold $\lambda$ may not suffice to satisfy the acceptance condition \eqref{eq:certificate_accepted_endpoint}.
Testing $q$ threshold levels in the certificate computation gives a joint certification cost of
\begin{equation} \label{eq:certified_runtime_certificate_cost}
    C_{\mathrm{cert}} =
    \begin{cases}
        \mathcal{O}\big(\rank(\mathbf{P}_{\mathbf{x}})\big), \\
        \mathcal{O}\left(k^2\,\rank(\mathbf{P}_{\mathbf{x}}) + qk^3\log\frac{2k}{\varepsilon_{\mathrm{opt}}}\right),
    \end{cases}
\end{equation}
where the experimental acquisition cost is independent of $q$.

We now decompose the \ac{QSV} algorithm cost into countable query factors.
The outer \ac{AE} procedure (\Cref{th:certified_spectral_verification}) requires
\begin{equation} \label{eq:runtime_Q_AE}
    Q_{\mathrm{AE}} = \mathcal{O}\!\left(\frac{\sqrt{c_E+\Delta}}{\Delta}\log\frac{1}{\delta}\right)
\end{equation}
queries to the spectral residual encodings $\mathcal U_{\mathbf Q}$ or $\mathcal U_{\mathbf Q}^\dagger$ and to the state preparation oracles $O_{\tilde{\mathbf x}_0}$ or $O_{\tilde{\mathbf x}_0}^\dagger$.
Each invocation of $\mathcal U_{\mathbf Q}$ requires
\begin{equation} \label{eq:runtime_Q_spec}
\begin{aligned}
    Q_{\mathrm{spec}}
    &= \mathcal{O}\!\left(\frac{\alpha_{\tilde{\mathbf{G}}}}{\lambda}\Big( 1 + \log\frac{1}{\Delta}\Big)\right) \\
    &= \mathcal{O}\!\left(\frac{\|\bar{\mathbf{x}}_T\|_2\|\bar{\mathbf{b}}_T\|_2}{\lambda\tilde{\gamma}_{\mathbf{x}}\tilde{\gamma}_{\mathbf{b}}}\Big( 1 + \log\frac{1}{\Delta}\Big)\right)
\end{aligned}
\end{equation}
queries to $\mathcal U_{\tilde{\mathbf G}}$ or $\mathcal U_{\tilde{\mathbf G}}^\dagger$.

We next decompose each call to $\mathcal U_{\tilde{\mathbf G}}$.
As shown in \Cref{s:wave_eq_candidate}, temporally disjoint acquisitions split into local factors around the input and output windows coupled by a central unitary propagator:
\begin{equation} \label{eq:runtime_C_G_split}
    C_{\tilde{\mathbf{G}}} = C_{\mathbf{x}} + C_{\mathrm{bridge}} + C_{\mathbf{b}}.
\end{equation}
When $\tilde{\gamma}_{\mathbf{x}}>1$ or $\tilde{\gamma}_{\mathbf{b}}>1$, spectral amplification of the corresponding local factor contributes the query factors
\begin{equation} \label{eq:runtime_Q_amp}
\begin{aligned}
    Q_{\mathrm{amp},\mathbf{x}}
    &= \mathcal{O}\!\left(\frac{\tilde{\gamma}_{\mathbf{x}}}{\delta_{\mathrm{amp}}}\log\frac{T}{\varepsilon_{\tilde{\mathbf{G}}}}\right),
    \\
    Q_{\mathrm{amp},\mathbf{b}}
    &= \mathcal{O}\!\left(\frac{\tilde{\gamma}_{\mathbf{b}}}{\delta_{\mathrm{amp}}}\log\frac{T}{\varepsilon_{\tilde{\mathbf{G}}}}\right).
\end{aligned}
\end{equation}
Otherwise, amplification is omitted and the corresponding base factor is queried once.
The output-factor cost is
\begin{equation} \label{eq:runtime_C_x}
    \begin{aligned}
        C_{\mathbf{x}}
        = \mathcal{O}\!\Bigg(
        &Q_{\mathrm{amp},\mathbf{x}}\Bigg[
        C(\mathcal{U}_{\mathbf{H}})
        \Big(
            \alpha_{\mathbf{H}}\Delta t\,T_{\mathbf{x}}
            +\log T_{\mathbf{x}}\,\\
            &\frac{\log(T/\varepsilon_{\tilde{\mathbf{G}}})}{\log\log(T/\varepsilon_{\tilde{\mathbf{G}}})}
        \Big)
        +C(O_{\mathbf{P}_{\mathbf{x}}})+C(O_{\bar{\mathbf{x}}_T})
        \Bigg]
        \Bigg),
    \end{aligned}
\end{equation}
and the input-factor cost is
\begin{equation} \label{eq:runtime_C_b}
    \begin{aligned}
        C_{\mathbf{b}}
        = \mathcal{O}\!\Bigg(
        &Q_{\mathrm{amp},\mathbf{b}}\Bigg[
        C(\mathcal{U}_{\mathbf{H}})
        \Big(
            \alpha_{\mathbf{H}}\Delta t\,T_{\mathbf{b}}
            +\log T_{\mathbf{b}}\,\\
            &\frac{\log(T/\varepsilon_{\tilde{\mathbf{G}}})}{\log\log(T/\varepsilon_{\tilde{\mathbf{G}}})}
        \Big)
        +C(O_{\mathbf{P}_{\mathbf{b}}})+C(O_{\bar{\mathbf{b}}_T})
        \Bigg]
        \Bigg).
    \end{aligned}
\end{equation}
The central propagator $\mathbf{U}^{\tau_{\mathbf{x}}-\tau_{\mathbf{b}}}$ is unitary and is not repeated by spectral amplification, with cost
\begin{equation} \label{eq:runtime_C_bridge}
    C_{\mathrm{bridge}}
    \!=\! \mathcal{O}\!\left(
    C(\mathcal{U}_{\mathbf{H}})\!
    \left[
        \alpha_{\mathbf{H}}\Delta t\,(\tau_{\mathbf{x}}-\tau_{\mathbf{b}})
        \!+\!\frac{\log(T/\varepsilon_{\tilde{\mathbf{G}}})}{\log\log(T/\varepsilon_{\tilde{\mathbf{G}}})}
    \right]
    \right).
\end{equation}

To decompose a Hamiltonian query $\mathcal{U}_{\mathbf{H}}$ into fundamental oracle calls, we collect the topology, material, and per-query gate costs into
\begin{equation} \label{eq:runtime_C_H}
    \begin{aligned}
        C(\mathcal{U}_{\mathbf{H}})
        :={}& \mathcal{O}\!\Bigg(
        \sum_{\mathcal{M}\in\{\mathbf{S}^+,\mathbf{S}^-\}}
        \Bigl(C(O_r^{(\mathcal{M})})+C(O_c^{(\mathcal{M})})\Bigr)\\
        &+C(O_{\mathbf{M}^{-1/2}})+C(O_{\mathbf{K}^{1/2}})+\log(NT)
        \Bigg).
    \end{aligned}
\end{equation}
Because \Cref{th:disjoint_system,th:precond_system} access $\mathbf{H}$ only through a black-box $(\alpha_{\mathbf{H}},a_{\mathbf{H}},\varepsilon_{\mathbf{H}})$-\ac{BE} with $a_{\mathbf{H}}=\mathcal{O}(\log N)$ and normalized error $\varepsilon_{\mathbf{H}}/\alpha_{\mathbf{H}}=\mathcal{O}\big(\varepsilon_{\tilde{\mathbf{G}}}/(TQ_{\tilde{\mathbf{G}}})\big)$, any alternative Hamiltonian encoding substitutes directly into \eqref{eq:runtime_C_x}-\eqref{eq:runtime_C_bridge} by replacing \eqref{eq:runtime_C_H} with its per-query gate cost plus $\log(NT)$.
Composing these bounds yields the end-to-end complexity:
\begin{corollary}[Certified End-to-End Cost, \Cref{s:advantage_results}]
    \label{cor:certified_verification_cost}
    Assume the hypotheses of \Cref{th:precond_system,th:certified_spectral_verification}.
    Let $0 < c_E < 1$, $0<\Delta\leq1-c_E$, and $\delta\in(0,1/3]$ be prescribed tolerance parameters.
    Suppose the selected certificate establishes
    \begin{equation} \label{eq:runtime_certified_threshold}
        E_{\lambda}^{\perp}(\tilde{\mathbf{G}}_0, \tilde{\mathbf{x}}_0)\leq c_E,
        \qquad
        0<\lambda\leq\alpha_{\tilde{\mathbf{G}}}.
    \end{equation}
    Let the candidate $\tilde{\mathbf{G}}$ be promised to satisfy either the accept or reject case of \Cref{pr:qsv_problem}.
    Choose the encoding error as
    \begin{equation} \label{eq:certified_runtime_encoding_precision}
        \varepsilon_{\tilde{\mathbf{G}}} = \Theta\!\left(\min\left\{\delta_{\mathrm{amp}}, \frac{\lambda \Delta}{1 + \log(1/\Delta)}\right\}\right).
    \end{equation}
    Then \Cref{pr:qsv_problem} can be solved with probability at least $1-\delta$ at total computational cost
    \begin{equation} \label{eq:certified_verification_total_cost}
        \begin{aligned}
            \mathcal{O}\!\Big(
            &C_{\mathrm{setup}}+C_{\mathrm{cert}}\\
            &+Q_{\mathrm{AE}}
            \left[
                C(O_{\tilde{\mathbf{x}}_0})
                +Q_{\mathrm{spec}}
                \left(C_{\mathbf{x}}+C_{\mathrm{bridge}}+C_{\mathbf{b}}\right)
            \right]
            \Big).
        \end{aligned}
    \end{equation}
\end{corollary}
Next, we evaluate these costs on a wave-scattering benchmark that exhibits favorable conditions for super-quadratic runtime advantages.

\subsection{Application: The Wave Equation}

We now consider a heterogeneous two-dimensional wave problem motivated by idealized ultrasonic non-destructive testing \cite{chakroun1995time,zhang2007microelectronic}.
An exterior source surrounding the heterogeneous region excites the medium, and four localized receivers observe the response in the interior.
Our goal is to test whether the resulting certificate parameters support favorable end-to-end costs.
Although we cannot prove that this numerical instance is classically hard, it illustrates the kind of real-world problem in which favorable verification scaling may arise.
Establishing genuine real-world advantage will require pairing experimental certificate acquisition and constant-factor resource estimates with adversarial classical algorithm search.

\subsubsection{Acoustic Hamiltonian} \label{s:acoustic_hamiltonian}

We extend the Hamiltonian framework of \Cref{s:ham_form} to the lossless acoustic wave equation \cite{bosch_quantum_2025}.
The spatial dimension $D$ is fixed, with $D=2$ in this application.
The dimensions $M$, $K$, and $N=M+K$ now count scalar pressure samples, directional particle velocity samples, and their combined degrees of freedom, respectively, with $K=DM$.

For time-independent density $\rho>0$ and wave speed $c>0$, identifying $\mathbf{v}$ with pressure and $-\mathbf{f}$ with particle velocity gives
\begin{equation} \label{eq:acoustic_materials}
    \mathbf{M}=\diag\big((\rho c^2)^{-1}\big), \qquad \mathbf{K}=\diag\big(\rho^{-1}\big),
\end{equation}
evaluated on the scalar and staggered directional grids, respectively.
Note that this switch of state component meaning is deliberate: in the acoustic form particle velocity is vector-valued while in the oscillator case the velocity is scalar.
Taking $\mathbf{T}$ to be the discrete gradient and $-\mathbf{T}^{\dagger}$ the divergence gives
\begin{equation} \label{eq:acoustic_second_order}
    \frac{d^2\mathbf{v}(t)}{dt^2} = -\mathbf{M}^{-1}\mathbf{T}^{\dagger}\mathbf{K}\mathbf{T}\mathbf{v}(t),
\end{equation}
which discretizes $\partial_t^2v=\rho c^2\nabla\cdot(\rho^{-1}\nabla v)$.
For uniform grid spacing $\Delta x$, the conserved discrete energy is
\begin{equation} \label{eq:acoustic_energy}
    E(t)=\frac{(\Delta x)^D}{2}\left(\mathbf{v}(t)^{\dagger}\mathbf{M}\mathbf{v}(t)+\mathbf{f}(t)^{\dagger}\mathbf{K}^{-1}\mathbf{f}(t)\right).
\end{equation}
Thus the energy-weighted state and Hermitian Hamiltonian of \Cref{s:ham_form} apply, with the common cell-volume factor absorbed into the state normalization.

We use a periodic staggered Fourier pseudospectral gradient \cite{wise2020pstd}.
For the quantum encoding below, each coordinate direction contains $M^{1/D}\geq2$ grid points, assumed to be a power of two, with signed Fourier indices $q_d=-M^{1/D}/2,\ldots,M^{1/D}/2-1$.
Writing $(\mathbf{T}\mathbf{v})_d$ for the directional block $d=0,\ldots,D-1$, the gradient is
\begin{equation} \label{eq:application_staggered_derivative} 
        (\mathbf{T}\mathbf{v})_d ={}\frac{\pi}{\Delta x}\mathrm{FT}\diag_{\mathbf{q}}\!\left(\mathrm{i}\frac{2q_d}{M^{1/D}}e^{\mathrm{i}\pi q_d/M^{1/D}}\right)\mathrm{FT}^{\dagger}\mathbf{v}.
\end{equation}
Here $\mathrm{FT}^{\dagger}$ is the discrete unitary \ac{FT} mapping grid samples to Fourier coefficients across all $D$ coordinates.
The exponential phase evaluates the derivative half a grid spacing away, and at the Nyquist frequency the derivative multiplier is $-\pi/\Delta x$.
Using the adjoint pair $\mathbf{T}$ and $-\mathbf{T}^{\dagger}$ preserves the energy and Hamiltonian structure above \cite{bosch_quantum_2025}.

\begin{lemma}[Pseudospectral Gradient Norm, \Cref{s:acoustic_apx}] \label{lem:staggered_gradient_norm}
    The periodic staggered Fourier gradient satisfies
    \begin{equation} \label{eq:application_stencil_norm}
        \|\mathbf{T}\| = \frac{\sqrt{D}\,\pi}{\Delta x}.
    \end{equation}
\end{lemma}

Consequently, the material-weighted Hamiltonian satisfies
\begin{equation}
    \|\mathbf{H}\| = \|\mathbf{K}^{1/2}\mathbf{T}\mathbf{M}^{-1/2}\| \leq \frac{\pi}{\Delta x}\sqrt{\frac{Dk_{\max}}{m_{\min}}}.
\end{equation}
We encode the gradient using \acp{FT}, uniform preparation of the direction register, and a binary comparison, while the material factors use the phase oracles of \Cref{def:material_oracles}.
As in the preceding encodings, arbitrary single-qubit rotations count as elementary gates \cite{li2023efficient}.
\begin{lemma}[Pseudospectral Hamiltonian Encoding, \Cref{s:acoustic_apx}] \label{lem:staggered_hamiltonian_encoding}
    For any target error $\varepsilon_{\mathbf{H}}>0$, the Hamiltonian $\mathbf{H}$ admits an $(\alpha_{\mathbf{H}},a_{\mathbf{H}},\varepsilon_{\mathbf{H}})$-\ac{BE} with normalization
    \begin{equation} \label{eq:application_hamiltonian_normalization}
        \alpha_{\mathbf{H}} = \frac{\pi}{\Delta x}\sqrt{\frac{Dk_{\max}}{m_{\min}}}.
    \end{equation}
    For fixed $D$, the encoding requires $a_{\mathbf{H}}=\mathcal{O}(\log N)$ ancillary qubits, $\mathcal{O}(\log^2 N)$ additional elementary gates, and $\mathcal{O}(1)$ queries to each material phase oracle $O_{\mathbf{M}^{-1/2}}$ and $O_{\mathbf{K}^{1/2}}$, implemented to accuracy at most $\varepsilon_{\mathbf{H}}/(2\alpha_{\mathbf{H}})$.
    Controlled versions and inverses have the same asymptotic costs.
\end{lemma}
The Hamiltonian query cost in \eqref{eq:runtime_C_H} therefore becomes
\begin{equation} \label{eq:application_hamiltonian_query_cost}
        C(\mathcal{U}_{\mathbf{H}}) = \mathcal{O}\!\Big(C(O_{\mathbf{M}^{-1/2}})+C(O_{\mathbf{K}^{1/2}}) +\log^2 N + \log T\Big),
\end{equation}
where the material-oracle costs are evaluated at the accuracy $\varepsilon_{\mathbf{H}}/(2\alpha_{\mathbf{H}})$ of \Cref{lem:staggered_hamiltonian_encoding} with $\varepsilon_{\mathbf{H}}/\alpha_{\mathbf{H}}=\mathcal{O}\big(\varepsilon_{\tilde{\mathbf{G}}}/(TQ_{\tilde{\mathbf{G}}})\big)$.

Fourier pseudospectral differentiation is spectrally accurate for smooth periodic fields, whereas discontinuous material interfaces can reduce convergence and introduce Gibbs oscillations.
The continuum interpretation of our verification guarantees assumes that discretization and boundary errors are controlled relative to the verification tolerance and rejection gap in the sense of \Cref{lem:robust_completeness}, with the periodic domain chosen large enough relative to the propagation time and maximum wave speed that wraparound effects remain small over the measured interval.
A detailed discretization analysis is important for instance specification and is left for future work.

\subsubsection{Application Instance \& Cost Simplifications}

We consider refinement on a fixed physical domain of side length $L$ over a fixed propagation interval $t_{\max}$, with uniformly bounded positive density $\rho$ and wave speed $c \le c_{\max}$ such that $c_{\max} t_{\max} / L = \Theta(1)$.
For $M^{1/2}$ grid points per spatial dimension,
\begin{equation}
    \begin{aligned}
        N&=3M=\Theta(M), \qquad \frac{\Delta x}{L}=M^{-1/2},\\
        \frac{c_{\max}\Delta t}{\Delta x}&=\Theta(1), \qquad T=\frac{t_{\max}}{\Delta t}=\Theta(N^{1/2}),
    \end{aligned}
\end{equation}
where $\Delta t$ is the temporal sampling interval.
Since $\Delta x$ and $c_{\max}$ cancel in $\alpha_{\mathbf{H}}\Delta t$, the uniform material bounds and \eqref{eq:application_hamiltonian_normalization} give
\begin{equation}
    \frac{1}{c_{\max}}\sqrt{\frac{k_{\max}}{m_{\min}}}=\Theta(1),
    \qquad
    \alpha_{\mathbf{H}}\Delta t=\Theta(1).
\end{equation}

The input acts at $t=0$ on a two-dimensional exterior shell surrounding the heterogeneous interior across both particle-velocity components, and a constant number of spatial receivers record the response over all $T$ times.
Thus
\begin{equation}
    \begin{aligned}
        \rank(\mathbf{P}_{\mathbf{b}})&=\Theta(N),\\
        \rank(\mathbf{P}_{\mathbf{x}})&=\Theta(N^{1/2}),\\
        T_{\mathbf{b}}&=1,\qquad T_{\mathbf{x}}=\Theta(N^{1/2}),\\
        \tau_{\mathbf{x}}-\tau_{\mathbf{b}}&=\Theta(N^{1/2}).
    \end{aligned}
\end{equation}
We assume analog target excitation with known norm $\|\tilde{\mathbf{b}}_0\|_2^2$ and analog roundtrip acquisition as in \Cref{s:data_cert}.
A possible analog realization of this roundtrip access, together with the required experimental conditions and supporting literature, is outlined in \Cref{app:analog_experimental_access}.
Digital realizations of experimental roundtrip access are well established \cite{fink1992time, chakroun1995time, prada1996decomposition, popoff2010measuring}, but in our example they would require different acquisition geometries to avoid representation bottlenecks.
We idealize excitations as impulsive and receivers as spatially localized, motivated by point-source models and time-reversal experiments \cite{rose1984point,fink1992time}.
Physically, this represents a many-wavelength scaling in which excitation durations and receiver widths track the grid scale as $\tilde{\Theta}(\Delta t)$ and $\tilde{\Theta}(\Delta x)$, for example with a fixed or polylogarithmic number of grid points per minimum wavelength.
Bandwidth, sensor resolution, dissipation, and noise restrict the practical refinement range and require detailed analysis.

We assume succinct candidate-material access, with coefficients evaluable at the required precision using $\operatorname{polylog}(N)$ gates \cite{li2023efficient}, reflecting an information-sparse heterogeneity model whose description size is independent of discretization resolution.
Together with \eqref{eq:application_hamiltonian_query_cost} and the simple acquisition supports, this gives
\begin{equation}
    \begin{aligned}
        C(\mathcal{U}_{\mathbf{H}})&=\operatorname{polylog}(N),\\
        C(O_{\mathbf{P}_{\mathbf{x}}}),\,
        C(O_{\mathbf{P}_{\mathbf{b}}})&=\operatorname{polylog}(N).
    \end{aligned}
\end{equation}
The unknown generating medium is accessed experimentally.
Our numerical study tests refinement behavior up to a fixed grid resolution.
In the asymptotic limit $N\rightarrow \infty$, the candidate and experimental material features must track the discretization $\Delta x$.

The single-time input simplifies the weighting:
\begin{equation}
    \bar{\mathbf{b}}_T=\ket{0},
    \qquad
    \mathbf{R}_{\mathbf{b}}=\mathbf{P}_{\mathbf{b}}.
\end{equation}
Its normalized input factor has unit norm, so no input-side amplification is possible.
Each receiver is accessible at every active output time, so its sum in \eqref{eq:acquisition_mask_bound} equals $\|\bar{\mathbf{x}}_T\|_2^2$, giving $\tilde{c}_{\mathbf{x}}=1$.
Since the output window already has length $\Theta(T)$, output-only amplification cannot reduce the leading cost by more than a constant factor.
We therefore use the unamplified construction, giving
\begin{equation}
    \tilde{\gamma}_{\mathbf{x}}=\tilde{\gamma}_{\mathbf{b}}=1,
    \qquad
    \alpha_{\tilde{\mathbf{G}}}=\|\bar{\mathbf{x}}_T\|_2.
\end{equation}
All subsequent acquisitions use the fixed target-derived weights from $\mathbf{x}_0$ and $\mathbf{b}_0$, without envelope truncation.

Both the measured state and its temporal envelope contain at most $\mathcal{O}(N^{1/2})$ entries.
Sparse state preparation \cite{malvetti2021sparse, gleinig2021efficient} and \ac{FFT}-based envelope extraction \cite{marple1999analytic} therefore have cost $\tilde{\mathcal{O}}(N^{1/2})$, and the exterior input $\mathbf{b}_0$ is never prepared on the \ac{QC} during verification.
Under analog roundtrip access (\Cref{def:roundtrip_acquisition_oracle}) with $\mathbf{R}_{\mathbf{b}}=\mathbf{P}_{\mathbf{b}}$ and analog target excitation, one experimental acquisition has cost $C_{\mathrm{acq}}=\mathcal{O}(\rank(\mathbf{P}_{\mathbf{x}}))=\mathcal{O}(N^{1/2})$ under \Cref{ass:experimental_acquisition_cost}.
The remaining data processing and oracle construction give setup cost $\tilde{\mathcal{O}}(N^{1/2})$, both one-time and candidate-dependent.

For classical \ac{QSP} and \ac{QSVT} phase synthesis, we rescale the target polynomials by a fixed constant factor below one, taking $1-\eta$ with $\eta\le\Delta/32$ for the threshold filter, and restoring unit normalization in \ac{QSP} \ac{HS} via $\mathcal{O}(1)$-step robust oblivious amplitude amplification \cite{gilyen_quantum_2019}, so that their magnitude stays bounded away from one by a constant margin.
Assuming the resulting polynomials satisfy the hypotheses of \cite{ni2025inverse}, complementary-polynomial completion and phase finding then run in time near-linear in the polynomial degree and are absorbed into the stated setup and circuit costs.

\begin{table*}[t]
\centering
\footnotesize
\renewcommand{\arraystretch}{1.15}
\setlength{\tabcolsep}{4pt}
\begin{tabularx}{\textwidth}{
    @{}>{\raggedright\arraybackslash}p{0.25\textwidth}
    >{\raggedright\arraybackslash}p{0.20\textwidth}
    >{\raggedright\arraybackslash}X
    >{\raggedright\arraybackslash}p{0.14\textwidth}@{}
}
\hline\hline
\textbf{Quantity} & \textbf{Scaling} & \textbf{Basis} & \textbf{Status} \\
\hline
$N$, $\Delta x/L$ & $3M$, $M^{-1/2}$ & Fixed two-dimensional physical domain of side length $L$. & By construction \\
$T$, $c_{\max}\Delta t/\Delta x$ & $\Theta(N^{1/2})$, $\Theta(1)$ & Fixed propagation interval $t_{\max}$ with $c_{\max}t_{\max}/L=\Theta(1)$. & By construction \\
$c_{\max}^{-1}\sqrt{k_{\max}/m_{\min}}$ & $\Theta(1)$ & Uniformly bounded positive density and wave speed $c\le c_{\max}$. & Material model \\
$L\|\mathbf{T}\|$ & $\sqrt{D}\,\pi M^{1/2}=\Theta(N^{1/2})$ & Periodic staggered Fourier gradient. & Discretization \\
$\alpha_{\mathbf{H}}\Delta t$ & $\Theta(1)$ & Gradient normalization and material bounds. & Derived \\
$\rank(\mathbf{P}_{\mathbf{b}})$, $\rank(\mathbf{P}_{\mathbf{x}})$ & $\Theta(N)$, $\Theta(N^{1/2})$ & Exterior spatial region at one time; localized receivers over $T$ times. & Geometry \\
$T_{\mathbf{b}}$, $T_{\mathbf{x}}$, $\tau_{\mathbf{x}}-\tau_{\mathbf{b}}$ & $1$, $\Theta(N^{1/2})$, $\Theta(N^{1/2})$ & Impulsive input and fixed physical recording interval. & Geometry \\
$\|\bar{\mathbf{b}}_T\|_2$, $\tilde{\gamma}_{\mathbf{x}}$, $\tilde{\gamma}_{\mathbf{b}}$ & $1$ & Single-time input and unamplified factor encodings. & Exact / chosen \\
$C(\mathcal{U}_{\mathbf{H}})$, $C(O_{\mathbf{P}_{\mathbf{x}}})$, $C(O_{\mathbf{P}_{\mathbf{b}}})$ & $\operatorname{polylog}(N)$ & Spatial \acp{FT}, succinct candidate materials, and geometric marking. & Access model \\
$C(O_{\tilde{\mathbf{x}}_0})$, $C(O_{\bar{\mathbf{x}}_T})$ & $\tilde{\mathcal{O}}(N^{1/2})$ & Sparse measured data and temporal envelope preparation. & Data size \\
$C_{\mathrm{acq}}$ & $\mathcal{O}(N^{1/2})$ & Analog roundtrip and target acquisition cost on $\operatorname{ran}(\mathbf{P}_{\mathbf{x}})$. & Access model \\
$C_{\mathrm{setup}}$ & $\tilde{\mathcal{O}}(N^{1/2})$ & Reusable data processing, candidate-dependent oracle construction, and phase synthesis. & Setup model \\
$c_E$, $\Delta$, $\delta$, $\varepsilon_{\mathrm{opt}}$ & $\Theta(1)$ & Fixed tolerances, rejection gap, and confidence. & Prescribed \\
\hline
$k$ & $\mathcal{O}(\operatorname{polylog}(N))$ & Acquisition depth sufficient for a favorable returned threshold. & Certificate outcome \\
$\|\bar{\mathbf{x}}_T\|_2/\widehat{\lambda}_k$ & $\mathcal{O}(\operatorname{polylog}(N))$ & Measured envelope norm divided by the certified threshold. & Certificate outcome \\
\hline\hline
\end{tabularx}
\caption{
Cost substitutions for the two-dimensional scattering instance.
}
\label{tab:application_scalings}
\end{table*}

We prescribe fixed $0<c_E<1$, $0<\Delta\leq1-c_E$, and $\delta\in(0,1/3]$, independently of refinement.
It remains to return a certified threshold $\widehat{\lambda}_k$ at a selected Lanczos level $k$.
The baseline certificate supplies the positive fallback
\begin{equation} \label{eq:lambda_transfer_bound}
    \lambda_1=\sqrt{c_E}\,
    \frac{\|\tilde{\mathbf{x}}_0\|_2}{\|\tilde{\mathbf{b}}_0\|_2}>0.
\end{equation}
At doubling checkpoints $k=2,4,8,\ldots$, we refine the bracket $[\lambda_1,\alpha_{\tilde{\mathbf{G}}}]$ by geometric bisection to fixed $\mathcal{O}(1)$ relative width, using the evaluated endpoints of \Cref{th:lanczos_cms_certificate} with fixed $0<\varepsilon_{\mathrm{opt}}<c_E/2$.
This returns a certified threshold $\widehat{\lambda}_k\in[\lambda_1,\alpha_{\tilde{\mathbf{G}}}]$ with $\widehat{c}_{E,k}^+(\widehat{\lambda}_k)\leq c_E$, falling back to $\lambda_1$ if no larger cutoff is certified.
We terminate once a fixed $\mathcal{O}(1)$ multiple $\kappa\widehat{\lambda}_k$ ($\kappa>1$) satisfies $\widehat{c}_{E,k}^-(\kappa\widehat{\lambda}_k)>c_E$ or reaches $\alpha_{\tilde{\mathbf{G}}}$, or upon Lanczos breakdown.
Otherwise we extend the transcript to the next checkpoint.
For $k=1$, we use this fallback directly.
Consequently,
\begin{equation} \label{eq:application_returned_threshold}
    \lambda_1\leq\widehat{\lambda}_k\leq\alpha_{\tilde{\mathbf{G}}},
    \qquad
    E_{\widehat{\lambda}_k}^{\perp}(\tilde{\mathbf{G}}_0, \tilde{\mathbf{x}}_0)\leq c_E.
\end{equation}
The number of bisection trials per checkpoint is
\begin{equation}
    q=\mathcal{O}\!\left(
    1+\log\!\left(1+\log\frac{\alpha_{\tilde{\mathbf{G}}}}{\lambda_1}\right)
    \right),
\end{equation}
which is $\mathcal{O}(\log N)$ assuming $\log(\alpha_{\tilde{\mathbf{G}}}/\lambda_1)=\mathcal{O}(\operatorname{poly}(N))$, i.e., that the target transfer is not super-exponentially small or $\mathcal{O}(\log\log N)$ unconditionally if the bracket is floored at $\alpha_{\tilde{\mathbf{G}}}/N$.
This holds for any physically realistic experiment, and we omit it from the statements below for brevity.
Because the checkpoints double geometrically, $\sum_{2^j\leq k}(2^j)^3=\mathcal{O}(k^3)$.
Writing $k$ for the total acquired level, all scalar post-processing therefore costs $\mathcal{O}\big(qk^3\log(2k/\varepsilon_{\mathrm{opt}})\big)$.
Accepted candidates satisfy $E_{\widehat{\lambda}_k}^{\perp}(\tilde{\mathbf{G}}, \tilde{\mathbf{x}}_0) \leq c_E$, while rejected candidates satisfy $E_{\widehat{\lambda}_k/2}^{\perp}(\tilde{\mathbf{G}}, \tilde{\mathbf{x}}_0) \geq c_E+\Delta$.

Substituting these quantities into \eqref{eq:certified_runtime_certificate_cost} and \eqref{eq:certified_verification_total_cost} for $1/\widehat{\lambda}_k=\mathcal{O}(\operatorname{poly}(N))$ gives
\begin{equation} \label{eq:application_simplified_cost}
    \tilde{\mathcal{O}}\!\left(
        \underbrace{k^2N^{1/2}+k^3}_{\text{one-time}}
        +\underbrace{\frac{\|\bar{\mathbf{x}}_T\|_2}{\widehat{\lambda}_k}N^{1/2}}_{\text{per candidate}}
    \right).
\end{equation}
The first term covers acquisition, reusable setup, and all adaptive threshold-search work. 
The second covers candidate-dependent setup, data preparation, and quantum verification.

The remaining experimental quantities are therefore $k$ and $\|\bar{\mathbf{x}}_T\|_2/\widehat{\lambda}_k$.
The squared envelope norm measures the effective number of occupied output time samples, capturing both the wake from the weak Huygens principle in two dimensions \cite{soodak1993wakes} and the scattering coda.
Because the cost depends only on the combined spectral-resolution ratio $\|\bar{\mathbf{x}}_T\|_2/\widehat{\lambda}_k$, favorable scaling need not hold for $\|\bar{\mathbf{x}}_T\|_2$ and $1/\widehat{\lambda}_k$ separately.
\Cref{tab:application_scalings} collects the known substitutions alongside the two certificate outcomes to be tested numerically.

\begin{corollary}[Application Instance Complexity]
    \label{cor:focusing_instance_complexity}
    Consider an instance satisfying the scalings in \Cref{tab:application_scalings}, and the candidate-access and rejection promises of \Cref{th:certified_spectral_verification} at the certified threshold $\widehat{\lambda}_k$.
    Then \ac{QSV} solves \Cref{pr:qsv_problem} with probability at least $1-\delta$ using
    \begin{equation}
        \tilde{\mathcal{O}}(N^{1/2})
    \end{equation}
    classical arithmetic operations and quantum gates, while explicit full-field time stepping uses $\Omega(N^{3/2})$ operations per candidate in the same refinement regime.
\end{corollary}

The classical bound holds for explicit time stepping schemes, which update $\Theta(N)$ spatial degrees of freedom over $\Theta(T)$ time steps \cite{bosch_quantum_2025}.
This gives a total quantum cost near-linear in $M^{1/2}$ against a classical cost at least cubic ($M^{3/2}$) for full-field propagation in two dimensions.
A lower bound for general classical verification and simulation strategies remains open and is likely hard to establish.
We expect this gap to generalize to a quartic separation in three dimensions when the receiver geometry is maintained and only the input volume grows.
We choose the two-dimensional setting so that numerical simulation remains feasible.

\subsubsection{Numerical Experiments} \label{ss:numerical_experiments}

\begin{figure*}[t]
\centering
\includegraphics[width=\textwidth]{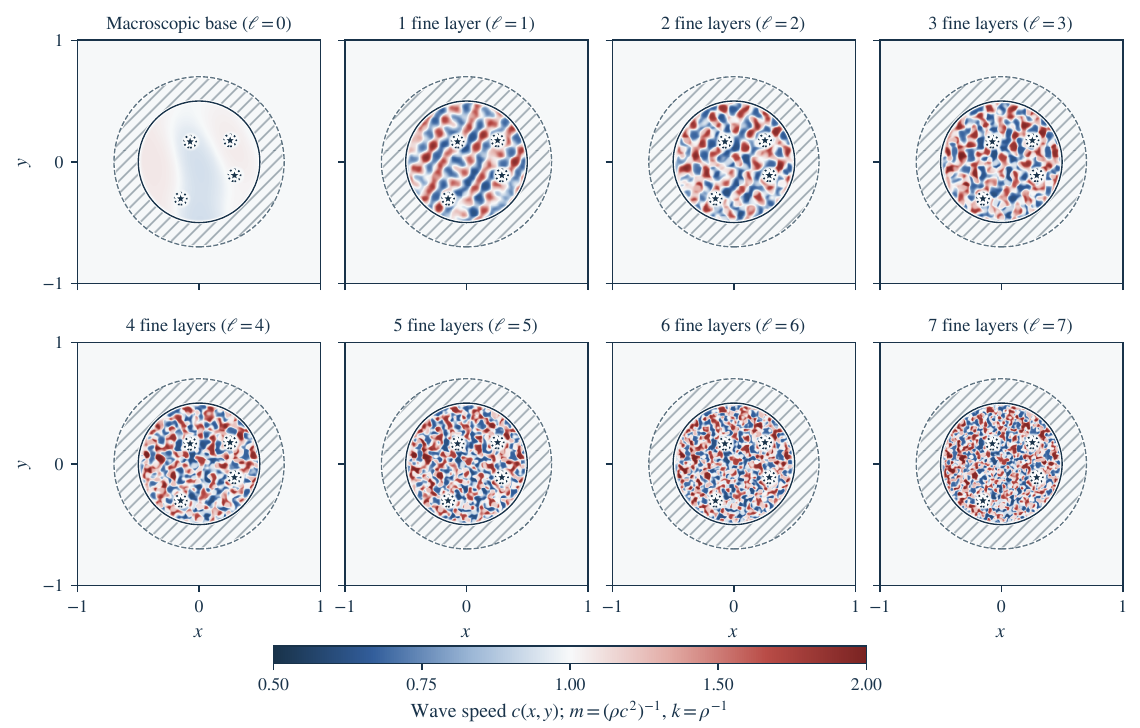}
\caption{
Wave-speed field $c(x, y)$ for model seed zero on the $512 \times 512$ grid, shown from the shared smooth macroscopic base at $\ell = 0$ to the full seven-layer fine microstructure at $\ell = 7$. The wave speed and paired density arise from independent fine-scale realizations of the compressibility $m$ and inverse density $k$. The hatched exterior source shell $\mathbf{P}_{\mathbf{b}}$ on both particle-velocity components, the outer buffer, and the four dotted receiver bubbles are fixed to homogeneous unit-impedance parameters, with smooth transitions across the interior and bubble boundaries. Heterogeneity is therefore confined to the interior disk outside the four receiver bubbles. The stars mark the four interior pressure receivers.
}
\label{fig:numerical_material}
\end{figure*}

We next provide numerical evidence for favorable certification parameters $k$ and $\|\bar{\mathbf{x}}_T\|_2/\widehat{\lambda}_k$ on a heterogeneous wave-scattering benchmark, and test whether \ac{QSV} separates distinct heterogeneous media.
We construct a family of heterogeneous wave-speed and density models in which spatial resolution and material complexity vary independently.
We simulate forward, adjoint, and roundtrip acquisitions by classical first-order wave propagation on periodic two-dimensional lattices of increasing resolution.
On each grid, we record the scalar pressure component at the four fixed interior receivers over $T=M^{1/2}$ uniform time samples.

Both the compressibility $m(\mathbf{r})=(\rho c^2)^{-1}$ and the inverse density $k(\mathbf{r})=\rho^{-1}$ carry independent fine-scale perturbations across ten random model seeds so that multiple scattering does not depend on a single material parameter.
Each field is built progressively over material levels $\ell\in\{0,\ldots,7\}$ by adding smooth zero-mean fine-scale microstructure layers onto a shared smooth macroscopic heterogeneous background at $\ell=0$.
The exact material generator and numerical propagation details are given in \Cref{app:numerical_model}, and an example realization is shown in \Cref{fig:numerical_material}.
This model exhibits strong multiple scattering, no periodicity, smooth variations across multiple fine scales, matched macroscopic homogenization across seeds and levels, heterogeneous wave speeds, and directional asymmetry.
It serves as a proxy for engineered CAD components or heterogeneous materials: a hard scattering problem that retains ballistic propagation while admitting a compact, succinct specification, although the specific choices are subjective and non-unique.

\begin{figure*}[t]
\centering
\includegraphics[width=\textwidth]{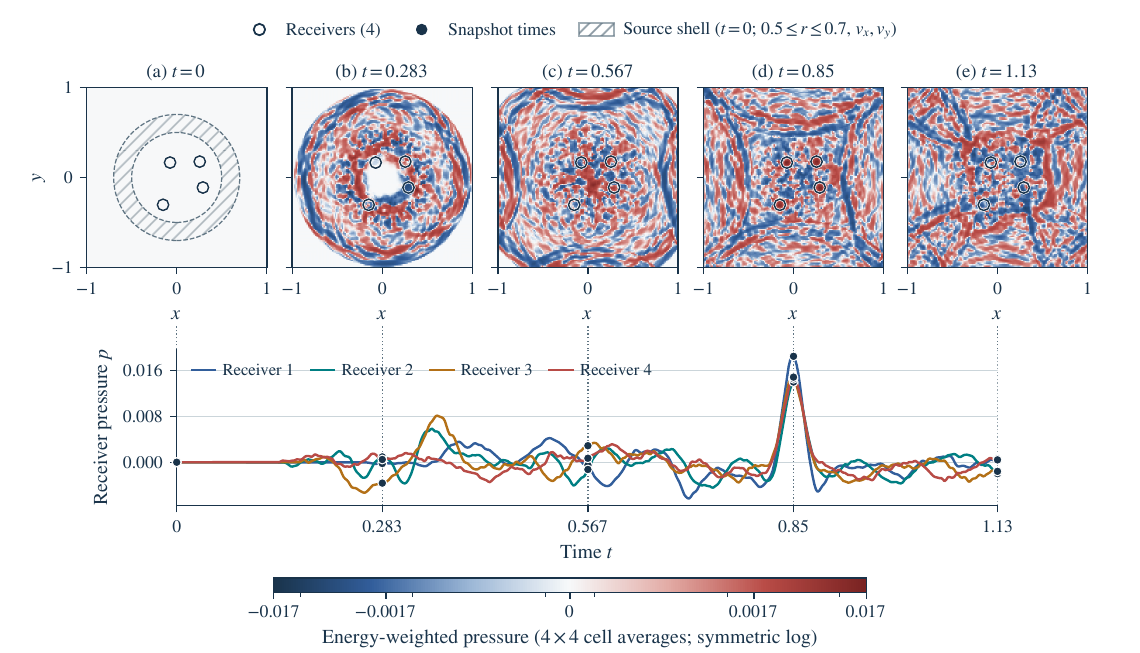}
\caption{
Wave evolution for model seed zero with the full seven-layer material on the $512\times512$ grid.
The medium is excited at $t=0$ by the normalized exterior velocity-shell time-reversed source $\mathbf{b}_0$.
The five upper panels show $4\times4$ cell averages of the energy-weighted pressure on a shared symmetric logarithmic color scale at $t=0$, $0.283$, $0.567$, $0.85$, and $1.13$.
These times match the marked samples on the four receiver pressure traces below.
The incoming wavefield focuses simultaneously onto all four receivers at $t=0.85$ and is followed by a multiply scattered coda.
Outward waves wrap across the periodic boundary in the exterior at later times, while all four receiver traces focus cleanly at $t=0.85$.
}
\label{fig:wave_evolution}
\end{figure*}

The input subspace $\mathbf{P}_{\mathbf{b}}$ consists of all staggered particle-velocity grid points in the bounded exterior shell, accounting for a constant fraction of the total state degrees of freedom.
The exterior region and four homogeneous bubbles around the fixed interior receivers share the same homogeneous unit-impedance parameters, confining heterogeneity to the interior disk outside the four receiver bubbles (\Cref{fig:numerical_material}).
Keeping the source and receiver neighborhoods homogeneous prevents local contrast at the transducers from dominating candidate discrimination, while the homogeneous outer buffer separates the bounded source shell from the periodic boundary without introducing an artificial impedance jump.

For each generating model, we construct the reference source $\mathbf{b}_0$ by time reversal so that the wave focuses coherently through the heterogeneous interior.
We propagate a unit-norm target waveform $\mathbf{e}_*\in\operatorname{ran}(\mathbf{P}_{\mathbf{x}})$ consisting of identical simultaneous Gaussian energy-weighted pressure pulses at all four receivers by the adjoint operator to $t=0$, project onto $\mathbf{P}_{\mathbf{b}}$, and normalize so that $\|\mathbf{b}_0\|_2=1$.
Thus $\mathbf{b}_0=\bar{\mathbf{G}}_0^\dagger\mathbf{e}_*/\|\bar{\mathbf{G}}_0^\dagger\mathbf{e}_*\|_2$.
Consequently, a single roundtrip query $\mathbf{y}_0=\mathcal{O}_{\bar{\mathbf{G}}_0\bar{\mathbf{G}}_0^\dagger}(\mathbf{e}_*)$ returns both the target trace $\mathbf{x}_0=\mathbf{y}_0/\sqrt{\mathbf{e}_*^\dagger\mathbf{y}_0}$ and the exact norm $\|\tilde{\mathbf{b}}_0\|_2=1$ without digitizing $\mathbf{b}_0$.
As shown in \Cref{fig:wave_evolution}, forward propagation focuses the wavefield simultaneously onto all four receivers at the focal time and then produces a multiply scattered coda.
The quiet early interval reflects the propagation delay from the shell to the receivers, while outward waves that wrap across the periodic exterior boundary do not reach any receiver before the focal peak.
This compact domain reflects a classical-simulatability tradeoff for our numerical examples, and enlarging the exterior cheaply eliminates late-time wraparound.
Across the ten realizations at $\ell=7$, both the focal amplitude and the coda energy vary noticeably from seed to seed.

We use time reversal of $\mathbf{e}_*$ only as a convenient way to synthesize a focusing source.
\ac{QSV} does not rely on knowing how $\mathbf{b}_0$ was produced.
If $\mathbf{b}_0\in\operatorname{ran}(\mathbf{P}_{\mathbf{b}})$ is instead provided as a black-box analog exterior source, its volumetric support across $\rank(\mathbf{P}_{\mathbf{b}})=\Theta(N)$ spatial degrees of freedom already imposes an $\Omega(N)$ overhead on any verification strategy that digitizes or prepares $\mathbf{b}_0$, breaking the $\tilde{\mathcal{O}}(N^{1/2})$ scaling.
Even if preparing $\mathbf{b}_0$ were free, the rank mismatch $\rank(\mathbf{P}_{\mathbf{b}})=\Theta(N)\gg\rank(\mathbf{P}_{\mathbf{x}})=\Theta(N^{1/2})$ leaves a $\Theta(N)$-dimensional joint null space $\ker(\bar{\mathbf{G}}_0)\cap\ker(\bar{\mathbf{G}})\cap\operatorname{ran}(\mathbf{P}_{\mathbf{b}})$.
Mixing a component from this null space into $\mathbf{b}_0$ at fixed $\|\mathbf{b}_0\|_2=1$ leaves $\bar{\mathbf{x}}_T$, $\tilde{\mathbf{G}}_0$, $\tilde{\mathbf{G}}$, $\ket{\tilde{\mathbf{x}}_0}$, and the Lanczos quadrature bounds invariant, while arbitrarily diluting the norm transfer, collapsing the baseline bound $\lambda_1$, and defeating fixed-source forward verification as in \Cref{th:source_data_separation}.

For each generating model, we compute the normalized multi-receiver analytic Hilbert envelope $\bar{\mathbf{x}}_T$ of $\mathbf{x}_0=\bar{\mathbf{G}}_0\mathbf{b}_0$, which fixes $\tilde{\mathbf{G}}_0$, $\tilde{\mathbf{x}}_0$, and $\alpha_{\tilde{\mathbf{G}}}=\|\bar{\mathbf{x}}_T\|_2$.
We test the certificate across all ten seeds along two refinement paths: fixing the full material complexity at $\ell=7$ while varying the grid width $M^{1/2}\in\{96,\ldots,512\}$, and fixing the $512\times512$ grid while varying the material level $\ell\in\{0,\ldots,7\}$.
We run Lanczos at checkpoints $k=2,4,8,\ldots$ for $c_E\in\{0.02,0.002\}$ using the geometric-bisection procedure above with the numerical parameters of \Cref{app:numerical_model}.
The larger tolerance is chosen intentionally loose to illustrate decision failure.
The scalar bounds are evaluated from the Lanczos coefficients as in \Cref{th:lanczos_cms_certificate}.
These bounds rigorously enclose the endpoints for the floating-point Lanczos coefficients, but they do not account for propagation or recurrence errors.

\begin{figure*}[t]
\centering
\includegraphics[width=\textwidth]{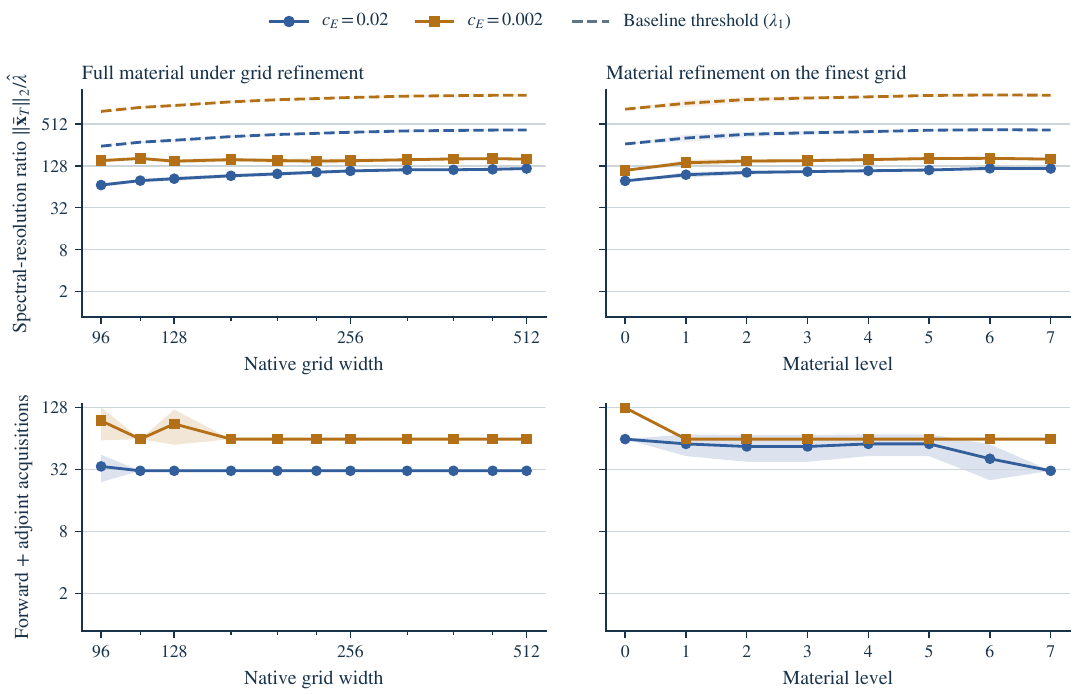}
\caption{
Certification parameters at the two acceptance tolerances $c_E\in\{0.02,0.002\}$ under spatial and material refinement.
The left panels fix the full seven-layer material and vary the native grid width $M^{1/2}\in\{96,\ldots,512\}$.
The right panels fix the $512\times512$ grid and vary the material level $\ell\in\{0,\ldots,7\}$.
Each generating model uses its own native source $\mathbf{b}_0$, target response, and envelope.
The upper panels show the spectral-resolution ratio $\|\bar{\mathbf{x}}_T\|_2/\widehat{\lambda}_k$.
Dashed curves use the baseline threshold $\lambda_1$, and solid curves use the Lanczos threshold.
The lower panels show the total number of forward and adjoint acquisitions.
Before breakdown this count equals $2k-1$ including the target experiment.
In the roundtrip model, this corresponds to $k-1$ Lanczos roundtrips, or $k$ roundtrips when the time-reversed target experiment also uses $\mathcal{O}_{\bar{\mathbf{G}}_0\bar{\mathbf{G}}_0^\dagger}$.
Curves and shaded bands show means and one sample standard deviation over ten seeds.
}
\label{fig:numerical_certificate_scaling}
\end{figure*}

\begin{figure*}[t]
\centering
\includegraphics[width=\textwidth]{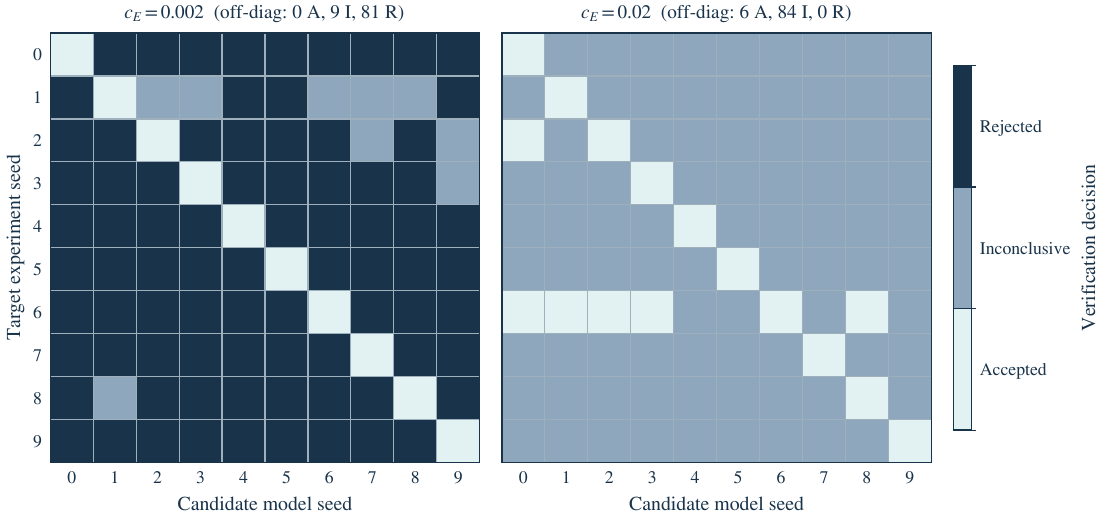}
\caption{
Cross-seed candidate decisions on the $512\times512$ grid at full material complexity $\ell=7$ for $c_E\in\{0.002,0.02\}$ and $\Delta=c_E$.
Rows index the target experiment seed and columns index the candidate model seed.
Each row uses the fixed envelope and certified cutoff $\widehat{\lambda}_k$ of that target seed.
All $10$ diagonal matching pairs are accepted at every tolerance.
The counts across the $90$ off-diagonal mismatched pairs are listed above each panel as A, I, and R.
}
\label{fig:seed_decisions}
\end{figure*}

As shown in \Cref{fig:numerical_certificate_scaling}, the Lanczos certificate yields small spectral-resolution ratios and low acquisition counts across all heterogeneous models on both refinement paths.
Under spatial refinement at $\ell=7$, the spectral-resolution ratio depends only weakly on $N$, while the acquisition counts stay nearly flat or decrease toward the finest grid.
On the finest grid, the mean ratio $\|\bar{\mathbf{x}}_T\|_2/\widehat{\lambda}_k$ is $117.3$ at $c_E=0.02$ and $160.1$ at $c_E=0.002$, about $3.6$ and $8.3$ times smaller than the corresponding mean ratios from the baseline threshold $\lambda_1$.
On this grid, the mean total numbers of forward and adjoint acquisitions are $31.0$ at $c_E=0.02$ and $63.0$ at $c_E=0.002$, corresponding to $15.0$ and $31.0$ Lanczos roundtrips on average, respectively.
Along the material-refinement path, the mean spectral-resolution ratio increases smoothly from $77.9$ at $c_E=0.02$ and $110.4$ at $c_E=0.002$ for the macroscopic base medium at $\ell=0$ to $117.3$ and $160.1$ at $\ell=7$, while the acquisition counts drop from $63.0$ at $\ell=0$ to $31.0$ at $\ell=7$ for $c_E=0.02$ and from $127.0$ at $\ell=0$ to $63.0$ across $\ell=1$-$7$ for $c_E=0.002$.
These results suggest that favorable certification parameters can hold over more than an order of magnitude in $N$ and across both tested tolerances, including the discriminating $c_E=0.002$ regime.

We next test candidate discrimination across all $10\times10$ pairs of generating and candidate seeds at $\ell=7$ on the $512\times512$ grid.
All ten models share the same homogeneous exterior, source shell $\mathbf{P}_{\mathbf{b}}$, receiver bubbles, smooth macroscopic background, and fine-scale material statistics, differing only in their random fine-scale microstructure in the interior disk outside the four receiver bubbles.
We set the rejection gap to $\Delta=c_E$.
A candidate is then accepted when $E_{\widehat{\lambda}_k}^{\perp}(\tilde{\mathbf{G}}, \tilde{\mathbf{x}}_0)\leq c_E$, rejected when $E_{\widehat{\lambda}_k/2}^{\perp}(\tilde{\mathbf{G}}, \tilde{\mathbf{x}}_0)\geq 2c_E$, and inconclusive otherwise.
Note that discrimination does not necessarily improve monotonically as $c_E$ decreases, because lowering the threshold can admit additional weak transfer channels that explain previously unexplained data components.
This reflects the fact that $\mathbf{Q}_\lambda$ is an unweighted orthogonal projector and does not penalize weak singular channels.

\Cref{fig:seed_decisions} shows the resulting verification decisions.
All $10$ matching diagonal pairs are accepted at both tolerances, as required by completeness of the certified cutoff.
Across the $90$ mismatched pairs, $c_E=0.02$ yields $6$ acceptances, $84$ inconclusive outcomes, and $0$ rejections, whereas tightening to $c_E=0.002$ yields $0$ acceptances, $9$ inconclusive outcomes, and $81$ rejections.
Thus $c_E=0.02$ is too loose to trigger rejections here, while $c_E=0.002$ eliminates off-diagonal acceptances and cleanly separates matching from mismatched seeds.
By \Cref{s:problem_reductions}, every off-diagonal rejection soundly falsifies $\bar{\mathbf{G}} = \bar{\mathbf{G}}_0$, while any candidate satisfying the rejection condition of \Cref{pr:physical_verification} at $\varepsilon = 2c_E$ and budget $B \ge 2\|\tilde{\mathbf{x}}_0\|_2/\widehat{\lambda}_k = \frac{2}{\sqrt{c_E}}(\lambda_1/\widehat{\lambda}_k)\|\tilde{\mathbf{b}}_0\|_2$ is guaranteed to be rejected, with this budget threshold dropping below $\|\tilde{\mathbf{b}}_0\|_2$ under sufficient null-space dilution.

We also quantify how material truncations and mismatched seeds perturb the verification problem relative to the full-material reference on the $512\times512$ grid.
Define the projector discrepancy
\begin{equation}
    \gamma(\lambda) = \|(\mathbf{Q}_{0,\lambda}-\mathbf{Q}_{\lambda})\ket{\tilde{\mathbf{x}}_0}\|_2^2,
\end{equation}
where $\mathbf{Q}_{0,\lambda}$ and $\mathbf{Q}_{\lambda}$ are the truncated projectors of the reference and candidate as in \eqref{eq:truncated_projector}.
By the reverse triangle inequality, $\big|\sqrt{E_{\lambda}^{\perp}(\tilde{\mathbf{G}}, \tilde{\mathbf{x}}_0)}-\sqrt{E_{\lambda}^{\perp}(\tilde{\mathbf{G}}_0, \tilde{\mathbf{x}}_0)}\big|\leq\sqrt{\gamma(\lambda)}$.
Since $E_{\widehat{\lambda}_k/2}^{\perp}(\tilde{\mathbf{G}}_0, \tilde{\mathbf{x}}_0)\leq c_E$, this gives sufficient conditions to rule out rejection and to guarantee acceptance:
\begin{align}
    \gamma(\widehat{\lambda}_k/2) &< \left(\sqrt{c_E+\Delta}-\sqrt{c_E}\right)^2, \label{eq:projector_gap_bound}\\
    \gamma(\widehat{\lambda}_k) &\leq \left(\sqrt{c_E}-\sqrt{E_{\widehat{\lambda}_k}^{\perp}(\tilde{\mathbf{G}}_0, \tilde{\mathbf{x}}_0)}\right)^2. \label{eq:projector_acc_bound}
\end{align}
For $\Delta=c_E$, the bound in \eqref{eq:projector_gap_bound} evaluates to $(\sqrt{2}-1)^2c_E\approx 0.172\,c_E$.

\begin{figure*}[t]
\centering
\includegraphics[width=\textwidth]{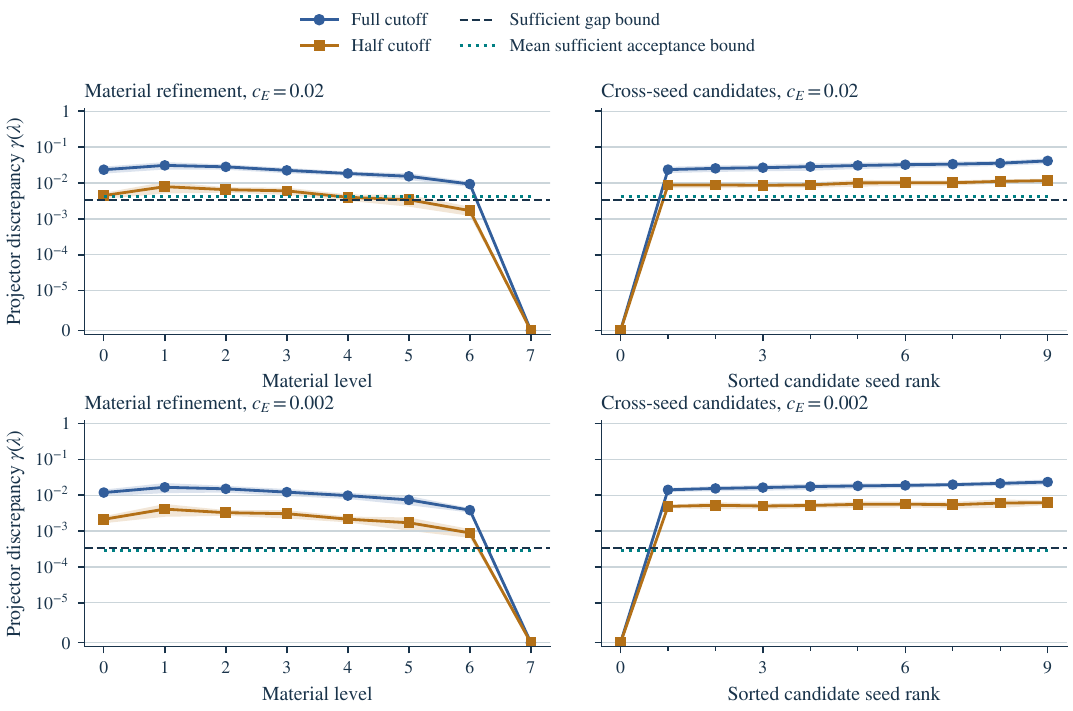}
\caption{
Projector discrepancy $\gamma(\lambda)$ relative to the full-material reference on the $512\times512$ grid for $c_E\in\{0.02,0.002\}$ and $\Delta=c_E$.
The left column varies the candidate material level $\ell\in\{0,\ldots,7\}$ for the same seed.
The right column shows all $10$ candidate seeds at $\ell=7$, sorted for each target seed by $\gamma(\widehat{\lambda}_k)$ so that rank $0$ is the matching seed.
Blue and orange curves correspond to the full and half cutoffs, respectively.
The dashed line shows the sufficient gap bound \eqref{eq:projector_gap_bound}, and the dotted line shows the mean sufficient acceptance bound \eqref{eq:projector_acc_bound}.
Curves and shaded bands show means and one sample standard deviation over ten seeds.
Discrepancies and bounds are computed separately for each seed.
The vertical axis is logarithmic above $10^{-5}$ and linear near zero.
}
\label{fig:projector_gamma}
\end{figure*}

\Cref{fig:projector_gamma} compares same-seed material truncation in the left column against cross-seed mismatches in the right column.
For the same seed, adding fine-scale layers reduces the mean values of both $\gamma(\widehat{\lambda}_k)$ and $\gamma(\widehat{\lambda}_k/2)$ to zero at $\ell=7$.
At both $c_E=0.02$ and $c_E=0.002$, the mean full-cutoff discrepancy remains above the mean acceptance bound through $\ell=6$, while the mean half-cutoff discrepancy remains above the gap bound through $\ell=4$ at $c_E=0.02$ and through $\ell=6$ at $c_E=0.002$, before dropping to zero at $\ell=7$.
For mismatched seeds, at both $c_E=0.02$ and $c_E=0.002$ the mean full-cutoff discrepancy exceeds the mean acceptance bound and the mean half-cutoff discrepancy exceeds the gap bound across all mismatched candidate ranks $1$-$9$.
Distinct scattering interiors therefore separate clearly in the retained spectral output space, even though the wide exterior input space still allows some mismatched candidates to remain within the looser tolerance.

Together with the measured certification parameters, these results support the conditional $\tilde{\mathcal{O}}(N^{1/2})$ end-to-end verification cost for this two-dimensional problem family under the stated access and promise assumptions, offering encouraging evidence that practically relevant advantageous instances exist.
Because $\mathbf{b}_0$ is volumetrically supported, the media are strongly scattering without obvious symmetries, and the physical experiment is black-box, we know of no classical method that achieves the same decision accuracy in fewer than $\Omega(NT)=\Omega(N^{3/2})$ operations, the natural cost of full-field simulation over the discretized space-time volume.

\subsection{BQP-Completeness} \label{ss:BQP}

Following the quantum circuit-to-oscillator reduction of~\cite{babbush2023exponential}, \ac{QSV} can be related to the computational complexity of simulating quantum circuits. The construction of~\cite{babbush2023exponential} maps any polynomial-size quantum circuit $U$ to a sparse network of coupled classical oscillators, such that the circuit's acceptance probability determines the kinetic energy of selected oscillators at a polynomial evolution time. 
A similar construction can be adapted to \ac{QSV} by appropriately selecting the admissible input and observed output subspaces. 
This defines a candidate input-output operator $\bar{\mathbf G}(U)$, which maps initial source velocities to measured receiver velocities at a later time.
Importantly, the oscillator network and its access oracles can be constructed efficiently from the gates composing $U$, without knowing its acceptance probability.
The verification decision is therefore encoded in the dynamics of the network.

More specifically, consider the (promise) BQP-complete problem of deciding whether a quantum circuit $U$ has acceptance probability $p(U)\ge 2/3$ or $p(U)\le 1/3$.
Using a compute-copy-uncompute construction as in~\cite{babbush2023exponential}, the circuit can be encoded into an oscillator network whose responses in two orthogonal receiver modes $\ket{\rm A}$ and $\ket{\rm B}$ are proportional to $p(U)$ and $1-p(U)$, respectively. 
Here, $\ket{\rm A}$ and $\ket{\rm B}$ correspond to antisymmetric velocity states, each associated with a different pair of known oscillators.
For a suitable initial condition $\ket s$, which represents two initially excited oscillators in an antisymmetric velocity state (e.g., one oscillator has initial velocity $+1$ and the other $-1$), the candidate operator satisfies $\bar{\mathbf G}(U)\ket s=a(p(U)\ket{\rm A}+(1-p(U))\ket{\rm B})$, where $a$ is an inverse-polynomial transfer amplitude that can be classically computed in polynomial time (i.e., it can be assumed to be known), and determined by the dynamics of a ``clock''.
The full action of $\bar{\mathbf G}(U)$ is specified by noting that, when acting on the symmetric initial state of the two oscillators that is orthogonal to $\ket s$, the output is a symmetric state orthogonal to $\ket{\rm A}$ and $\ket{\rm B}$. 
The candidate transfer matrix for this example is then effectively of dimension $4 \times 2$ and has low rank. 
Note that, for this example, the weights are trivial, so that $\tilde{\mathbf G}(U)=\bar{\mathbf G}(U)$ and $\tilde{\mathbf x}_0=\mathbf x_0$.

We choose the verification datum as $\mathbf {x}_0=a \ket{\rm A}$, which corresponds to the ideal receiver response associated with an always accepting, hypothetical circuit (or experiment) where $p(U)=1$. 
For this choice, $\tilde {\mathbf G}_0=\bar {\mathbf G}_0$ satisfies $\bar {\mathbf G}_0 \ket s = a \ket{\rm A}$; as before, $\bar {\mathbf G}_0$ maps the orthogonal symmetric state to a state orthogonal to $\ket{\rm A}$ and $\ket{\rm B}$.
We also choose the threshold as $\lambda=|a|/2$. 
The relevant singular value of $\bar {\mathbf G}(U)$, which corresponds to the antisymmetric states, satisfies $\sigma=|a|\sqrt{(p(U))^2 + (1-p(U))^2} > \lambda$.
This follows from noting that $(\bar {\mathbf G}(U))^\dagger \bar {\mathbf G}(U)$ is diagonal, and the entry for the relevant antisymmetric space is $\sigma^2 = \bra s(\bar {\mathbf G}(U))^\dagger \bar {\mathbf G}(U) \ket s$.
Consequently, the spectral verification loss becomes $E^\perp_\lambda(\bar{\mathbf G}(U), \mathbf{x}_0)=E^\perp_{\lambda/2}(\bar{\mathbf G}(U), \mathbf{x}_0)=(1-p(U))^2/(p(U)^2+(1-p(U))^2)$. 
The circuit's acceptance and rejection promises then yield losses at most $E^\perp_\lambda(\bar{\mathbf G}(U), \mathbf{x}_0)\le 1/5$ for $p(U) \ge 2/3$ and at least $E^\perp_{\lambda/2}(\bar{\mathbf G}(U), \mathbf{x}_0)\ge 4/5$ for $p(U) \le 1/3$, satisfying \Cref{pr:qsv_problem} with  $c_E=1/4$ and $\Delta=1/2$. 
In addition, rejecting circuits ($p(U) \le 1/3$) satisfy the rejection condition of \Cref{pr:physical_verification} for every budget $B \ge 1$ with $\varepsilon = 4/5$, whereas bounded-error accepting circuits ($2/3 \le p(U) < 1$) rely on the approximate acceptance condition of \Cref{pr:qsv_problem}.

This gives a route to establishing BQP-completeness of \ac{QSV} for such instances of succinctly specified oscillator networks. 
Specifically, we established that given constants $c_E>0$ and $\Delta>0$, a threshold $\lambda>0$ that is inverse polynomial, and given efficient access to $\bar {\mathbf{G}}$ and ${\mathbf x}_0$,  solving the \ac{QSV} decision problem allows determining whether $p(U) \ge 2/3$ or $p(U) \le 1/3$, and hence the problem is BQP-hard. 
Furthermore, to show it is contained in BQP and thus BQP-complete, we can use the  quantum algorithm we provided for \ac{QSV}.  
The result then provides complexity-theoretic evidence for quantum advantage in general, going beyond comparisons with classical full-field propagation.

Furthermore, while $\bar{\mathbf G}(U)$ in this example is of low rank, its entries depend on the acceptance probability $p(U)$, and hence the circuit $U$, and are not efficiently computable classically in general. 
This precludes constructing classical sample-and-query access to the candidate operator $\bar{\mathbf G}(U)$, and thus forbids the direct use of low-rank linear-algebra dequantization results in the \ac{QSV} problem, such as those in~\cite{chia2022sampling}.

\section{Discussion and Outlook}

We developed the \ac{QSV} framework for assessing classical oscillator models by combining experimental access with quantum algorithms.
\ac{QSV} adapts variable projection to test whether a candidate's sufficiently transmitting input-output modes can account for the experimentally measured response. 
By allowing the source to vary within a prescribed input space, it accommodates uncertainty in the excitation and avoids the high cost of preparing the full source vector as a quantum state. 
The computation targets a verification statistic without reconstructing the full simulated wavefield, providing a useful alternative when forward simulation or detailed source characterization is costly.

A central contribution is to use the experiment itself to assess the cost of verification, i.e., an upper bound on the quantum runtime.
Classical processing of experimental responses can certify a spectral threshold $\lambda$ without reconstructing the generating operator.
Together with temporal weighting and split spectral amplification for model encoding, these certificates turn a conditional quantum query bound into an instance-dependent runtime bound that includes acquisition, classical certification, and quantum verification. 
This is particularly useful when favorable spectral properties are difficult to establish analytically, which is a common obstacle for quantum algorithms in scientific computing. 
Certification can also be reused when screening many candidate hypotheses against the same measured response, with fixed input and output spaces, weights, and certification tolerance.

The theoretical and numerical results identify regimes in which this approach can be beneficial. 
Our oracle separation establishes an advantage over fixed-source verification under the specified quantum access restrictions, while the BQP-completeness result establishes worst-case quantum advantage for succinctly specified oscillator networks assuming $\mathrm{BPP}\ne\mathrm{BQP}$.
For our two-dimensional wave benchmark, the stated access assumptions and favorable certified parameters give a conditional end-to-end cost of $\tilde{\mathcal{O}}(N^{1/2})$, compared with $\Omega(N^{3/2})$ for explicit classical full-field time stepping. 
Our numerical study indicates that favorable certificate parameters can coexist, motivating further investigation of these methods for locally coupled oscillator systems.

Nevertheless, it is important to remark that establishing practical quantum advantage beyond worst-case arguments requires additional evidence. 
Experimental certification bounds quantum cost, but does not establish classical hardness of an individual instance.  
Comparisons must therefore include the strongest classical alternatives granted the same experimental access, alongside circuit-level resource estimates that account for fault-tolerant clock rates and constant factors. 
Coherent focusing or strong ballistic channels may improve the certified threshold while also helping tailored classical algorithms.
Demonstrating useful discrimination at realistic scales and benchmarking the complete workflow are consequently essential steps toward ultimately assessing a practical crossover.
These challenges motivate several directions for future work on model verification in more general experimental settings.

\textbf{From idealized lattices to physical experiments.}
The relation between the discrete verification problem and a physical experiment might require further studies. 
\Cref{lem:robust_completeness} controls perturbations of the discrete weighted transfer operator, but bounds connecting spatial and temporal discretization errors directly to the verification loss are not included. 
Such bounds would help distinguish physical agreement from apparent agreement caused by discretization errors or loose tolerances. 
They are also needed to assess whether favorable scaling survives when resolution and verification tolerances are chosen jointly.
Additionally, our certificates currently assume noiseless acquisition and exact classical arithmetic. 
Extending them to measurement noise, calibration errors, drift, imperfect adjoints, and finite precision requires quantitative bounds on error propagation. 
To this end, repetition could be useful to reduce random noise, but systematic errors would still require a separate treatment. 
Also, the feasibility and cost of analog roundtrip access (\Cref{app:analog_experimental_access}) will depend on the physical platform, and since dissipation and diffusive scattering may attenuate the measured transfer channels, determining when useful certificates persist in realistic media is an important next step.

\textbf{Verification statistics and smooth filters.}
Our choice of a sharp spectral truncation introduces a transition band and can yield non-monotonic discrimination as weaker transfer channels are admitted. 
In contrast, smooth regularized filters, including Tikhonov-type filters, may improve stability and alter the tradeoff between cost and discrimination, although their guarantees and implementation costs require further analysis. 
The fixed-source $L^2$ tests remain competitive when the source is simple and strongly transferred. 
Moreover, spectral compatibility with a measured response need not identify a unique model. 
Choosing acquisition geometries, weighting schemes, and verification statistics jointly could improve discrimination among physically relevant alternatives, providing another research direction.

\textbf{Operational workflows and amortization.}
The experimental workflow should also guide future development. 
Testing composite hypotheses, such as whether any member of a parameterized model family is consistent with the data, could broaden the scope of \ac{QSV} beyond individual candidates. Conversely, repeated comparisons against one fixed blueprint may favor precomputing and reusing its classical response, while a trusted physical reference provides a direct experimental baseline. These alternatives should be evaluated over the full experimental campaign, where acquisition, preprocessing, and repeated verification costs can be amortized differently.

\textbf{Generalized dynamics and runtime certification.}
Finally, extending the framework beyond lossless oscillators could connect it to weakly damped or non-Markovian dynamics~\cite{schade2026quantumsimulationdissipativenonmarkovian} and broader linear dynamics through shadow Hamiltonian simulation~\cite{somma2025shadow}. Each extension requires suitable experimental access and new certification guarantees. More generally, our results motivate a theory of experiment-assisted runtime certification: identifying which parameters governing quantum computational cost can be bounded economically from physical measurements. This would expand the role of experiments from supplying observations to helping determine which (quantum) computations are feasible for modeling the systems that produce them.

\begin{acknowledgments}
    We  thank Marco Bortolotti, Sophia Simon, Nathan Wiebe, Thomas O'Brien, Robin Kothari, Johannes Aichele, and Dirk-Jan van Manen for discussions, and Stephen Jordan for comments on an earlier draft.
    C.B. was supported by the Swiss National Science Foundation (SNSF) through a Postdoc.Mobility fellowship (P500PT 217673/1).
\end{acknowledgments}

\noindent\textbf{AI statement.}
    We disclose the use of AI tools (large language models) for text revision, implementing the code for the numerical study, formalizing and verifying the certificate proofs, and refining other theorems.
    All core conceptual and intellectual contributions are those of the authors, who reviewed and verified all AI-assisted outputs and take full responsibility for the content of the manuscript.

\noindent\textbf{Data availability.}
No external datasets were analyzed in this study. 
The simulation code and data supporting the numerical results are available from the corresponding author upon reasonable request.


%

\clearpage
\onecolumngrid
\appendix

\section{Prerequisites} \label{apx:prerequisites}

The aim of this section is to review background material necessary for our spectral verification algorithm. 
It is largely taken without change from our previous work \cite{schade2026quantumsimulationdissipativenonmarkovian}.

Block encoding is a standard technique used in quantum algorithm design wherein a general matrix is embedded as a subspace of a higher dimensional matrix.  
A \ac{BE} of a matrix $\mathbf{C}\in \mathbb{C}^{N\times N}$ is a unitary matrix $\mathcal{U}_\mathbf{C}$ acting on an enlarged Hilbert space, such that
\begin{equation} \label{eq:block_encoding}
    {\mathcal{U}_\mathbf{C}
    = \begin{bmatrix}
    \mathbf{C}/\alpha_{\mathbf{C}} & \cdot \\
    \cdot & \cdot
    \end{bmatrix},}
\end{equation}
where $\alpha_{\mathbf{C}}$ is a normalization constant satisfying $\|\mathbf{C}/\alpha_{\mathbf{C}}\|\leq1$. 
Here $\|\cdot\|$ denotes the spectral norm. 
Equivalently, this relation can be written in terms of projection onto $\ketbra{0}{0}$, namely
\begin{equation} \label{eq:block_encoding_proj}
    \mathbf{C}/\alpha_{\mathbf{C}} = \bigl(\bra{0}^{\otimes a} \otimes \mathbf{I}_N\bigr)\mathcal{U}_\mathbf{C}\bigl(\ket{0}^{\otimes a} \otimes \mathbf{I}_N\bigr),
\end{equation}
where $\mathbf{I}_N$ is the $N \times N$ identity.
When $\mathcal{U}_\mathbf{C}$ uses $a$ ancillary qubits, we call it an $a$-qubit \ac{BE} of $\mathbf{C}$.

The probability of successfully measuring $\ket{0}^{\otimes a}$ for an input state $\ket{\psi}$ is
\begin{equation}
    \Pr[a=0] = \|\mathbf{C}\ket{\psi}\|^2_2/\alpha_{\mathbf{C}}^2.
\end{equation}
One can employ \ac{AA} techniques \cite{brassard_quantum_2002} to boost this success probability to near unity using $\mathcal{O}(\alpha_{\mathbf{C}}/\|\mathbf{C}\ket{\psi}\|_2)$ queries. 
We define a general \ac{BE} notation:
\begin{definition}[Block encoding; see \cite{gilyen_quantum_2019}]
    Suppose that $\mathbf{C} \in \mathbb{C}^{N \times N}$ is an operator, $\alpha_{\mathbf{C}}, \varepsilon \geq 0$, and $a\in\mathbb{N}$.
    Then we say that the $(a + \lceil\log_2 N\rceil)$-qubit unitary $\mathcal{U}_\mathbf{C}$ is an $(\alpha_{\mathbf{C}},a,\varepsilon)$-\ac{BE} of $\mathbf{C}$, if 
    \begin{equation}
        {\|\mathbf{C} - \alpha_{\mathbf{C}}\bigl(\bra{0}^{\otimes a} \otimes \mathbf{I}_N\bigr)\mathcal{U}_\mathbf{C}\bigl(\ket{0}^{\otimes a} \otimes \mathbf{I}_N\bigr) \| \leq \varepsilon.}
    \end{equation}
\end{definition}

One prominent algorithm that implements block encodings is the \ac{LCU} framework \cite{childs2012hamiltonian}.
The implementation of an operator $\mathbf{C}$ through \ac{LCU} requires a decomposition as a linear combination of unitary matrices
\begin{equation} \label{eq:lcu}
    {\mathbf{C}=\sum_{j=0}^{J-1}\alpha_j \mathcal{U}_j,}
\end{equation}
where $\alpha_j > 0$ are real, positive coefficients and $\mathcal{U}_{j}$ are unitaries. 
We can formalize the \ac{BE} construction as follows:

\begin{lemma}[LCU Block Encoding; see \cite{childs2012hamiltonian}] \label{lem:lcu}
    Let $\mathbf{C}$ be decomposed as in \eqref{eq:lcu} with $L^1$-norm $\alpha_{\mathbf{C}} = \sum_j \alpha_j$. 
    Given a prepare unitary $\operatorname{PREP}$ acting on $a = \lceil \log_2 J \rceil$ ancilla qubits such that
    \begin{equation}
        \operatorname{PREP} \ket{0}^{\otimes a} = \sum_{j=0}^{J-1} \sqrt{\frac{\alpha_j}{\alpha_{\mathbf{C}}}} \ket{j},
    \end{equation}
    and a select unitary $\operatorname{SEL} = \sum_{j=0}^{J-1} \ketbra{j}{j} \otimes \mathcal{U}_j$, 
    the operator 
    \begin{equation}
        {\mathcal{U}_{\mathbf{C}} = (\operatorname{PREP}^\dagger \otimes \mathbf{I}_N) \operatorname{SEL} (\operatorname{PREP} \otimes \mathbf{I}_N),}
    \end{equation}
    is an $(\alpha_{\mathbf{C}}, a, 0)$-\ac{BE} of $\mathbf{C}$.
\end{lemma}

\section{Spectral Bounds} \label{s:spec_bounds}
\subsection{Temporal Integration}

\begin{proof}[Proof of \Cref{lem:spec_norm_original}]
To determine the spectral norm of the $T\times T$ discrete integration operator $\mathbf{L}_T$, we analyze the inverse discrete derivative operator $\mathbf{L}_T^{-1}$.
We consider the matrix product
\begin{equation}
    (\mathbf{L}_T^{-1})^\dagger\mathbf{L}_T^{-1} =
    \begin{bmatrix}
        2 & -1 & 0 & \cdots & 0 \\
        -1 & 2 & -1 & \cdots & 0 \\
        0 & -1 & 2 & \ddots & \vdots \\
        \vdots & \vdots & \ddots & \ddots & -1 \\
        0 & 0 & \cdots & -1 & 1
    \end{bmatrix}.
\end{equation}
This is a perturbed tridiagonal matrix.
It has analytically known eigenvalues $\lambda_k=2-2\cos\big((2k-1)\pi/(2T+1)\big)$ \cite{yueh2005eigenvalues}.
Using the half-angle identity $1-\cos\theta=2\sin^2(\theta/2)$, we obtain $\lambda_k=4\sin^2\big((2k-1)\pi/(4T+2)\big)$.
The singular values of $\mathbf{L}_T$ are the inverse square roots of these eigenvalues,
\begin{equation}
    \alpha_k = \bigg(2\sin\Big(\frac{(2k-1)\pi}{4T+2}\Big)\bigg)^{-1}.
\end{equation}
The largest singular value occurs for $k=1$, giving
\begin{equation}
    \|\mathbf{L}_T\| = \bigg(2\sin\Big(\frac{\pi}{4T+2}\Big)\bigg)^{-1}.
\end{equation}
Using $\sin(x)\leq x$ for $x\geq0$ yields $\|\mathbf{L}_T\|\geq(2T+1)/\pi\geq2T/\pi\approx0.64T$.
\end{proof}

\subsection{Temporally Disjoint Supports}

\begin{proof}[Proof of \Cref{lem:spec_norm_disjoint}]
By \Cref{def:temporally_disjoint}, every active pair satisfies $i\geq j$ for $(i,j)\in\mathcal{T}_{\mathbf{x}}\times\mathcal{T}_{\mathbf{b}}$.
Thus the causal condition in \eqref{eq:LT_unprec} holds on the entire active index set, and $\bra{i}\mathbf{L}_T\ket{j}=1$ throughout.
The integration operator therefore acts as the all-ones matrix:
\begin{equation} \label{eq:all_ones}
    \mathbf{P}_{\mathbf{x}}(\mathbf{L}_T\otimes\mathbf{I}_N)\mathbf{P}_{\mathbf{b}}
    = T\mathbf{P}_{\mathbf{x}}(\ket{+}\!\bra{+}\otimes\mathbf{I}_N)\mathbf{P}_{\mathbf{b}}.
\end{equation}
Since $\ket{+}\!\bra{+}$ is idempotent, submultiplicativity gives
\begin{equation}
    \|\mathbf{P}_{\mathbf{x}}(\mathbf{L}_T\otimes\mathbf{I}_N)\mathbf{P}_{\mathbf{b}}\|
    \leq T\|\mathbf{P}_{\mathbf{x}}(\ket{+}\!\bra{+}\otimes\mathbf{I}_N)\|
    \|(\ket{+}\!\bra{+}\otimes\mathbf{I}_N)\mathbf{P}_{\mathbf{b}}\|.
\end{equation}
Using $\mathbf{P}_{\mathbf{x}}^2=\mathbf{P}_{\mathbf{x}}$ and $\braket{+|i}\!\braket{i|+}=1/T$, the first factor satisfies
\begin{equation}
    \|\mathbf{P}_{\mathbf{x}}(\ket{+}\!\bra{+}\otimes\mathbf{I}_N)\|^2
    = \bigg\|\ket{+}\!\bra{+}\otimes\frac{1}{T}\sum_{i\in\mathcal{T}_{\mathbf{x}}}\mathbf{P}_{\mathbf{x}}^{(i)}\bigg\|
    \leq \frac{|\mathcal{T}_{\mathbf{x}}|}{T},
\end{equation}
where the last inequality applies the triangle inequality to $|\mathcal{T}_{\mathbf{x}}|$ terms of unit spectral norm.
The second factor is bounded by $\sqrt{|\mathcal{T}_{\mathbf{b}}|/T}$ in the same way, proving the first bound.
The second follows from $|\mathcal{T}_{\mathbf{x}}|\leq T_{\mathbf{x}}$ and $|\mathcal{T}_{\mathbf{b}}|\leq T_{\mathbf{b}}$.

Both windows lie inside $\{0,\dots,T-1\}$ and overlap in at most the single time step $\max(\mathcal{T}_{\mathbf{b}})=\min(\mathcal{T}_{\mathbf{x}})$.
Since $\min(\mathcal{T}_{\mathbf{x}})\geq\max(\mathcal{T}_{\mathbf{b}})$,
\begin{equation}
    T_{\mathbf{x}}+T_{\mathbf{b}}
    \leq \max(\mathcal{T}_{\mathbf{x}})-\min(\mathcal{T}_{\mathbf{b}})+2
    \leq T+1.
\end{equation}
The arithmetic-geometric mean inequality therefore gives $\sqrt{T_{\mathbf{x}}T_{\mathbf{b}}}\leq(T_{\mathbf{x}}+T_{\mathbf{b}})/2\leq(T+1)/2\approx0.5T$.
\end{proof}

\subsection{Signal Weighting}

\begin{proof}[Proof of \Cref{lem:spec_norm_precond}]
We use the normalized temporal envelope components $\bar{x}_{T,i}=x_{T,i}/\|\mathbf{x}_T\|_\infty$ and $\bar{b}_{T,j}=b_{T,j}/\|\mathbf{b}_T\|_\infty$.
Let $\tau_0=\min\{\tau\in\{0,\dots,T-1\}\mid\bar{b}_{T,\tau}>0\}$ denote the first input time.
Since $\bar{b}_{T,j}=0$ for $j<\tau_0$ and $\mathbf{L}_T$ is lower triangular, all rows and columns of $\tilde{\mathbf{L}}_T$ indexed by $\tau<\tau_0$ vanish.
Consequently,
\begin{equation}
    \tilde{\mathbf{L}}_T
    = \mathbf{0}_{\tau_0\times\tau_0}\oplus\tilde{\mathbf{L}}_{[\tau_0,T-1]},
    \qquad
    \|\tilde{\mathbf{L}}_T\|=\|\tilde{\mathbf{L}}_{[\tau_0,T-1]}\|.
\end{equation}
On this active subinterval, consider an arbitrary real vector $\mathbf{v}\in\mathbb{R}^{T-\tau_0}$.
The elements of $\mathbf{y}=\tilde{\mathbf{L}}_{[\tau_0,T-1]}\mathbf{v}$ are
\begin{equation}
    y_i=\bar{x}_{T,i}\sum_{j=\tau_0}^{i}\bar{b}_{T,j}v_j,
    \qquad i\in\{\tau_0,\dots,T-1\}.
\end{equation}
The spectral norm is the supremum of $\|\mathbf{y}\|_2/\|\mathbf{v}\|_2$ over nonzero $\mathbf{v}$.
Since $\bar{b}_{T,j}=0$ for $j<\tau_0$, we have $B_\tau=0$ for $\tau<\tau_0$ and $B_\tau=\sum_{j=\tau_0}^{\tau}\bar{b}_{T,j}^2\geq\bar{b}_{T,\tau_0}^2>0$ for every $\tau\in\{\tau_0,\dots,T-1\}$, so
\begin{equation}
    C=\max_{0\leq\tau<T}\sqrt{B_\tau X_\tau}=\max_{\tau\geq\tau_0}\sqrt{B_\tau X_\tau}.
\end{equation}

For the lower bound, fix $\tau\geq\tau_0$ and choose $\mathbf{v}^{(\tau)}$ with $v_j^{(\tau)}=\bar{b}_{T,j}$ for $\tau_0\leq j\leq\tau$ and $v_j^{(\tau)}=0$ for $j>\tau$.
Then
\begin{equation}
    \|\mathbf{v}^{(\tau)}\|_2^2=B_\tau,
    \qquad
    y_i^{(\tau)}=\bar{x}_{T,i}B_\tau \quad\text{for }i\geq\tau.
\end{equation}
Restricting the output squared-norm sum to $i\geq\tau$ gives
\begin{equation}
    \|\mathbf{y}^{(\tau)}\|_2^2
    =\sum_{i=\tau_0}^{T-1}(y_i^{(\tau)})^2
    \geq\sum_{i=\tau}^{T-1}(\bar{x}_{T,i}B_\tau)^2
    =B_\tau^2X_\tau.
\end{equation}
Therefore,
\begin{equation}
    \|\tilde{\mathbf{L}}_T\|^2
    =\sup_{\mathbf{v}\neq\mathbf{0}}\frac{\|\mathbf{y}\|_2^2}{\|\mathbf{v}\|_2^2}
    \geq\frac{\|\mathbf{y}^{(\tau)}\|_2^2}{\|\mathbf{v}^{(\tau)}\|_2^2}
    \geq B_\tau X_\tau.
\end{equation}
Maximizing over $\tau$ proves $\|\tilde{\mathbf{L}}_T\|\geq C$.

For the upper bound, apply Cauchy-Schwarz with the positive weights $B_j^{-1/4}$:
\begin{equation}
    y_i^2
    =\bar{x}_{T,i}^2\left(\sum_{j=\tau_0}^{i}\frac{\bar{b}_{T,j}}{B_j^{1/4}}v_jB_j^{1/4}\right)^2
    \leq\bar{x}_{T,i}^2
    \left(\sum_{j=\tau_0}^{i}\frac{\bar{b}_{T,j}^2}{\sqrt{B_j}}\right)
    \left(\sum_{j=\tau_0}^{i}v_j^2\sqrt{B_j}\right).
\end{equation}
Since $x\mapsto1/\sqrt{x}$ is decreasing and $\bar{b}_{T,j}^2=B_j-B_{j-1}$,
\begin{equation}
    \frac{B_j-B_{j-1}}{\sqrt{B_j}}
    \leq\int_{B_{j-1}}^{B_j}\frac{dx}{\sqrt{x}}
    =2\sqrt{B_j}-2\sqrt{B_{j-1}}.
\end{equation}
Summing from $j=\tau_0$ to $i$, with $B_{\tau_0-1}=0$, yields
\begin{equation}
    \sum_{j=\tau_0}^{i}\frac{\bar{b}_{T,j}^2}{\sqrt{B_j}}
    \leq2\sqrt{B_i},
    \qquad
    y_i^2\leq2\bar{x}_{T,i}^2\sqrt{B_i}\sum_{j=\tau_0}^{i}v_j^2\sqrt{B_j}.
\end{equation}
Summing over $i$ and exchanging the finite summations gives
\begin{equation}
    \|\mathbf{y}\|_2^2
    \leq2\sum_{i=\tau_0}^{T-1}\bar{x}_{T,i}^2\sqrt{B_i}
    \sum_{j=\tau_0}^{i}v_j^2\sqrt{B_j}
    =2\sum_{j=\tau_0}^{T-1}v_j^2\sqrt{B_j}
    \sum_{i=j}^{T-1}\bar{x}_{T,i}^2\sqrt{B_i}.
\end{equation}
The definition of $C$ gives $\sqrt{B_i}\leq C/\sqrt{X_i}$ whenever $X_i>0$; terms with $X_i=0$ vanish because then $\bar{x}_{T,i}=0$, so
\begin{equation}
    \sum_{i=j}^{T-1}\bar{x}_{T,i}^2\sqrt{B_i}
    \leq C\sum_{\substack{i=j\\X_i>0}}^{T-1}\frac{\bar{x}_{T,i}^2}{\sqrt{X_i}}.
\end{equation}
Using $\bar{x}_{T,i}^2=X_i-X_{i+1}$, with $X_T=0$, and the same integral bound,
\begin{equation}
    \sum_{\substack{i=j\\X_i>0}}^{T-1}\frac{X_i-X_{i+1}}{\sqrt{X_i}}
    \leq\sum_{\substack{i=j\\X_i>0}}^{T-1}\int_{X_{i+1}}^{X_i}\frac{dx}{\sqrt{x}}
    =2\sqrt{X_j}.
\end{equation}
Since $X_j\leq C^2/B_j$, the inner sum is at most $2C\sqrt{X_j}\leq2C^2/\sqrt{B_j}$.
Substituting this into the output squared-norm bound gives
\begin{equation}
    \|\mathbf{y}\|_2^2
    \leq2\sum_{j=\tau_0}^{T-1}v_j^2\sqrt{B_j}\frac{2C^2}{\sqrt{B_j}}
    =4C^2\sum_{j=\tau_0}^{T-1}v_j^2
    =4C^2\|\mathbf{v}\|_2^2.
\end{equation}
Dividing by $\|\mathbf{v}\|_2^2$ proves $\|\tilde{\mathbf{L}}_T\|\leq2C$.
Together, the two bounds give the discrete Hardy-type inequalities \cite{opic1990hardy}
\begin{equation}
    C\leq\|\tilde{\mathbf{L}}_T\|\leq2C.
\end{equation}
\end{proof}

\subsection{Input and Output Factor Norms}

\begin{proof}[Proof of \Cref{lem:acquisition_mask_bound}]
Since $\tilde{\mathbf{O}}(\tau)=\tilde{\mathbf{O}}(0)\mathbf{U}^{-\tau}$, it suffices to consider $\tau=0$.
Let $\boldsymbol{\psi}(t)=\mathbf{U}(t)\boldsymbol{\psi}(0)$ with $\|\boldsymbol{\psi}(0)\|_2=1$.
Conservation of $\sum_s|\psi_s(t)|^2=1$ implies that the derivatives of the squared components sum to zero.
Using the Schrödinger equation and Cauchy-Schwarz, we obtain
\begin{equation}
\begin{aligned}
    \sum_s\max\left\{0,\frac{d}{dt}|\psi_s(t)|^2\right\}
    &=\frac{1}{2}\sum_s\left|\frac{d}{dt}|\psi_s(t)|^2\right|\\
    &\leq\sum_s|\psi_s(t)|\,|(\mathbf{H}\boldsymbol{\psi}(t))_s|\\
    &\leq\|\boldsymbol{\psi}(t)\|_2
          \|\mathbf{H}\boldsymbol{\psi}(t)\|_2
    \leq\alpha_{\mathbf{H}}.
\end{aligned}
\end{equation}
For each $s$, integrate from the first active time to a sample at which $|\psi_s(i\Delta t)|^2$ is maximal.
Bounding the derivative by its positive part and extending the integral to the last active time gives
\begin{equation}
\begin{aligned}
    \sum_s\max_{i\in\mathcal{T}}|\psi_s(i\Delta t)|^2
    &\leq \sum_s|\psi_s(\min(\mathcal{T})\Delta t)|^2
    +\int_{\min(\mathcal{T})\Delta t}^{\max(\mathcal{T})\Delta t}
      \sum_s\max\left\{0,\frac{d}{dt}|\psi_s(t)|^2\right\}\,dt\\
    &\leq 1+\alpha_{\mathbf{H}}(T_{\mathcal{T}}-1)\Delta t.
\end{aligned}
\end{equation}
By temporal orthogonality and diagonality of the spatial projectors,
\begin{equation}
\begin{aligned}
    \|\tilde{\mathbf{O}}(0)\boldsymbol{\psi}(0)\|_2^2
    &=\frac{1}{\|\mathbf{w}\|_2^2}
      \sum_s\sum_{i\in\mathcal{T}}
      w_i^2(\mathbf{P}^{(i)})_{ss}|\psi_s(i\Delta t)|^2\\
    &\leq
      \frac{\max_s\sum_{i\in\mathcal{T}}w_i^2(\mathbf{P}^{(i)})_{ss}}
           {\|\mathbf{w}\|_2^2}
      \sum_s\max_{i\in\mathcal{T}}|\psi_s(i\Delta t)|^2.
\end{aligned}
\end{equation}
The first line is also bounded by one since each $\mathbf{P}^{(i)}$ is a projector and $\|\boldsymbol{\psi}(i\Delta t)\|_2=1$.
Taking the supremum over normalized initial states proves \eqref{eq:acquisition_mask_bound}.

If the spatial supports are pairwise disjoint, each spatial index is accessible at most once.
Some index is accessible at a time of maximum envelope weight, so the maximum in \eqref{eq:acquisition_mask_bound} is exactly $\|\mathbf{w}\|_\infty^2$.
The uniform case follows by taking $\mathbf{w}=\mathds{1}_{\mathcal{T}}$.
\end{proof}

\section{Block Encodings} \label{s:block_enc}
\subsection{Causal Integration and Effective Systems}

\begin{proof}[Proof of \Cref{lem:integrator_encoding}]
We introduce one ancillary qubit to extend the temporal space from $T$ to $2T$ and define the unitary cyclic shift
\begin{equation}
    \mathbf{S}=\sum_{i=0}^{2T-1}\ket{i+1\pmod{2T}}\!\bra{i}.
\end{equation}
The maximum required shift is $T-1$, so cyclic wraparound is avoided, and projection onto the ancillary $\ket{0}$ state gives
\begin{equation}
    \mathbf{L}_T
    =(\bra{0}\otimes\mathbf{I}_T)
    \left(\sum_{k=0}^{T-1}\mathbf{S}^k\right)
    (\ket{0}\otimes\mathbf{I}_T).
\end{equation}
Writing $k=\sum_{m=0}^{n-1}b_m2^m$, with $b_m\in\{0,1\}$ and $n=\log_2T$, the extended sum factorizes as
\begin{equation}
    \sum_{k=0}^{T-1}\mathbf{S}^k
    =\sum_{b_0=0}^{1}\cdots\sum_{b_{n-1}=0}^{1}
    \prod_{m=0}^{n-1}(\mathbf{S}^{2^m})^{b_m}
    =\prod_{m=0}^{n-1}(\mathbf{I}_{2T}+\mathbf{S}^{2^m}).
\end{equation}
The uniform superposition is invariant under both the cyclic shifts and the identity.
Consequently, each binomial factor $\mathbf{F}_m=\mathbf{I}_{2T}+\mathbf{S}^{2^m}$ has norm
\begin{equation}
    \|\mathbf{F}_m\|=\|\mathbf{I}_{2T}\|+\|\mathbf{S}^{2^m}\|=2.
\end{equation}
Each factor therefore admits an exact \ac{BE} with normalization $\alpha_m=2$, using a one-ancilla \ac{LCU} that places a controlled shift $\mathrm{C}_m\text{-}\mathbf{S}^{2^m}$ between Hadamard gates.
Composing these encodings on distinct ancillas gives
\begin{equation}
    \alpha_{\mathbf{L}}=\prod_{m=0}^{n-1}\alpha_m=2^n=T.
\end{equation}
The operations on distinct \ac{LCU} ancillas commute, so the circuit consists of initial and final Hadamard layers surrounding
\begin{equation}
    \mathbf{U}_{\mathrm{core}}
    =\prod_{m=0}^{n-1}\mathrm{C}_m\text{-}\mathbf{S}^{2^m}.
\end{equation}
On $\ket{b}=\ket{b_{n-1}\dots b_0}$, this shifts the target by $\sum_m b_m2^m=b$.
Its full action is therefore the in-place addition $\ket{b}\ket{t}\mapsto\ket{b}\ket{t+b\pmod{2T}}$.
This asymmetric $(n+1)$-bit addition maps to the symmetric $n$-bit adder of \cite{takahashi_quantum_2009} by identifying the highest bit of $\ket{t}$ as the carry-out qubit.
It uses no additional ancillas and $\mathcal{O}(n)$ elementary gates.
The resulting exact encoding has $\alpha_{\mathbf{L}}=T$, $a_{\mathbf{L}}=n+1=\log_2T+1$, and gate complexity $\mathcal{O}(\log T)$.
\end{proof}

\begin{proof}[Proof of \Cref{lem:effective_encoding}]
Allocate error $\varepsilon_{\mathbf{U}_T}=\varepsilon_{\bar{\mathbf{G}}}/(4T)$ to each of the two propagator encodings.
All other constituent encodings are exact.
The factor $T$ compensates for the normalization of $\mathcal{U}_{\mathbf{L}}$, as verified below.

For $\mathbf{P}\in\{\mathbf{P}_{\mathbf{x}},\mathbf{P}_{\mathbf{b}}\}$, the marking-oracle identity of \Cref{def:marking_oracles} gives
\begin{equation}
    \mathbf{P}=\frac{1}{2}\mathbf{I}-\frac{1}{2}O_{\mathbf{P}}.
\end{equation}
The coefficients have absolute sum one.
The standard one-ancilla \ac{LCU} construction \cite{gilyen_quantum_2019} therefore gives an exact $(1,1,0)$-\ac{BE}, using one controlled query to $O_{\mathbf{P}}$ and $\mathcal{O}(1)$ additional gates.

To implement $\mathbf{U}_T=\bigoplus_{t=0}^{T-1}\mathbf{U}^t$, use a temporal register of $n_T=\lceil\log_2T\rceil$ qubits.
The binary expansion $t=\sum_{k=0}^{n_T-1}t_k2^k$ gives
\begin{equation}
    \mathbf{U}^t=\prod_{k=0}^{n_T-1}\mathbf{U}(2^k\Delta t)^{t_k},
    \qquad
    \mathbf{U}_T=\prod_{k=0}^{n_T-1}\Lambda_k\big(\mathbf{U}(2^k\Delta t)\big),
\end{equation}
where $\Lambda_k$ controls the operation on temporal qubit $k$.
Each controlled evolution uses \Cref{lem:undamped_evolution} for time $\tau_k=2^k\Delta t$, with controlled versions of its gates.

Reusing the $a_{\mathbf{U}}=\mathcal{O}(\log N)$ simulation ancillas across all steps requires accounting for leakage.
Let $\Pi$ project onto their all-zero state, let $\bar{\Pi}=\mathbf{I}-\Pi$, and write the unitary for step $k$ as blocks
\begin{equation}
    A_k=\Pi W_k\Pi,\qquad B_k=\Pi W_k\bar{\Pi},\qquad C_k=\bar{\Pi}W_k\Pi,
\end{equation}
with $\|A_k-V_k\|\leq\varepsilon$ for the ideal block $V_k=\Lambda_k(\mathbf{U}(2^k\Delta t))\Pi$.
Unitarity gives $A_k^\dagger A_k+C_k^\dagger C_k=\Pi$ and $A_kA_k^\dagger+B_kB_k^\dagger=\Pi$.
Since $V_k$ is unitary on $\operatorname{ran}\Pi$,
\begin{equation}
    \Pi-A_k^\dagger A_k=(V_k-A_k)^\dagger V_k+A_k^\dagger(V_k-A_k),
\end{equation}
and likewise for $\Pi-A_kA_k^\dagger$.
Hence, for $\varepsilon\leq1$,
\begin{equation}
    \|B_k\|,\|C_k\|\leq\sqrt{2\varepsilon+\varepsilon^2}\leq\sqrt{3\varepsilon}.
\end{equation}
Expand $\Pi W_{n_T-1}\cdots W_0\Pi$ over the intermediate subspaces.
The path with no excursion contributes $A_{n_T-1}\cdots A_0$, within $n_T\varepsilon$ of the ideal product because all factors are contractions.
Every other path must leave $\operatorname{ran}\Pi$ through a $C_k$ and return through a $B_k$.
A path with $m$ excursions is therefore suppressed by $(3\varepsilon)^m$, and there are at most $\binom{n_T}{2m}$ such paths.
Thus
\begin{equation}
    \sum_{m\geq1}\binom{n_T}{2m}(3\varepsilon)^m
    \leq\cosh\big(n_T\sqrt{3\varepsilon}\big)-1
    \leq2n_T^2\varepsilon
\end{equation}
whenever $n_T\sqrt{3\varepsilon}\leq1$.
The total algorithmic error is at most $3n_T^2\varepsilon$.
Choosing
\begin{equation} \label{eq:per_step_error}
    \varepsilon=\frac{\varepsilon_{\mathbf{U}_T}}{6n_T^2}
\end{equation}
bounds this error by $\varepsilon_{\mathbf{U}_T}/2$ and ensures $n_T\sqrt{3\varepsilon}\leq1/\sqrt{2}$.

Summing the simulation query costs gives
\begin{equation}
\begin{aligned}
    Q_{\mathbf{U}_T}
    &=\sum_{k=0}^{n_T-1}\mathcal{O}\left(\alpha_{\mathbf{H}}2^k\Delta t+
    \frac{\log(1/\varepsilon)}{\log\log(1/\varepsilon)}\right)\\
    &=\mathcal{O}\left(\alpha_{\mathbf{H}}t_{\max}+
    \log T\frac{\log(T/\varepsilon_{\bar{\mathbf{G}}})}{\log\log(T/\varepsilon_{\bar{\mathbf{G}}})}\right),
\end{aligned}
\end{equation}
where $t_{\max}=T\Delta t$ and $1/\varepsilon\leq(T/\varepsilon_{\bar{\mathbf{G}}})^{\mathcal{O}(1)}$.
Under this relation, $\log(x)/\log\log(x)$ changes only by a constant factor.

Compose the encodings using the multiplication rule \cite{gilyen_quantum_2019}:
\begin{equation}
    \bar{\mathbf{G}}
    =\mathbf{P}_{\mathbf{x}}\mathbf{U}_T(\mathbf{L}_T\otimes\mathbf{I}_N)
    \mathbf{U}_T^\dagger\mathbf{P}_{\mathbf{b}}.
\end{equation}
Their normalizations multiply to
\begin{equation}
    \alpha_{\bar{\mathbf{G}}}
    =\alpha_{\mathbf{P}_{\mathbf{x}}}\alpha_{\mathbf{U}_T}\alpha_{\mathbf{L}}
    \alpha_{\mathbf{U}_T^\dagger}\alpha_{\mathbf{P}_{\mathbf{b}}}
    =1\cdot1\cdot T\cdot1\cdot1=T.
\end{equation}
Ancilla reuse gives $a_{\mathbf{U}_T}=\mathcal{O}(\log N)$, so
\begin{equation}
\begin{aligned}
    a_{\bar{\mathbf{G}}}
    &=a_{\mathbf{P}_{\mathbf{x}}}+a_{\mathbf{U}_T}+a_{\mathbf{L}}
      +a_{\mathbf{U}_T^\dagger}+a_{\mathbf{P}_{\mathbf{b}}}\\
    &=1+a_{\mathbf{U}_T}+a_{\mathbf{L}}+a_{\mathbf{U}_T}+1
    =\mathcal{O}(\log(NT)).
\end{aligned}
\end{equation}
Only the two propagator encodings contribute error.
Each error is multiplied by the normalization $T$ of the integration encoding, so the composite error is at most $2T\varepsilon_{\mathbf{U}_T}<\varepsilon_{\bar{\mathbf{G}}}$.

The algorithmic half of the propagator-error budget is supplied by \eqref{eq:per_step_error}, using exact phase oracles.
An $\varepsilon'$-approximate phase oracle perturbs the circuit unitary by at most $\varepsilon'$ per query.
The $\mathcal{O}(Q_{\mathbf{U}_T})$ queries therefore perturb the complete circuit, and hence its encoded block, by $\mathcal{O}(Q_{\mathbf{U}_T}\varepsilon')$.
Bounding this by $\varepsilon_{\mathbf{U}_T}/2$ gives the required oracle accuracy
\begin{equation}
    \varepsilon'=\mathcal{O}\left(\frac{\varepsilon_{\bar{\mathbf{G}}}}{TQ_{\mathbf{U}_T}}\right).
\end{equation}
The index oracles are exact.
The projector encodings contribute $\mathcal{O}(1)$ additional gates, the integration encoding contributes $\mathcal{O}(\log T)$ gates, and the two propagator encodings contribute $\mathcal{O}(Q_{\mathbf{U}_T}\log N)$ additional gates.
Their sum gives the stated gate complexity.
\end{proof}

\subsection{Individual Input and Output Factors}

We first encode the individual factors in \eqref{eq:factors_form}, which are used in the disjoint system encoding.

\begin{lemma}[Factorization Encoding] \label{lem:factor_encoding}
Let $\bar{\mathbf{O}}(\tau)\in\{\bar{\mathbf{O}}_{\mathbf{x}}(\tau_{\mathbf{x}}),\bar{\mathbf{O}}_{\mathbf{b}}(\tau_{\mathbf{b}})\}$, with corresponding projector $\mathbf{P}\in\{\mathbf{P}_{\mathbf{x}},\mathbf{P}_{\mathbf{b}}\}$, active support $\mathcal{T}\in\{\mathcal{T}_{\mathbf{x}},\mathcal{T}_{\mathbf{b}}\}$ of known cardinality, and window duration $T_{\mathcal{T}}$.
Assume $T_{\mathcal{T}}$ is a power of two and $\min(\mathcal{T})$ is an integer multiple of $T_{\mathcal{T}}$.
Let $c$ be a known bound $\|\bar{\mathbf{O}}(\tau)\|\leq c\leq1$, let $\delta_{\mathrm{amp}}\in(0,1/2)$, and define
\begin{equation}
    \gamma=\max\left\{1,\frac{1-2\delta_{\mathrm{amp}}}{c}\right\}\in[1,\sqrt{|\mathcal{T}|}\,].
\end{equation}
For any $\varepsilon_{\bar{\mathbf{O}}(\tau)}\in(0,2\delta_{\mathrm{amp}}/\gamma)$, the factor admits an $(\alpha_{\bar{\mathbf{O}}(\tau)},a_{\bar{\mathbf{O}}(\tau)},\varepsilon_{\bar{\mathbf{O}}(\tau)})$-\ac{BE} $\mathcal{U}_{\bar{\mathbf{O}}(\tau)}$ with
\begin{equation}
    \alpha_{\bar{\mathbf{O}}(\tau)}=\gamma^{-1}.
\end{equation}
It uses $\mathcal{O}\big(\gamma\log(1/\varepsilon_{\bar{\mathbf{O}}(\tau)})/\delta_{\mathrm{amp}}\big)$ queries each to $O_{\mathbf{P}}$ and $O_{\mathcal{T}}$, and $\mathcal{O}(Q_{\bar{\mathbf{O}}(\tau)})$ queries to $O_r^{(\mathcal{M})},O_c^{(\mathcal{M})},O_{\mathbf{M}^{-1/2}},O_{\mathbf{K}^{1/2}}$, where $O_{\mathcal{T}},O_{\mathbf{M}^{-1/2}},O_{\mathbf{K}^{1/2}}$ are $\mathcal{O}\big(\varepsilon_{\bar{\mathbf{O}}(\tau)}/(1+Q_{\bar{\mathbf{O}}(\tau)})\big)$-approximate and
\begin{equation}
    Q_{\bar{\mathbf{O}}(\tau)}
    =\mathcal{O}\left(
    \frac{\gamma}{\delta_{\mathrm{amp}}}\log\frac{1}{\varepsilon_{\bar{\mathbf{O}}(\tau)}}
    \left[\alpha_{\mathbf{H}}T_{\mathcal{T}}\Delta t+
    \log T_{\mathcal{T}}
    \frac{\log(T_{\mathcal{T}}/\varepsilon_{\bar{\mathbf{O}}(\tau)})}
    {\log\log(T_{\mathcal{T}}/\varepsilon_{\bar{\mathbf{O}}(\tau)})}\right]\right),
\end{equation}
with
\begin{equation}
    \alpha_{\mathbf{H}}=(\sqrt{d_{\operatorname{in}}}+\sqrt{d_{\operatorname{out}}})
    \sqrt{\frac{k_{\max}}{m_{\min}}}.
\end{equation}
The encoding uses $a_{\bar{\mathbf{O}}(\tau)}=\mathcal{O}(\log(NT))$ ancillas and $\mathcal{O}\big((1+Q_{\bar{\mathbf{O}}(\tau)})\log(NT)\big)$ additional gates.
\end{lemma}

\begin{proof}
We first analyze the construction with exact preparation and phase oracles.
Their approximation errors are included at the end.

Since $\bar{\mathbf{O}}(\tau)$ maps $\mathbb{C}^N$ to $\mathbb{C}^{NT}$, we encode its square padding
\begin{equation} \label{eq:factor_padded}
    \bar{\mathbf{O}}(\tau)(\bra{0}\otimes\mathbf{I}_N)
    =\frac{1}{\sqrt{|\mathcal{T}|}}\sum_{i\in\mathcal{T}}
    \ket{i}\!\bra{0}\otimes\mathbf{P}^{(i)}\mathbf{U}^{i-\tau}.
\end{equation}
The padding preserves the singular values and spectral norm because $\ket{0}\otimes\mathbf{I}_N$ is an isometry.
Use a temporal register of $n_T$ qubits and a spatial register of $n_N$ qubits, with $T=2^{n_T}$ and $N=2^{n_N}$.
For $s\in\frac{1}{2}\mathbb{Z}$, powers mean $\mathbf{U}^s=e^{-\mathrm{i}\mathbf{H}s\Delta t}$; the centered frame $\tau$ is half-integer for even $T_{\mathcal{T}}$.

First fix the temporal input index to $\ket{0}$.
The diagonal projector admits the two-term \ac{LCU}
\begin{equation} \label{eq:input_lcu}
    \ketbra{0}{0}\otimes\mathbf{I}_N
    =\frac{1}{2}\left(\mathbf{I}-
    \left(\mathbf{I}-2\ketbra{0}{0}\otimes\mathbf{I}_N\right)\right).
\end{equation}
The reflection is a multi-controlled phase on the temporal register, requiring no oracle query and $\mathcal{O}(\log T)$ gates.
The one-ancilla \ac{LCU} gives an exact $(1,1,0)$-\ac{BE} \cite{gilyen_quantum_2019}.

Next apply the state preparation oracle of \Cref{def:state_preparation_oracle}:
\begin{equation} \label{eq:factor_prep}
    O_{\mathcal{T}}\ket{0}_{n_T}
    =\frac{1}{\sqrt{|\mathcal{T}|}}\sum_{i\in\mathcal{T}}\ket{i}.
\end{equation}
Binary alignment separates the temporal register into fixed upper bits identifying the window and $n_{\mathcal{T}}=\log_2T_{\mathcal{T}}$ lower bits encoding the local index $x\in\{0,\dots,T_{\mathcal{T}}-1\}$:
\begin{equation} \label{eq:binary_expansion}
    x=\sum_{k=0}^{n_{\mathcal{T}}-1}b_k2^k,\qquad b_k\in\{0,1\}.
\end{equation}
The upper bits remain untouched.
Since $\tau=\min(\mathcal{T})+(T_{\mathcal{T}}-1)/2$,
\begin{equation} \label{eq:offset_algebra}
    i-\tau
    =(\min(\mathcal{T})+x)-\left(\min(\mathcal{T})+\frac{T_{\mathcal{T}}-1}{2}\right)
    =x-\sum_{k=0}^{n_{\mathcal{T}}-1}2^{k-1}.
\end{equation}
Writing $\sigma_k=2b_k-1\in\{-1,1\}$ gives
\begin{equation} \label{eq:offset_symmetric}
    i-\tau=\sum_{k=0}^{n_{\mathcal{T}}-1}(2b_k-1)2^{k-1}
    =\sum_{k=0}^{n_{\mathcal{T}}-1}\sigma_k2^{k-1}.
\end{equation}
On the active temporal subspace $\operatorname{span}\{\ket{i}:i\in\mathcal{T}\}\otimes\mathbb{C}^{N}$, the select-evolution factorizes as
\begin{equation} \label{eq:select_evolution}
    \sum_{i\in\mathcal{T}}\ketbra{i}{i}\otimes\mathbf{U}^{i-\tau}
    =\prod_{k=0}^{n_{\mathcal{T}}-1}
    \left(\ketbra{0}{0}_k\otimes\mathbf{U}^{-2^{k-1}}
    +\ketbra{1}{1}_k\otimes\mathbf{U}^{2^{k-1}}\right).
\end{equation}
Here $\ketbra{\cdot}{\cdot}_k$ acts on lower temporal qubit $k$.
Each factor propagates forward or backward by half its binary weight, leaving the temporal index unchanged.

The right-hand side of \eqref{eq:select_evolution} is unitary on the full temporal register and equals the left-hand side on $\mathcal{T}$.
The input projector \eqref{eq:input_lcu} restricts the encoded block to the temporal column $\ket{0}$, and \eqref{eq:factor_prep} has no support outside $\mathcal{T}$.
The substitution is therefore exact on the encoded block, independently of the circuit action elsewhere.

Each factor can be written as
\begin{equation}
    \ketbra{0}{0}_k\otimes\mathbf{U}^{-2^{k-1}}
    +\ketbra{1}{1}_k\otimes\mathbf{U}^{2^{k-1}}
    =e^{-\mathrm{i}(-\mathbf{Z}_k\otimes\mathbf{H})2^{k-1}\Delta t},
    \qquad
    \mathbf{Z}_k=\ketbra{0}{0}_k-\ketbra{1}{1}_k.
\end{equation}
Tensoring the Hamiltonian with the unitary Hermitian operator $-\mathbf{Z}_k$ preserves its normalization $\alpha_{\mathbf{H}}$.
The evolution therefore follows from \Cref{lem:undamped_evolution}.
As in the effective-system proof, precision $\varepsilon=\mathcal{O}(\varepsilon_{\bar{\mathbf{O}}(\tau)}/n_{\mathcal{T}}^2)$ per step controls excursions through the reused ancilla register.
Since $\sum_{k=0}^{n_{\mathcal{T}}-1}2^{k-1}\Delta t=(T_{\mathcal{T}}-1)\Delta t/2$, the select-evolution cost is
\begin{equation} \label{eq:select_cost}
\begin{aligned}
    &\mathcal{O}\left(\alpha_{\mathbf{H}}\frac{(T_{\mathcal{T}}-1)\Delta t}{2}
    +\log T_{\mathcal{T}}
    \frac{\log(T_{\mathcal{T}}/\varepsilon_{\bar{\mathbf{O}}(\tau)})}
    {\log\log(T_{\mathcal{T}}/\varepsilon_{\bar{\mathbf{O}}(\tau)})}\right)\\
    &\qquad=\mathcal{O}\left(\alpha_{\mathbf{H}}T_{\mathcal{T}}\Delta t
    +\log T_{\mathcal{T}}
    \frac{\log(T_{\mathcal{T}}/\varepsilon_{\bar{\mathbf{O}}(\tau)})}
    {\log\log(T_{\mathcal{T}}/\varepsilon_{\bar{\mathbf{O}}(\tau)})}\right).
\end{aligned}
\end{equation}
Finally, the marking oracle gives
\begin{equation} \label{eq:projector_lcu}
    \mathbf{P}=\frac{1}{2}(\mathbf{I}-O_{\mathbf{P}}).
\end{equation}
Conjugating controlled $-O_{\mathbf{P}}$ by Hadamards on one ancilla gives an exact $(1,1,0)$-\ac{BE}.
No temporal controls are needed because $\mathbf{P}$ is diagonal in the joint index.

Composing \eqref{eq:input_lcu}, \eqref{eq:factor_prep}, \eqref{eq:select_evolution}, and \eqref{eq:projector_lcu}, then projecting the encoding ancillas onto zero, gives
\begin{equation}
\begin{aligned}
    &\mathbf{P}\left(\sum_{i\in\mathcal{T}}\ketbra{i}{i}\otimes\mathbf{U}^{i-\tau}\right)
    (O_{\mathcal{T}}\otimes\mathbf{I}_N)(\ketbra{0}{0}\otimes\mathbf{I}_N)\\
    &\quad=\mathbf{P}\left(\sum_{i\in\mathcal{T}}\ketbra{i}{i}\otimes\mathbf{U}^{i-\tau}\right)
    \frac{1}{\sqrt{|\mathcal{T}|}}\sum_{i\in\mathcal{T}}\ket{i}\!\bra{0}\otimes\mathbf{I}_N\\
    &\quad=\mathbf{P}\frac{1}{\sqrt{|\mathcal{T}|}}\sum_{i\in\mathcal{T}}
    \ket{i}\!\bra{0}\otimes\mathbf{U}^{i-\tau}\\
    &\quad=\frac{1}{\sqrt{|\mathcal{T}|}}\sum_{i\in\mathcal{T}}
    \ket{i}\!\bra{0}\otimes\mathbf{P}^{(i)}\mathbf{U}^{i-\tau},
\end{aligned}
\end{equation}
which is \eqref{eq:factor_padded}.
All constituent normalizations are one, yielding a $(1,a_{\bar{\mathbf{O}}(\tau)},\varepsilon_{\bar{\mathbf{O}}(\tau)}/2)$-\ac{BE}.
The adjoint input factor follows by circuit inversion.
For $\gamma=1$, the base encoding already suffices and obeys the stated resource upper bounds.
The following amplification argument applies only when $\gamma>1$.

Temporal orthogonality and $(\mathbf{P}^{(i)})^\dagger\mathbf{P}^{(i)}=\mathbf{P}^{(i)}$ give
\begin{equation} \label{eq:factor_gram}
    \bar{\mathbf{O}}^\dagger(\tau)\bar{\mathbf{O}}(\tau)
    =\frac{1}{|\mathcal{T}|}\sum_{i\in\mathcal{T}}
    \mathbf{U}^{-(i-\tau)}\mathbf{P}^{(i)}\mathbf{U}^{i-\tau}.
\end{equation}
This is a normalized sum of $|\mathcal{T}|$ positive-semidefinite terms of unit norm.
Hence $\|\bar{\mathbf{O}}(\tau)\|\in[|\mathcal{T}|^{-1/2},1]$, so
\begin{equation}
    c\geq|\mathcal{T}|^{-1/2},
    \qquad
    \gamma\leq(1-2\delta_{\mathrm{amp}})\sqrt{|\mathcal{T}|}\leq\sqrt{|\mathcal{T}|}.
\end{equation}

Let $\varsigma_i$ be the singular values of the block actually encoded by the base circuit.
Weyl's inequality and the target-error hypothesis imply
\begin{equation} \label{eq:band_condition}
    \varsigma_{\max}
    \leq\|\bar{\mathbf{O}}(\tau)\|+\frac{\varepsilon_{\bar{\mathbf{O}}(\tau)}}{2}
    \leq\frac{1-2\delta_{\mathrm{amp}}}{\gamma}+\frac{\delta_{\mathrm{amp}}}{\gamma}
    =\frac{1-\delta_{\mathrm{amp}}}{\gamma}.
\end{equation}
All base singular values therefore lie below the transition band of uniform singular value amplification \cite{gilyen_quantum_2019}.
Apply amplification with factor $\gamma$, gap $\delta_{\mathrm{amp}}$, and precision $\gamma\varepsilon_{\bar{\mathbf{O}}(\tau)}/2<\delta_{\mathrm{amp}}<1/2$.
It uses $\mathcal{O}\big(\gamma\log(1/\varepsilon_{\bar{\mathbf{O}}(\tau)})/\delta_{\mathrm{amp}}\big)$ base-circuit queries and returns unchanged singular vectors with singular values $\gamma\varsigma_i(1+\varepsilon_i)$, where $|\varepsilon_i|\leq\gamma\varepsilon_{\bar{\mathbf{O}}(\tau)}/2$.
Rescaling by $\gamma^{-1}$ gives
\begin{equation}
    \max_i\left|\gamma^{-1}\gamma\varsigma_i(1+\varepsilon_i)-\varsigma_i\right|
    =\max_i\varsigma_i|\varepsilon_i|
    \leq\frac{1-\delta_{\mathrm{amp}}}{\gamma}
    \frac{\gamma\varepsilon_{\bar{\mathbf{O}}(\tau)}}{2}
    \leq\frac{\varepsilon_{\bar{\mathbf{O}}(\tau)}}{2}.
\end{equation}
Since amplification preserves the singular vectors of the base block, unitary invariance of the spectral norm identifies the preceding maximum with the operator-norm difference between the base block and the rescaled amplified block.
The triangle inequality then bounds the total encoding error by
\begin{equation}
    \frac{\varepsilon_{\bar{\mathbf{O}}(\tau)}}{2}
    +\frac{\varepsilon_{\bar{\mathbf{O}}(\tau)}}{2}
    =\varepsilon_{\bar{\mathbf{O}}(\tau)}.
\end{equation}
This gives the claimed $(\gamma^{-1},a_{\bar{\mathbf{O}}(\tau)},\varepsilon_{\bar{\mathbf{O}}(\tau)})$-\ac{BE}.
The base error enters additively with coefficient one, while the transformation error is suppressed by $\gamma^{-1}$.
Multiplying \eqref{eq:select_cost} by the amplification overhead gives $Q_{\bar{\mathbf{O}}(\tau)}$.

Apply the preceding exact-oracle construction with target error $\varepsilon_{\bar{\mathbf{O}}(\tau)}/2$, which changes the stated resource bounds only by constant factors.
For an $\varepsilon'$-approximate preparation oracle $O_{\mathcal{T}}$, there exists an exact preparation unitary $O_{\mathcal{T}}^{\mathrm{ex}}$ such that
\begin{equation}
    O_{\mathcal{T}}^{\mathrm{ex}}\ket{0}
    =\ket{\mathds{1}_{\mathcal{T}}},
    \qquad
    \|O_{\mathcal{T}}-O_{\mathcal{T}}^{\mathrm{ex}}\|
    \leq
    \|O_{\mathcal{T}}\ket{0}-\ket{\mathds{1}_{\mathcal{T}}}\|_2
    \leq\varepsilon'.
\end{equation}
Such a unitary is obtained by correcting the prepared state with a unitary acting on the span of the actual and target states and as the identity on its orthogonal complement.
The exact-oracle proof applies to this completion because it only specifies the preparation unitary's action on $\ket{0}$.
This comparison unitary need not be implemented.
The same operator-norm bound holds for inverse and controlled queries.
Together with the phase-oracle error bounds, telescoping over the $\mathcal{O}(1+Q_{\bar{\mathbf{O}}(\tau)})$ oracle calls bounds the complete circuit-unitary perturbation by $\mathcal{O}\big((1+Q_{\bar{\mathbf{O}}(\tau)})\varepsilon'\big)$.
Projection onto the encoding ancillas and rescaling by $\gamma^{-1}\leq1$ cannot increase this bound.
Choosing $\varepsilon'=\mathcal{O}\big(\varepsilon_{\bar{\mathbf{O}}(\tau)}/(1+Q_{\bar{\mathbf{O}}(\tau)})\big)$ with a sufficiently small constant therefore contributes at most $\varepsilon_{\bar{\mathbf{O}}(\tau)}/2$ additional encoding error.
The total error is at most $\varepsilon_{\bar{\mathbf{O}}(\tau)}$.
The index oracles are exact.
Counting the temporal register, the two \ac{LCU} ancillas, the singular-value-transformation ancilla, and the simulation ancillas gives $a_{\bar{\mathbf{O}}(\tau)}=\mathcal{O}(\log(NT))$.
Each amplification step also reflects about the all-zero ancilla state, giving total additional gate complexity $\mathcal{O}\big((1+Q_{\bar{\mathbf{O}}(\tau)})\log(NT)\big)$.
\end{proof}

\subsection{Temporally Disjoint Systems}

\begin{proof}[Proof of \Cref{th:disjoint_system}]
The factorization \eqref{eq:fact_time} gives
\begin{equation}
    \bar{\mathbf{G}}
    =\sqrt{|\mathcal{T}_{\mathbf{x}}||\mathcal{T}_{\mathbf{b}}|}
    \bar{\mathbf{O}}_{\mathbf{x}}(\tau_{\mathbf{x}})
    \mathbf{U}^{\tau_{\mathbf{x}}-\tau_{\mathbf{b}}}
    \bar{\mathbf{O}}_{\mathbf{b}}^\dagger(\tau_{\mathbf{b}}).
\end{equation}
The factorization lemma encodes the padded factors \eqref{eq:factor_padded}.
The central propagator is $\mathbf{I}_T\otimes\mathbf{U}^{\tau_{\mathbf{x}}-\tau_{\mathbf{b}}}$, and the padding contracts as
\begin{equation}
    (\bra{0}\otimes\mathbf{I}_N)
    (\mathbf{I}_T\otimes\mathbf{U}^{\tau_{\mathbf{x}}-\tau_{\mathbf{b}}})
    (\ket{0}\otimes\mathbf{I}_N)
    =\mathbf{U}^{\tau_{\mathbf{x}}-\tau_{\mathbf{b}}}.
\end{equation}
Thus the three square blocks multiply to
\begin{equation}
\begin{aligned}
    &\bar{\mathbf{O}}_{\mathbf{x}}(\tau_{\mathbf{x}})(\bra{0}\otimes\mathbf{I}_N)
    (\mathbf{I}_T\otimes\mathbf{U}^{\tau_{\mathbf{x}}-\tau_{\mathbf{b}}})
    (\ket{0}\otimes\mathbf{I}_N)\bar{\mathbf{O}}_{\mathbf{b}}^\dagger(\tau_{\mathbf{b}})\\
    &\quad=\bar{\mathbf{O}}_{\mathbf{x}}(\tau_{\mathbf{x}})
    \mathbf{U}^{\tau_{\mathbf{x}}-\tau_{\mathbf{b}}}
    \bar{\mathbf{O}}_{\mathbf{b}}^\dagger(\tau_{\mathbf{b}})
    =\frac{\bar{\mathbf{G}}}{\sqrt{|\mathcal{T}_{\mathbf{x}}||\mathcal{T}_{\mathbf{b}}|}}.
\end{aligned}
\end{equation}
The multiplication rule \cite{gilyen_quantum_2019} composes $(\alpha,a,\varepsilon_1)$ and $(\beta,b,\varepsilon_2)$ encodings into an $(\alpha\beta,a+b,\alpha\varepsilon_2+\beta\varepsilon_1)$ encoding.

Allocate a common error $\varepsilon'$ to the three factors, whose normalizations are $\gamma_{\mathbf{x}}^{-1},1,\gamma_{\mathbf{b}}^{-1}$.
The first product has error $\varepsilon'(1+\gamma_{\mathbf{x}}^{-1})$.
Appending the third factor gives error
\begin{equation}
    \gamma_{\mathbf{x}}^{-1}\varepsilon'
    +\gamma_{\mathbf{b}}^{-1}\varepsilon'(1+\gamma_{\mathbf{x}}^{-1})
    =\varepsilon'(\gamma_{\mathbf{x}}^{-1}+\gamma_{\mathbf{b}}^{-1}
    +\gamma_{\mathbf{x}}^{-1}\gamma_{\mathbf{b}}^{-1})
    \leq3\varepsilon'.
\end{equation}
Rescaling by $\sqrt{|\mathcal{T}_{\mathbf{x}}||\mathcal{T}_{\mathbf{b}}|}$ gives the stated normalization and error at most $3\sqrt{|\mathcal{T}_{\mathbf{x}}||\mathcal{T}_{\mathbf{b}}|}\varepsilon'$.
Choose
\begin{equation} \label{eq:disjoint_error_alloc}
    \varepsilon'
    =\frac{\varepsilon_{\bar{\mathbf{G}}}}
    {3\sqrt{|\mathcal{T}_{\mathbf{x}}||\mathcal{T}_{\mathbf{b}}|}}.
\end{equation}
Since $\sqrt{|\mathcal{T}_{\mathbf{x}}||\mathcal{T}_{\mathbf{b}}|}\leq(T+1)/2\leq T$, this is $\Omega(\varepsilon_{\bar{\mathbf{G}}}/T)$, and $\log(1/\varepsilon')=\mathcal{O}(\log(T/\varepsilon_{\bar{\mathbf{G}}}))$.

Apply \Cref{lem:undamped_evolution} to the central propagator at physical time $(\tau_{\mathbf{x}}-\tau_{\mathbf{b}})\Delta t$ and precision $\varepsilon'$.
Its query cost is
\begin{equation}
    \mathcal{O}\left(\alpha_{\mathbf{H}}(\tau_{\mathbf{x}}-\tau_{\mathbf{b}})\Delta t
    +\frac{\log(T/\varepsilon_{\bar{\mathbf{G}}})}
    {\log\log(T/\varepsilon_{\bar{\mathbf{G}}})}\right).
\end{equation}
For the local factors, apply \Cref{lem:factor_encoding} with $c_{\mathbf{x}},c_{\mathbf{b}}$, gap $\delta_{\mathrm{amp}}$, and error $\varepsilon'$.
Its admissibility condition follows from $\gamma_k\leq\sqrt{|\mathcal{T}_k|}\leq\sqrt{|\mathcal{T}_{\mathbf{x}}||\mathcal{T}_{\mathbf{b}}|}$ and $\varepsilon_{\bar{\mathbf{G}}}<2\delta_{\mathrm{amp}}$:
\begin{equation}
    \varepsilon'
    <\frac{2\delta_{\mathrm{amp}}}{3\sqrt{|\mathcal{T}_{\mathbf{x}}||\mathcal{T}_{\mathbf{b}}|}}
    <\frac{2\delta_{\mathrm{amp}}}{\gamma_k},
    \qquad k\in\{\mathbf{x},\mathbf{b}\}.
\end{equation}
The two encodings therefore have parameters $(\gamma_{\mathbf{x}}^{-1},\mathcal{O}(\log(NT)),\varepsilon')$ and $(\gamma_{\mathbf{b}}^{-1},\mathcal{O}(\log(NT)),\varepsilon')$.
The input adjoint is obtained by circuit inversion.
For amplified factors, the band conditions are already covered by \eqref{eq:band_condition}.

Adding the three constituent costs gives
\begin{equation}
\begin{aligned}
    Q_{\bar{\mathbf{G}}}
    =\mathcal{O}\Bigg(&\alpha_{\mathbf{H}}(\tau_{\mathbf{x}}-\tau_{\mathbf{b}})\Delta t
    +\frac{\log(T/\varepsilon_{\bar{\mathbf{G}}})}{\log\log(T/\varepsilon_{\bar{\mathbf{G}}})}\\
    &+\frac{\gamma_{\mathbf{x}}}{\delta_{\mathrm{amp}}}\log\frac{T}{\varepsilon_{\bar{\mathbf{G}}}}
    \left[\alpha_{\mathbf{H}}T_{\mathbf{x}}\Delta t+
    \log T_{\mathbf{x}}\frac{\log(T/\varepsilon_{\bar{\mathbf{G}}})}
    {\log\log(T/\varepsilon_{\bar{\mathbf{G}}})}\right]\\
    &+\frac{\gamma_{\mathbf{b}}}{\delta_{\mathrm{amp}}}\log\frac{T}{\varepsilon_{\bar{\mathbf{G}}}}
    \left[\alpha_{\mathbf{H}}T_{\mathbf{b}}\Delta t+
    \log T_{\mathbf{b}}\frac{\log(T/\varepsilon_{\bar{\mathbf{G}}})}
    {\log\log(T/\varepsilon_{\bar{\mathbf{G}}})}\right]\Bigg).
\end{aligned}
\end{equation}
Equivalently,
\begin{equation}
\begin{aligned}
    Q_{\bar{\mathbf{G}}}
    =\mathcal{O}\Bigg(&\alpha_{\mathbf{H}}\Delta t
    \left[(\tau_{\mathbf{x}}-\tau_{\mathbf{b}})
    +\frac{\log(T/\varepsilon_{\bar{\mathbf{G}}})}{\delta_{\mathrm{amp}}}
    (\gamma_{\mathbf{x}}T_{\mathbf{x}}+\gamma_{\mathbf{b}}T_{\mathbf{b}})\right]\\
    &+\frac{\log(T/\varepsilon_{\bar{\mathbf{G}}})}{\log\log(T/\varepsilon_{\bar{\mathbf{G}}})}
    \left[1+\frac{\log(T/\varepsilon_{\bar{\mathbf{G}}})}{\delta_{\mathrm{amp}}}
    (\gamma_{\mathbf{x}}\log T_{\mathbf{x}}+\gamma_{\mathbf{b}}\log T_{\mathbf{b}})\right]\Bigg),
\end{aligned}
\end{equation}
where $T_{\mathcal{T}_{\mathbf{x}}}=T_{\mathbf{x}}$, $T_{\mathcal{T}_{\mathbf{b}}}=T_{\mathbf{b}}$, and $\log(T_{\mathcal{T}_k}/\varepsilon')=\mathcal{O}(\log(T/\varepsilon_{\bar{\mathbf{G}}}))$.

The preparation and phase oracles are queried within $\mathcal{O}(Q_{\bar{\mathbf{G}}})$ circuit repetitions.
The accumulation argument of \Cref{lem:factor_encoding} therefore gives the stated accuracy $\mathcal{O}(\varepsilon_{\bar{\mathbf{G}}}/(TQ_{\bar{\mathbf{G}}}))$.
The marking and index oracles are exact.
The constituent ancilla spaces give $a_{\bar{\mathbf{G}}}=\mathcal{O}(\log(NT))$.
The normalization upper bound follows from \Cref{lem:spec_norm_disjoint}.
For tight bounds $c_k=\|\bar{\mathbf{O}}_k\|$ and $\gamma_{\mathbf{x}},\gamma_{\mathbf{b}}>1$, the normalization is $\alpha_{\bar{\mathbf{G}}}=\|\bar{\mathbf{G}}\|/(\eta(1-2\delta_{\mathrm{amp}})^2)$, recovering \eqref{eq:residual_gap}.
\end{proof}

\subsection{Weighted Systems}

\begin{proof}[Proof of \Cref{th:precond_system}]
The factorization \eqref{eq:precond_fact_time} gives
\begin{equation}
    \tilde{\mathbf{G}}
    =\|\bar{\mathbf{x}}_T\|_2\|\bar{\mathbf{b}}_T\|_2
    \tilde{\mathbf{O}}_{\mathbf{x}}(\tau_{\mathbf{x}})
    \mathbf{U}^{\tau_{\mathbf{x}}-\tau_{\mathbf{b}}}
    \tilde{\mathbf{O}}_{\mathbf{b}}^\dagger(\tau_{\mathbf{b}}).
\end{equation}
This has the same structure as the disjoint factorization, with scalar $\|\bar{\mathbf{x}}_T\|_2\|\bar{\mathbf{b}}_T\|_2$ and envelope-weighted factors.
It suffices to extend \Cref{lem:factor_encoding} to these factors.
The three-factor composition, error allocation, central propagation, and resource accounting then follow the preceding proof.

Take $\tilde{\mathbf{O}}(\tau)\in\{\tilde{\mathbf{O}}_{\mathbf{x}}(\tau_{\mathbf{x}}),\tilde{\mathbf{O}}_{\mathbf{b}}(\tau_{\mathbf{b}})\}$ and $\mathbf{w}\in\{\bar{\mathbf{x}}_T,\bar{\mathbf{b}}_T\}$.
The padded factor is
\begin{equation}
    \tilde{\mathbf{O}}(\tau)(\bra{0}\otimes\mathbf{I}_N)
    =\frac{1}{\|\mathbf{w}\|_2}\sum_{i\in\mathcal{T}}
    w_i\ket{i}\!\bra{0}\otimes\mathbf{P}^{(i)}\mathbf{U}^{i-\tau}.
\end{equation}
Replace the uniform preparation oracle by the oracle of \Cref{def:state_preparation_oracle}, preparing $\ket{\mathbf{w}}=\sum_i(w_i/\|\mathbf{w}\|_2)\ket{i}$.
This has the same query cost and error behavior.
The input-fixing \ac{LCU}, marking oracle, and select-evolution remain unchanged.
The select-evolution substitution remains exact on the encoded block because $\ket{\mathbf{w}}$ has no support outside $\mathcal{T}$.
This is guaranteed by \eqref{eq:env_restriction}; unrestricted transform tails could otherwise populate indices outside the binary-aligned window.
The base construction gives a $(1,\mathcal{O}(\log(NT)),\varepsilon/2)$-\ac{BE} with unchanged resource counts.
For $\tilde{\gamma}=1$, the base encoding already suffices and obeys the stated resource upper bounds.
The following amplification argument applies only when $\tilde{\gamma}>1$.

The weighted Gramian is
\begin{equation}
    \tilde{\mathbf{O}}^\dagger(\tau)\tilde{\mathbf{O}}(\tau)
    =\frac{1}{\|\mathbf{w}\|_2^2}\sum_{i\in\mathcal{T}}
    w_i^2\mathbf{U}^{-(i-\tau)}\mathbf{P}^{(i)}\mathbf{U}^{i-\tau}.
\end{equation}
The conjugated projectors are positive semidefinite with norm at most one, giving $\|\tilde{\mathbf{O}}(\tau)\|\leq1$.
Peak normalization after \eqref{eq:env_restriction} supplies an index with $w_i=1$.
Its summand gives $\|\tilde{\mathbf{O}}(\tau)\|\geq\|\mathbf{w}\|_2^{-1}$.
Thus $\tilde{c}\geq\|\mathbf{w}\|_2^{-1}$ and $\tilde{\gamma}=(1-2\delta_{\mathrm{amp}})/\tilde{c}\leq\|\mathbf{w}\|_2$.

The band condition and amplification-error argument depend only on $\tilde{c}$ and $\delta_{\mathrm{amp}}$.
They therefore give a $(\tilde{\gamma}^{-1},\mathcal{O}(\log(NT)),\varepsilon)$-\ac{BE} using $\mathcal{O}\big(\tilde{\gamma}\log(1/\varepsilon)/\delta_{\mathrm{amp}}\big)$ base-circuit repetitions.

All envelope entries lie in $[0,1]$, so
\begin{equation}
    \|\bar{\mathbf{x}}_T\|_2\|\bar{\mathbf{b}}_T\|_2
    \leq\sqrt{|\mathcal{T}_{\mathbf{x}}||\mathcal{T}_{\mathbf{b}}|}
    \leq T.
\end{equation}
The error allocation
\begin{equation}
    \varepsilon'
    =\frac{\varepsilon_{\tilde{\mathbf{G}}}}
    {3\|\bar{\mathbf{x}}_T\|_2\|\bar{\mathbf{b}}_T\|_2}
    =\Omega(\varepsilon_{\tilde{\mathbf{G}}}/T)
\end{equation}
and its admissibility $\varepsilon'<2\delta_{\mathrm{amp}}/\tilde{\gamma}_k$ follow as before.
Their logarithmic dependence is absorbed into $\log(T/\varepsilon_{\tilde{\mathbf{G}}})$.
Multiplying the factor normalizations and rescaling gives the stated $\alpha_{\tilde{\mathbf{G}}}$, while summing the constituent costs gives $Q_{\tilde{\mathbf{G}}}$.

For truncation, let $\mathbf{R}_{\mathbf{x}}',\mathbf{R}_{\mathbf{b}}'$ be formed from the truncated envelopes and set $\tilde{\mathbf{G}}'=\mathbf{R}_{\mathbf{x}}'\bar{\mathbf{G}}\mathbf{R}_{\mathbf{b}}'$.
The truncated preparation states remain supported inside the original binary-aligned windows, so the same select-evolution circuit applies.
The diagonal differences obey
\begin{equation}
    \|\mathbf{R}_{\mathbf{x}}-\mathbf{R}_{\mathbf{x}}'\|,
    \|\mathbf{R}_{\mathbf{b}}-\mathbf{R}_{\mathbf{b}}'\|
    <\frac{\varepsilon_{\tilde{\mathbf{G}}}}{4\|\mathbf{L}_T\|},
\end{equation}
and all four weighting factors have norm at most one.
Using $\|\bar{\mathbf{G}}\|\leq\|\mathbf{L}_T\|$ gives
\begin{equation}
    \|\tilde{\mathbf{G}}-\tilde{\mathbf{G}}'\|
    \leq2\frac{\varepsilon_{\tilde{\mathbf{G}}}}{4\|\mathbf{L}_T\|}
    \|\mathbf{L}_T\|
    =\frac{\varepsilon_{\tilde{\mathbf{G}}}}{2}.
\end{equation}
Encoding $\tilde{\mathbf{G}}'$ to error $\varepsilon_{\tilde{\mathbf{G}}}/2$ therefore encodes the original operator to total error $\varepsilon_{\tilde{\mathbf{G}}}$.
This constant-factor reallocation is absorbed in the stated complexities.
\end{proof}

\section{Quantum Spectral Verification} \label{s:meas}
\subsection{Problem Reductions} \label{s:problem_reductions}

Here we show that the verification task in \Cref{pr:physical_verification} reduces directly to fixed-source weighted $L^2$ verification (when $\mathbf{b}_0$ is known) and conditionally to \ac{QSV} (\Cref{pr:qsv_problem}, without requiring knowledge of $\mathbf{b}_0$), and that rejection under \Cref{pr:qsv_problem} is sound for any valid choice of weights.

\begin{lemma}[Reduction to Fixed-Source $L^2$ Verification] \label{lem:reduction_l2}
    Consider an instance of \Cref{pr:physical_verification} with weights $\mathbf{W}_{\mathbf{x}}, \mathbf{W}_{\mathbf{b}} \succeq \mathbf{0}$, excitation $\mathbf{b}_0 \in \operatorname{ran}\mathbf{W}_{\mathbf{b}}$, response $\mathbf{x}_0 = \bar{\mathbf{G}}_0\mathbf{b}_0$ satisfying $\|\mathbf{x}_0\|_{\mathbf{W}_{\mathbf{x}}} > 0$, threshold $\varepsilon \in (0,1]$, and budget $B \ge \|\mathbf{b}_0\|_{\mathbf{W}_{\mathbf{b}}}$.
    Define the fixed-source relative weighted $L^2$ misfit
    \begin{equation}
        L^2_{\mathbf{W}}(\bar{\mathbf{G}})
        := \frac{\|\bar{\mathbf{G}}\mathbf{b}_0 - \mathbf{x}_0\|_{\mathbf{W}_{\mathbf{x}}}^2}{\|\mathbf{x}_0\|_{\mathbf{W}_{\mathbf{x}}}^2}.
    \end{equation}
    Then every accepted candidate satisfies $L^2_{\mathbf{W}}(\bar{\mathbf{G}}) = 0$, and every rejected candidate satisfies $L^2_{\mathbf{W}}(\bar{\mathbf{G}}) \ge \varepsilon$.
\end{lemma}

\begin{proof}
    In the accept case, $\bar{\mathbf{G}} = \bar{\mathbf{G}}_0$ implies $\bar{\mathbf{G}}\mathbf{b}_0 = \bar{\mathbf{G}}_0\mathbf{b}_0 = \mathbf{x}_0$, so $L^2_{\mathbf{W}}(\bar{\mathbf{G}}) = 0$.
    In the reject case, $\mathbf{b}_0 \in \operatorname{ran}\mathbf{W}_{\mathbf{b}}$ and $\|\mathbf{b}_0\|_{\mathbf{W}_{\mathbf{b}}} \le B$, so $\mathbf{b}_0$ is feasible in the minimization of \Cref{pr:physical_verification}, giving
    \begin{equation}
        L^2_{\mathbf{W}}(\bar{\mathbf{G}})
        \ge
        \min_{\substack{\mathbf{b}\in\operatorname{ran}\mathbf{W}_{\mathbf{b}} \\ \|\mathbf{b}\|_{\mathbf{W}_{\mathbf{b}}} \le B}}
        \frac{\|\bar{\mathbf{G}}\mathbf{b} - \mathbf{x}_0\|_{\mathbf{W}_{\mathbf{x}}}^2}{\|\mathbf{x}_0\|_{\mathbf{W}_{\mathbf{x}}}^2}
        \ge \varepsilon.
    \end{equation}
\end{proof}

\begin{lemma}[Reduction to \ac{QSV}] \label{lem:reduction_qsv}
    Under the hypotheses of \Cref{lem:reduction_l2}, set $\mathbf{R}_{\mathbf{x}} = \mathbf{W}_{\mathbf{x}}^{1/2}$ and $\mathbf{R}_{\mathbf{b}} = (\mathbf{W}_{\mathbf{b}}^+)^{1/2}$, and define the weighted operators and datum
    \begin{equation}
        \tilde{\mathbf{G}}_0 = \mathbf{R}_{\mathbf{x}}\bar{\mathbf{G}}_0\mathbf{R}_{\mathbf{b}}, \qquad
        \tilde{\mathbf{G}} = \mathbf{R}_{\mathbf{x}}\bar{\mathbf{G}}\mathbf{R}_{\mathbf{b}}, \qquad
        \tilde{\mathbf{x}}_0 = \mathbf{R}_{\mathbf{x}}\mathbf{x}_0.
    \end{equation}
    Choose any $c_E \in (0, \varepsilon)$ and set $\Delta = \varepsilon - c_E \in (0, 1 - c_E]$.
    Suppose $\lambda > 0$ satisfies $E_{\lambda}^{\perp}(\tilde{\mathbf{G}}_0, \tilde{\mathbf{x}}_0) \le c_E$, and suppose the budget obeys
    \begin{equation}
        B \ge \max\!\left\{\|\mathbf{b}_0\|_{\mathbf{W}_{\mathbf{b}}},\; \frac{2\|\mathbf{x}_0\|_{\mathbf{W}_{\mathbf{x}}}}{\lambda}\right\}.
    \end{equation}
    Then $\tilde{\mathbf{x}}_0 = \tilde{\mathbf{G}}_0\tilde{\mathbf{b}}_0 \neq \mathbf{0}$ for $\tilde{\mathbf{b}}_0 = \mathbf{W}_{\mathbf{b}}^{1/2}\mathbf{b}_0$, and every accept or reject instance of \Cref{pr:physical_verification} satisfies the corresponding accept or reject condition of \Cref{pr:qsv_problem}:
    \begin{equation}
        \begin{cases}
            E_{\lambda}^{\perp}(\tilde{\mathbf{G}}, \tilde{\mathbf{x}}_0) \le c_E, & \text{(ACCEPT)}, \\[4pt]
            E_{\lambda/2}^{\perp}(\tilde{\mathbf{G}}, \tilde{\mathbf{x}}_0) \ge c_E + \Delta, & \text{(REJECT)}.
        \end{cases}
    \end{equation}
\end{lemma}

\begin{proof}
    Since $\mathbf{W}_{\mathbf{x}}, \mathbf{W}_{\mathbf{b}} \succeq \mathbf{0}$, we have $\|\tilde{\mathbf{x}}_0\|_2 = \|\mathbf{x}_0\|_{\mathbf{W}_{\mathbf{x}}} > 0$ and $\mathbf{R}_{\mathbf{b}}\tilde{\mathbf{b}}_0 = (\mathbf{W}_{\mathbf{b}}^+)^{1/2}\mathbf{W}_{\mathbf{b}}^{1/2}\mathbf{b}_0 = \mathbf{b}_0$ because $\mathbf{b}_0 \in \operatorname{ran}\mathbf{W}_{\mathbf{b}}$, so $\tilde{\mathbf{G}}_0\tilde{\mathbf{b}}_0 = \mathbf{R}_{\mathbf{x}}\bar{\mathbf{G}}_0\mathbf{b}_0 = \tilde{\mathbf{x}}_0$.
    In the accept case, $\bar{\mathbf{G}} = \bar{\mathbf{G}}_0$ gives $\tilde{\mathbf{G}} = \tilde{\mathbf{G}}_0$, and hence $E_{\lambda}^{\perp}(\tilde{\mathbf{G}}, \tilde{\mathbf{x}}_0) = E_{\lambda}^{\perp}(\tilde{\mathbf{G}}_0, \tilde{\mathbf{x}}_0) \le c_E$.
    In the reject case, let $\tilde{\mathbf{G}} = \sum_{j=1}^{NT}\alpha_j\ket{\mathbf{u}_j}\!\bra{\mathbf{v}_j}$ be a singular value decomposition of $\tilde{\mathbf{G}}$, and define
    \begin{equation}
        \tilde{\mathbf{b}}^* = \sum_{\alpha_j > \lambda/2}\frac{\braket{\mathbf{u}_j | \tilde{\mathbf{x}}_0}}{\alpha_j}\ket{\mathbf{v}_j},
        \qquad
        \mathbf{b}^* = \mathbf{R}_{\mathbf{b}}\tilde{\mathbf{b}}^*.
    \end{equation}
    Each right singular vector with $\alpha_j > 0$ lies in $\operatorname{ran}(\tilde{\mathbf{G}}^\dagger) \subseteq \operatorname{ran}\mathbf{R}_{\mathbf{b}} = \operatorname{ran}\mathbf{W}_{\mathbf{b}}$, so both $\tilde{\mathbf{b}}^*$ and $\mathbf{b}^*$ belong to $\operatorname{ran}\mathbf{W}_{\mathbf{b}}$.
    Because $\mathbf{R}_{\mathbf{b}}\mathbf{W}_{\mathbf{b}}\mathbf{R}_{\mathbf{b}}$ is the orthogonal projector onto $\operatorname{ran}\mathbf{W}_{\mathbf{b}}$,
    \begin{equation}
        \|\mathbf{b}^*\|_{\mathbf{W}_{\mathbf{b}}}^2
        = \|\tilde{\mathbf{b}}^*\|_2^2
        = \sum_{\alpha_j > \lambda/2}\frac{|\braket{\mathbf{u}_j | \tilde{\mathbf{x}}_0}|^2}{\alpha_j^2}
        \le \frac{4\|\tilde{\mathbf{x}}_0\|_2^2}{\lambda^2}
        = \frac{4\|\mathbf{x}_0\|_{\mathbf{W}_{\mathbf{x}}}^2}{\lambda^2}
        \le B^2.
    \end{equation}
    Moreover, $\tilde{\mathbf{G}}\tilde{\mathbf{b}}^* = \mathbf{Q}_{\lambda/2}\tilde{\mathbf{x}}_0$, where $\mathbf{Q}_{\lambda/2}$ projects onto the left singular subspace with $\alpha_j > \lambda/2$.
    Using $\mathbf{R}_{\mathbf{x}}(\bar{\mathbf{G}}\mathbf{b}^* - \mathbf{x}_0) = \tilde{\mathbf{G}}\tilde{\mathbf{b}}^* - \tilde{\mathbf{x}}_0$ and feasibility of $\mathbf{b}^*$ in \Cref{pr:physical_verification} therefore yields
    \begin{equation}
        E_{\lambda/2}^{\perp}(\tilde{\mathbf{G}}, \tilde{\mathbf{x}}_0)
        = \frac{\|\tilde{\mathbf{G}}\tilde{\mathbf{b}}^* - \tilde{\mathbf{x}}_0\|_2^2}{\|\tilde{\mathbf{x}}_0\|_2^2}
        = \frac{\|\bar{\mathbf{G}}\mathbf{b}^* - \mathbf{x}_0\|_{\mathbf{W}_{\mathbf{x}}}^2}{\|\mathbf{x}_0\|_{\mathbf{W}_{\mathbf{x}}}^2}
        \ge \varepsilon
        = c_E + \Delta.
    \end{equation}
\end{proof}

\begin{corollary}[Soundness of Spectral Rejection] \label{cor:sound_rejection}
    Let $\mathbf{W}_{\mathbf{x}}, \mathbf{W}_{\mathbf{b}} \succeq \mathbf{0}$ satisfy $\|\mathbf{x}_0\|_{\mathbf{W}_{\mathbf{x}}} > 0$, define $\tilde{\mathbf{G}}_0, \tilde{\mathbf{G}}, \tilde{\mathbf{x}}_0$ as in \Cref{lem:reduction_qsv}, and suppose $\lambda > 0$ satisfies $E_{\lambda}^{\perp}(\tilde{\mathbf{G}}_0, \tilde{\mathbf{x}}_0) \le c_E$.
    Then every candidate $\bar{\mathbf{G}}$ satisfying $E_{\lambda}^{\perp}(\tilde{\mathbf{G}}, \tilde{\mathbf{x}}_0) > c_E$, including every candidate in the reject case of \Cref{pr:qsv_problem}, obeys $\bar{\mathbf{G}} \neq \bar{\mathbf{G}}_0$.
    Moreover, for every $\mathbf{b} \in \operatorname{ran}\mathbf{W}_{\mathbf{b}}$ with $\|\mathbf{b}\|_{\mathbf{W}_{\mathbf{b}}} \le B'$,
    \begin{equation}
        \frac{\|\bar{\mathbf{G}}\mathbf{b} - \mathbf{x}_0\|_{\mathbf{W}_{\mathbf{x}}}}{\|\mathbf{x}_0\|_{\mathbf{W}_{\mathbf{x}}}}
        > \sqrt{c_E} - \frac{\lambda B'}{\|\mathbf{x}_0\|_{\mathbf{W}_{\mathbf{x}}}},
    \end{equation}
    so no input with $\|\mathbf{b}\|_{\mathbf{W}_{\mathbf{b}}} \le \frac{\sqrt{c_E}}{\lambda}\|\mathbf{x}_0\|_{\mathbf{W}_{\mathbf{x}}}$ reproduces $\mathbf{x}_0$ exactly under $\bar{\mathbf{G}}$.
    Conversely, for any threshold $\mu > 0$, there exists an admissible input $\mathbf{b}^* \in \operatorname{ran}\mathbf{W}_{\mathbf{b}}$ with $\|\mathbf{b}^*\|_{\mathbf{W}_{\mathbf{b}}} \le \|\mathbf{x}_0\|_{\mathbf{W}_{\mathbf{x}}}/\mu$ achieving relative weighted squared misfit $E_{\mu}^{\perp}(\tilde{\mathbf{G}}, \tilde{\mathbf{x}}_0)$; in particular, any candidate not in the reject case of \Cref{pr:qsv_problem} reproduces $\mathbf{x}_0$ to relative weighted squared misfit less than $c_E + \Delta$ with norm at most $2\|\mathbf{x}_0\|_{\mathbf{W}_{\mathbf{x}}}/\lambda$ (and at most $c_E$ with norm at most $\|\mathbf{x}_0\|_{\mathbf{W}_{\mathbf{x}}}/\lambda$ in the accept case).
\end{corollary}

\begin{proof}
    If $\bar{\mathbf{G}} = \bar{\mathbf{G}}_0$, then $\tilde{\mathbf{G}} = \tilde{\mathbf{G}}_0$ and hence $E_{\lambda}^{\perp}(\tilde{\mathbf{G}}, \tilde{\mathbf{x}}_0) = E_{\lambda}^{\perp}(\tilde{\mathbf{G}}_0, \tilde{\mathbf{x}}_0) \le c_E$.
    Contrapositively, $E_{\lambda}^{\perp}(\tilde{\mathbf{G}}, \tilde{\mathbf{x}}_0) > c_E$ implies $\bar{\mathbf{G}} \neq \bar{\mathbf{G}}_0$; for any candidate in the reject case of \Cref{pr:qsv_problem}, monotonicity (\Cref{lem:verif_mono}) gives $E_{\lambda}^{\perp}(\tilde{\mathbf{G}}, \tilde{\mathbf{x}}_0) \ge E_{\lambda/2}^{\perp}(\tilde{\mathbf{G}}, \tilde{\mathbf{x}}_0) \ge c_E + \Delta > c_E$.
    Finally, for any $\mathbf{b} \in \operatorname{ran}\mathbf{W}_{\mathbf{b}}$ with $\|\mathbf{b}\|_{\mathbf{W}_{\mathbf{b}}} \le B'$, set $\tilde{\mathbf{b}} = \mathbf{W}_{\mathbf{b}}^{1/2}\mathbf{b}$, so $\mathbf{R}_{\mathbf{b}}\tilde{\mathbf{b}} = \mathbf{b}$ and $\|\tilde{\mathbf{b}}\|_2 = \|\mathbf{b}\|_{\mathbf{W}_{\mathbf{b}}} \le B'$.
    Projecting onto the complementary output subspace $\mathbf{Q}_\lambda^\perp = \mathbf{I}_{NT} - \mathbf{Q}_\lambda$, on which $\|\mathbf{Q}_\lambda^\perp \tilde{\mathbf{G}}\| \le \lambda$, yields
    \begin{equation}
        \begin{aligned}
            \|\bar{\mathbf{G}}\mathbf{b} - \mathbf{x}_0\|_{\mathbf{W}_{\mathbf{x}}}
            &= \|\tilde{\mathbf{G}}\tilde{\mathbf{b}} - \tilde{\mathbf{x}}_0\|_2
            \ge \|\mathbf{Q}_\lambda^\perp(\tilde{\mathbf{G}}\tilde{\mathbf{b}} - \tilde{\mathbf{x}}_0)\|_2 \\
            &\ge \|\mathbf{Q}_\lambda^\perp \tilde{\mathbf{x}}_0\|_2 - \|\mathbf{Q}_\lambda^\perp \tilde{\mathbf{G}}\tilde{\mathbf{b}}\|_2
            \ge \sqrt{E_\lambda^\perp(\tilde{\mathbf{G}}, \tilde{\mathbf{x}}_0)}\,\|\tilde{\mathbf{x}}_0\|_2 - \lambda B'.
        \end{aligned}
    \end{equation}
    Dividing by $\|\tilde{\mathbf{x}}_0\|_2 = \|\mathbf{x}_0\|_{\mathbf{W}_{\mathbf{x}}}$ and using $E_\lambda^\perp(\tilde{\mathbf{G}}, \tilde{\mathbf{x}}_0) > c_E$ gives the rejection bound.
    For the converse, repeating the truncated pseudoinverse construction of \Cref{lem:reduction_qsv} at any threshold $\mu > 0$ produces $\mathbf{b}^* \in \operatorname{ran}\mathbf{W}_{\mathbf{b}}$ with $\|\mathbf{b}^*\|_{\mathbf{W}_{\mathbf{b}}} \le \|\mathbf{x}_0\|_{\mathbf{W}_{\mathbf{x}}}/\mu$ and relative weighted squared misfit $E_\mu^\perp(\tilde{\mathbf{G}}, \tilde{\mathbf{x}}_0)$; taking $\mu = \lambda/2$ and $\mu = \lambda$ yields the two stated cases.
\end{proof}

\subsection{Spectral Residual Encoding} \label{s:spec_ver_proofs}

\begin{proof}[Proof of \Cref{lem:spectral_instrument}]
The bounded singular-value threshold approximation \cite{gilyen_quantum_2019} supplies an even real polynomial $\widehat{P}_d$ of degree $d$ as in \eqref{eq:spectral_degree}, bounded by one on $[-1, 1]$, such that $P_d(s) = \widehat{P}_d(s/2)$ is bounded by one on $[-2, 2]$ and approximates $1$ for
\begin{equation}
    |s| \leq \frac{\lambda}{2\alpha_{\tilde{\mathbf{G}}}}
\end{equation}
and $0$ for
\begin{equation}
    \frac{\lambda}{\alpha_{\tilde{\mathbf{G}}}} \leq |s| \leq 2
\end{equation}
to error $\mathcal{O}(\varepsilon_{\mathbf{Q}})$.

Apply the corresponding even singular value transformation to $\mathcal{U}_{\tilde{\mathbf{G}}}^\dagger$, whose implemented block $\tilde{\mathbf{G}}_{\mathrm{imp}}^\dagger/\alpha_{\tilde{\mathbf{G}}}$ satisfies $\|\tilde{\mathbf{G}}_{\mathrm{imp}}\|\leq\alpha_{\tilde{\mathbf{G}}}$ and $\|\tilde{\mathbf{G}}_{\mathrm{imp}}-\tilde{\mathbf{G}}\|\leq\varepsilon_{\tilde{\mathbf{G}}}$.
Under the assumed encoding accuracy (with $\varepsilon_{\tilde{\mathbf{G}}} \le \alpha_{\tilde{\mathbf{G}}}/2$), every singular value of $\tilde{\mathbf{G}}/\alpha_{\tilde{\mathbf{G}}}$ lies in $[0, 2]$, and the right singular vectors of $\tilde{\mathbf{G}}^{\dagger}$ are the output vectors $|\mathbf{u}_j\rangle$ of \eqref{eq:verification_svd}.
For the ideal block $\tilde{\mathbf{G}}^\dagger/\alpha_{\tilde{\mathbf{G}}}$, the residual amplitude is $1+\mathcal{O}(\varepsilon_{\mathbf{Q}})$ for $\alpha_j\leq\lambda/2$, $\mathcal{O}(\varepsilon_{\mathbf{Q}})$ for $\alpha_j\geq\lambda$, and has magnitude at most one in the transition interval.

The components with $\alpha_j\leq\lambda/2$ therefore give
\begin{equation}
    \left\|P_d^{(\mathrm{SV})}\!\left(\frac{\tilde{\mathbf{G}}^\dagger}{\alpha_{\tilde{\mathbf{G}}}}\right)
    \ket{\tilde{\mathbf{x}}_0}\right\|_2^2
    \geq E_{\lambda/2}^{\perp}(\tilde{\mathbf{G}}, \tilde{\mathbf{x}}_0)-\mathcal{O}(\varepsilon_{\mathbf{Q}}).
\end{equation}
All components with $\alpha_j\leq\lambda$ enter with squared amplitude at most one, while those with $\alpha_j>\lambda$ contribute only $\mathcal{O}(\varepsilon_{\mathbf{Q}}^2)$.
Hence
\begin{equation}
    \left\|P_d^{(\mathrm{SV})}\!\left(\frac{\tilde{\mathbf{G}}^\dagger}{\alpha_{\tilde{\mathbf{G}}}}\right)
    \ket{\tilde{\mathbf{x}}_0}\right\|_2^2
    \leq E_{\lambda}^{\perp}(\tilde{\mathbf{G}}, \tilde{\mathbf{x}}_0)+\mathcal{O}(\varepsilon_{\mathbf{Q}}^2).
\end{equation}

Because $P_d$ is even, $P_d^{(\mathrm{SV})}(\mathbf{X}/\alpha_{\tilde{\mathbf{G}}}) = \widehat{P}_d^{(\mathrm{SV})}(\mathbf{X}/(2\alpha_{\tilde{\mathbf{G}}}))$.
Set $\mathbf{A} = \tilde{\mathbf{G}}_{\mathrm{imp}}^{\dagger}/(2\alpha_{\tilde{\mathbf{G}}})$ and $\tilde{\mathbf{A}} = \tilde{\mathbf{G}}^{\dagger}/(2\alpha_{\tilde{\mathbf{G}}})$, so $\|\mathbf{A}\| \le 1/2$, $\|\tilde{\mathbf{A}}\| \le 3/4$, $\|\mathbf{A} - \tilde{\mathbf{A}}\| \le \varepsilon_{\tilde{\mathbf{G}}}/(2\alpha_{\tilde{\mathbf{G}}}) \le 1/4$, and $\|\mathbf{A} - \tilde{\mathbf{A}}\| + \|(\mathbf{A} + \tilde{\mathbf{A}})/2\|^2 \le 41/64 < 1$.
Completing $\widehat{P}_d$ to a degree-$d$ \ac{QSP}-admissible complex polynomial, averaging with its conjugate, and applying Lipschitz robustness of singular value transformation away from unit norm \cite{gilyen_quantum_2019} therefore contributes operator-norm error
\begin{equation}
\left\| P_d^{(\mathrm{SV})}\!\left(\frac{\tilde{\mathbf{G}}_{\mathrm{imp}}^{\dagger}}{\alpha_{\tilde{\mathbf{G}}}}\right) - P_d^{(\mathrm{SV})}\!\left(\frac{\tilde{\mathbf{G}}^{\dagger}}{\alpha_{\tilde{\mathbf{G}}}}\right) \right\|
\le d \sqrt{\frac{2}{1 - \|(\mathbf{A} + \tilde{\mathbf{A}})/2\|^2}}\,\|\mathbf{A} - \tilde{\mathbf{A}}\|
\le \frac{d}{\alpha_{\tilde{\mathbf{G}}}}\varepsilon_{\tilde{\mathbf{G}}}
= \mathcal{O}(\varepsilon_{\mathbf{Q}})
\end{equation}
under the assumed encoding accuracy.
The input is normalized, and the ideal and implemented transformed blocks have norm at most $1+\mathcal{O}(\varepsilon_{\mathbf{Q}})$.
Their perturbation therefore changes the residual probability by $\mathcal{O}(\varepsilon_{\mathbf{Q}})$.
Choosing the constants in the polynomial and encoding accuracies gives \eqref{eq:instrument_action}.

An even degree-$d$ transformation uses $d$ alternating queries to $\mathcal{U}_{\tilde{\mathbf{G}}}$ and its inverse.
The additional flag implements the real even transformation and controls only the phase rotations, so controlled access to $\mathcal{U}_{\tilde{\mathbf{G}}}$ is unnecessary.
\end{proof}

\subsection{Residual Preparation and Estimation}

\begin{proof}[Proof of \Cref{th:spectral_residual_preparation}]
The residual branch has amplitude $\|\check{\boldsymbol{\chi}}_{\lambda}^{\perp}\|_2$.
Fixed-point \ac{AA} \cite{gilyen_quantum_2019} prepares its normalized state to error $\varepsilon_{\boldsymbol{\chi}}$ using
\begin{equation}
    \mathcal{O}\left(\frac{1}{\|\check{\boldsymbol{\chi}}_{\lambda}^{\perp}\|_2}
    \log\frac{1}{\varepsilon_{\boldsymbol{\chi}}}\right)
\end{equation}
applications of the residual preparation circuit and its inverse.
Each application uses one $\mathcal{U}_{\mathbf{Q}}$ or $\mathcal{U}_{\mathbf{Q}}^\dagger$ and one $O_{\tilde{\mathbf{x}}_0}$ or $O_{\tilde{\mathbf{x}}_0}^\dagger$.
\end{proof}

\begin{proof}[Proof of \Cref{th:spectral_residual_estimation}]
The residual preparation circuit has success probability $\check{E}_{\lambda}^{\perp}$.
By \ac{AE} \cite{brassard_quantum_2002}, estimation depth $M$ gives additive error
\begin{equation}
    \mathcal{O}\left(\frac{\sqrt{\check{E}_{\lambda}^{\perp}}}{M}+\frac{1}{M^2}\right).
\end{equation}
Choosing $M=\Theta(1/\sqrt{\varepsilon_E})$ yields
\begin{equation}
    \mathcal{O}\left(\sqrt{\check{E}_{\lambda}^{\perp}\varepsilon_E}+\varepsilon_E\right).
\end{equation}
Repetition and median amplification reduce the failure probability to $\delta$ with an additional factor $\mathcal{O}(\log(1/\delta))$.
\end{proof}

\subsection{Verification Cost Separation}

\begin{proof}[Proof of \Cref{th:source_data_separation}]
Set $\alpha_j = 2^{-(j-1)}$ for $j \in \{1,\dots,N/2\}$, so $\alpha_{N/2} = 2^{-(N/2-1)} \le 1/16$ for even $N \ge 10$.
Exchanging $\ket{\mathbf{u}_1} \leftrightarrow \ket{\mathbf{u}_{N/2}}$ gives the rank-one difference
\begin{equation}
    \tilde{\mathbf{G}}-\tilde{\mathbf{G}}_0
    =(\ket{\mathbf{u}_{N/2}}-\ket{\mathbf{u}_1})
    (\bra{\mathbf{v}_1}-\alpha_{N/2}\bra{\mathbf{v}_{N/2}}).
\end{equation}
Consequently,
\begin{equation}
    \|\tilde{\mathbf{G}}-\tilde{\mathbf{G}}_0\|
    =\sqrt{2(1+\alpha_{N/2}^2)}\geq\sqrt{2},
\end{equation}
and
\begin{equation} \label{eq:sep_residual_vec}
    (\tilde{\mathbf{G}}-\tilde{\mathbf{G}}_0)\tilde{\mathbf{b}}_0
    =\sqrt{\frac{2}{N}}(1-\alpha_{N/2})(\ket{\mathbf{u}_{N/2}}-\ket{\mathbf{u}_1}).
\end{equation}
Thus
\begin{equation}
    \|\tilde{\mathbf{G}}\tilde{\mathbf{b}}_0-\tilde{\mathbf{x}}_0\|_2^2
    =\frac{4(1-\alpha_{N/2})^2}{N}
    =\Theta\left(\frac{1}{N}\right),
\end{equation}
proving the first and third relations in \eqref{eq:sep_geometry}.

For part i), the data norm is
\begin{equation}
    \|\tilde{\mathbf{x}}_0\|_2^2
    =\frac{2}{N}\sum_{j=1}^{N/2}4^{-(j-1)}
    =\frac{8(1-4^{-N/2})}{3N}.
\end{equation}
The candidate preserves all singular values and right singular vectors, so
\begin{equation}
    \|\tilde{\mathbf{G}}\tilde{\mathbf{b}}_0\|_2^2
    =\|\tilde{\mathbf{G}}_0\tilde{\mathbf{b}}_0\|_2^2
    =\|\tilde{\mathbf{x}}_0\|_2^2
    =\Theta\left(\frac{1}{N}\right),
\end{equation}
proving the second relation in \eqref{eq:sep_geometry}.
To verify the fourth relation in \eqref{eq:sep_geometry}, note that $N \mapsto \sqrt{N}\,2^{-(N/2-1)}$ is decreasing for even $N \ge 10$ and obeys $5\sqrt{10}/16 = \sqrt{250}/16 < 1$, so $1 < \frac{2^{N/2-1}}{5\sqrt{N}}$.
For any $\tilde{\mathbf{b}} \in \mathbb{R}^{NT}$ with $\|\tilde{\mathbf{b}}\|_2 \le B \le \frac{2^{N/2-1}}{5\sqrt{N}}$, the component along $\ket{\mathbf{u}_1}$ satisfies $|\braket{\mathbf{u}_1|\tilde{\mathbf{G}}\tilde{\mathbf{b}}}| = \alpha_{N/2}|\braket{\mathbf{v}_{N/2}|\tilde{\mathbf{b}}}| \le \alpha_{N/2} B \le \frac{1}{5\sqrt{N}}$ while $\braket{\mathbf{u}_1|\tilde{\mathbf{x}}_0} = \sqrt{\frac{2}{N}}$.
Using $\|\tilde{\mathbf{x}}_0\|_2^2 < 8/(3N)$ and $\sqrt{2} > 7/5$ therefore yields
\begin{equation}
    \frac{\|\tilde{\mathbf{G}}\tilde{\mathbf{b}}-\tilde{\mathbf{x}}_0\|_2^2}{\|\tilde{\mathbf{x}}_0\|_2^2}
    \ge \frac{|\braket{\mathbf{u}_1|(\tilde{\mathbf{G}}\tilde{\mathbf{b}}-\tilde{\mathbf{x}}_0)}|^2}{\|\tilde{\mathbf{x}}_0\|_2^2}
    > \frac{(\sqrt{2} - 1/5)^2/N}{8/(3N)}
    > \frac{27}{50}
    > \frac{1}{2}.
\end{equation}
Hence $(\tilde{\mathbf{G}}_0,\tilde{\mathbf{G}})$ satisfies \Cref{pr:physical_verification} with $\mathbf{W}_{\mathbf{x}}=\mathbf{W}_{\mathbf{b}}=\mathbf{I}_{NT}$, $\varepsilon=1/2$, and any budget $1 \le B \le \frac{2^{N/2-1}}{5\sqrt{N}}$.

The normalized data weight on $\ket{\mathbf{u}_1}$ satisfies
\begin{equation}
    \frac{|\braket{\mathbf{u}_1|\tilde{\mathbf{x}}_0}|^2}
    {\|\tilde{\mathbf{x}}_0\|_2^2}
    =\frac{3}{4(1-4^{-N/2})}>\frac{3}{4}.
\end{equation}
For the generating instance,
\begin{equation}
    E_{\lambda}^{\perp}(\tilde{\mathbf{G}}_0, \tilde{\mathbf{x}}_0)
    =\frac{\sum_{\alpha_j\leq\lambda}\alpha_j^2}{\sum_{j=1}^{N/2}\alpha_j^2}
    =\frac{\sum_{j=3}^{N/2}4^{-(j-1)}}{\sum_{j=1}^{N/2}4^{-(j-1)}}
    =\frac{1}{16}\frac{1-4^{-(N/2-2)}}{1-4^{-N/2}}
    <\frac{1}{16}.
\end{equation}
For the candidate, $\ket{\mathbf{u}_1}$ carries singular value $\alpha_{N/2} \le 1/16 = \lambda/4 < \lambda/2$, so $E_{\lambda/2}^{\perp}(\tilde{\mathbf{G}}, \tilde{\mathbf{x}}_0)>3/4$.
Applying \Cref{lem:spectral_instrument} with $\varepsilon_{\mathbf{Q}}=1/16$ gives
\begin{equation}
    \check{E}_{\lambda}^{\perp}(\tilde{\mathbf{G}}_0, \tilde{\mathbf{x}}_0)<\frac{1}{8},
    \qquad
    \check{E}_{\lambda}^{\perp}(\tilde{\mathbf{G}}, \tilde{\mathbf{x}}_0)>\frac{11}{16}.
\end{equation}
The polynomial degree is
\begin{equation}
    d=\mathcal{O}\left(\frac{1}{\lambda}\log\frac{1}{\varepsilon_{\mathbf{Q}}}\right)
    =\mathcal{O}(1).
\end{equation}
Estimating the residual probability to fixed additive error below $1/8$ and deciding at threshold $1/2$ requires $\mathcal{O}(\log(1/\delta))$ repetitions.
This proves part i).

For part ii), prepare $\ket{\tilde{\mathbf{x}}_0}$ with all flag and ancillary registers zero, apply $\mathcal{U}_{\mathbf{x}}^\dagger$, and mark the all-zero outcome.
For the generating instance, its probability is
\begin{equation}
    q_0
    =|\braket{\tilde{\mathbf{x}}_0|\tilde{\mathbf{G}}_0\tilde{\mathbf{b}}_0}|^2
    =\|\tilde{\mathbf{x}}_0\|_2^2
    =\frac{8(1-4^{-N/2})}{3N}.
\end{equation}
For the candidate,
\begin{equation}
    q_1
    =|\braket{\tilde{\mathbf{x}}_0|\tilde{\mathbf{G}}\tilde{\mathbf{b}}_0}|^2
    =\frac{2\left(\sum_{j=1}^{N/2}\alpha_j^2-(1-\alpha_{N/2})^2\right)^2}
    {N\sum_{j=1}^{N/2}\alpha_j^2}.
\end{equation}
Therefore,
\begin{equation}
    \frac{q_1}{q_0}
    =\left(1-\frac{(1-\alpha_{N/2})^2}{\sum_{j=1}^{N/2}\alpha_j^2}\right)^2
    \leq\left(\frac{71}{192}\right)^2<\frac{1}{4},
\end{equation}
using $\alpha_{N/2}\leq1/16\leq1/12$ and $1<\sum_j\alpha_j^2<4/3$.
Since $q_0\geq2/N$, the probabilities differ by at least $3/(2N)$.
\ac{AE} at depth $M=\Theta(\sqrt{N})$ distinguishes them with constant probability.
The known data norm fixes $q_0$ and a valid decision threshold.
Median repetition gives the stated upper bound.

For the lower bound, choose a valid $\mathcal{U}_{\mathbf{x}}^{(0)}$ whose constrained input column has flagged component $\tilde{\mathbf{x}}_0$ and a garbage component orthogonal to the flagged subspace.
Since
\begin{equation}
    \|\tilde{\mathbf{G}}\tilde{\mathbf{b}}_0\|_2=\|\tilde{\mathbf{x}}_0\|_2,
\end{equation}
replacing the flagged component by $\tilde{\mathbf{G}}\tilde{\mathbf{b}}_0$ while preserving the garbage gives another normalized column.
Let $\mathbf{R}$ be the shortest two-dimensional rotation between these complete columns, acting as the identity on their orthogonal complement.
Its spectral-norm distance from the identity equals the Euclidean distance between the columns.
Their difference is supported entirely in the flagged component.

Define $\mathcal{U}_{\mathbf{x}}^{(1)}=\mathbf{R}\mathcal{U}_{\mathbf{x}}^{(0)}$.
Then
\begin{equation}
\begin{aligned}
    \|\mathbf{R}-\mathbf{I}\|^2
    &=\|\mathcal{U}_{\mathbf{x}}^{(1)}\ket{0}_f\ket{0}_a\ket{0}
    -\mathcal{U}_{\mathbf{x}}^{(0)}\ket{0}_f\ket{0}_a\ket{0}\|_2^2\\
    &=\|\tilde{\mathbf{G}}\tilde{\mathbf{b}}_0-\tilde{\mathbf{x}}_0\|_2^2.
\end{aligned}
\end{equation}
This is a valid candidate forward encoding, and
\begin{equation}
\begin{aligned}
    \|\mathcal{U}_{\mathbf{x}}^{(1)}-\mathcal{U}_{\mathbf{x}}^{(0)}\|
    &=\|(\mathbf{R}-\mathbf{I})\mathcal{U}_{\mathbf{x}}^{(0)}\|
    =\|\mathbf{R}-\mathbf{I}\|\\
    &=\|\tilde{\mathbf{G}}\tilde{\mathbf{b}}_0-\tilde{\mathbf{x}}_0\|_2
    =\frac{2(1-\alpha_{N/2})}{\sqrt{N}}
    =\mathcal{O}(N^{-1/2}).
\end{aligned}
\end{equation}
The same bound holds for controlled versions and inverses.
The source and data preparation oracles and the known data norm are identical in both promise cases.
A hybrid argument replacing one forward-oracle query at a time therefore bounds the final-state difference after $Q$ queries by $\mathcal{O}(Q/\sqrt{N})$.
Success probability at least $2/3$ requires constant trace distance, implying
\begin{equation}
    Q=\Omega(\sqrt{N}).
\end{equation}
This proves part ii).
\end{proof}

\section{Spectral Certificates} \label{s:certificate_definitions}
\subsection{Verification Monotonicity} \label{s:certificate_mono}

\begin{proof}[Proof of \Cref{lem:verif_mono}]
For $0\leq\lambda_1\leq\lambda_2$, every singular value above $\lambda_2$ is also above $\lambda_1$.
The retained subspaces are nested, so
\begin{equation}
    \mathbf{Q}_{\lambda_2}\mathbf{Q}_{\lambda_1}=\mathbf{Q}_{\lambda_2}.
\end{equation}
Consequently,
\begin{equation}
    \mathbf{Q}_{\lambda_2}^{\perp}\ket{\tilde{\mathbf{x}}_0}
    =\mathbf{Q}_{\lambda_1}^{\perp}\ket{\tilde{\mathbf{x}}_0}
    +(\mathbf{Q}_{\lambda_1}-\mathbf{Q}_{\lambda_2})\ket{\tilde{\mathbf{x}}_0}.
\end{equation}
The two terms belong to orthogonal singular subspaces.
Taking squared norms gives
\begin{equation}
    E_{\lambda_2}^{\perp}(\tilde{\mathbf{G}}, \tilde{\mathbf{x}}_0)
    =E_{\lambda_1}^{\perp}(\tilde{\mathbf{G}}, \tilde{\mathbf{x}}_0)
    +\|(\mathbf{Q}_{\lambda_1}-\mathbf{Q}_{\lambda_2})\ket{\tilde{\mathbf{x}}_0}\|_2^2
    \geq E_{\lambda_1}^{\perp}(\tilde{\mathbf{G}}, \tilde{\mathbf{x}}_0).
\end{equation}
\end{proof}

\subsection{Certificate Composition and Construction} \label{s:certificate_comp}
\subsubsection{Certified Quantum Spectral Verification}

\begin{proof}[Proof of \Cref{lem:det_certificate_composition}]
In the accept case of \Cref{pr:qsv_problem}, $E_{\lambda}^{\perp}(\tilde{\mathbf{G}}, \tilde{\mathbf{x}}_0) \leq c_E$, which includes $\tilde{\mathbf{G}}_0$ since $E_{\lambda}^{\perp}(\tilde{\mathbf{G}}_0, \tilde{\mathbf{x}}_0) \leq c_E^+(\lambda) \leq c_E$.
The upper bound of \Cref{lem:spectral_instrument} therefore implies
\begin{equation}
    \check{E}_{\lambda}^{\perp}(\tilde{\mathbf{G}}, \tilde{\mathbf{x}}_0) \leq E_{\lambda}^{\perp}(\tilde{\mathbf{G}}, \tilde{\mathbf{x}}_0) + \varepsilon_{\mathbf{Q}} \leq c_E + \varepsilon_{\mathbf{Q}}.
\end{equation}
In the reject case of \Cref{pr:qsv_problem}, the lower bound gives
\begin{equation}
    \check{E}_{\lambda}^{\perp}(\tilde{\mathbf{G}}, \tilde{\mathbf{x}}_0)
    \geq E_{\lambda/2}^{\perp}(\tilde{\mathbf{G}}, \tilde{\mathbf{x}}_0)-\varepsilon_{\mathbf{Q}}
    \geq c_E+\Delta-\varepsilon_{\mathbf{Q}}.
\end{equation}
Subtracting the accepted upper bound from the rejected lower bound gives the gap $\Delta-2\varepsilon_{\mathbf{Q}}$.
The \ac{QSVT} degree follows from \Cref{lem:spectral_instrument}.
\end{proof}

\begin{proof}[Proof of \Cref{th:certified_spectral_verification}]
Set $\varepsilon_{\mathbf{Q}}=\Delta/8$ in \Cref{lem:det_certificate_composition}.
Then
\begin{equation}
    \begin{aligned}
        \check{E}_{\lambda}^{\perp}(\tilde{\mathbf{G}}, \tilde{\mathbf{x}}_0) &\leq c_E + \frac{\Delta}{8}, \\
        \check{E}_{\lambda}^{\perp}(\tilde{\mathbf{G}}, \tilde{\mathbf{x}}_0) &\geq c_E + \frac{7\Delta}{8}
    \end{aligned}
\end{equation}
for the accept and reject cases of \Cref{pr:qsv_problem}, respectively.

Write $\check{E}_{\lambda}^{\perp} = \check{E}_{\lambda}^{\perp}(\tilde{\mathbf{G}}, \tilde{\mathbf{x}}_0)$ and let $p$ be the residual probability with actual input $O_{\tilde{\mathbf{x}}_0}\ket{0}$.
Unitary invariance and contractivity of the residual projection imply
\begin{equation}
    |\sqrt{p}-\sqrt{\check{E}_{\lambda}^{\perp}}|\leq\varepsilon'.
\end{equation}
Since both probabilities lie in $[0,1]$,
\begin{equation}
    |p-\check{E}_{\lambda}^{\perp}|
    =|\sqrt{p}-\sqrt{\check{E}_{\lambda}^{\perp}}|
    (\sqrt{p}+\sqrt{\check{E}_{\lambda}^{\perp}})
    \leq2\varepsilon'\leq\frac{\Delta}{16}.
\end{equation}

Apply \Cref{th:spectral_residual_estimation} to the actual prepared state with
\begin{equation}
    \varepsilon_E=\Theta\left(\frac{\Delta^2}{c_E+\Delta}\right).
\end{equation}
Using $c_E+\Delta\geq\Delta$ and $2\sqrt{p(c_E+\Delta)}\leq p+c_E+\Delta$, a sufficiently small constant gives, with probability at least $1-\delta$,
\begin{equation}
    |\widehat{E}_{\lambda}^{\perp}-p|
    \leq\frac{\Delta}{32}\left(1+\frac{p}{c_E+\Delta}\right).
\end{equation}
Hence
\begin{equation} \label{eq:certified_verification_ae_error}
\begin{aligned}
    |\widehat{E}_{\lambda}^{\perp}-\check{E}_{\lambda}^{\perp}|
    &\leq2\varepsilon'+\frac{\Delta}{32}
    \left(1+\frac{\check{E}_{\lambda}^{\perp}+2\varepsilon'}{c_E+\Delta}\right)\\
    &\leq\frac{\Delta}{8}
    \left(1+\frac{\check{E}_{\lambda}^{\perp}}{c_E+\Delta}\right).
\end{aligned}
\end{equation}
For an accepted candidate, $\check{E}_{\lambda}^{\perp}\leq c_E+\Delta/8\leq c_E+\Delta$, so
\begin{equation}
    \widehat{E}_{\lambda}^{\perp}
    \leq\check{E}_{\lambda}^{\perp}+\frac{\Delta}{4}
    \leq c_E+\frac{3\Delta}{8}.
\end{equation}
For a rejected candidate,
\begin{equation}
\begin{aligned}
    \widehat{E}_{\lambda}^{\perp}
    &\geq\left(1-\frac{\Delta}{8(c_E+\Delta)}\right)
    \check{E}_{\lambda}^{\perp}-\frac{\Delta}{8}\\
    &\geq\left(1-\frac{\Delta}{8(c_E+\Delta)}\right)
    \left(c_E+\frac{7\Delta}{8}\right)-\frac{\Delta}{8}\\
    &\geq c_E+\frac{5\Delta}{8}.
\end{aligned}
\end{equation}
The second inequality uses positivity of the coefficient of $\check{E}_{\lambda}^{\perp}$; the last uses $c_E+7\Delta/8\leq c_E+\Delta$.
Thus accepting when
\begin{equation} \label{eq:certified_verification_decision}
    \widehat{E}_{\lambda}^{\perp}\leq c_E+\frac{\Delta}{2}
\end{equation}
and rejecting otherwise correctly classifies both promise cases with probability at least $1-\delta$.

The estimation uses
\begin{equation}
    \mathcal{O}\left(\frac{1}{\sqrt{\varepsilon_E}}\log\frac{2}{\delta}\right)
    =\mathcal{O}\left(\frac{\sqrt{c_E+\Delta}}{\Delta}\log\frac{2}{\delta}\right)
\end{equation}
queries to $\mathcal{U}_{\mathbf{Q}}$ or its inverse and to $O_{\tilde{\mathbf{x}}_0}$ or its inverse.
Each residual-encoding query uses
\begin{equation}
    d=\mathcal{O}\left(\frac{\alpha_{\tilde{\mathbf{G}}}}{\lambda}
    \log\frac{8}{\Delta}\right)
\end{equation}
queries to $\mathcal{U}_{\tilde{\mathbf{G}}}$ or its inverse.
Multiplying by $d$ proves \eqref{eq:certified_verification_model_queries}.
The preparation count gives \eqref{eq:certified_verification_data_queries}.
\end{proof}

\begin{proof}[Proof of \Cref{lem:robust_completeness}]
Let $P_d(s) = \widehat{P}_d(s/2)$ be the even real polynomial of degree $d \geq 2$ from the proof of \Cref{lem:spectral_instrument} at $\varepsilon_{\mathbf{Q}} = \Delta/8$, where $|\widehat{P}_d(u)| \leq 1$ on $[-1, 1]$.
Let 
\begin{equation}
    \tilde{\mathbf{G}}_{\mathrm{imp}} = \alpha_{\tilde{\mathbf{G}}}\big(\bra{0}_{a_{\tilde{\mathbf{G}}}} \otimes \mathbf{I}_{NT}\big)\mathcal{U}_{\tilde{\mathbf{G}}}\big(\ket{0}_{a_{\tilde{\mathbf{G}}}} \otimes \mathbf{I}_{NT}\big),
\end{equation}
denote the block encoded by $\mathcal{U}_{\tilde{\mathbf{G}}}$, so $\|\tilde{\mathbf{G}}_{\mathrm{imp}}\| \leq \alpha_{\tilde{\mathbf{G}}}$, $\|\tilde{\mathbf{G}}_{\mathrm{imp}} - \tilde{\mathbf{G}}\| \leq \varepsilon_{\tilde{\mathbf{G}}}$, and $\check{\boldsymbol{\chi}}_\lambda^\perp(\tilde{\mathbf{G}}) = P_d^{(\mathrm{SV})}(\tilde{\mathbf{G}}_{\mathrm{imp}}^\dagger/\alpha_{\tilde{\mathbf{G}}})\ket{\tilde{\mathbf{x}}_0}$.

Choose the hidden constant in the encoding accuracy of \Cref{lem:spectral_instrument} sufficiently small that $(d/\alpha_{\tilde{\mathbf{G}}})\varepsilon_{\tilde{\mathbf{G}}} \le \varepsilon_{\mathbf{Q}}/8$. 
At $\varepsilon_{\mathbf{Q}} = \Delta/8$, using $c_E + \Delta \le 1$, this gives
\begin{equation}
\frac{d}{\alpha_{\tilde{\mathbf{G}}}}\varepsilon_{\tilde{\mathbf{G}}} \le \frac{\Delta}{64} \le \frac{\Delta}{64\sqrt{c_E + \Delta}}.
\end{equation}
Choosing a sufficiently small implied constant in \eqref{eq:robust_completeness} with $d = \mathcal{O}\bigl((\alpha_{\tilde{\mathbf{G}}}/\lambda)(1 + \log(1/\Delta))\bigr)$ yields
\begin{equation} \label{eq:robust_perturbation_budget}
    \frac{d}{\alpha_{\tilde{\mathbf{G}}}}\left(\varepsilon_{\tilde{\mathbf{G}}} + \|\tilde{\mathbf{G}} - \tilde{\mathbf{G}}_0\|\right) \leq \frac{\Delta}{32\sqrt{c_E + \Delta}}.
\end{equation}
Since $d \geq 2$ and $\Delta/\sqrt{c_E + \Delta} \leq \sqrt{\Delta} \leq 1$, this ensures $\varepsilon_{\tilde{\mathbf{G}}} + \|\tilde{\mathbf{G}} - \tilde{\mathbf{G}}_0\| < \alpha_{\tilde{\mathbf{G}}}/2$ and hence $\|\tilde{\mathbf{G}}_0\| \leq \frac{3}{2}\alpha_{\tilde{\mathbf{G}}}$.
Set $\mathbf{A} = \tilde{\mathbf{G}}_{\mathrm{imp}}^\dagger/(2\alpha_{\tilde{\mathbf{G}}})$ and $\tilde{\mathbf{A}} = \tilde{\mathbf{G}}_0^\dagger/(2\alpha_{\tilde{\mathbf{G}}})$, so $\|\mathbf{A}\| \leq 1/2$, $\|\tilde{\mathbf{A}}\| \leq 3/4$, $\|\mathbf{A} - \tilde{\mathbf{A}}\| \leq 1/4$, and $\|\mathbf{A} - \tilde{\mathbf{A}}\| + \|(\mathbf{A} + \tilde{\mathbf{A}})/2\|^2 \leq 41/64 < 1$.
The Lipschitz robustness bound applies also to the real polynomial $\widehat{P}_d$: complete it to a degree-$d$ \ac{QSP}-admissible complex polynomial with real part $\widehat{P}_d$, and average the bounds for that polynomial and its coefficientwise conjugate.
Because $P_d$ is even, $P_d^{(\mathrm{SV})}(\mathbf{X}/\alpha_{\tilde{\mathbf{G}}}) = \widehat{P}_d^{(\mathrm{SV})}(\mathbf{X}/(2\alpha_{\tilde{\mathbf{G}}}))$, and Lipschitz robustness of singular value transformation away from unit norm \cite{gilyen_quantum_2019} together with \eqref{eq:robust_perturbation_budget} gives
\begin{equation}
    \left\|P_d^{(\mathrm{SV})}\!\left(\frac{\tilde{\mathbf{G}}_{\mathrm{imp}}^\dagger}{\alpha_{\tilde{\mathbf{G}}}}\right) - P_d^{(\mathrm{SV})}\!\left(\frac{\tilde{\mathbf{G}}_0^\dagger}{\alpha_{\tilde{\mathbf{G}}}}\right)\right\|
    \leq d\sqrt{\frac{2}{1 - \|(\mathbf{A} + \tilde{\mathbf{A}})/2\|^2}}\,\|\mathbf{A} - \tilde{\mathbf{A}}\|
    \leq \frac{d}{\alpha_{\tilde{\mathbf{G}}}}\left(\varepsilon_{\tilde{\mathbf{G}}} + \|\tilde{\mathbf{G}} - \tilde{\mathbf{G}}_0\|\right)
    \leq \frac{\Delta}{32\sqrt{c_E + \Delta}}.
\end{equation}

Every singular value of $\tilde{\mathbf{G}}_0/\alpha_{\tilde{\mathbf{G}}}$ lies in $[0, 3/2] \subset [0, 2]$, so the exact-block upper bound in the proof of \Cref{lem:spectral_instrument} at $\varepsilon_{\mathbf{Q}} = \Delta/8$ with $E_{\lambda}^\perp(\tilde{\mathbf{G}}_0, \tilde{\mathbf{x}}_0) \leq c_E^+(\lambda) \leq c_E$ gives $\|P_d^{(\mathrm{SV})}(\tilde{\mathbf{G}}_0^\dagger/\alpha_{\tilde{\mathbf{G}}})\ket{\tilde{\mathbf{x}}_0}\|_2^2 \leq c_E + \Delta/8$.
By the triangle inequality,
\begin{equation}
    \check{E}_\lambda^\perp(\tilde{\mathbf{G}}, \tilde{\mathbf{x}}_0) \leq \left(\sqrt{c_E + \frac{\Delta}{8}} + \frac{\Delta}{32\sqrt{c_E + \Delta}}\right)^2 \leq c_E + \frac{\Delta}{8} + \frac{\Delta}{16} + \frac{\Delta}{1024} \leq c_E + \frac{\Delta}{4}.
\end{equation}
The lower bound of \Cref{lem:spectral_instrument} at $\varepsilon_{\mathbf{Q}} = \Delta/8$ then yields $E_{\lambda/2}^\perp(\tilde{\mathbf{G}}, \tilde{\mathbf{x}}_0) \leq \check{E}_\lambda^\perp(\tilde{\mathbf{G}}, \tilde{\mathbf{x}}_0) + \Delta/8 \leq c_E + 3\Delta/8 < c_E + \Delta$.
Since $\check{E}_\lambda^\perp(\tilde{\mathbf{G}}, \tilde{\mathbf{x}}_0) \leq c_E + \Delta/4 \leq c_E + \Delta$, the estimation bound in the proof of \Cref{th:certified_spectral_verification} gives $\widehat{E}_\lambda^\perp \leq \check{E}_\lambda^\perp(\tilde{\mathbf{G}}, \tilde{\mathbf{x}}_0) + \Delta/4 \leq c_E + \Delta/2$ with probability at least $1 - \delta$, satisfying the acceptance rule $\widehat{E}_\lambda^\perp \leq c_E + \Delta/2$.
\end{proof}

\subsubsection{Baseline Certificate}

\begin{proof}[Proof of \Cref{lem:single_experiment_certificate}]
The weak singular subspace satisfies
\begin{equation}
    \|\mathbf{Q}_{0,\lambda}^{\perp}\tilde{\mathbf{G}}_0\|\leq\lambda.
\end{equation}
Using $\tilde{\mathbf{x}}_0=\tilde{\mathbf{G}}_0\tilde{\mathbf{b}}_0$ gives
\begin{equation}
\begin{aligned}
    E_{\lambda}^{\perp}(\tilde{\mathbf{G}}_0, \tilde{\mathbf{x}}_0)
    &=\frac{\|\mathbf{Q}_{0,\lambda}^{\perp}\tilde{\mathbf{x}}_0\|_2^2}
    {\|\tilde{\mathbf{x}}_0\|_2^2}\\
    &=\frac{\|\mathbf{Q}_{0,\lambda}^{\perp}\tilde{\mathbf{G}}_0\tilde{\mathbf{b}}_0\|_2^2}
    {\|\tilde{\mathbf{x}}_0\|_2^2}
    \leq\lambda^2\frac{\|\tilde{\mathbf{b}}_0\|_2^2}{\|\tilde{\mathbf{x}}_0\|_2^2}.
\end{aligned}
\end{equation}
Together with $E_{\lambda}^{\perp}(\tilde{\mathbf{G}}_0, \tilde{\mathbf{x}}_0)\leq1$, this proves \eqref{eq:single_experiment_tail_certificate}.

The input and output have at most $\rank(\mathbf{P}_{\mathbf{b}})$ and $\rank(\mathbf{P}_{\mathbf{x}})$ active coordinates.
Applying the fixed diagonal weighting factors and evaluating their squared norms requires
\begin{equation}
    \mathcal{O}\left(\rank(\mathbf{P}_{\mathbf{x}})+\rank(\mathbf{P}_{\mathbf{b}})\right)
\end{equation}
arithmetic operations.
Forming the ratio, multiplying by $\lambda^2$, and taking the minimum with one requires $\mathcal{O}(1)$ further operations.
Combining this with the single forward acquisition and \Cref{ass:experimental_acquisition_cost} gives the claimed certification cost.
If instead $\mathbf{b}_0$ is applied in analog and $\|\tilde{\mathbf{b}}_0\|_2^2$ is known, digital input weighting and input-norm evaluation are omitted.
Applying the fixed diagonal weighting factor $\mathbf{R}_{\mathbf{x}}$ to the acquired output, evaluating $\|\tilde{\mathbf{x}}_0\|_2^2$, and performing the remaining $\mathcal{O}(1)$ scalar operations then require $\mathcal{O}(\rank(\mathbf{P}_{\mathbf{x}}))$ arithmetic operations.
By \Cref{ass:experimental_acquisition_cost}, the analog forward acquisition also has complexity $\mathcal{O}(\rank(\mathbf{P}_{\mathbf{x}}))$, giving the claimed analog certification cost.
\end{proof}

\subsubsection{Dictionary Certificate}

\begin{proof}[Proof of \Cref{lem:dictionary_certificate}]
For every $\mathbf{c}\in\mathbb{C}^k$,
\begin{equation}
\begin{aligned}
    \|\mathbf{Q}_{0,\lambda}^{\perp}\tilde{\mathbf{x}}_0^{(1)}\|_2
    &\leq\|\tilde{\mathbf{x}}_0^{(1)}-\tilde{\mathbf{X}}_k\mathbf{c}\|_2
    +\|\mathbf{Q}_{0,\lambda}^{\perp}\tilde{\mathbf{X}}_k\mathbf{c}\|_2\\
    &=\|\tilde{\mathbf{x}}_0^{(1)}-\tilde{\mathbf{X}}_k\mathbf{c}\|_2
    +\|\mathbf{Q}_{0,\lambda}^{\perp}\tilde{\mathbf{G}}_0\tilde{\mathbf{B}}_k\mathbf{c}\|_2\\
    &\leq\|\tilde{\mathbf{x}}_0^{(1)}-\tilde{\mathbf{X}}_k\mathbf{c}\|_2
    +\lambda\|\tilde{\mathbf{B}}_k\mathbf{c}\|_2.
\end{aligned}
\end{equation}
The last inequality uses $\|\mathbf{Q}_{0,\lambda}^{\perp}\tilde{\mathbf{G}}_0\|\leq\lambda$.
Minimizing, squaring, dividing by $\|\tilde{\mathbf{x}}_0^{(1)}\|_2^2$, and using $E_{\lambda}^{\perp}(\tilde{\mathbf{G}}_0, \tilde{\mathbf{x}}_0)\leq1$ proves $E_{\lambda}^{\perp}(\tilde{\mathbf{G}}_0, \tilde{\mathbf{x}}_0)\leq c_{E,k}^+(\lambda)$.

The minimum is attained.
Since $\tilde{\mathbf{X}}_k=\tilde{\mathbf{G}}_0\tilde{\mathbf{B}}_k$, we have $\ker(\tilde{\mathbf{B}}_k)\subseteq\ker(\tilde{\mathbf{X}}_k)$.
The objective is constant along $\ker(\tilde{\mathbf{B}}_k)$.
On its orthogonal complement, $\tilde{\mathbf{B}}_k$ is injective and $\lambda\|\tilde{\mathbf{B}}_k\mathbf{c}\|_2$ makes the objective coercive.

Appending a probe enlarges the coefficient space.
Setting its coefficient to zero recovers the previous optimization, so
\begin{equation}
    c_{E,k+1}^+(\lambda)\leq c_{E,k}^+(\lambda).
\end{equation}
For every fixed coefficient vector, the objective is nondecreasing in $\lambda$, giving the other monotonicity statement.

For $k=1$, the inner minimization is
\begin{equation}
    \min_{c\in\mathbb{C}}
    \left(\|\tilde{\mathbf{x}}_0^{(1)}\|_2|1-c|
    +\lambda\|\tilde{\mathbf{b}}_0^{(1)}\|_2|c|\right).
\end{equation}
Using $|1-c|+|c|\geq1$ bounds this below by
\begin{equation}
    \min\left\{\|\tilde{\mathbf{x}}_0^{(1)}\|_2,
    \lambda\|\tilde{\mathbf{b}}_0^{(1)}\|_2\right\},
\end{equation}
with equality at $c=0$ or $c=1$.
Consequently,
\begin{equation}
    c_{E,1}^+(\lambda)
    =\min\left\{1,\lambda^2
    \frac{\|\tilde{\mathbf{b}}_0^{(1)}\|_2^2}{\|\tilde{\mathbf{x}}_0^{(1)}\|_2^2}\right\},
\end{equation}
recovering the baseline certificate.

For the computational cost, let $\mathbf{e}_1\in\mathbb{C}^k$ be the first standard basis vector.
Since $\tilde{\mathbf{x}}_0^{(1)}=\tilde{\mathbf{X}}_k\mathbf{e}_1$, the objective depends only on
\begin{equation}
    \mathbf{H}_{\mathbf{x}}=\tilde{\mathbf{X}}_k^\dagger\tilde{\mathbf{X}}_k,
    \qquad
    \mathbf{H}_{\mathbf{b}}=\tilde{\mathbf{B}}_k^\dagger\tilde{\mathbf{B}}_k,
\end{equation}
through
\begin{equation}
\begin{aligned}
    \|\tilde{\mathbf{x}}_0^{(1)}-\tilde{\mathbf{X}}_k\mathbf{c}\|_2^2
    &=(\mathbf{e}_1-\mathbf{c})^\dagger\mathbf{H}_{\mathbf{x}}(\mathbf{e}_1-\mathbf{c}),\\
    \|\tilde{\mathbf{B}}_k\mathbf{c}\|_2^2
    &=\mathbf{c}^\dagger\mathbf{H}_{\mathbf{b}}\mathbf{c}.
\end{aligned}
\end{equation}
Forming these Gram matrices costs
\begin{equation}
    \mathcal{O}\left(k^2\big(\rank(\mathbf{P}_{\mathbf{x}})+\rank(\mathbf{P}_{\mathbf{b}})\big)\right).
\end{equation}
Positive-semidefinite factorizations $\mathbf{H}_{\mathbf{x}}=\mathbf{C}_{\mathbf{x}}^\dagger\mathbf{C}_{\mathbf{x}}$ and $\mathbf{H}_{\mathbf{b}}=\mathbf{C}_{\mathbf{b}}^\dagger\mathbf{C}_{\mathbf{b}}$ cost $\mathcal{O}(k^3)$.
Take a column-pivoted (rank-revealing) QR factorization, absorbing the column permutation into $\mathbf{F}$,
\begin{equation}
    \begin{bmatrix}\mathbf{C}_{\mathbf{x}}\\ \lambda\mathbf{C}_{\mathbf{b}}\end{bmatrix}
    =\begin{bmatrix}\mathbf{V}_{\mathbf{x}}\\ \mathbf{V}_{\mathbf{b}}\end{bmatrix}\mathbf{F},
    \qquad
    \mathbf{V}_{\mathbf{x}}^\dagger\mathbf{V}_{\mathbf{x}}
    +\mathbf{V}_{\mathbf{b}}^\dagger\mathbf{V}_{\mathbf{b}}=\mathbf{I},
\end{equation}
where $\mathbf{F}$ has full row rank and at most $k$ rows.
This also costs $\mathcal{O}(k^3)$.

Set
\begin{equation}
    \boldsymbol{\zeta}=\frac{\mathbf{F}\mathbf{c}}{\|\tilde{\mathbf{x}}_0^{(1)}\|_2}.
\end{equation}
The normalized inner minimization is equivalent to
\begin{equation}
\begin{aligned}
    \operatorname*{minimize}_{\boldsymbol{\zeta},r_{\mathbf{x}},r_{\mathbf{b}}}\quad
    &r_{\mathbf{x}}+r_{\mathbf{b}},\\
    \mathrm{subject\ to}\quad
    &\left\|\frac{\mathbf{C}_{\mathbf{x}}\mathbf{e}_1}
    {\|\tilde{\mathbf{x}}_0^{(1)}\|_2}-\mathbf{V}_{\mathbf{x}}\boldsymbol{\zeta}\right\|_2
    \leq r_{\mathbf{x}},\\
    &\|\mathbf{V}_{\mathbf{b}}\boldsymbol{\zeta}\|_2\leq r_{\mathbf{b}},\\
    &\|\boldsymbol{\zeta}\|_2^2+r_{\mathbf{x}}^2+r_{\mathbf{b}}^2\leq9.
\end{aligned}
\end{equation}
The final constraint is redundant at an optimum.
Indeed, $\|\mathbf{C}_{\mathbf{x}}\mathbf{e}_1\|_2=\|\tilde{\mathbf{x}}_0^{(1)}\|_2$, so $\boldsymbol{\zeta}=\mathbf{0}$, $r_{\mathbf{x}}=1$, $r_{\mathbf{b}}=0$ is feasible.
Also,
\begin{equation}
\begin{aligned}
    \|\boldsymbol{\zeta}\|_2
    &=\left\|\begin{bmatrix}\mathbf{V}_{\mathbf{x}}\boldsymbol{\zeta}\\
    \mathbf{V}_{\mathbf{b}}\boldsymbol{\zeta}\end{bmatrix}\right\|_2\\
    &\leq1+\left\|\frac{\mathbf{C}_{\mathbf{x}}\mathbf{e}_1}
    {\|\tilde{\mathbf{x}}_0^{(1)}\|_2}-\mathbf{V}_{\mathbf{x}}\boldsymbol{\zeta}\right\|_2
    +\|\mathbf{V}_{\mathbf{b}}\boldsymbol{\zeta}\|_2.
\end{aligned}
\end{equation}
An optimizer can therefore be chosen with nonnegative $r_{\mathbf{x}},r_{\mathbf{b}}$, their sum at most one, and $\|\boldsymbol{\zeta}\|_2\leq2$.
It satisfies
\begin{equation}
    \|\boldsymbol{\zeta}\|_2^2+r_{\mathbf{x}}^2+r_{\mathbf{b}}^2\leq5<9.
\end{equation}
Full row rank of $\mathbf{F}$ preserves the optimum, which is $\sqrt{c_{E,k}^+(\lambda)}$.

After separating $\boldsymbol{\zeta}$ into real and imaginary parts, this is a bounded conic quadratic program.
For $n$ real design variables, $m$ conic quadratic inequalities of vector dimensions $k_i$, and an explicit Euclidean radius bound, \cite{ben2001lectures} gives an $\varepsilon$-solution using
\begin{equation}
    \mathcal{O}\left(
    \sqrt{m+1}\,n\left(n^2+m+\sum_{i=0}^{m}k_i^2\right)
    \log\frac{\operatorname{Size}+\|\operatorname{Data}\|_1+\varepsilon^2}{\varepsilon}
    \right)
\end{equation}
arithmetic operations.
Here there are $\mathcal{O}(k)$ variables, two conic inequalities of dimension $\mathcal{O}(k)$, and a constant radius bound.
Moreover, $\|\mathbf{V}_{\mathbf{x}}\|,\|\mathbf{V}_{\mathbf{b}}\|\leq1$ and
\begin{equation}
    \left\|\frac{\mathbf{C}_{\mathbf{x}}\mathbf{e}_1}
    {\|\tilde{\mathbf{x}}_0^{(1)}\|_2}\right\|_2=1.
\end{equation}
There are therefore $\mathcal{O}(k^2)$ scalar data of bounded magnitude, giving $\operatorname{Size}+\|\operatorname{Data}\|_1=\mathcal{O}(k^2)$.
The optimization cost is consequently
\begin{equation}
    \mathcal{O}\left(k^3\log\frac{2k}{\varepsilon}\right).
\end{equation}

Choose $\varepsilon=\varepsilon_{\mathrm{opt}}/6$.
An $\varepsilon$-solution in \cite{ben2001lectures} violates each conic constraint by at most $\varepsilon$ and exceeds the optimal objective by at most $\varepsilon$.
Thus
\begin{equation}
\begin{aligned}
    &\left\|\frac{\mathbf{C}_{\mathbf{x}}\mathbf{e}_1}{\|\tilde{\mathbf{x}}_0^{(1)}\|_2}
    -\mathbf{V}_{\mathbf{x}}\widehat{\boldsymbol{\zeta}}\right\|_2
    +\|\mathbf{V}_{\mathbf{b}}\widehat{\boldsymbol{\zeta}}\|_2\\
    &\qquad\leq\widehat{r}_{\mathbf{x}}+\widehat{r}_{\mathbf{b}}+2\varepsilon
    \leq\sqrt{c_{E,k}^+(\lambda)}+3\varepsilon,
\end{aligned}
\end{equation}
with the last expression at most $1+3\varepsilon$ when the outer minimum in \eqref{eq:dictionary_certificate_objective} is active.
Because $\mathbf{F}$ has full row rank, coefficients satisfying
\begin{equation}
    \mathbf{F}\widehat{\mathbf{c}}
    =\|\tilde{\mathbf{x}}_0^{(1)}\|_2\widehat{\boldsymbol{\zeta}}
\end{equation}
exist and can be obtained in $\mathcal{O}(k^3)$ operations.

The exact minimum is no larger than the objective at these coefficients.
The map $u\mapsto\min\{1,u^2\}$ is $2$-Lipschitz on $u\geq0$.
Therefore,
\begin{equation}
\begin{aligned}
    c_{E,k}^+(\lambda)
    &\leq\min\left\{1,
    \frac{\big(\|\tilde{\mathbf{x}}_0^{(1)}-\tilde{\mathbf{X}}_k\widehat{\mathbf{c}}\|_2
    +\lambda\|\tilde{\mathbf{B}}_k\widehat{\mathbf{c}}\|_2\big)^2}
    {\|\tilde{\mathbf{x}}_0^{(1)}\|_2^2}\right\}\\
    &\leq c_{E,k}^+(\lambda)+\varepsilon_{\mathrm{opt}}.
\end{aligned}
\end{equation}
The $k$ acquisitions and fixed diagonal weightings cost $\mathcal{O}\big(k(\rank(\mathbf{P}_{\mathbf{x}})+\rank(\mathbf{P}_{\mathbf{b}}))\big)$, dominated by Gram-matrix formation.
Combining all costs gives
\begin{equation}
    \mathcal{O}\left(k^2\big(\rank(\mathbf{P}_{\mathbf{x}})+\rank(\mathbf{P}_{\mathbf{b}})\big)
    +k^3\log\frac{2k}{\varepsilon_{\mathrm{opt}}}\right).
\end{equation}
If instead the physical inputs $\mathbf{R}_{\mathbf{b}}\tilde{\mathbf{b}}_0^{(1)},\ldots,\mathbf{R}_{\mathbf{b}}\tilde{\mathbf{b}}_0^{(k)}$ are applied in analog and the Gram matrix $\mathbf{H}_{\mathbf{b}}=\tilde{\mathbf{B}}_k^\dagger\tilde{\mathbf{B}}_k$ is known, the $k$ analog forward acquisitions cost $\mathcal{O}\big(k\,\rank(\mathbf{P}_{\mathbf{x}})\big)$ by \Cref{ass:experimental_acquisition_cost}, and the fixed diagonal output weightings by $\mathbf{R}_{\mathbf{x}}$ likewise cost $\mathcal{O}\big(k\,\rank(\mathbf{P}_{\mathbf{x}})\big)$.
Digital input weighting and the formation of $\mathbf{H}_{\mathbf{b}}$ are omitted, so Gram-matrix formation requires only constructing $\mathbf{H}_{\mathbf{x}}=\tilde{\mathbf{X}}_k^\dagger\tilde{\mathbf{X}}_k$ in $\mathcal{O}\big(k^2\,\rank(\mathbf{P}_{\mathbf{x}})\big)$ operations, which dominates the acquisition and output-weighting costs.
Because the factorizations, conic optimization, recovery of $\widehat{\mathbf{c}}$, and evaluation of the upper bound at $\widehat{\mathbf{c}}$ depend on the inputs solely through $\mathbf{H}_{\mathbf{b}}$, the remaining post-processing cost is unchanged, yielding the analog certification cost
\begin{equation}
    \mathcal{O}\left(k^2\,\rank(\mathbf{P}_{\mathbf{x}})
    +k^3\log\frac{2k}{\varepsilon_{\mathrm{opt}}}\right).
\end{equation}
\end{proof}

\subsubsection{Lanczos Certificate}

\begin{lemma}[Certified Cumulative Weights] \label{lem:cms_cumulative_weights}
Let $k\geq1$, $\lambda>0$, and $\varepsilon_{\mathrm{opt}}\in(0,1)$.
Let $f,g\in\mathbb{R}[z]$ be supplied by their coefficients, with $f\neq0$, $\deg f\leq k$, and $\deg g\leq2k-2$.
Assume all roots of $f$ are real and simple, $f(\lambda^2)\neq0$, and
\begin{equation}
    g(\xi)>0\quad\text{whenever }f(\xi)=0,
    \qquad
    \sum_{f(\xi)=0}\frac{1}{g(\xi)}\leq1.
\end{equation}
Then exact real arithmetic computes an enclosure
\begin{equation} \label{eq:cms_cumulative_enclosure}
\begin{aligned}
    0\leq\underline{c}
    &\leq\sum_{\substack{f(\xi)=0\\ \xi<\lambda^2}}\frac{1}{g(\xi)}
    \leq\overline{c}\leq1,\\
    \overline{c}-\underline{c}&\leq\varepsilon_{\mathrm{opt}},
\end{aligned}
\end{equation}
using $\mathcal{O}\big(k^3\log(2k/\varepsilon_{\mathrm{opt}})\big)$ arithmetic operations.
A nonzero constant $f$ is allowed and gives $\underline{c}=\overline{c}=0$.
\end{lemma}

\begin{proof}
A constant $f$ has no roots, so assume $f$ is nonconstant.
For a trial weight $u\in[0,1]$, define
\begin{equation} \label{eq:cms_weight_count}
    \nu(u)=\#\{\xi<\lambda^2:f(\xi)=0,\ 1-ug(\xi)>0\}.
\end{equation}
Since $g$ is positive at the roots, this counts the selected weights $1/g(\xi)$ exceeding $u$.

For a real polynomial $h$, define
\begin{equation}
    \operatorname{TaQ}_{<\lambda^2}(h,f)
    :=\sum_{\substack{f(\xi)=0\\ \xi<\lambda^2}}\operatorname{sign}(h(\xi)).
\end{equation}
Set $g_u(z)=1-ug(z)$.
The identity $\mathds{1}[v>0]=(\operatorname{sign}(v)+\operatorname{sign}(v^2))/2$ gives
\begin{equation} \label{eq:cms_two_tarski_queries}
    \nu(u)=\frac{1}{2}\left[
    \operatorname{TaQ}_{<\lambda^2}(g_u,f)
    +\operatorname{TaQ}_{<\lambda^2}(g_u^2,f)\right].
\end{equation}
Weights equal to $u$ are excluded exactly; equal weights at different roots are counted separately.

Evaluate each interval query with the Sturm-Tarski algorithm \cite{basu2006algorithms}.
Reduce $f'h$ modulo $f$ and form the signed remainder sequence beginning with $f$ and this remainder.
Each subsequent polynomial is minus the remainder of the preceding two, stopping before a zero polynomial.
The query is the sign variation at $-\infty$ minus that at $\lambda^2$, omitting zero entries.
A zero initial remainder gives query zero.
Signs at $-\infty$ follow from leading coefficients and degrees, while $f(\lambda^2)\neq0$ excludes a root at the finite endpoint.
All degrees are $\mathcal{O}(k)$, including that of $g_u^2$, so construction, remainders and endpoint evaluation cost $\mathcal{O}(k^2)$ per count.
All sign and zero tests are exact.

The number of selected weights is $\nu(0)$.
Order them as $\omega_{(1)}\geq\cdots\geq\omega_{(\nu(0))}>0$.
Then
\begin{equation}
    \omega_{(j)}>u\quad\Longleftrightarrow\quad\nu(u)\geq j.
\end{equation}
Every weight lies in $[0,1]$ by the total-weight assumption.
Thus $\lceil\log_2(k/\varepsilon_{\mathrm{opt}})\rceil$ bisections enclose each ordered weight to width at most $\varepsilon_{\mathrm{opt}}/k$.
Summing the intervals and intersecting with $[0,1]$ proves \eqref{eq:cms_cumulative_enclosure}, since at most $k$ weights are selected.
An empty selection gives $[0,0]$.
The total cost is
\begin{equation}
    \left(1+k\left\lceil\log_2\frac{k}{\varepsilon_{\mathrm{opt}}}\right\rceil\right)
    \mathcal{O}(k^2)
    =\mathcal{O}\left(k^3\log\frac{2k}{\varepsilon_{\mathrm{opt}}}\right).
\end{equation}
\end{proof}

\begin{proof}[Proof of \Cref{th:lanczos_cms_certificate}]
The fixed diagonal weighting factors are self-adjoint and commute with the access projectors.
Thus \eqref{eq:physical_adjoint_action}-\eqref{eq:physical_round_trip_action} are admissible acquisitions applying $\tilde{\mathbf{G}}_0^\dagger$ followed by $\tilde{\mathbf{G}}_0$.
The recurrence \eqref{eq:certificate_lanczos} is exact Lanczos for $\tilde{\mathbf{G}}_0\tilde{\mathbf{G}}_0^\dagger$, starting from $\ket{\tilde{\mathbf{x}}_0^{(1)}}$, with every direction in $\operatorname{ran}(\mathbf{P}_{\mathbf{x}})$.

Define
\begin{equation}
    \mathcal{I}[h]
    :=\bra{\tilde{\mathbf{x}}_0^{(1)}}
    h(\tilde{\mathbf{G}}_0\tilde{\mathbf{G}}_0^\dagger)
    \ket{\tilde{\mathbf{x}}_0^{(1)}}.
\end{equation}
This is a positive functional with $\mathcal{I}[1]=1$.
Nonnegativity of the physical spectrum gives
\begin{equation}
    E_{\lambda}^{\perp}(\tilde{\mathbf{G}}_0, \tilde{\mathbf{x}}_0)=\mathcal{I}[\mathds{1}_{(-\infty,\lambda^2]}].
\end{equation}
Before breakdown, induction in the vector and polynomial recurrences proves \eqref{eq:certificate_polynomial_vectors}.
Consequently,
\begin{equation}
    \mathcal{I}[p_ip_j]
    =\braket{\tilde{\mathbf{x}}_0^{(i+1)}|\tilde{\mathbf{x}}_0^{(j+1)}}
    =\delta_{ij},
    \qquad 0\leq i,j\leq k-1.
\end{equation}

Assume $k\geq2$ and no breakdown.
Telescoping \eqref{eq:certificate_orthogonal_polynomials} gives
\begin{equation} \label{eq:certificate_cd_identity}
\begin{aligned}
    (z-\lambda^2)K_{k-1}(\lambda^2,z)
    ={}&(z-\lambda^2)p_{k-1}(\lambda^2)p_{k-1}(z)\\
    &+b_{k-1}\left[p_{k-2}(\lambda^2)p_{k-1}(z)
    -p_{k-1}(\lambda^2)p_{k-2}(z)\right].
\end{aligned}
\end{equation}
This Christoffel-Darboux identity uses no polynomial beyond degree $k-1$.

Let $\mathbf{T}_{k-1}$ be the measured symmetric tridiagonal matrix
\begin{equation} \label{eq:certificate_tridiagonal}
    [\mathbf{T}_{k-1}]_{ij}
    =\begin{cases}
        a_i,&i=j,\\
        b_{\min\{i,j\}},&|i-j|=1,\\
        0,&|i-j|>1,
    \end{cases}
    \qquad 1\leq i,j\leq k-1,
\end{equation}
and let $\mathbf{T}_j$ denote its leading $j\times j$ submatrix.
The determinant recurrence gives
\begin{equation} \label{eq:certificate_polynomial_determinant}
    p_j(z)=\frac{\det(z\mathbf{I}-\mathbf{T}_j)}{b_1\cdots b_j},
    \qquad1\leq j\leq k-1,
\end{equation}
with empty determinant and product equal to one.

At an ordinary cutoff, $p_{k-1}(\lambda^2)\neq0$.
Append a row and column to $\mathbf{T}_{k-1}$ with coupling $b_{k-1}\mathbf{e}_{k-1}$ and diagonal entry
\begin{equation} \label{eq:certificate_canonical_matrix}
    [\mathbf{J}_k(\lambda)]_{kk}
    =\lambda^2-b_{k-1}\frac{p_{k-2}(\lambda^2)}{p_{k-1}(\lambda^2)},
\end{equation}
where $\mathbf{e}_j$ is a standard basis vector.
By \eqref{eq:certificate_cd_identity}, $(z-\lambda^2)K_{k-1}(\lambda^2,z)$ is proportional to $\det(z\mathbf{I}-\mathbf{J}_k(\lambda))$.
Its roots are therefore the nodes of \eqref{eq:certificate_kernel_nodes}.
The matrix is real symmetric with positive subdiagonal entries, so its eigenvalues are real and simple.
An eigenvector at $\xi$ is proportional to
\begin{equation}
    \begin{bmatrix}p_0(\xi)&\cdots&p_{k-1}(\xi)\end{bmatrix}^{\mathsf{T}}.
\end{equation}
Its squared normalized first component is $1/K_{k-1}(\xi,\xi)=\omega_k(\xi)$.
The weights are positive and sum to one.

The rule is exact through degree $2k-2$.
For $0\leq j\leq k-1$,
\begin{equation}
    (\tilde{\mathbf{G}}_0\tilde{\mathbf{G}}_0^\dagger)^j
    \ket{\tilde{\mathbf{x}}_0^{(1)}}
    =
    \begin{bmatrix}
        \ket{\tilde{\mathbf{x}}_0^{(1)}}&\cdots&\ket{\tilde{\mathbf{x}}_0^{(k)}}
    \end{bmatrix}
    \mathbf{J}_k(\lambda)^j\mathbf{e}_1.
\end{equation}
Inner products of two such identities reproduce all moments through degree $2k-2$.

At an exceptional cutoff, $p_{k-1}(\lambda^2)=0$.
Consecutive orthogonal polynomials have no common root, and \eqref{eq:certificate_cd_identity} reduces to
\begin{equation}
    (z-\lambda^2)K_{k-1}(\lambda^2,z)
    =b_{k-1}p_{k-2}(\lambda^2)p_{k-1}(z).
\end{equation}
The nodes are precisely the roots of $p_{k-1}$, equivalently the eigenvalues of $\mathbf{T}_{k-1}$.
At these nodes $K_{k-1}(\xi,\xi)=K_{k-2}(\xi,\xi)$, so the weights coincide with those of the $(k-1)$-node Gaussian rule.
This rule is exact through degree $2k-3$ \cite{simon2008christoffel}.
No change to the node or weight definitions is needed.

For either rule, write
\begin{equation}
    \mathcal{Q}_{k,\lambda}[h]
    :=\sum_{\xi\in\Xi_k(\lambda)}\omega_k(\xi)h(\xi).
\end{equation}
We have established
\begin{equation} \label{eq:certificate_canonical_quadrature}
    \mathcal{I}[h]=\mathcal{Q}_{k,\lambda}[h]
    \quad\text{for}\quad
    \deg h\leq
    \begin{cases}
        2k-2,&p_{k-1}(\lambda^2)\neq0,\\
        2k-3,&p_{k-1}(\lambda^2)=0.
    \end{cases}
\end{equation}

Order the nodes as $\xi_1<\cdots<\xi_m$, with $\xi_s=\lambda^2$ and $m=k$ or $m=k-1$.
The \ac{CMS} interpolation polynomials $h^\pm$ have degree at most $2m-2$ and satisfy
\begin{equation}
\begin{aligned}
    h^-(\xi_i)&=\mathds{1}[i<s],&
    h^+(\xi_i)&=\mathds{1}[i\leq s],\\
    (h^\pm)'(\xi_i)&=0,&&i\neq s.
\end{aligned}
\end{equation}
These $2m-1$ conditions determine each polynomial uniquely.
The interpolation argument of \cite{simon2008christoffel}, with reflection for the minorant, gives
\begin{equation}
    h^-\leq\mathds{1}_{(-\infty,\lambda^2)},
    \qquad
    h^+\geq\mathds{1}_{(-\infty,\lambda^2]}
    \quad\text{on }\mathbb{R}.
\end{equation}
The extreme cases are $h^-\equiv0$ for $s=1$ and $h^+\equiv1$ for $s=m$, including the one-node rule.

Both rules integrate their interpolation polynomials exactly: the degrees are at most $2k-2$ in the ordinary case and $2k-4$ in the exceptional case.
Therefore,
\begin{equation}
\begin{aligned}
    \mathcal{I}[h^-]&=\mathcal{Q}_{k,\lambda}[h^-]=c_{E,k}^-(\lambda),\\
    \mathcal{I}[h^+]&=\mathcal{Q}_{k,\lambda}[h^+]
    =c_{E,k}^-(\lambda)+\omega_k(\lambda^2).
\end{aligned}
\end{equation}
Positivity of $\mathcal{I}$ and the baseline bound imply
\begin{equation} \label{eq:certificate_cms_inequalities}
    c_{E,k}^-(\lambda)
    \leq\mathcal{I}[\mathds{1}_{(-\infty,\lambda^2)}]
    \leq E_{\lambda}^{\perp}(\tilde{\mathbf{G}}_0, \tilde{\mathbf{x}}_0)
    \leq c_{E,k}^+(\lambda).
\end{equation}
The same identities give \eqref{eq:cms_kernel_width}.

At fixed cutoff, the next pre-breakdown rule is exact through at least degree $2k-1$, including when exceptional.
It therefore integrates the level-$k$ polynomials $h^\pm$ exactly.
Their global bounds at the new nodes give
\begin{equation}
\begin{aligned}
    c_{E,k}^-(\lambda)
    &=\mathcal{Q}_{k+1,\lambda}[h^-]\leq c_{E,k+1}^-(\lambda),\\
    \mathcal{Q}_{k+1,\lambda}[\mathds{1}_{(-\infty,\lambda^2]}]
    &\leq\mathcal{Q}_{k+1,\lambda}[h^+]
    =\mathcal{Q}_{k,\lambda}[\mathds{1}_{(-\infty,\lambda^2]}].
\end{aligned}
\end{equation}
Taking the minimum with the unchanged baseline proves upper-endpoint monotonicity in $k$.

For comparisons across cutoffs, account for the exceptional rule's lost degree of exactness.
The leading coefficient of $p_{k-1}$ is $(b_1\cdots b_{k-1})^{-1}$, and $\mathcal{I}[p_{k-1}^2]=1$.
For $\deg h\leq2k-2$, subtracting its leading term as a multiple of $p_{k-1}^2$ gives, at an exceptional cutoff,
\begin{equation} \label{eq:cms_exceptional_remainder}
    \mathcal{I}[h]-\mathcal{Q}_{k,\lambda}[h]
    =\frac{h^{(2k-2)}}{(2k-2)!}\prod_{j=1}^{k-1}b_j^2.
\end{equation}
The derivative is constant and vanishes for lower degree.
A polynomial bounded above on $\mathbb{R}$ has nonpositive coefficient at this even degree, while one bounded below has nonnegative coefficient.
Since $h^-\leq1$ and $h^+\geq0$, any such pair of degree at most $2k-2$ satisfies
\begin{equation}
    \mathcal{I}[h^-]\leq\mathcal{Q}_{k,\lambda}[h^-],
    \qquad
    \mathcal{Q}_{k,\lambda}[h^+]\leq\mathcal{I}[h^+]
\end{equation}
at every cutoff, with equality at ordinary cutoffs.

For $0<\lambda_1\leq\lambda_2$, evaluate the minorant for $\lambda_1$ in the rule for $\lambda_2$:
\begin{equation}
\begin{aligned}
    c_{E,k}^-(\lambda_1)
    &=\mathcal{I}[h^-]\leq\mathcal{Q}_{k,\lambda_2}[h^-]\\
    &\leq\mathcal{Q}_{k,\lambda_2}[\mathds{1}_{(-\infty,\lambda_2^2)}]
    =c_{E,k}^-(\lambda_2).
\end{aligned}
\end{equation}
Conversely, evaluate the majorant for $\lambda_2$ at $\lambda_1$:
\begin{equation}
\begin{aligned}
    \mathcal{Q}_{k,\lambda_1}[\mathds{1}_{(-\infty,\lambda_1^2]}]
    &\leq\mathcal{Q}_{k,\lambda_1}[h^+]\\
    &\leq\mathcal{I}[h^+]
    =\mathcal{Q}_{k,\lambda_2}[\mathds{1}_{(-\infty,\lambda_2^2]}].
\end{aligned}
\end{equation}
The baseline is nondecreasing in $\lambda$, so taking its minimum preserves the upper ordering.
The level-$1$ orderings follow from its zero lower bound and baseline upper bound.

If the first breakdown occurs at step $k-1$, $\mathbf{T}_{k-1}$ is defined but $p_{k-1}$ is not formed.
The Lanczos relation closes:
\begin{equation}
\begin{aligned}
    &\tilde{\mathbf{G}}_0\tilde{\mathbf{G}}_0^\dagger
    \begin{bmatrix}
        \ket{\tilde{\mathbf{x}}_0^{(1)}}&\cdots&\ket{\tilde{\mathbf{x}}_0^{(k-1)}}
    \end{bmatrix}\\
    &\qquad=
    \begin{bmatrix}
        \ket{\tilde{\mathbf{x}}_0^{(1)}}&\cdots&\ket{\tilde{\mathbf{x}}_0^{(k-1)}}
    \end{bmatrix}\mathbf{T}_{k-1}.
\end{aligned}
\end{equation}
This subspace is invariant, so its tridiagonal matrix represents the spectral distribution at $\ket{\tilde{\mathbf{x}}_0^{(1)}}$ exactly.
Consequently, defining
\begin{equation}
    c_{E,k}^-(\lambda)=c_{E,k}^+(\lambda)
    :=\mathbf{e}_1^\dagger\mathds{1}_{[0,\lambda^2]}(\mathbf{T}_{k-1})\mathbf{e}_1,
\end{equation}
where $\mathds{1}_{[0,\lambda^2]}(\mathbf{T}_{k-1})$ is the spectral projector of $\mathbf{T}_{k-1}$ onto $[0,\lambda^2]$, yields $c_{E,k}^-(\lambda)=E_{\lambda}^{\perp}(\tilde{\mathbf{G}}_0, \tilde{\mathbf{x}}_0)=c_{E,k}^+(\lambda)$.
Both endpoints include any cutoff weight.
The exact loss belongs to every preceding interval and is nondecreasing in $\lambda$, preserving both orderings at termination.

Before breakdown, apply \Cref{lem:cms_cumulative_weights} with
\begin{equation}
    f(z)=K_{k-1}(\lambda^2,z),
    \qquad
    g(z)=K_{k-1}(z,z).
\end{equation}
Their degrees are at most $k-1$ and $2k-2$.
The roots of $f$ are real and simple, their total weight is $1-\omega_k(\lambda^2)\leq1$, and $f(\lambda^2)=g(\lambda^2)\geq1$.
All hypotheses hold, including constant $f$.
The lemma encloses the strict cumulative sum.
Compute $\omega_k(\lambda^2)=1/K_{k-1}(\lambda^2,\lambda^2)$ exactly and return
\begin{equation} \label{eq:cms_kernel_evaluated_endpoints}
\begin{aligned}
    \widehat{c}_{E,k}^-(\lambda)&=\underline{c},\\
    \widehat{c}_{E,k}^+(\lambda)
    &=\min\{c_{E,1}^+(\lambda),\,\overline{c}+\omega_k(\lambda^2)\}.
\end{aligned}
\end{equation}
The cumulative-sum enclosure has width at most $\varepsilon_{\mathrm{opt}}$.
Adding the exact cutoff weight and taking the baseline minimum proves \eqref{eq:cms_evaluated_endpoints}.
Both returned values lie in $[0,1]$.

At breakdown, instead use
\begin{equation}
    f(z)=\det(z\mathbf{I}-\mathbf{T}_{k-1}),
    \qquad
    g(z)=K_{k-2}(z,z).
\end{equation}
The eigenvector recurrence gives weights $1/g(\xi)$ at the roots.
The cutoff weight is
\begin{equation}
    \omega_\lambda=
    \begin{cases}
        1/g(\lambda^2),&f(\lambda^2)=0,\\
        0,&f(\lambda^2)\neq0.
    \end{cases}
\end{equation}
If the cutoff is a root, divide $f$ by $z-\lambda^2$ before applying \Cref{lem:cms_cumulative_weights}.
Simplicity makes the removal exact and leaves a polynomial nonzero at the cutoff.
Otherwise leave $f$ unchanged.
The resulting enclosure covers the remaining strict sum, and we return
\begin{equation}
\begin{aligned}
    \widehat{c}_{E,k}^-(\lambda)&=\underline{c}+\omega_\lambda,\\
    \widehat{c}_{E,k}^+(\lambda)
    &=\min\{c_{E,1}^+(\lambda),\,\overline{c}+\omega_\lambda\}.
\end{aligned}
\end{equation}
The exact endpoints equal the closed sum, bounded by the baseline, so \eqref{eq:cms_evaluated_endpoints} also holds at breakdown.
The exact endpoints coincide, although their finite-accuracy enclosures need not.

Constructing the acquired polynomials by recurrence costs $\mathcal{O}(k^2)$.
At fixed threshold, forming $K_{k-1}(\lambda^2,z)$ costs $\mathcal{O}(k^2)$, while direct multiplication forms $K_{k-1}(z,z)$ in $\mathcal{O}(k^3)$.
At breakdown, the tridiagonal determinant recurrence forms $f$ in $\mathcal{O}(k^2)$.
Cutoff tests, root removal, and cutoff-weight evaluation fit within this bound.
The scalar cost is therefore dominated by \Cref{lem:cms_cumulative_weights}:
\begin{equation}
    \mathcal{O}\left(k^3\log\frac{2k}{\varepsilon_{\mathrm{opt}}}\right).
\end{equation}
For $k=1$, direct baseline evaluation suffices.

The target experiment uses one forward acquisition; each completed roundtrip uses one acquisition of each type.
Fixed diagonal weightings, inner products, norms and vector updates cost $\mathcal{O}(\rank(\mathbf{P}_{\mathbf{x}})+\rank(\mathbf{P}_{\mathbf{b}}))$ per step, while full reorthogonalization in $\operatorname{ran}(\mathbf{P}_{\mathbf{x}})$ costs $\mathcal{O}(j\,\rank(\mathbf{P}_{\mathbf{x}}))$ at step $j$, summing to $\mathcal{O}\big(k^2\,\rank(\mathbf{P}_{\mathbf{x}})\big)$ over $k-1$ steps.
Combining these costs with \Cref{ass:experimental_acquisition_cost} proves \eqref{eq:cms_certification_cost}.
If instead analog roundtrip access is available with $\mathbf{R}_{\mathbf{b}}=\mathbf{P}_{\mathbf{b}}$, $\mathbf{b}_0$ is applied in analog, and $\|\tilde{\mathbf{b}}_0\|_2^2$ is known, self-adjointness of the weighting factors and $\operatorname{ran}(\bar{\mathbf{G}}_0^\dagger)\subseteq\operatorname{ran}(\mathbf{P}_{\mathbf{b}})$ give $\tilde{\mathbf{G}}_0\tilde{\mathbf{G}}_0^\dagger=\mathbf{R}_{\mathbf{x}}\bar{\mathbf{G}}_0\bar{\mathbf{G}}_0^\dagger\mathbf{R}_{\mathbf{x}}$.
Because $\mathbf{R}_{\mathbf{x}}$ commutes with $\mathbf{P}_{\mathbf{x}}$ and every Lanczos vector lies in $\operatorname{ran}(\mathbf{P}_{\mathbf{x}})$, each completed roundtrip replaces \eqref{eq:physical_adjoint_action}-\eqref{eq:physical_round_trip_action} by the single admissible query $\mathbf{R}_{\mathbf{x}}\mathcal{O}_{\bar{\mathbf{G}}_0\bar{\mathbf{G}}_0^\dagger}(\mathbf{R}_{\mathbf{x}}\ket{\tilde{\mathbf{x}}_0^{(j)}})$, leaving \eqref{eq:certificate_lanczos} and all derived quantities unchanged.
By \Cref{lem:single_experiment_certificate} and \Cref{ass:experimental_acquisition_cost}, the initial analog target acquisition, normalization of $\ket{\tilde{\mathbf{x}}_0^{(1)}}$, and baseline evaluation $c_{E,1}^+(\lambda)$ cost $\mathcal{O}(\rank(\mathbf{P}_{\mathbf{x}}))$.
Each of the $k-1$ analog roundtrip acquisitions likewise costs $\mathcal{O}(\rank(\mathbf{P}_{\mathbf{x}}))$ by \Cref{ass:experimental_acquisition_cost}, and because no intermediate vector in $\operatorname{ran}(\mathbf{P}_{\mathbf{b}})$ is formed, the fixed diagonal weightings by $\mathbf{R}_{\mathbf{x}}$, inner products, norms, and reorthogonalized vector updates in \eqref{eq:certificate_lanczos} cost $\mathcal{O}(j\,\rank(\mathbf{P}_{\mathbf{x}}))$ at step $j$.
Combining these $\mathcal{O}\big(k^2\,\rank(\mathbf{P}_{\mathbf{x}})\big)$ costs with the unchanged scalar post-processing bound proves \eqref{eq:cms_certification_cost_rt}.
\end{proof}

\section{End-to-End Cost} \label{s:advantage_results}

\begin{proof}[Proof of \Cref{cor:certified_verification_cost}]
Set $\varepsilon_{\mathbf{Q}}=\Delta/8$ as in \Cref{th:certified_spectral_verification}.
Substitute the normalization of \Cref{th:precond_system} into the degree and encoding accuracy of \Cref{lem:spectral_instrument}:
\begin{equation}
\begin{aligned}
    d &= \mathcal{O}\!\left(\frac{\|\bar{\mathbf{x}}_T\|_2 \|\bar{\mathbf{b}}_T\|_2}{\lambda \tilde{\gamma}_{\mathbf{x}} \tilde{\gamma}_{\mathbf{b}}} \log\frac{8}{\Delta}\right), \\
    \varepsilon_{\tilde{\mathbf{G}}} &= \mathcal{O}\!\left(\frac{\lambda \Delta}{\log(8/\Delta)}\right).
\end{aligned}
\end{equation}
Taking the minimum with $\delta_{\mathrm{amp}}$ in \eqref{eq:certified_runtime_encoding_precision} also ensures $\varepsilon_{\tilde{\mathbf{G}}}<2\delta_{\mathrm{amp}}$.

The outer \ac{AE} procedure uses $\mathcal{O}(Q_{\mathrm{AE}})$ residual-circuit applications and preparations of $\ket{\tilde{\mathbf{x}}_0}$.
Each residual circuit uses $\mathcal{O}(Q_{\mathrm{spec}})$ queries to $\mathcal{U}_{\tilde{\mathbf{G}}}$ or its inverse.
Data preparation therefore contributes
\begin{equation}
    \mathcal{O}\big(Q_{\mathrm{AE}}C(O_{\tilde{\mathbf{x}}_0})\big),
\end{equation}
while the model-dependent contribution is
\begin{equation}
    \mathcal{O}\big(Q_{\mathrm{AE}}Q_{\mathrm{spec}}C_{\tilde{\mathbf{G}}}\big).
\end{equation}

One query to $\mathcal{U}_{\tilde{\mathbf{G}}}$ consists of the central propagator and the independently amplified local factors.
Collecting the Hamiltonian-query costs into $C(\mathcal{U}_{\mathbf{H}})$ gives \eqref{eq:runtime_C_bridge}.
The output factor is repeated
\begin{equation}
    Q_{\mathrm{amp},\mathbf{x}}
    =\mathcal{O}\!\left(\frac{\tilde{\gamma}_{\mathbf{x}}}{\delta_{\mathrm{amp}}}
    \log\frac{T}{\varepsilon_{\tilde{\mathbf{G}}}}\right)
\end{equation}
times, with $Q_{\mathrm{amp},\mathbf{x}}=1$ when $\tilde{\gamma}_{\mathbf{x}}=1$.
Each repetition contains local propagation over $T_{\mathbf{x}}$, one output marking query, and one output-envelope preparation query, giving \eqref{eq:runtime_C_x}.
The same argument gives \eqref{eq:runtime_C_b}.
Thus
\begin{equation}
    C_{\tilde{\mathbf{G}}}=C_{\mathbf{x}}+C_{\mathrm{bridge}}+C_{\mathbf{b}}.
\end{equation}
Adding setup and the selected certification cost proves \eqref{eq:certified_verification_total_cost}.
\end{proof}

\section{Acoustic Example} \label{s:acoustic_apx}
\subsection{Pseudospectral Gradient Norm}

\begin{proof}[Proof of \Cref{lem:staggered_gradient_norm}]
Fourier diagonalization of $\mathbf{T}^\dagger\mathbf{T}$ in \eqref{eq:application_staggered_derivative} gives
\begin{equation}
    \|\mathbf{T}\|^2
    =\max_{\mathbf{q}}\sum_{d=0}^{D-1}
    \left(\frac{2\pi q_d}{M^{1/D}\Delta x}\right)^2
    =\frac{D\pi^2}{(\Delta x)^2}.
\end{equation}
The phase factors have unit modulus, and the maximum is attained at $q_d=-M^{1/D}/2$ in every coordinate direction.
\end{proof}

\subsection{Pseudospectral Hamiltonian Encoding}

\begin{proof}[Proof of \Cref{lem:staggered_hamiltonian_encoding}]
Embed the scalar and directional spaces by zero padding, including projectors onto their valid labels.
Prepare the direction register as $D^{-1/2}\sum_{d=0}^{D-1}\ket{d}$ and apply $\mathrm{FT}^\dagger$ to the spatial register.

Prepare an auxiliary register uniformly over $r=0,\dots,M^{1/D}-1$.
Conditioned on $(d,\mathbf{q})$, apply $(-1)^{\mathds{1}[r\geq M^{1/D}/2+q_d]}$ using reversible comparison and phase kickback.
Uncompute the comparison workspace and undo uniform preparation.
Projection of the auxiliary register onto zero gives
\begin{equation}
    \frac{1}{M^{1/D}}\sum_{r=0}^{M^{1/D}-1}
    (-1)^{\mathds{1}[r\geq M^{1/D}/2+q_d]}
    =\frac{2q_d}{M^{1/D}}.
\end{equation}
There are $M^{1/D}/2+q_d$ positive phases and $M^{1/D}/2-q_d$ negative phases.
The auxiliary register is a block-encoding ancilla; only the comparison workspace must return deterministically to zero.

Apply $\mathrm{i}e^{\mathrm{i}\pi q_d/M^{1/D}}$ and then $\mathrm{FT}$.
By \eqref{eq:application_staggered_derivative}, the resulting block is $\Delta x\,\mathbf{T}/(\sqrt{D}\,\pi)$.
Comparison, diagonal phases and support checks use $\mathcal{O}(\log N)$ gates and ancillas.
For fixed $D$, the two spatial \acp{FT} use $\mathcal{O}(\log^2N)$ gates \cite{li2023efficient}.
The gradient encoding is exact in the stated gate model.

For $\mathbf{R}\in\{\mathbf{M}^{-1/2},\mathbf{K}^{1/2}\}$, the construction $(O_{\mathbf{R}}+O_{\mathbf{R}}^\dagger)/2$ encodes $\mathbf{R}/\|\mathbf{R}\|$ with error at most $\varepsilon_{\mathbf{H}}/(2\alpha_{\mathbf{H}})$.
Compose the material and gradient encodings on separate ancillas.
Their normalization is
\begin{equation}
    \frac{\sqrt{D}\,\pi}{\Delta x}
    \|\mathbf{K}^{1/2}\|\,\|\mathbf{M}^{-1/2}\|
    =\alpha_{\mathbf{H}}.
\end{equation}
All normalized factors and implemented blocks are contractions, so the normalized product error is at most $\varepsilon_{\mathbf{H}}/\alpha_{\mathbf{H}}$ \cite{gilyen_quantum_2019}.

Applying the weighted-gradient encoding on $\ket{0}$ and its inverse on $\ket{1}$ of the block register, followed by Pauli $Y$ on the block register, implements the Hermitian dilation defining $\mathbf{H}$.
Normalization and error are preserved because an off-diagonal Hermitian block matrix has the norm of its off-diagonal block.
The unnormalized error is therefore at most $\varepsilon_{\mathbf{H}}$.
Control, inversion and dilation preserve the stated asymptotic resource bounds.
\end{proof}

\subsection{Numerical Model} \label{app:numerical_model}

This appendix specifies the material generator, discrete geometry, time-reversed source, and classical propagation method used in \Cref{ss:numerical_experiments}.
We simulate forward, adjoint, and roundtrip acquisitions by classical first-order wave propagation on eleven periodic lattices over the physical domain $[-1,1)^2$.
The grid widths range from $M^{1/2}=96$ to $512$, giving grid spacing $\Delta x=2/M^{1/2}$ and total dimension $N=3M$ up to $786\,432$.
The periodic staggered Fourier gradient in \eqref{eq:application_staggered_derivative} is evaluated using the \ac{FFT}.
The time evolution uses Chebyshev matrix-exponential integration converged to tolerance $2\times10^{-13}$ through a uniform Bessel tail bound.
On each grid we record the scalar pressure component at the four fixed interior receivers over $t\in[0,17/15)$ at $T=M^{1/2}$ uniform time samples.
This fixes the time step to $\Delta t=(17/15)/M^{1/2}=\frac{17}{30}\Delta x$.

We consider ten model seeds $s\in\{0,\ldots,9\}$.
All models share one smooth low-wavenumber macroscopic background at $\ell=0$ inside the interior disk $r<0.5$ outside the four receiver bubbles, and differ in their progressive fine-scale microstructure layers for $\ell\in\{1,\ldots,7\}$.
Let $w(\mathbf{r})\in[0,1]$ be a smooth interior window that equals zero for $r\geq 0.5$ and inside each receiver bubble $d_q\leq r_b=0.05$, and transitions smoothly over taper width $w_{\mathrm{taper}}=0.04$ via $w(\mathbf{r})=s\bigl((0.5-r)/w_{\mathrm{taper}}\bigr)\prod_{q=1}^{4}s\bigl((d_q-r_b)/w_{\mathrm{taper}}\bigr)$, where $s(u)=0$ for $u\leq 0$, $s(u)=1$ for $u\geq 1$, and $s(u)=\frac{1}{2}\bigl(1+\tanh((2u-1)/(2u(1-u)))\bigr)$ for $0<u<1$.
The shared background combines six cosine modes, two at each frequency in $\{0.9,1.4,2.0\}$ with fixed random directions, phases, and amplitudes in $[-1,1]$ from seeds $9990$ and $9991$, mapped through $f_{\mathrm{bg}}(\mathbf{r})=1+w(\mathbf{r})\bigl(\exp(a_{\mathrm{bg}}\tanh(u_{\mathrm{bg}}(\mathbf{r})/\sqrt{3}))-1\bigr)$ with $a_{\mathrm{bg}}=0.08$ to define $c_{\mathrm{bg}}(\mathbf{r})$ and $\rho_{\mathrm{bg}}(\mathbf{r})$, giving $m_{\mathrm{bg}}=(\rho_{\mathrm{bg}}c_{\mathrm{bg}}^2)^{-1}$ and $k_{\mathrm{bg}}=\rho_{\mathrm{bg}}^{-1}$.

Each model seed pairs two independent fine-scale realizations of the same smooth zero-mean construction, using field seed $2s$ for the compressibility $m(\mathbf{r})=(\rho c^2)^{-1}$ and field seed $2s+1$ for the inverse density $k(\mathbf{r})=\rho^{-1}$.
For material level $\ell\in\{0,1,\ldots,7\}$, we sum $\ell$ equal-variance smooth layers indexed by $j=0,\ldots,\ell-1$ with geometrically spaced wavelengths $\lambda_j$ from $0.16$ down to $0.05$, normalized by the full-family norm $W_7=\sqrt{7}$,
\begin{equation} \label{eq:numerical_material}
    \xi_\ell(\mathbf{r})
    = \frac{1}{\sqrt{2}\,W_7}\sum_{j=0}^{\ell-1}
      \bigl(\chi_j(\mathbf{r})+\psi_j(\mathbf{r})\bigr).
\end{equation}
Here $\chi_j(\mathbf{r})=2\sin(2\pi u_j/\lambda_j+\phi_{j,x})\sin(2\pi v_j/\lambda_j+\phi_{j,y})$ is a smooth rotated sinusoidal checkerboard of wavelength $\lambda_j$ in rotated coordinates $u_j=\cos\varphi_j\,x+\sin\varphi_j\,y$ and $v_j=-\sin\varphi_j\,x+\cos\varphi_j\,y$ with random angle $\varphi_j\in[0,\pi)$ and phases $\phi_{j,x},\phi_{j,y}\in[0,2\pi)$, and $\psi_j(\mathbf{r})=\sqrt{2}\sin\!\big(2\pi(\cos\theta_j\,x+\sin\theta_j\,y)/\lambda_j+\phi_j\big)$ is an oblique smooth harmonic grating whose angle $\theta_j$ is offset from $\varphi_j$ by $\pi/4$ plus a uniform perturbation in $[-0.2,0.2]$ with random phase $\phi_j\in[0,2\pi)$.
For $\ell=0$, the empty sum gives $\xi_0\equiv 0$.
The material coefficients are then evaluated via odd-symmetric saturation as
\begin{equation} \label{eq:numerical_material_mk}
    m_\ell(\mathbf{r})=m_{\mathrm{bg}}(\mathbf{r})\bigl(1+\eta_{m,\ell}(\mathbf{r})\bigr),
    \qquad
    k_\ell(\mathbf{r})=k_{\mathrm{bg}}(\mathbf{r})\exp\!\bigl(\eta_{k,\ell}(\mathbf{r})\bigr),
\end{equation}
where $\eta_{m,\ell}(\mathbf{r})=\beta_m w(\mathbf{r})\tanh\!\bigl(g\,\xi_{m,\ell}(\mathbf{r})\bigr)$ and $\eta_{k,\ell}(\mathbf{r})=\beta_k w(\mathbf{r})\tanh\!\bigl(g\,\xi_{k,\ell}(\mathbf{r})\bigr)$, with $\beta_m=0.55$, $\beta_k=0.45$, and $g=2.4$.
Because $\eta_{m,\ell}$ has zero local mean and $\eta_{k,\ell}$ is zero-mean and odd-symmetric, this construction preserves the macroscopic mean compressibility and the two-dimensional homogenized effective inverse density across seeds and levels, while keeping the smooth wave-speed and density fields bounded across all ten realizations with $c\in[0.60,2.01]$ and $\rho\in[0.59,1.67]$.

The exterior input subspace $\mathbf{P}_{\mathbf{b}}$ consists of all staggered particle-velocity grid points in the bounded shell $0.5\leq r\leq0.7$.
On the discrete lattice, these are the staggered velocity points at distance between $M^{1/2}/4-1/2$ and $7M^{1/2}/20-1/2$ from the center.
They account for roughly $12.5\%$ of the total state degrees of freedom.
The entire exterior region $r\geq0.5$ comprising $\mathbf{P}_{\mathbf{b}}$ and the outer buffer $r>0.7$ is fixed to homogeneous parameters $c_{\mathrm{hom}}=1.0$ and $\rho_{\mathrm{hom}}=1.0$ with unit impedance $Z=\rho_{\mathrm{hom}}c_{\mathrm{hom}}=1.0$.
The four fixed interior receivers are drawn once deterministically with seed $12345$ uniformly by area inside $r\leq0.38$ with minimum separation $0.25$, giving $\mathbf{r}_1\approx(-0.0738,0.1655)$, $\mathbf{r}_2\approx(-0.1517,-0.3035)$, $\mathbf{r}_3\approx(0.2911,-0.1114)$, and $\mathbf{r}_4\approx(0.2557,0.1759)$, and snapped to the nearest grid point on each lattice.
Each receiver is surrounded by a homogeneous bubble of radius $r_b=0.05$ with the same impedance and fixed homogeneous parameters $c=1.0$ and $\rho=1.0$.
Heterogeneity from the background and fine-scale microstructure is therefore confined to the interior disk $r<0.5$ outside the four receiver bubbles.

For each generating model, the reference source $\mathbf{b}_0$ is formed by time reversal from a unit-norm target waveform $\mathbf{e}_*\in\operatorname{ran}(\mathbf{P}_{\mathbf{x}})$ consisting of identical simultaneous Gaussian energy-weighted pressure pulses at all four receivers.
Each pulse is centered at focal time $t_{\mathrm{focus}}=0.85$, corresponding to sample index $i_0=\operatorname{round}(\frac{3}{4}T)$, with temporal standard deviation $\sigma_t=8\Delta t$, i.e., proportional to $\exp\!\bigl(-\frac{1}{2}((i-i_0)/8)^2\bigr)$ at time sample $i\in\{0,\ldots,T-1\}$ with equal amplitude at all four receivers and jointly normalized to $\|\mathbf{e}_*\|_2=1$.
This resolves $95\%$ of the pulse energy with more than $10$ grid points per wavelength even at $c=0.5$.
It is propagated by the adjoint operator to $t=0$, projected onto $\mathbf{P}_{\mathbf{b}}$ across the staggered particle-velocity components $v_x$ and $v_y$, and normalized so that $\|\mathbf{b}_0\|_2=1$.

In the classical emulation of the certification procedure, we use two-pass classical Gram-Schmidt reorthogonalization in $\operatorname{ran}(\mathbf{P}_{\mathbf{x}})$ for the Lanczos vectors.
For the geometric bisection we use relative width $2^{-8}$ and stopping factor $\kappa=1.5$.
The scalar \ac{CMS} endpoints \eqref{eq:cms_evaluated_endpoints} are enclosed to accuracy $\varepsilon_{\mathrm{opt}}=10^{-6}$ in outward-rounded dyadic interval arithmetic directly on the Gauss-Radau tridiagonal matrix.

\subsection{Analog Experimental Access} \label{app:analog_experimental_access}

Here we outline a possible analog realization of the roundtrip access in \Cref{def:roundtrip_acquisition_oracle} for the wave problem of \Cref{ss:numerical_experiments}.
The generating medium has a heterogeneous interior, four localized scalar pressure receivers, and a homogeneous exterior at $r\geq0.5$ containing the bounded source shell $0.5\leq r\leq0.7$ on which the single-time input acts across both particle-velocity components.
We use all four receivers also as phase-synchronized calibrated pressure sources and assume lossless propagation, with the outer boundary sufficiently far away to have no effect during either propagation leg.
We write $\mathbf{P}_{\mathbf{b}}=\ket{0}\!\bra{0}\otimes\mathbf{P}_{\mathbf{b}}^{(0)}$ to distinguish its spatial support from its single input time.

In the acoustic identification of \Cref{s:acoustic_hamiltonian}, $\mathbf{v}$ is pressure and $-\mathbf{f}$ is particle velocity.
Let $\mathbf{P}_{\mathrm{p}}=\diag(\mathbf{I}_M,\mathbf{0}_K)$ retain only pressure and define
\begin{equation}
    \mathbf{J}=2\mathbf{P}_{\mathrm{p}}-\mathbf{I}_N
    =\diag(\mathbf{I}_M,-\mathbf{I}_K).
\end{equation}
Thus $\mathbf{J}$ reverses particle velocities while leaving pressure unchanged.
It commutes with the diagonal weighting and with $\mathbf{P}_{\mathbf{b}}^{(0)}$.
The off-diagonal Hamiltonian of \Cref{s:ham_form} gives
\begin{equation} \label{eq:analog_time_reversal}
    \mathbf{J}\mathbf{H}_0\mathbf{J}=-\mathbf{H}_0,
    \qquad
    \mathbf{J}\mathbf{U}_0(t)\mathbf{J}
    =e^{\mathrm{i}\mathbf{H}_0t}
    =\mathbf{U}_0(t)^\dagger.
\end{equation}
This relates acoustic time reversal to adjoint propagation \cite{fink1992time}.

For a query $\mathbf{x}\in\operatorname{ran}(\mathbf{P}_{\mathbf{x}})$, let $\mathbf{x}_i$ be its spatial block at time $i\Delta t$.
Because $\mathbf{P}_{\mathbf{x}}$ retains only pressure, every query satisfies $\mathbf{J}\mathbf{x}_i=\mathbf{x}_i$.
Since $\mathbf{P}_{\mathbf{b}}^{(0)}$ selects exterior velocities while $\mathbf{x}_0$ is interior pressure, $\mathbf{P}_{\mathbf{b}}^{(0)}\mathbf{x}_0=\mathbf{0}$, so the $i=0$ term does not contribute to $\bar{\mathbf{G}}_0^\dagger\mathbf{x}$.
Starting from rest, we therefore inject the pressure samples $\mathbf{x}_i=\mathbf{J}\mathbf{x}_i$ for $i=1,\ldots,T-1$ at physical times $t_{\max}-i\Delta t\in(0,t_{\max})$, where $t_{\max}=T\Delta t$.
At the end of this first leg the weighted state is $\boldsymbol{\psi}=\sum_{i=1}^{T-1}\mathbf{U}_0(i\Delta t)\mathbf{J}\mathbf{x}_i$.
By \eqref{eq:analog_time_reversal} and $\mathbf{J}^2=\mathbf{I}_N$, this yields
\begin{equation} \label{eq:analog_adjoint_preparation}
    \begin{aligned}
        \bar{\mathbf{G}}_0^\dagger\mathbf{x}
        &=\ket{0}\otimes\mathbf{P}_{\mathbf{b}}^{(0)}
          \sum_{i=0}^{T-1}\mathbf{U}_0(i\Delta t)^\dagger\mathbf{x}_i\\
        &=\ket{0}\otimes\mathbf{J}\mathbf{P}_{\mathbf{b}}^{(0)}\boldsymbol{\psi}.
    \end{aligned}
\end{equation}
For the target query $\mathbf{e}_*$, this consists of identical simultaneous time-reversed Gaussian pressure pulses at all four receivers centered at $t_{\max}-t_{\mathrm{focus}}$ with $t_{\mathrm{focus}}=0.85$ and width $\sigma_t=8\Delta t$, propagated up to $t_{\max}=17/15$ before the intervention.
The desired roundtrip is therefore the measured forward response from the initial state $\mathbf{J}\mathbf{P}_{\mathbf{b}}^{(0)}\boldsymbol{\psi}$.

Because $\mathbf{P}_{\mathbf{b}}^{(0)}$ selects only the two particle-velocity components in the bounded exterior shell $0.5\leq r\leq0.7$, we have $\mathbf{P}_{\mathrm{p}}\mathbf{P}_{\mathbf{b}}^{(0)}=0$ and thus
\begin{equation}
    \mathbf{J}\mathbf{P}_{\mathbf{b}}^{(0)}
    =-\mathbf{P}_{\mathbf{b}}^{(0)}
    =\bigl(\mathbf{I}_N-\mathbf{P}_{\mathbf{b}}^{(0)}\bigr)-\mathbf{I}_N.
\end{equation}
The velocity-reset and control runs start their second legs from
$\bigl(\mathbf{I}_N-\mathbf{P}_{\mathbf{b}}^{(0)}\bigr)\boldsymbol{\psi}$
and $\boldsymbol{\psi}$, respectively.
Their difference is therefore exactly the required spatial adjoint state
$\mathbf{J}\mathbf{P}_{\mathbf{b}}^{(0)}\boldsymbol{\psi}$.
Repeating the same first-leg excitation and retaining a common amplitude calibration, linearity gives
\begin{equation} \label{eq:analog_two_experiments}
    \bar{\mathbf{G}}_0\bar{\mathbf{G}}_0^\dagger\mathbf{x}
    =\mathbf{x}_{\mathrm{vel}}-\mathbf{x}_{\mathrm{ctrl}}.
\end{equation}
This identity holds for every query used in certification under the stated lossless-propagation and ideal-reset assumptions.

The two-experiment procedure is as follows.
In the control, we apply the receiver excitation over the first interval and simply continue the evolution for another $t_{\max}$, without any projection.
In the second experiment, we repeat the excitation, reset both particle-velocity components in the bounded exterior shell $0.5\leq r\leq0.7$ at $t_{\max}$ while preserving pressure and the rest of the field, and then continue under the original dynamics for another $t_{\max}$.
This means we apply, for example, instantaneous full dissipation of the velocity components through changes of the material properties.
Both runs therefore last $2t_{\max}$, with the first interval including the time-reversed query waveforms.
We record the pressure at all four receivers over the second interval and take the signed difference $\mathbf{x}_{\mathrm{vel}}-\mathbf{x}_{\mathrm{ctrl}}$, without separately normalizing the traces.
For the numerical target waveform, the first interval injects these time-reversed pressure pulses simultaneously over $(0,17/15)$, and the second records the full relative window $[0,17/15)$ (physical times $[17/15,34/15)$).

A possible physical mechanism for the reset is a short, strong damping pulse which arrests particle motion before the compression changes appreciably, motivated by experimental damping-driven time reversal \cite{hidalgo2023damping}.
Related water-wave experiments demonstrate analog time reversal and temporal wave control without recording and replaying the intermediate field \cite{bacot2016time,bacot2019phase,peng2020time,apffel2022frequency,apffel2022disordered}.
These results support the physical principle, while leaving an exact experimental realization of our tested setup open.

Under these assumptions, the exterior field remains analog and only the receiver waveforms are digitally specified, recorded, and combined.
The constant number of experiments and the subtraction therefore require $\mathcal{O}(\rank(\mathbf{P}_{\mathbf{x}}))=\mathcal{O}(N^{1/2})$ classical arithmetic operations, as assumed in \Cref{ass:experimental_acquisition_cost}.
Since $\mathbf{R}_{\mathbf{b}}=\mathbf{P}_{\mathbf{b}}$, applying the fixed $\mathbf{R}_{\mathbf{x}}$ before and after the roundtrip gives the corresponding weighted acquisition.
The attainable accuracy and refinement range remain application-dependent.
A quantitative acquisition-error analysis for certification is left for future work.

\end{document}